%% file: paper.tex
\documentclass[11pt]{article}

\usepackage[margin=1in]{geometry}
\usepackage{graphicx} 

\usepackage{subcaption}
 
\usepackage[T1]{fontenc}
\usepackage[utf8]{inputenc}
\usepackage[english]{babel}	

\usepackage[hidelinks,draft=false]{hyperref}
\usepackage[dvipsnames]{xcolor}

\usepackage{amsmath}    
\usepackage{amssymb}    
\usepackage{amsthm}     
\usepackage{mathtools}  
\usepackage{amsfonts}   
\usepackage{bm}         
\usepackage{bbm}        
\usepackage{thmtools}   
\usepackage{nicefrac}   
\usepackage{mathrsfs}   
\usepackage{stmaryrd}   

\usepackage{centernot} 
\usepackage{ tipa }

\usepackage{enumitem}

\usepackage[rightcaption]{sidecap}

\usepackage{xparse}

\usepackage{tikz}
\usetikzlibrary{decorations.pathreplacing}
\usetikzlibrary{arrows}
\usetikzlibrary{arrows.meta}
\usetikzlibrary{patterns}
\usetikzlibrary{patterns.meta}
\usetikzlibrary{decorations.pathreplacing}
\usetikzlibrary{positioning}

\usepackage{orcidlink}

\makeatletter
\renewcommand{\@fnsymbol}[1]{%
    \ensuremath{%
        \ifcase#1\or
        \dagger\or
        \ddagger\or
        \mathsection\or
        \mathparagraph\or
        \Vert\or
        \dagger\dagger\or
        \ddagger\ddagger
        \else\@ctrerr\fi
    }%
}
\makeatother

\definecolor{li}{HTML}{00677C} %
\definecolor{wi}{HTML}{A4C73B} %
\definecolor{ti}{HTML}{F29400} %
\definecolor{si}{HTML}{E43117} %
\definecolor{vi}{HTML}{39842E} %
\definecolor{hi}{HTML}{9B0a7d} %
\definecolor{di}{HTML}{B062D3} 
\definecolor{ki}{HTML}{9EDDE3}

\definecolor{myblue1}{RGB}{166,206,227}
\definecolor{myblue2}{RGB}{31,120,180}
\definecolor{mygreen1}{RGB}{178,223,138}
\definecolor{mygreen2}{RGB}{51,160,44}
\definecolor{mypink}{RGB}{255,200,210}
\definecolor{myorange}{RGB}{245,150,0}

\definecolor{colorSpecialItems}{HTML}{E4622B} 
\definecolor{colorRemovedItems}{HTML}{26A7E4} 
\definecolor{colorNamedItems}{HTML}{D2EDFD} 
\definecolor{colorBackgroundItems}{HTML}{D0CEC5} 
\definecolor{colorDiscardedItems}{HTML}{f45b69} 
\definecolor{colorGreenSoft}{HTML}{CCFB7B} 

\colorlet{colora}{myblue1} 

\colorlet{colorb}{mygreen1}

\colorlet{colorc}{myblue2!90!white}

\colorlet{colord}{mygreen2}

\colorlet{colore}{mygreen1}

\colorlet{colorf}{li!60!white}
\colorlet{colorg}{vi!60!white}
\colorlet{colorh}{ti!70!white}

\colorlet{colorSelectRegion}{yellow!50}

\colorlet{colorProfile}{orange}
\colorlet{colorProfile2}{cyan}

\usepackage[ruled,vlined,linesnumbered]{algorithm2e}

\usepackage[nameinlink,noabbrev,capitalise]{cleveref}

\crefname{algorithm}{Algorithm}{Algorithms}
\Crefname{algorithm}{Algorithm}{Algorithms}

\crefname{algocf}{Algorithm}{Algorithms}
\Crefname{algocf}{Algorithm}{Algorithms}

\crefname{proc}{Procedure}{Procedures}
\Crefname{proc}{Procedure}{Procedures}

\newcounter{repacking}

\crefname{repacking}{Repacking}{Repackings}
\Crefname{repacking}{Repacking}{Repackings}

\newenvironment{repackinglemma}[1]
{%
    \refstepcounter{repacking}%
    \label{#1}%
    \begin{lemma}[Repacking~\therepacking]%
}
{%
    \end{lemma}%
}

\theoremstyle{plain}
\newtheorem{theorem}{Theorem}[section]
\newtheorem{lemma}[theorem]{Lemma}
\newtheorem{corollary}[theorem]{Corollary}

\theoremstyle{definition} 
\newtheorem{definition}[theorem]{Definition}

\theoremstyle{remark}

\newtheorem{observation}[theorem]{Observation}

\newcommand{\eps}{\varepsilon}
\newcommand{\opt}{\mathrm{OPT}}
\newcommand{\items}{\mathcal{I}}

\newcommand{\tightminus}{\mkern-3mu-\mkern-3mu}
\NewDocumentCommand{\wideItemsLeft}{O{\bin} O{\sigma}}{%
  \items_{#2,#1}^{\eps, \nicefrac{1}{2}}%
}

\NewDocumentCommand{\wideItemsRight}{O{\bin} O{\sigma}}{%
  \items_{#2,#1}^{\nicefrac{1}{2}, (1-\eps)}%
}

\NewDocumentCommand{\tallEdgesLeft}{O{\bin} O{\sigma}}{%
  X_{#2,#1}^{L}%
}

\NewDocumentCommand{\tallEdgesRight}{O{\bin} O{\sigma}}{%
  X_{#2,#1}^{R}%
}

\NewDocumentCommand{\caseEdgeLeft}{O{\bin} O{\sigma}}{%
    x_{}^{L}%
}

\NewDocumentCommand{\caseEdgeRight}{O{\bin} O{\sigma}}{%
    x_{}^{R}%
}

\DeclareFontFamily{U}{mathx}{\hyphenchar\font45}
\DeclareFontShape{U}{mathx}{m}{n}{
      <5> <6> <7> <8> <9> <10>
      <10.95> <12> <14.4> <17.28> <20.74> <24.88>
      mathx10
      }{}
\DeclareSymbolFont{mathx}{U}{mathx}{m}{n}
\DeclareFontSubstitution{U}{mathx}{m}{n}
\DeclareMathAccent{\widecheck}{0}{mathx}{"71}

\newcommand{\ILarge}{\mathcal{L}}
\newcommand{\IHor}{\mathcal{H}}
\newcommand{\IVer}{\mathcal{V}}
\newcommand{\ISmall}{\mathcal{S}}
\newcommand{\IMed}{\mathcal{M}}
\newcommand{\area}{a}

\newcommand{\size}{\mathrm{size}}

\newcommand{\tall}{\mathrm{tall}}
\newcommand{\rem}{\mathrm{rem}}
\newcommand{\PP}{\mathrm{P}}
\newcommand{\NP}{\mathrm{NP}}
\newcommand{\LP}{\mathrm{LP}}
\newcommand{\ILP}{\mathrm{ILP}}
\newcommand{\CLP}{\mathrm{CLP}}
\newcommand{\bin}{b}

\newcommand{\iBotLeft}{{\raisebox{1.4ex}{\rotatebox{180}{\textnormal{\textcorner}}}}i}
\newcommand{\iTopRight}{{i{\rotatebox{0}{\textnormal{\textcorner}}}}}
\newcommand{\iTopRightB}{{\iTopRight}_{\mkern-6mu\bin}}

\newcommand{\itemsTallLeft}{L_{\sigma,\bin}^{\tall}}
\newcommand{\itemsTallRight}{R_{\sigma,\bin}^{\tall}}

\usepackage[mathscr]{eucal}
\newcommand{\Sizes}{\mathscr{Z}}
\newcommand{\SSizes}{\mathscr{S}}
\newcommand{\Widths}{\mathscr{H}}
\newcommand{\Heights}{\mathscr{V}}
\newcommand{\ISizes}{\mathscr{I}}
\newcommand{\calC}{\mathcal{C}}
\newcommand{\lrg}{\delta}
\newcommand{\sml}{\mu}

\newcommand{\Itl}{{\items}^{\SSizes}}
\newcommand{\Stl}{\widetilde{\items}^{\SSizes}}

\usepackage{xspace}
\newcommand{\bbig}{large\xspace}
\newcommand{\tinn}{small\xspace}
\newcommand{\medm}{medium\xspace}
\newcommand{\horz}{horizontal\xspace}
\newcommand{\verl}{vertical\xspace}
\newcommand{\Apack}{\mathtt{pack}}

\renewcommand{\epsilon}{\varepsilon}

\newcommand{\Kver}{\mathcal{K}_{\IVer}}
\newcommand{\Khor}{\mathcal{K}_{\IHor}}

\title{A Tight $2$-Approximation for Demand Bin Packing}

\author{
    Debajyoti Kar\orcidlink{0000-0003-4007-4648}\\[2pt]
    \small Indian Statistical Institute, Kolkata, India\\
    \and
    Arindam Khan\orcidlink{0000-0001-7505-1687}\\[2pt]
    \small Indian Institute of Science, Bengaluru, India\\
    \and
    Malin Rau\orcidlink{0000-0002-5710-560X}
    \thanks{Malin Rau and Albert Vesterlund were funded
    by the Swedish Research Council under grant
    number 2025-04724 during this work.}
    \quad
    Ann-Brith Str\"omberg\orcidlink{0000-0003-1962-7279}
    \quad
    Albert Vesterlund\orcidlink{0009-0000-2085-6840}
    \footnotemark[1]\\[2pt]
    \small Chalmers University of Technology and
    University of Gothenburg, Sweden\\
}
\date{}

\begin{document}

\maketitle

\thispagestyle{empty}
\begin{abstract}
    \noindent
    We study the {\em Demand Bin Packing} problem, where we are given an unlimited supply of identical bins (machines), each providing a fixed time horizon and uniform resource capacity, and a set of items. Each item (job) is characterized by a processing time and a resource demand. The objective is to assign all items to as few bins as possible so that, at any time in each bin, the total demand of items active at that time does not exceed the bin capacity.
    This problem generalizes classical Bin Packing and captures a broad range of demand allocation and scheduling settings. 
    Demand Bin Packing can also be viewed as a variant of two-dimensional Geometric Bin Packing. Each item corresponds to a rectangle whose width equals its processing time and whose height equals its demand, while each bin corresponds to a unit square. Rectangles may be sliced vertically, but all slices of an item must occupy contiguous horizontal positions and cannot be stacked vertically. 
    The objective is to pack all rectangles without overlap into the minimum number of bins subject to these constraints. Albers, Gálvez, and Özdemir (2025) showed that it is $\NP$-hard to achieve a $(2-\varepsilon)$-approximation for any constant $\varepsilon>0$, even when all items are squares. They also presented a 3-approximation algorithm.
    
    We present both improved asymptotic and absolute approximation algorithms.
    We first develop an asymptotic $(1+\ln(\frac32)+\varepsilon)$-approximation algorithm, matching the best-known bound for two-dimensional Geometric Bin Packing. 
    This result is based on a new restructuring theorem showing that any optimal demand packing with a sufficiently large number of bins can be transformed into a structured packing at a loss of only a $(\frac32+\eps)$ factor. 
    We then combine this structure with a {\em Round-and-Approx framework} via randomized rounding of a configuration linear program to obtain the improved asymptotic approximation. 
    Building on these techniques, we obtain our main result, a {\em tight} absolute 2-approximation algorithm, resolving an open problem posed by Albers, Gálvez, and Özdemir (2025). 
    A key ingredient is a structural result showing that whenever all items can be demand-packed into a single bin, one can efficiently construct a demand packing using at most two bins. 
    We also present a brief argument for a lower bound of $1+\frac{1}{2196}$ on the asymptotic approximation ratio of any polynomial-time algorithm for Demand Bin Packing, unless $\mathrm{P}=\mathrm{NP}$.
    We show that every demand-packed bin with a certain structure can also be geometrically packed into a single bin.
    Utilizing this result, we can show that the bin allocation of items in the instance for the lower bound of Geometric Bin Packing by Bansal and Sviridenko (2004) is also optimal under the assumptions of Demand Bin Packing, transferring the explicit lower bound computed by Chlebík and Chlebíková (2009) directly.
    
\end{abstract}

\section{Introduction} 

We study a fundamental optimization problem at the intersection of geometric packing and scheduling, known as {\em Demand Bin Packing}. 
In this problem, we are given a finite set $\items$ of items, where   
each item $i \in \items$ has a \emph{width} $w(i) \in (0,1]$ and a \emph{height} $h(i) \in (0,1]$.  
These items have to be packed into two-dimensional bins that are identical rectangles of size $[0,1]\times[0,1]$.
A \emph{packing} of the items in $\items$ into bins is a mapping
$\sigma : \items \to \mathbb{N}_{+} \times [0,1), 
i \mapsto (\bin_{\sigma}(i), x_{\sigma}(i))$,
where $\bin_{\sigma}(i)$ denotes the index of the bin that contains item $i$ and 
$x_{\sigma}(i)$ is the horizontal start position of $i$ in that bin.
A packing $\sigma$ is \emph{feasible} if for all $i \in \items$, 
$x_{\sigma}(i) + w(i) \le 1$, and for every bin $\bin$ and every $x \in [0,1)$,
$h\bigl( \{\, i \in \items \mid \bin_{\sigma}(i) = \bin, x_{\sigma}(i) \le x < x_{\sigma}(i) + w(i) \,\} \bigr) \le 1$, where $h(\items') = \sum_{i \in \items'} h(i)$ for any (sub)set $\items' \subseteq \items$, i.e., for any $x$, the total height of the items passing through $x$ is at most $1$.
The objective of the {\em Demand Bin Packing} problem is to find a feasible packing $\sigma(\items)$ of items $\items$ that minimizes the number of bins used, i.e., that minimizes $\max_{i\in \items} \bin_{\sigma}(i)$.
This problem generalizes the classical {\em Bin Packing} problem, which is
obtained when all items have identical unit heights.

\begin{figure}[ht]
    \centering
	\input{figures/comparison_geom_demand}%
    \caption{
        Illustration showing that demand packing is a relaxation of geometric packing: a set of eight items which cannot be geometrically packed (left), but can be feasibly demand-packed into one bin (right). 
    }
    \label{fig:demand-vs-geometric-packing}
\end{figure}
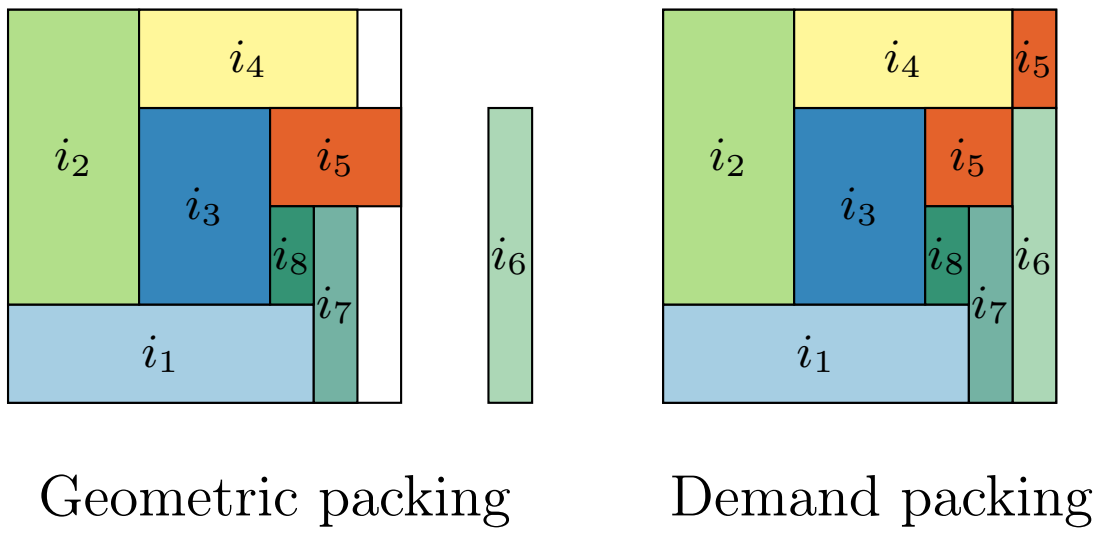

Demand Bin Packing admits both geometric and scheduling interpretations,
making it a natural model for resource allocation problems.
From a scheduling perspective, Demand Bin Packing can be viewed as a
non-preemptive scheduling problem on identical parallel machines with capacity constraints. 
Each item corresponds to a job whose processing time and resource demand
are given by the item's width and height, respectively.
The objective is to schedule all jobs on as few machines as possible without
violating the capacity constraint of any machine at any point in time.
In its geometric interpretation, Demand Bin Packing is related to
two-dimensional {\em Geometric Bin Packing}, where rectangles must be packed
without overlap into a minimum number of bins.
Demand packing can be viewed as a relaxed geometric model in which items may be sliced vertically but must occupy contiguous horizontal intervals.
A feasibility constraint requires that no
vertical line intersects more than one slice of the same item, i.e., vertical stacking of two slices of the same item is not allowed. If an item is packed adhering to these constraints, we say that it is {\em demand-packed}. 
See \cref{fig:demand-vs-geometric-packing} for an illustration of the difference between geometric packing and demand packing. 

Demand packing problems have attracted increasing attention in practice \cite{ranjan2014offline, ranjan2015offline, ranjan2016smart, yaw2014peak}, as they
more accurately capture scenarios where cumulative resource usage over time is the primary concern rather than strict geometric placement.
A prominent example arises in energy management, where the height of an item
represents power demand, and its width corresponds to the duration for which the demand must be sustained \cite{alamdari2013smart,tang2013smoothing}.
Similar abstractions appear in cloud computing
\cite{cohen2019overcommitment}, smart grid scheduling
\cite{hou2024optimized}, and wavelength division multiplexing
\cite{winkler2003wavelength}.
See \cite{alamdari2013smart, albers20252d} for more applications of demand allocation problems. 
These problems have also received recent interest in terms of approximation algorithms, e.g., for {\em Demand Strip Packing}, where the goal is to demand-pack all items into a unit-width strip so as to minimize the height.  
Following a long line of work \cite{ranjan2014offline, ranjan2015offline, ranjan2016smart, DBLP:journals/algorithmica/DeppertJKRT23, Galvez0AK21} on Demand Strip Packing, Eberle, Hommelsheim, Rau, and  Walzer  \cite{eberle2025tight} recently obtained a tight polynomial-time $(\frac32+\varepsilon)$-approximation at SODA 2025, while Jansen, Rau, and Tutas \cite{DBLP:conf/spaa/JansenRT24} obtained a tight pseudo-polynomial-time $(\frac54+\varepsilon)$-approximation at SPAA 2024.

To the best of our knowledge, the approximability of the Demand Bin Packing problem was first studied by Albers, G\'alvez, and \"Ozdemir \cite{albers20252d}, who showed that it is $\NP$-hard to decide whether a given set of items can be demand-packed into a single bin, or whether at least two bins are
necessary, via a reduction from the {\em Partition} problem.
This hardness result holds even when all items are squares.
Hence, for any $\epsilon > 0$, there is no $(2-\epsilon)$-approximation for {\em Demand Bin Packing} unless $\PP = \NP$.

\begin{figure}
    \centering
    \input{figures/comparison-U-L}
    \caption{An example of a rearrangement of a “U”-shaped geometric packing 
        into an “L”-shape (left) that cannot be realized for a similar “U”-shaped packing in the demand packing setting (right).
    }
    \label{fig:both-U-L-conversion}
\end{figure}
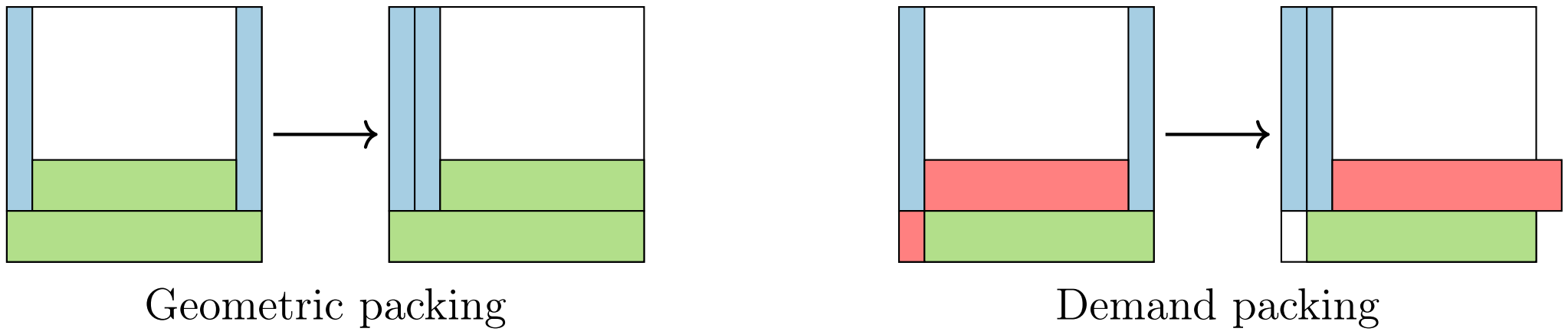

A key distinction between demand packing and geometric packing is that many structural techniques developed for the latter do not directly carry over to the former. 
As observed in~\cite{albers20252d}, instances exist (see \cref{fig:demand-vs-geometric-packing}) for which the optimal number of bins in geometric packing is twice that required in demand packing, indicating that enforcing geometric constraints may lead to substantially suboptimal solutions for demand packing.
We illustrate this difficulty with an example. Consider a geometric packing of a set of wide (width $> \frac12$) and tall (height $> \frac12$) items into a single bin, arranged in a “U”-shaped configuration consisting of three stacks. 
Such a packing can easily be rearranged into an “L”-shaped packing with two stacks (see \cite{galvez2021approximating} and \cref{fig:both-U-L-conversion} (left));
this transformation enables a simple greedy strategy that packs wide and tall items into separate stacks. 
In demand packing, the situation is more delicate. 
\cref{fig:both-U-L-conversion} (right) shows a similar instance, where wide and tall items are demand-packed into a “U”-shaped region, which cannot be rearranged into an “L”-shape. 
The greedy strategy that succeeds in geometric packing thus fails in the demand setting.

In \cite{albers20252d}, polynomial-time $2$-approximation algorithms are obtained for two special cases of Demand Bin Packing, namely when all items have a height $\leq \frac{1}{9}$ and when all items are squares.
The authors also provide a polynomial-time $3$-approximation algorithm for the problem. 
They explicitly identify the central open problem as closing this gap, noting that while a tight $2$-approximation is known for Geometric Bin Packing \cite{harren2009absolute,jansen2009two}, achieving such a guarantee here appears substantially harder.
In particular, the difficulty manifests already when $\opt = 1$, and existing approaches treat tall, wide, and fat (large) items largely independently, suggesting that fundamentally new ideas are required.

Motivated by strong $\NP$-hardness results, bin packing problems are often studied from the perspective of asymptotic approximation, where the approximation ratio is evaluated for a sufficiently large optimal number of bins.%
\footnote{
Let $\mathcal{A}(I)$ and $\opt(I)$ denote the values of the solution produced by an algorithm
$\mathcal{A}$ and of the optimal solution, respectively, on instance $I$.
For a minimization problem, $\mathcal{A}$ 
has an
\emph{(absolute) approximation ratio} 
$\alpha \ge 1$ if, for every instance $I$,
$\mathcal{A}(I) \le \alpha \opt(I)$, and it has an {\em asymptotic approximation ratio} $\rho \in [1, \alpha]$ if $\limsup_{\opt(I) \to \infty} \frac{\mathcal{A}(I)}{\opt(I)} \le \rho$.
}
In this regime, Geometric Bin Packing admits a $(1+\ln(\frac{3}{2})+\epsilon)<(1.406+\epsilon)$-asymptotic approximation \cite{bansal2014improved}. 
It is, however, unclear how to even get something better than a 2-asymptotic approximation algorithm for the Demand Bin Packing problem.
As observed in \cite{albers20252d}, whether comparable guarantees can be obtained for the present problem---possibly via simpler or more unified techniques---remains an important open problem.

\subsection{Results, Challenges and Techniques}
\label{sec:results-and-technical-contributions}

We resolve both open questions posed by Albers, G\'alvez, and \"Ozdemir~\cite{albers20252d}. Our first two main results are asymptotic approximation algorithms matching the best-known asymptotic guarantee for Geometric Bin Packing for deterministic and randomized algorithms.

\begin{restatable}{theorem}{ThmRoundingBasedAlgorithmThreeHalf}
\label{thm:rounding-based-algorithm-three-half}
    There exists a polynomial-time algorithm for Demand Bin Packing that places all items $\items$ into at most $(\frac32+\eps) \opt(\items) + 4$ bins.
\end{restatable}

\begin{restatable}{theorem}{ThmRandomizedAsymptotic}
    \label{thm:theorem1}
    For every $\eps>0$, there exists a randomized 
    polynomial-time algorithm for Demand Bin Packing 
    that achieves an asymptotic approximation ratio of
    $1+\ln(\frac32)+\eps$ with high probability.
\end{restatable}

Our third main result settles the absolute approximability of the problem.

\begin{theorem}
    \label{thm:theorem2}
    There exists a polynomial-time $2$-approximation algorithm for Demand Bin Packing.
\end{theorem}

The asymptotic approximation algorithm for Geometric Bin Packing by Bansal and Khan~\cite{bansal2014improved} combines the Round-and-Approx framework~\cite{bansal2010new} with the structural result of Jansen and Pr\"adel~\cite{jansen2016new}. Their structural theorem transforms an optimal packing into a \emph{container packing} using at most $(\frac32+\eps)\opt+O(1)$ bins. 
In such a packing, sufficiently large items can be rounded to a constant number of sizes and each bin can be partitioned into a constant number of rectangular containers, yielding only a constant number of feasible bin configurations.

While Demand Bin Packing is closely related to Geometric Bin Packing, the structural theorem does not transfer directly. 
The key difference is that a demand packing specifies only the horizontal interval occupied by each item. 
Feasibility is determined by the cumulative load at every $x$-position, whereas the vertical positions of the items are irrelevant. 
Consequently, a demand packing is described by its load profile rather than by a geometric partition of the bin.

This difference affects both ingredients of the geometric approach. First, the restructuring of Jansen and Pr\"adel repeatedly clears narrow horizontal or vertical strips to create space for rounding large items. While a vertical strip has a natural analog in a demand packing, the notion of a horizontal strip is no longer well defined, since items do not have fixed vertical positions. Instead, the relevant quantity is the load profile, and creating slack requires selecting items whose removal decreases the load at every point simultaneously.

To overcome this obstacle, we develop two sweep-based item-selection procedures together with a collection of repacking techniques. The selected items are reorganized into one of a constant number of complementary half-bin types, allowing two original bins to be transformed into three structured bins on average. The resulting packing has the crucial property that one sufficiently large dimension of every large item can be rounded while preserving feasibility. 

The second obstacle is that classical container packings no longer exist: 
There exist demand packings that cannot be partitioned into independent rectangular regions without discarding a constant fraction of the packed area. 
Instead, we employ a notion of \emph{demand-container packings}, in which horizontal, vertical, and small containers represent only the aggregate capacities required by their respective item types rather than geometric regions. 
A similar container abstraction has previously been proposed for Demand Strip Packing~\cite{Galvez0AK21,DBLP:journals/algorithmica/DeppertJKRT23}. 
However, the corresponding structural theorem relies crucially on resource augmentation by increasing the strip height during the restructuring process. 
Since no analogous augmentation is possible in bin packing, these results cannot be transferred to our setting. 
Our second main technical contribution is to show that every structured packing can nevertheless be transformed into a bounded-complexity demand-container packing while removing only items of total area $O(\eps)$ from each bin.
In particular, this transformation introduces only a constant number of rounded sizes, container dimensions, and container positions, implying that the number of feasible bin layouts is bounded by a constant.

Since only a constant number of layouts remain, the resulting structured packing can be found in polynomial time, yielding an asymptotic $(\frac32+\eps)$-approximation.
To improve this ratio further, we adapt the Round-and-Approx framework. 
Unlike the geometric setting, however, the separation problem of the corresponding configuration LP becomes a Demand Knapsack problem. 
We develop an approximation scheme for a bounded profit-to-area variant of Demand Knapsack, which enables an approximate solution of the configuration LP. 
Together with the new demand-container layouts, this allows us to carry out the residual-packing argument of Round-and-Approx, resulting in the asymptotic approximation ratio of $1+\ln(\frac32)+\eps$.

Next, we turn to the absolute approximation ratio. Here, the only remaining challenge is the case $\opt=1$. 
We establish a new structural property of one-bin demand packings, showing that the wide items can be partitioned into two sets, each admitting a geometric packing below the original wide-item profile. 
Combined with additional repacking arguments inspired by Harren and van Stee~\cite{harren2009absolute}, this yields a packing into two bins and therefore a tight absolute $2$-approximation.
\cref{sec:overview} gives a more detailed overview of the proof structure and explains how these ingredients combine to obtain the two approximation algorithms.

Finally, we show that the lower bound of $1+\frac{1}{2196}$ for 2D Bin Packing in \cite{chlebik2009hardness} transfers to Demand Bin Packing.

\subsection{Related Work}

We discuss three related classical geometric packing problems. 
For {\em Geometric Bin Packing}, Jansen, Pr\"adel, and Schwarz \cite{jansen2009two}, and independently Harren and van Stee \cite{harren2009absolute}, obtained tight absolute $2$-approximation algorithms;
the currently best-known asymptotic approximation ratio of $1+\ln(\frac32)+\varepsilon$ is due to Bansal and Khan \cite{bansal2014improved}.
In the \emph{Strip Packing} problem, we are given a strip of unit width and infinite height, and must pack all items so as to minimize the height used; 
in the asymptotic setting, Kenyon and R{\'e}mila \cite{kenyon2000near} obtained an AFPTAS; 
in the absolute approximation regime, Harren, Jansen, Pr\"adel, and van Stee \cite{harren20145} gave a $(\frac53+\varepsilon)$-approximation algorithm.

In the {\em Geometric Knapsack} problem 
\cite{galvez2021approximating,galvez2021improved},
each item has an associated profit and the goal is to 

pack a maximum-profit subset of the items; the current best approximation ratio for this problem is $1.857$ \cite{KKW26}.

Demand packing is closely related to several scheduling models, in particular

{\em Non-Contiguous Multiple Organization Packing} \cite{bougeret2010approximating}, which is similar to Demand Strip Packing, but requires slices to be horizontally aligned in order to satisfy concurrency constraints. Other related models include {\em Malleable Task Scheduling}  \cite{jansen2004scheduling}, {\em Parallel Task Scheduling} \cite{jansen2010approximation}, and {\em Moldable Task Scheduling} \cite{KJansen12, jansen2018scheduling}.

In the context of Demand Bin Packing, items may be assigned arbitrary starting positions within a bin. If starting positions are fixed as part of the input, the problem becomes the {\em Round-UFP} problem, for which  Kar, Khan, and Wiese \cite{kar2022approximation} gave an asymptotic $(2+\varepsilon)$-approximation; this result also applies when items must be packed as non-overlapping rectangles, known as the {\em Round-SAP} problem. They further obtained an $O(\log\log n)$-absolute approximation for both problems when bins are allowed to have arbitrary capacity profiles.

Another related problem is {\em Two-dimensional Vector Bin Packing}, where each item is represented by a (2D) vector rather than a rectangle. Kulik, Mnich, and Shachnai \cite{kulik2023improved} recently obtained a $(\frac43+\varepsilon)$-asymptotic approximation, while the best absolute approximation ratio is $(\frac32+\eps)$ \cite{bansal2016improved}. The Round-and-Approx framework has been applied to Vector Bin Packing \cite{bansal2010new} as well as to its extension with geometric  constraints, known as {\em Generalized Multidimensional Bin Packing} \cite{KhanSS22}.

Other related problems include {\em Maximum Independent Set of Rectangles} \cite{galvez20212+}, {\em Guillotine Packing} \cite{bansal2005tale, DBLP:conf/compgeom/0001MSW21, KhanLMSW25}, {\em Unsplittable Flow on a Path} (UFP) \cite{grandoni2022ptas}, {\em Storage Allocation Problems} (SAP) \cite{momke20152+, momke2020breaking}, {\em Dynamic Storage Allocation} \cite{buchsbaum2003opt}, and {\em Minimum Area Container} \cite{bansal2006bin, kurpisz2023improved}. For a broader overview of geometric and multidimensional packing problems, we refer the reader to the survey of Christensen, Khan, Pokutta, and Tetali \cite{christensen2017approximation}.

\subsection{Preliminaries}
\label{sec:preliminaries}
Given an integer $k \in \mathbb{N}$, we define $[k] := \{i \in \mathbb{N} \mid 1\leq i \leq k\}$.
Given a set of items $\items$, we define $w(\items) := \sum_{i \in \items} w(i)$, $h(\items) := \sum_{i \in \items} h(i)$, and $\area(\items) := \sum_{i \in \items} w(i) h(i)$. 
Note that $\opt(\items) \geq \lceil \area(\items) \rceil$.
Given a packing $\sigma : \items \to \mathbb{N}_{+} \times [0,1), 
i \mapsto (\bin_{\sigma}(i), x_{\sigma}(i))$, we denote by $\items_{\sigma,\bin} := \{\, i \in \items \mid \bin_{\sigma}(i) = \bin \,\}$ the set of items assigned to bin $\bin$ using the packing $\sigma$. 
Further, for any subset $\items' \subseteq \items$, we denote by $\items'_{\sigma,\bin}(x) := \{\, i \in \items_{\sigma,\bin}\cap \items' \mid x_{\sigma}(i) \leq x < x_{\sigma}(i) +w(i) \,\}$ the set of items intersecting position $x$ in bin $\bin$ under packing $\sigma$.
Given any set of items $\items' \subseteq \items$, we define $h_{\max}(\items') := \max \{\, h(i) \mid i \in \items' \,\}$ and  $w_{\max}(\items') := \max \{ w(i) \mid i \in \items' \}$.
We refer to $x_{\sigma}(i)$ as the starting point of item $i \in \items$, and to $x_{\sigma}(i) +w(i)$ as its endpoint.
Further, we say an item $i \in \items$ \emph{ends before} $x \in [0,1)$ if $x_{\sigma}(i) +w(i) \leq x$, \emph{ends after} $x \in [0,1)$ if $x_{\sigma}(i) +w(i) > x$, \emph{starts before} $x \in [0,1)$ if  $x_{\sigma}(i) < x$, \emph{starts after} $x \in [0,1)$ if $x_{\sigma}(i) > x$, and \emph{starts at} $x \in [0,1)$ if $x_{\sigma}(i) = x$.
Given sets $\SSizes, \SSizes_1,\SSizes_2 \subseteq \mathbb{R}$, we define $\SSizes_1 \oplus \SSizes_2 = \{s_1+s_2 \mid s_1 \in \SSizes_1, s_2 \in \SSizes_2\}$, and $\SSizes^{\oplus k} = \{\sum_{j \in [k]} s_j \mid s_j \in \SSizes \cup \{0\}, \forall j \in [k]\}$.
Further, for any $\lambda \in \mathbb{R}$, we denote $\lambda \SSizes = \{\lambda \cdot s \mid s \in \SSizes\}$.

\subsection{Overview of the Proof}
\label{sec:overview}
\begin{figure}[ht]
    \centering
    \resizebox{\textwidth}{!}{
    \input{figures/overview-proof-dependencies}%
    }
    \caption{Logical dependencies between the main results.}
    \label{fig:overview-results}
\end{figure}
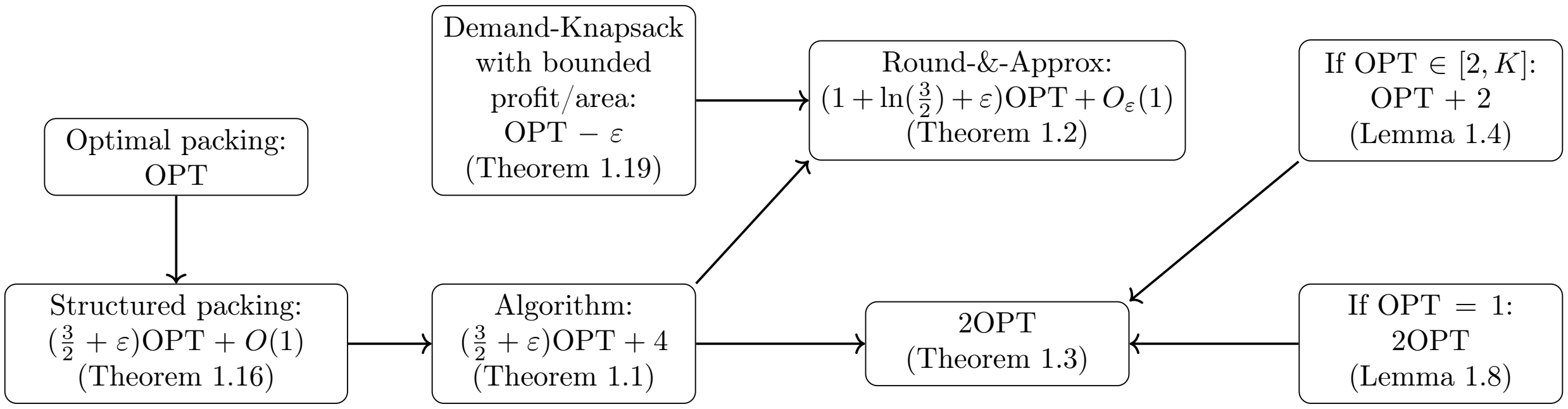

\Cref{fig:overview-results} shows how the main results depend on
each other. We first describe the absolute $2$-approximation
(\cref{sec:absolute-approx}) and then the two asymptotic algorithms.

\subsubsection{An absolute \texorpdfstring{$2$}{2}-approximation for Demand Bin Packing}
\label{sec:absolute-approx}
In this section, we give an overview of how \cref{thm:theorem2} is proven. 
For convenience, we let $\opt$ denote both the number of bins in the optimal packing and the optimal packing itself. 
To begin, assume there exists an algorithm for Demand Bin Packing that, for some $\alpha\in (1,2)$ and $\beta\ge 1$, returns a packing using at most $\alpha \opt+\beta$ bins for every input instance $\items$. 
For instance, \cref{thm:rounding-based-algorithm-three-half} provides such an algorithm with $\alpha= \frac{3}{2}+\eps$. 
Let $K:= \lceil \frac{\beta}{2-\alpha}\rceil$ and note that if $\opt > K$, the above algorithm will return a packing that uses at most $\alpha \opt+\beta \le 2 \, \opt$ bins, and we obtain a $2$-approximate solution directly. Henceforth, we consider the case when $\opt$ uses at most $K$ bins. 
We show in \cref{sec:2-approx-for-DBP} that it is possible to compute a packing of a subset $\items' \subseteq \items$ with $\area(\items \setminus \items')\le \frac12$ into $\opt$ bins. 
Following this, the items of $\items\setminus \items'$ can be packed into $2$ bins using Steinberg's algorithm \cite{steinberg1997strip}. 
Overall, we obtain the following lemma (see \cref{sec:opt-more-than-one} for details).

\begin{restatable}{lemma}{smallopt}
\label{lem:small-opt}
    For $\opt(\items) \leq K$ there exists a polynomial-time algorithm with $\mathcal A(\items) \leq\opt(\items)+2$.
\end{restatable}

Note that if $\opt\ge 2$, \cref{lem:small-opt} already yields a $2$-approximation. 
It remains to handle the case when $\opt=1$, and we want to compute a packing using $2$ bins. 
Here, we only highlight the main ingredient of our proof, which is a structural result connecting demand packing and geometric packing. The final packing into $2$ bins requires an elaborate case analysis depending on the heights and widths of various subsets of items, similar to the template in \cite{harren2009absolute}. 
See \cref{sec:2-approx-for-DBP} for details.

Let $\mathcal{W} := \{i\in \items \mid w(i)>\frac12\}$, and $\mathcal{T} := \{i\in \items\setminus \mathcal{W} \mid h(i)>\frac12\}$. 
Consider an optimal demand packing $\sigma$ of the items of $\mathcal{W}\cup \mathcal{T}$ into one bin. 
Our goal is to show the following lemma.

\begin{restatable}{lemma}{Lpacking}
\label{lem:l-packing}
    If $\opt = 1$, the following statements hold.
    \begin{enumerate}
    \renewcommand{\labelenumi}{(\theenumi)} \parskip -0.18em
        \item \label{le:Lpacking-1} There exists a set $\mathcal{T}^*\subseteq \mathcal{T}$ with $w(\mathcal{T}^*)\ge \frac{1}{2} w(\mathcal{T})$ and a feasible packing $\sigma: \mathcal{T}^* \cup \mathcal{W} \to \{1\}\times [0,1)$ such that items of $\mathcal{T}^*$ are stacked at the top-left corner and items of $\mathcal{W}$ are stacked at the bottom-right corner of the bin.
        \item \label{le:Lpacking-2} There exists a set $\mathcal{W}^*\subseteq \mathcal{W}$ with $h(\mathcal{W}^*)\ge \frac{1}{2} h(\mathcal{W})$ and a feasible packing $\sigma: \mathcal{T} \cup \mathcal{W}^* \to \{1\}\times [0,1)$ such that items of $\mathcal{T}$ are stacked at the top-left corner and items of $\mathcal{W}^*$ are stacked at the bottom-right corner of the bin.
    \end{enumerate}  
\end{restatable}

In order to prove \cref{lem:l-packing}, we show a structural result about the wide items $\mathcal{W}$. This structure relates to the profile of wide items in the optimal packing.

\begin{definition}[Profile]
\label{def:profile-alt} 
    A \emph{profile} $P: [0,1) \to [0,1]$ is a piecewise constant function, i.e., 
        there exists a set $\mathcal{X}_P = \{ x_j \}_{j=1}^{k} \subset [0,1)$ where 
        $x_1= 0$, $x_j < x_{j+1}$, $j=1, \ldots, k$, and $x_{k+1}=1$,
        such that for each $j \in \{ 1,\dots,k \}$ and each $x \in [x_j,x_{j+1})$ it holds that $P(x) = P(x_j)$.
    We call the elements of $\mathcal{X}_P$ \emph{steps} of $P$, and denote by $|\mathcal{X}_P|= k$ the number of steps of the function $P$.
\end{definition}
We consider a type of profile that is generated by the packing of a subset of items:
Given a packing $\sigma: \items \to [m]\times[0,1)$, a bin $\bin \in [m]$, and a subset of items $\items' \subseteq \items$, we define  
$P_{\sigma,\bin}^{\items'}: [0,1) \to [0,1], x \mapsto h(\items'_{\sigma,\bin}(x))$. Note that $h(\items'_{\sigma,\bin}(x)) = \sum_{i \in \items'_{\sigma,\bin}(x)} h(i)$ and that $P_{\sigma,\bin}^{\items'}$ indeed defines a profile with at most $2|\items'_{\sigma,\bin}|+1$ steps.

\begin{figure}[h]
    \centering
    \input{figures/partition}
    \caption{An example partitioning of $\mathcal{W}$ into $\widehat{\mathcal W}$ and $\widecheck{\mathcal W}$, each of which can be packed geometrically below the original profile of $\mathcal{W}$.}
    \label{fig:partition}
\end{figure}
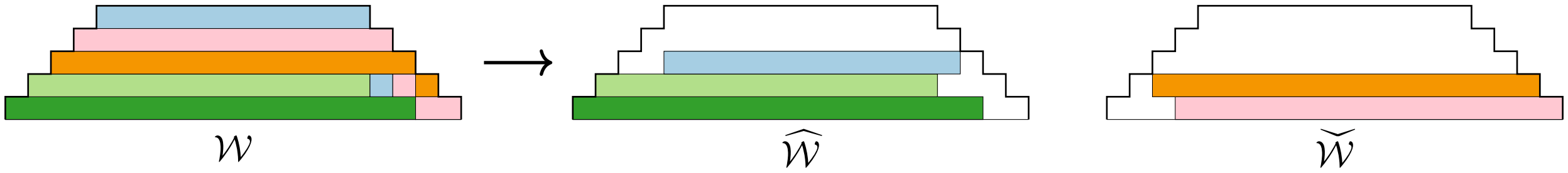

\begin{restatable}{lemma}{partitionwideitems}
\label{lem:partition-wide-items-main}
    Let $\sigma: \mathcal{W} \cup \mathcal{T} \to \{1\}\times [0,1)$ be a feasible packing.
    There exists a partition of $\mathcal{W}$ into two sets $\widehat{\mathcal W}$ and $\widecheck{\mathcal W}$, such that each of them can be packed as non-overlapping rectangles under the profile $P_{\sigma,1}^{\mathcal{W}}$.
\end{restatable}
\begin{proof}
    Note that $\mathcal{W} \subseteq \items_{\sigma,1}(\frac12)$, as they all have a width larger than $\frac12$. 
    As a consequence, the profile $P_{\sigma,1}^{\mathcal{W}}$ is non-decreasing in $[0,\frac12]$ and non-increasing in $[\frac12,1)$.

    The items are partitioned as follows (see \cref{fig:partition}):
    Sort the items $i \in \mathcal{W}$ in non-decreasing order of their starting points $x_{\sigma}(i)$.
    Build the set $\widehat{\mathcal W}$ greedily while maintaining the invariant that the items in $\widehat{\mathcal W}$ can be geometrically packed one above the other (using the same $x$-position of their starting points as in $\sigma$) without exceeding the profile $P_{\sigma,1}^{\mathcal{W}}$ at any point.
    Since $P_{\sigma,1}^{\mathcal{W}}$ is non-increasing on $(\frac12,1)$, it is sufficient to check the profile only at the right endpoint of an item.
    For an item $i$, let $\widehat{\mathcal W}(i)\subseteq \widehat{\mathcal W}$ denote the set of items that have already been assigned to $\widehat{\mathcal W}$ when $i$ is considered.
    Add $i$ to $\widecheck{\mathcal W}$ if there exists an $x \in [1/2,x_{\sigma}(i)+w(i))$ with $h(\widehat{\mathcal W}(i))+h(i)> P_{\sigma,1}^{\mathcal{W}}(x)$; otherwise, assign $i$ to $\widehat{\mathcal W}$.

    Due to our invariant, the items of $\widehat{\mathcal W}$ can all be packed under the profile $P_{\sigma,1}^{\mathcal{W}}$ as non-overlapping rectangles.
    It remains to show that the same also holds for the items of $\widecheck{\mathcal W}$.
    Construct a packing $\hat{\sigma}$ of $\widecheck{\mathcal W}$ as follows. Sort the items in non-increasing order of their ending points. Then place them one above the other in this order, keeping the $x$-position of each item's starting point the same as in the original packing~$\sigma$. 
    We show that $\widecheck{\mathcal W}$ does not overshoot the profile $P_{\sigma,1}^{\mathcal{W}}$ at any point. 
    Consider any $i\in \widecheck{\mathcal W}$. 
    Note that $x_{\sigma}(i) \in [0,\frac12)$ and $x_{\sigma}(i) +w(i)\in (\frac12,1]$. 
    Also, let $\widecheck{\mathcal W}(i) \subseteq \widecheck{\mathcal W}$ be the items that are placed below $i$ in the packing $\hat{\sigma}$.

    Note that since $\widecheck{\mathcal W}\subseteq \mathcal{W}$, the packing $\hat{\sigma}$ does not overshoot the profile $P_{\sigma,1}^{\mathcal{W}}$ in the interval $[\frac12,1]$. 
    In order to show that $\hat{\sigma}$ also lies below $P_{\sigma,1}^{\mathcal{W}}$ in the interval $[0,\frac12)$, it suffices to show that $P_{\sigma,1}^{\mathcal{W}}(x_{\sigma}(i))\ge h(\widecheck{\mathcal W}(i))+h(i)$. 
    To this end, since the item $i$ was not included in $\widehat{\mathcal W}$, it holds that there exists an $x \in [1/2,x_{\sigma}(i) +w(i))$ with
    \begin{equation}
    \label{eqn:equation1}
        h(\widehat{\mathcal W}(i))+h(i) > P_{\sigma,1}^{\mathcal{W}}(x).
    \end{equation}
    Since the items in $\widehat{\mathcal W}(i)\cup \{i\}$ all pass through $x_{\sigma}(i)$, it must be the case that 
    \begin{equation}
    \label{eqn:equation2}
        P_{\sigma,1}^{\mathcal{W}}(x_{\sigma}(i))\ge h(\widehat{\mathcal W}(i))+h(i).
    \end{equation}
    Finally, since the items in $\widecheck{\mathcal W}(i)\cup \{i\}$ all pass through $x_{\sigma}(i)+w(i)$, for each $x \in [\frac{1}{2},x_{\sigma}(i) +w(i))$ it must hold that
    \begin{equation}
    \label{eqn:equation3}
        P_{\sigma,1}^{\mathcal{W}}(x)\ge h(\widecheck{\mathcal W}(i))+h(i).
    \end{equation}
    From \eqref{eqn:equation1}, \eqref{eqn:equation2}, and \eqref{eqn:equation3}, we obtain that $P_{\sigma,1}^{\mathcal{W}}(x_{\sigma}(i))>h(\widecheck{\mathcal W}(i))+h(i)$, and we are done.
\end{proof}

To see that \cref{lem:l-packing} holds, consider a packing $\sigma: \mathcal{W}\cup \mathcal{T} \to \{1\}\times [0,1)$. 
Define $\mathcal{T}_{\mathrm{left}} := \{i \in \mathcal{T} \mid x_\sigma(i) < 1/2\}$ and $\mathcal{T}_{\mathrm{right}} = \mathcal{T} \setminus \mathcal{T}_{\mathrm{left}}$ and shifting the items in $\mathcal{T}_{\mathrm{left}}$ to the left, keeping their order, such that each item starts where the previous one ends, and the items in $\mathcal{T}_{\mathrm{right}}$ to the right such that each item ends where the next one starts and the last item ends at $1$.
After this process, the items of $\mathcal{T}$ will be packed in two vertical stacks at the left and right boundaries of the bin above the profile $P_{\sigma,1}^{\mathcal{W}}$, as before $1/2$ the profile is non-decreasing and after $1/2$ the profile is non-increasing. 

Owing to \cref{lem:partition-wide-items-main}, \cref{lem:l-packing}{\em (\ref{le:Lpacking-2})} follows directly by letting $\mathcal{W}^*$ be the set with the larger total height among $\widehat{\mathcal W}$ and $\widecheck{\mathcal W}$ plus some rearrangement argument for the tall items, and {\em (\ref{le:Lpacking-1})} follows by letting $\mathcal{T}^*$ be the wider vertical stack at the left or right boundary of the bin (see \cref{sec:opt-is-one} for a complete proof).
As mentioned at the beginning, \cref{lem:l-packing} combined with an elaborate case analysis of the structure of the optimal packing gives us the following result (see \cref{sec:opt-is-one} for details).

\begin{restatable}{lemma}{optisone}
\label{lem:opt-is-one}
    If the optimal packing uses a single bin, then in polynomial time, it is possible to compute a packing of $\items$ using two bins.
\end{restatable}

%
%
%

\subsubsection{An asymptotic \texorpdfstring{$(\frac{3}{2}+\epsilon)$}{(3/2+ε)}-approximation for Demand Bin Packing}
\label{sec:asymptotic}

In this section, we provide an overview of how we will prove the existence of an asymptotic $(\frac{3}{2}+\epsilon)$-approximation algorithm for Demand Bin Packing, for any sufficiently small constant $\eps>0$. 
First, we show the existence of a structured packing (called $(k,\SSizes)$-container packing) into $(\frac{3}{2}+\epsilon)\opt+O(1)$ bins (see \Cref{sec:restructuring-statement} for missing details) and then present an algorithm to find such a (near-optimal) structured packing  (see \Cref{sec:three-half-asymptotic-approximation} for details).

\paragraph{Existence of a structured packing}
First, as is standard in many packing-based algorithms, we classify the items by size, such that there is a suitable size gap between items of different classes. 
Assume we are given values $\mu,\delta \in \Omega_{\eps}(1)$ with $\mu < \delta <\eps$.
We partition $\items$ into the following sets:
\begin{itemize} \parskip -0.18em 
    \item 
    $\ILarge := \{ i \in \items \mid h(i) \geq \delta, w(i)\geq \delta \}$ (large),
    \item 
    $\IHor := \{ i \in \items \mid h(i) \leq \mu, w(i)\geq \delta \}$ (horizontal),
    \item 
    $\IVer := \{ i \in \items \mid h(i) \geq \delta, w(i)\leq \mu \}$ (vertical),
    \item 
    $\ISmall := \{ i \in \items \mid h(i) \leq \mu, w(i)\leq \mu \}$ (small), and
    \item 
    $\IMed := \{ i \in \items \mid (\mu < h(i) < \delta) \vee (\mu < w(i)< \delta) \}$ (medium),
\end{itemize}
where $\area(\IMed) \leq \eps \area(\items)$ holds by the choice of $\delta$ and $\mu$.

To define a structured packing, we will round the heights of items in $\IVer$, the widths of items in $\IHor$, and both heights and widths of items in $\ILarge$ to sizes from a set $\SSizes$ with $|\SSizes| \leq O_{\eps}(1)$.
We define sets of sizes that are potential elements of $\SSizes$. 
Geometric sizes are defined as
\[\Sizes := \left\{\, \ell \eps^k \,\big|\,  k \in \mathbb{N}_{\geq 2} \text{ with } \eps^k \geq \eps^2\delta, \ \ell \in \left[ 1 + \frac{1}{\eps}, \frac{1}{\eps^2} \right] \cap \mathbb{N} \,\right\} \cup \left\{ \frac{1}{2}, \frac{1}{4}, \frac{3}{4} \right\}.\] 
Note that  $|\Sizes| \in O(\frac{1}{\eps^2}\log_{\eps}(\delta)) = O(\frac{1}{\eps^3})$ for $\delta > \eps^{O(1/\eps)}$.
We denote the set of sizes given by the set of items $\items$ as \[\ISizes := \{\, w(i), 1-w(i), h(i), 1-h(i) \mid  i \in \items \,\}.\]
Given an item $i \in \items$ with width $w(i) $ and height $h(i)$ and a finite set of sizes $\SSizes  \subset [0,1]$, we define the rounded width 
$w_{\SSizes}(i) = \min \{\, s \in \SSizes \mid w(i) \leq s \,\}$ if $w(i) \geq \delta$ and $w_{\SSizes}(i) = w(i)$ otherwise, the rounded height $h_{\SSizes}(i) = \min \{\, s \in \SSizes \mid h(i) \leq s \,\}$ if $h(i) \geq \delta$ and $h_{\SSizes}(i) = h(i)$ otherwise, and the rounded area $\area_{\SSizes}(i) = w_{\SSizes}(i)h_{\SSizes}(i)$. 

\begin{definition}[$\SSizes$-half-compliant] 
\label{def:half-compliant-compliant}
    Let $\SSizes \subseteq (0,1]$ be a set of sizes. 
    A packing $\sigma:\items\to[m]\times[0,1)$ is $\SSizes$\emph{-half-compliant} if feasibility is preserved when simultaneously for each item $i \in \ILarge$, either its width $w(i)$ is rounded up to $w_{\SSizes}(i)$ or its height $h(i)$ is rounded up to $h_{\SSizes}(i)$.
\end{definition}

\begin{observation}
    \label{obs:LargerSetOfSizes}
    Let $\SSizes' \subseteq \SSizes \subseteq (0,1]$ 
    and let the packing $\sigma: \items \to [m] \times [0,1)$ be $\SSizes'$-\mbox{half-compliant}. 
    Since for all $i \in \items$ and any $\SSizes \supseteq \SSizes'$,
    $w_\SSizes(i) \in [ w(i), w_{\SSizes'}(i)]$, $\sigma$ is also $\SSizes$-half-compliant.
\end{observation}

Note that, in the structural result for Geometric Bin Packing in \cite{jansen2016new}, one of the item dimensions is rounded to sizes that are independent of input values.
However, due to intricate interactions of items in demand packing, we need values in $\SSizes$ that depend on the input sizes.

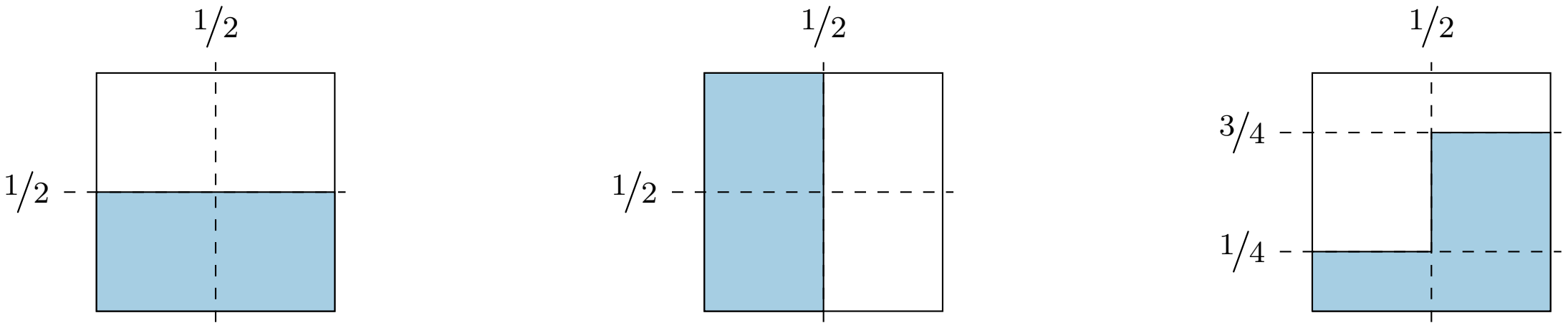
\begin{figure}[ht]
    \centering
    \input{figures/subfigure-half-bins}%
    \caption{The three different types of half-bins. The shaded region marks where items can exist.}
    \label{fig:half-bins-2}
\end{figure}

A key contribution of our work is to show that any demand packing $\sigma: \items \to [m]\times[0,1)$ can be modified to become $\SSizes$-half-compliant while adding at most $\lceil\frac{1}{2} m\rceil + 1$ bins and removing a set of items $\items_{\rem}$ with total area of at most $O(\eps m)$.

We show that, intuitively, for any bin $\bin$, the packed items $\items_{\sigma,\bin}$
can be partitioned into sets $\items_{\sigma,\bin}'$, $\items_{\sigma,\bin}''$ and $\items_{\sigma,\bin}^{\rem}$ such that $\area(\items_{\sigma,\bin}^{\rem}) \in O(\eps)$,  
$\items_{\sigma,\bin}'$ is packed into a bin either with an empty narrow horizontal (or vertical) strip or into a bin with additional structure, while $\items_{\sigma,\bin}''$ is packed into a {\em half-filled bin}. 
Half-filled bins have one of three types (see \cref{fig:half-bins-2}).
Let $h(\items_{\sigma,\bin}(x))$ denote the total height of all items packed in $\bin$ which intersect $x$.
We say a bin $\bin$ in a packing $\sigma$ is a \emph{vertical half-bin} if every item $i \in \items_{\sigma,\bin}$ satisfies $x_\sigma(i) + w(i) \leq \frac12$;
a \emph{horizontal half-bin} if  $h(\items_{\sigma,\bin}(x)) \leq \frac12$ for all $x \in [0,1)$;
or an \emph{L-half-bin} if $h(\items_{\sigma,\bin}(x)) \leq \frac14$ for all $x \in [0,\frac12)$ and $h(\items_{\sigma,\bin}(x)) \leq \frac34$ for all $x \in [\frac12,1)$.  
Compared to the approach in \cite{jansen2016new}, the small number of half-bin types allows us to have a significantly smaller number of additional bins; namely, we use only $4$ extra bins in the final algorithm, which stem from greedily packing residual items and removing the rounding for $\lceil\frac{1}{2} m\rceil + 1$, while $69$ extra bins are required for the approach in \cite{jansen2016new}.

A challenge arises when we aim to clear a horizontal strip of height $\eps$.
The selection of potential items to remove can be tricky, as the items are not assigned a vertical position.
We introduce two item-selection procedures that sweep the bin from left to right to identify a set of items to remove.
The first procedure ensures that, after removing the selected items, each vertical line $x$ either intersects items with a total height of at most $1-\eps$ or only items that each have a height that is larger than $\eps$.
The total area of items removed by this procedure is bounded by $O(\eps)$, and we include them in the set $\items_{\sigma,\bin}^{\rem}$.
The second procedure can be performed after the first has been applied to the bin. 
It selects only items with height at least $\eps$ and at most one item per vertical line through the strip.
After applying this procedure and removing the selected set of items, the total height of items intersecting each vertical line through the bin is bounded by $(1-\eps)$. 
Items that are removed by this process are assigned to $\items_{\sigma,\bin}''$, and the remaining items are assigned to $\items_{\sigma,\bin}'$. 
In contrast to the first procedure, the total area of the set of items selected by the second method is not generally bounded, and hence, it will only be applied in some cases. 

After creating the empty strip, we can use the extra space for rounding up the items in $\items_{\sigma,\bin}'$.
Unlike \cite{jansen2016new}, due to complicated interactions of items, it may not always be possible to create such an empty strip. 
In this case, we show an alternative way to round the items. 
These insights result in the following theorem. 

\begin{restatable}{theorem}{ThmSHalfCompliantPackings}
\label{lem:S-height-or-width-compliant-packings}
    Consider a packing $\sigma: \items \to [m]\times [0,1)$ and $\eps > 0$. 
    There exists a set $\SSizes \subseteq \Sizes \cup \ISizes$ with $|\SSizes|=O(\frac{1}{\eps^4} + \frac{1}{\eps}\log(\frac1\delta))$, a subset $\items_{\rem} \subseteq \items$ with $\area(\items_{\rem}) \in O(\eps m)$ and an $\SSizes$-half-compliant packing $\hat{\sigma}: \items \setminus{\items_{\rem}} \to  [\hat{m}]\times [0,1)$ where $\hat{m} \leq \lceil \frac{3}{2} m\rceil +1$.
\end{restatable}

Next, we prove that an $\SSizes$-half-compliant packing $\sigma$ can be transformed so that each bin has a structure similar to that of a container packing used in geometric packings, e.g., \cite{DBLP:conf/soda/AdamaszekW15}.
In a container packing, all item sizes that are larger than $\delta$ have to be rounded. To formalize this, we introduce $\SSizes$-compliant packings:

\begin{definition}[$\SSizes$-compliant] \label{def:compliant-compliant}
    Given a triple of sizes $\SSizes = (\SSizes_{\ILarge},\SSizes_{\IVer},\SSizes_{\IHor})$, 
    a packing $\sigma:\items\to[m]\times[0,1)$ is $\SSizes$\emph{-compliant} if feasibility is preserved when simultaneously for each item $i\in\IHor$ the width is rounded up to $w_{\SSizes_{\IHor}}(i)$, for each item $i \in \ILarge$ the width is rounded up to $w_{\SSizes_{\ILarge}}(i)$ and the height is rounded up to $h_{\SSizes_{\ILarge}}(i)$ and for each item $i\in\IVer$ the height is rounded up to $h_{\SSizes_{\IVer}}(i)$.
\end{definition}

A geometric container packing cannot be achieved, as the items are not placed as contiguous rectangles.
Therefore, not every packing can be geometrically partitioned into independent rectangular areas, each containing only one type of item, without losing a constant fraction of the area of items (consider \cref{fig:demand-vs-geometric-packing}).  
Instead, we introduce non-geometric containers that behave like items.
Note that these flexible containers have been used before, e.g., in \cite{Galvez0AK21}. 

\begin{definition}[Container]
    A container $c$ is characterized by a width $w(c)$, a height $h(c)$,
    and a type, which is either vertical, horizontal or small.
    If $c$ is part of a packing $\sigma$, it additionally has a start position
    $x_\sigma(c)$, a bin $\bin_{\sigma}(c)$ and is assigned a set of items $\items(c)$.
    In a packing $\sigma$, each container $c$ is assigned a set of items $\items(c)$ satisfying the following conditions.
    If $c$ is vertical, then every item in $\items(c)$ has height at most $h(c)$,
    $w(\items(c))\le w(c)$, and the items are placed side by side without overlap.
    If $c$ is horizontal, then every item in $\items(c)$ has width at most $w(c)$,
    $h(\items(c))\le h(c)$, and the items have the same start position.
    If $c$ is small, then it holds that $\area(\items(c)) \leq \area(c)$.
\end{definition}

In a geometric container packing, usually the number of containers is bounded, their lower-left corners are positioned at a constant number of allowed positions, and their heights and widths come from a predefined set.
We will impose similar requirements for the structure we introduce.
We define the analog to a container packing: the $(k,\SSizes)$-layout.

\begin{definition}[Layout and container packing]
    Let $\sigma: \items \to [m] \times [0,1)$ and  $\SSizes = (\SSizes_{\ILarge},\SSizes_{\IVer},\SSizes_{\IHor})$. We say bin $\bin \in [m]$ has a $(k,\SSizes)$-layout, if it is $\SSizes$-compliant, $\items_{\sigma,\bin} \cap \IMed = \emptyset$ and 
    all items in $\ISmall\cup \IVer \cup \IHor$ are assigned to small containers $\mathcal{K}_{\ISmall}$, vertical containers $\mathcal{K}_{\IVer}$ and horizontal containers $\mathcal{K}_{\IHor}$ with $|\mathcal{K}_{\ISmall}|, h(\mathcal{K}_{\IVer}), w(\mathcal{K}_{\IHor}) \in O(k)$, $h(c_{v}) \in \SSizes_{\IVer}$, and $w(c_{h}) \in \SSizes_{\IHor}$ for each $c_v \in \mathcal{K}_{\IVer}$ and $c_h \in \mathcal{K}_{\IHor}$.
    
    We say the $(k,\SSizes)$-layout is \emph{$\mu$-aligned} if all vertical and small containers start at multiples of $\mu$ and have widths that are multiples of $\mu$ and if all horizontal and small containers have heights that are multiples of $\mu$ and start at $x$-positions from $(\SSizes_{\ILarge} \cup \SSizes_{\IHor})^{\oplus\nicefrac{1}{\delta}} \oplus (\mu \mathbb{Z} \cap [0,1])$. 
    We say a packing $\sigma$ is a ($\mu$-aligned) \emph{$(k,\SSizes)$-container packing}, if each bin either has a ($\mu$-aligned) $(k,\SSizes)$-layout
    or contains only medium items.
\end{definition}

We show that each $\SSizes$-half-compliant packing can be transformed into a $(k,\hat{\SSizes})$-container packing while adding only a constant number of bins for suitable rounding sizes from $\ISizes \cup \Sizes$ and removing only a small set of items.
Given sets of sizes $\SSizes_{\ILarge},\SSizes_{\IVer},\SSizes_{\IHor} \subseteq \SSizes \cup \ISizes$ and $\hat{\SSizes} = (\SSizes_{\ILarge},\SSizes_{\IVer}, \SSizes_{\IHor})$ and some set of items $\items' \subseteq \items$, we define $\area_{\hat{\SSizes}}(\items') = \sum_{i \in \ILarge \cap \items'} h_{\SSizes_{\ILarge}}(i) w_{\SSizes_{\ILarge}}(i) + \sum_{i \in \IVer \cap \items'} h_{\SSizes_{\IVer}}(i) w(i) + \sum_{i \in \IHor \cap \items'} h(i) w_{\SSizes_{\IHor}}(i)  + \sum_{i \in \items' \setminus (\ILarge \cup \IVer \cup \IHor)} h(i)w(i)$.

\begin{restatable}{lemma}{halfCompliantToCompliant}
\label{lem:halfcompliant-to-compliant-citeable-lemma}
    Let $\sigma: \items \to [m]\times [0,1)$ be an $\SSizes$-half-compliant packing with $\area(\IMed) \in O(\eps m)$ and $\mu \cdot \frac{1}{\eps\delta} \in O(\eps)$. 
    Then there exists $\hat{\SSizes} =(\SSizes_{\ILarge},\SSizes_{\IVer},\SSizes_{\IHor})$ with $\SSizes_{\ILarge},\SSizes_{\IVer},\SSizes_{\IHor}\subseteq (\SSizes \cup \ISizes \cup \Sizes)$, $|\SSizes_{\ILarge}| \in O(|\SSizes\cup \Sizes|\cdot \frac{1}{\eps}\log(\frac{1}{\delta}))$, $|\SSizes_{\IVer}|,|\SSizes_{\IHor}| \in O(\frac{1}{\eps}\log(\frac{1}{\delta}))$ such that for each set $\items' \subseteq \items$ it holds that $\area_{\hat{\SSizes}}(\items') \in O(\area(\items'))$, a subset $\items_{\rem} \subseteq \items$ with $\area(\items_{\rem}) \in O(\eps m)$, and a $\mu$-aligned $(\frac{1}{\eps\delta},\hat{\SSizes})$-container packing $\hat{\sigma}: \items \setminus \items_{\rem} \to [m]\times [0,1)$.
\end{restatable}

Note that the removed items $\items_{\rem}$ can be placed into $4\lceil \area(\items_{\rem})\rceil$ bins, by \cite{martello1998exact}.
We show that these bins can be constructed to have a $(\frac{1}{\eps\delta},\SSizes)$-layout.
Further, we need that $\frac{\mu}{\eps\delta} \in O(\eps)$. 
Hence, it is sufficient to set $\mu = \eps^2\delta$ and $\delta\leq \eps$. 
Suitable values for $\mu$ and $\delta$ such that $\area(\IMed) \in O(\eps m)$ can be found in polynomial time (see, e.g., \cite{martello1998exact}).
Hence, combining \cref{lem:S-height-or-width-compliant-packings} and \cref{lem:halfcompliant-to-compliant-citeable-lemma} yields our main structural result.

\begin{restatable}{theorem}{ThmkDeltaSCompliantPackings}
\label{thm:structural-theorem}
    For any $\eps > 0$  and set of items $\items$, there exist $\hat{\eps} \in O(\eps)$ and $\mu,\delta$, with $\delta \in [\hat{\eps}^{O(\nicefrac{1}{\hat{\eps}})},\hat{\eps}]$ and $\mu = \hat{\eps}^2\delta$, such that 
    any packing $\sigma: \items\to [m] \times [0,1)$ can be transformed into a $\mu$-aligned $(\frac{\eps}{\mu}, \SSizes)$-container packing $\hat{\sigma}:\items \to [\hat{m}] \times [0,1)$ with $ \hat{m} \leq \lceil\frac{3}{2}m\rceil + \lfloor\eps m\rfloor + 6$, for $\SSizes = (\SSizes_{\ILarge},\SSizes_{\IVer}, \SSizes_{\IHor}) $ with $\SSizes_{\ILarge},\SSizes_{\IVer},\SSizes_{\IHor} \subseteq \ISizes \cup \Sizes$, $|\SSizes_{\ILarge}| \in O(\frac{1}{\eps^7})$, and $|\SSizes_{\IHor}|,|\SSizes_{\IVer}| \in O(\frac{1}{\eps^2}\log(\frac{1}{\eps}))$.
\end{restatable}

\cref{thm:structural-theorem} provides the structural foundation for our algorithmic results. At the same time, \cref{lem:halfcompliant-to-compliant-citeable-lemma} identifies a particularly useful intermediate notion. Any $\SSizes$-half-compliant packing can be transformed into a container packing while removing a set of items with small area and introducing only a constant number of additional sizes. 
Consequently, future improvements of the approximation ratio need only focus on constructing better half-compliant packings; the transformation into a container packing and the subsequent algorithmic framework can then be reused unchanged.
Note that in our approach, in the half-compliant packing, within each bin, the same item side is rounded; however, the framework even allows items from the same bin to be rounded in different directions, leaving more flexibility for future approaches.

Beyond its role in the present paper, the stronger container-packing structure may also be useful in settings that directly exploit the geometry of demand packings. 
For example, it appears well suited as a starting point for extensions to higher-dimensional variants, similar to the use of structural packing results in recent work on 3D Bin Packing~\cite{Kar0R25}.

\paragraph{Rounding-based algorithm}
Thanks to the structural result \cref{thm:structural-theorem}, we can find an asymptotic $(\frac{3}{2}+ \eps)$-approximation. 
Note that we show a rather general result that allows us to replace the structural result with a stronger one while still allowing a polynomial-time algorithm.
The only requirement is that the set of sizes $\SSizes$ has a constant number of elements, which may depend on $\eps$.
Another feature introduced, differing from previous 2D Bin Packing results, is the assumption that each item is rounded up to the next larger size in $\SSizes$. 
For 2D Bin Packing, the algorithm described in \cite{jansen2016new} first guesses the rounded sizes and afterward uses a flow network to determine which items are rounded to which size. 
We can entirely skip the assignment via a flow network.

\begin{restatable}{theorem}{ThmRoundingBasedAlgorithm}
\label{thm:rounding-based-algorithm-from-container-packing}
    Assume that, for any set of items $\items$ and any small enough $\eps >0$, values $\delta$ and $\mu$ can be found in polynomial time such that any optimal packing of items $\items$ can be transformed into a $(\frac{\eps}{\mu},\SSizes)$-container packing for some set $\SSizes= (\SSizes_{\ILarge}, \SSizes_{\IVer},\SSizes_{\IHor})$ with $|\SSizes_{\ILarge}|, |\SSizes_{\IHor}|,|\SSizes_{\IVer}|\in O_{\eps}(1)$ that uses at most $\alpha \opt(\items) + \beta$ bins for some constants $\alpha \geq 1$ and $\beta \geq 0$. 
    Then there exists a polynomial-time rounding-based algorithm that places all items $\items$ into at most $(\alpha+\eps) \opt(\items) + O(\beta)$ bins.
\end{restatable}

We specify this general result and show that there exists an asymptotic $(\frac32+\eps)$-approximation as stated in \cref{thm:rounding-based-algorithm-three-half}; for more details, see \cref{sec:three-half-asymptotic-approximation}.

%
%
%

\subsubsection{An asymptotic \texorpdfstring{$(1+\ln(\frac{3}{2})+\epsilon)$}{(1+ln(3/2)+ε)}-approximation for Demand Bin Packing}
\label{sec:algrna}
Our approach is based on the \emph{Round-and-Approx} framework~\cite{bansal2010new}, which first packs items using randomized rounding of the solution to a configuration LP and then packs the remaining items using a rounding-based algorithm.
The complete technical details are deferred to \Cref{sec:improved-asymptotic-algorithm}.

First, we define the configuration LP for Demand Bin Packing. 
A {\em configuration} is a feasible demand packing of a bin.
Let $\calC$ be the set of all configurations for an input instance $\items$.
The standard configuration LP, $\CLP(\items)$, is defined as 
\begin{equation}
\label{confLP-nr1}
    \textstyle \min \left\{\, \sum_{C \in \mathcal{C}} x_C \ : \  \sum_{C \ni i} x_C \ge 1 \ \forall i \in \items,\ x_C \ge 0 \ \forall C \in \mathcal{C} \,\right\}.
\end{equation}
While this LP has exponentially many variables, we show that it admits an efficient approximate solution.

\begin{restatable}{theorem}{confLPptas}
\label{thm:confLPptas} 
    For every $\eps>0$, there exists a polynomial-time
    algorithm that computes a feasible solution to $\CLP(\items)$ 
    with objective value $z^*$ satisfying
        $z^* \leq (1+\eps)\CLP^*(\items)+2$,
    where $\CLP^*(\items)$ denotes the optimal objective
    value of $\CLP(\items)$.
\end{restatable}

See \cref{sec:proving-aptas} for a proof of \cref{thm:confLPptas}.
The algorithm uses a suitable variant of the Demand Knapsack problem (DKP) with bounded profit-to-area ratio as a subroutine (see \cref{sec:demand-knapsack} for details). 
To the best of our knowledge, the following result is new:

\begin{restatable}{theorem}{KnapsackTheorem}
\label{thm:profit-area-ptas}
    For any fixed $r > 1$ and $\eps > 0$, there exists a polynomial-time algorithm that, given a set of items $\items$ with $\frac{p(i)}{\area(i)} \in [\frac{1}{r},r]$ for each $i \in \items$, selects a subset of items $\hat{\items} \subseteq \items$ and computes a packing of the items $\hat{\items}$ into one bin, such that $p(\hat{\items})\geq \opt_{\mathrm{DKP}}(\items)-\eps$.
\end{restatable}

We next show that the $(\frac32+\eps)$-approximation algorithm from \cref{thm:rounding-based-algorithm-three-half} admits additional structural properties that make it compatible with the Round-and-Approx framework. 
We refer to an algorithm with these properties as a \emph{rounding-based algorithm}. Details are given in \Cref{subsec:rounding}.
  
\paragraph{Round-and-Approx framework}
We now describe our algorithm, which follows the three-stage Round-and-Approx framework.
First, it packs a set of items with small area using a simple algorithm. 
Then, it packs some bins using a few iterations of randomized rounding of the configuration LP. 
In the last stage, it uses roundings from a rounding-based ($\rho$-approximation) algorithm to pack the residual items that were not packed so far. In our case, $\rho=\frac32$ due to \cref{thm:rounding-based-algorithm-three-half}.
\begin{enumerate} \parskip -0.2em
    \item Classify the items: Pack the medium items using a simple area-based algorithm (see, e.g., \cite{martello1998exact}).
    \item Solve 
    $\CLP(\items)$ in \eqref{confLP-nr1} using the APTAS for the configuration LP, which relies on the required variant of the Demand Knapsack problem (\Cref{thm:confLPptas}) to obtain a (near-)optimal solution  $x^*$ with objective value $z^*=\sum_{C \in \mathcal{C}} x^*_C$.
    \item \label{rand-round} Randomized Rounding: For $\lceil (\ln \rho) z^* \rceil$ iterations, select a configuration $C' \in \mathcal{C}$ at random with probability $\frac{\left(x_{C'}^*\right)}{z^*}$ and pack all (the unpacked) items in $C'$ into a bin according to $C'$.
    \item Rounding-based Algorithm:  
    Let $\items_{\rem} \subset \items$ be the set of items not packed at the end of step~\ref{rand-round}.
    For each set of sizes $\SSizes =(\SSizes_{\ILarge}, \SSizes_{\IVer},\SSizes_{\IHor})$ with $\SSizes_{\ILarge}, \SSizes_{\IVer},\SSizes_{\IHor} \subseteq \ISizes \cup \Sizes$ and  $|\SSizes_{\ILarge}| \in O(\frac{1}{\eps^7})$, $|\SSizes_{\IHor}|,|\SSizes_{\IVer}| \in O(\frac{1}{\eps^2}\log(\frac{1}{\eps}))$, round the items in $\items_{\rem}$ according to $\SSizes$, i.e., for each item, any side $\geq \delta$ is rounded to a value in $\SSizes$. 
    We call the resulting rounded set ${\items}_{\rem}^{\SSizes}$.
    Then find a near-optimal packing for the set ${\items}_{\rem}^{\SSizes}$. Over all possible $\SSizes$, choose the packing of the corresponding set ${\items}_{\rem}^{\SSizes}$ that requires the minimum number of bins.
\end{enumerate}
Using the property of the rounding-based algorithm, we show that ${\items}_{\rem}^{\SSizes}$ can be packed into nearly $\opt(\items)$ bins (see \cref{sec:round-and-approx-packing} for a proof).

Now we find the total number of bins. 
Packing of medium items requires $O(\eps) \opt(\items)$ bins. Randomized rounding packs items into $\lceil (\ln \rho) z^* \rceil \le (1+O(\eps))(\ln \rho) \opt(\items)+O(1)$ bins. 
Finally, the items in ${\items}_{\rem}^{\SSizes}$ are packed into $(1+O(\eps))\opt(\items)+O_{\eps}(1)$ bins. 
This outlines how we obtain the desired asymptotic approximation ratio. The detailed analysis of the Round-and-Approx framework and the formal proof of \Cref{thm:theorem1} are provided in \cref{sec:improved-asymptotic-algorithm}.
%
%
%

\section{Packing two bins into three --- in a structured way}
\label{sec:restructuring-statement}

In this section, we prove the core structural result of this paper, \cref{thm:structural-theorem}. 
In \cref{sec:delta-S-half-compliant-packings}, we show that there exists a set of sizes $\SSizes$, with $|\SSizes|\in O(\frac{1}{\eps^4} + \frac{1}{\eps}\log(\frac1\delta))$ for which any packing $\sigma: \items \to [m]\times [0,1)$ can be transformed such that each bin is $\SSizes$-half-compliant, i.e., one side of each item, where both sides are larger than $\delta$, is rounded to a size in $\SSizes$. 
This transformation increases the number of bins by at most $\lceil \frac{1}{2}m\rceil + 1$.

Finally, in \cref{sec:compliant-packings}, we show that by introducing $O(\eps m)$ additional bins, the packing can be transformed to a $(\frac{\eps}{\mu},\SSizes)$-container packing.

%
%
%

\subsection{\texorpdfstring{$\SSizes$-half-compliant packings --- proof of \cref{lem:S-height-or-width-compliant-packings}}{S-half-compliant packings}}
\label{sec:delta-S-half-compliant-packings}

In this subsection, we prove that each packing can be transformed into a half-compliant packing, without increasing the number of bins too much, i.e., the following theorem:
\ThmSHalfCompliantPackings*

\paragraph{Bins with an empty strip}
In the following (\cref{lem:Z-width-compliant,lem:Z-height-compliant}), we show that such $\SSizes$-half-compliant packings can be generated if the original packing contains an empty strip of height 1 and width $\eps$, or of height $\eps$ and width $1$.
A similar observation was made in \cite{jansen2016new} for 2D Bin Packing; we must, however, adapt the proof to Demand Bin Packing. 
Furthermore, in our case 
it holds that $|\Sizes| \in O(\frac{1}{\eps^3})$, which is achievable by state-of-the-art rounding techniques---see, e.g., \cite{DBLP:conf/soda/NadiradzeW16}---while in \cite{jansen2016new} the number of sizes used in the rounding was substantially larger.

\begin{lemma}
\label{lem:Z-width-compliant}
    Let $\sigma: \items \to \{\bin\} \times [0,1)$ be a packing, 
    such that $0\leq x_\sigma(i) + w(i)\leq 1-\eps $ for all $i \in \items$.
    Then $\check{\sigma}: \items \to \{\bin\} \times [0,1), i \mapsto (\bin,(1+\eps)x_\sigma(i))$ is a $\Sizes$-half-compliant packing. 
\end{lemma}
\begin{proof}
Let $\hat{\items}$ be a set of items that contains, for each item $i \in \items$, an item with width $\hat{w}(i) = (1+\eps)w(i)$ and height $h(i)$.
Further, define 
$\hat{\sigma}: \hat{\items} \to \{\bin\} \times [0,1), i \mapsto (\bin, x_{\hat{\sigma}}(i))$, where $x_{\hat{\sigma}}(i) = (1+\eps)x_\sigma(i)$.
Note that $\hat{\sigma}$ is a feasible packing, as 
$x_{\hat{\sigma}}(i)+\hat{w}(i)=(1+\eps)x_\sigma(i) + (1+\eps)w(i) \leq (1+\eps)(1 -\eps) < 1$ for each $i \in \hat{\items}$
and 
$h(\hat{\items}_{\hat{\sigma},\bin}(x))= h(\items_{\sigma,\bin}(\frac{x}{1+\eps}))\leq 1$
for each $x \in [0,1-\eps^2]$.
Note that $\hat{w}(i)$ might not be in $\Sizes$.

We will show that for all $i \in \items$ with $w(i)\geq \delta$, by definition of $w_{\Sizes}(i) = \min \{\, z \in \Sizes \mid w(i) \leq z \,\}$, it holds that $w_{\Sizes}(i) \in [ w(i), \hat{w}(i))$, and hence that the packing $\check{\sigma}$
is $\Sizes$-half-compliant.
Let $i \in \items$ with $w(i)\geq \delta$. 
Note that $w(i) \leq w_{\Sizes}(i)$ and that there exists
a $k_i \in \mathbb{N}_{\geq 2}$ with $w(i) \in (\eps^{k_i-1},\eps^{k_i-2}]$ and $\eps^{k_i} \geq \eps^2\delta$. 
Defining $\ell_i := \min \{\, \ell \in \mathbb{N} \mid \ell \eps^{k_i} \geq w(i) \,\}$ it holds that 
$\ell_i \eps^{k_i} \geq w(i) > (\ell_i-1) \eps^{k_i}$, i.e.,
$\ell_i \eps^{k_i} \in [w(i), w(i)+\eps^{k_i})$.
Hence, as $w(i) > \eps^{k_i-1}$, $\ell_i > \frac{1}{\eps}$ holds, and as $w(i) \leq \eps^{k_i-2}$, $\ell_i < 1+\frac{1}{\eps^2}$ holds, such that $\ell_i \in [1+\frac{1}{\eps}, \frac{1}{\eps^2}] \cap \mathbb{N}$.
As $w(i) > (\ell_i-1) \eps^{k_i} \geq \eps^{k_i-1}$, $\hat{w}(i) = w(i) +\eps w(i) > w(i) + \eps^{k_i} > \ell_i \eps^{k_i} \geq w(i)$ hold. 
As $\ell_i \eps^{k_i} \in \Sizes$, it holds that $w_{\Sizes}(i) \leq \ell_i \eps^{k_i}$ and the packing $\check{\sigma}$ is $\Sizes$-half-compliant. 

\end{proof}
Notably, for a packing $\sigma$ and bin $\bin$ where $x_\sigma(i) > \eps$ for all $i \in \items_{\sigma,\bin}$, shifting each item by $-\eps$ yields a packing $\hat{\sigma}$ where $x_{\hat{\sigma}}(i) = x_\sigma(i) - \eps$ and $x_{\hat{\sigma}}(i) + w(i) \leq 1-\eps$ for all $i \in \items_{\hat{\sigma},\bin}$. 
Hence, by such a modification, \cref{lem:Z-width-compliant} can be applied for a packing $\sigma$ and bin $\bin$ where $x_\sigma(i) > \eps$ for all $i \in \items_{\sigma,\bin}$.

\begin{lemma}
\label{lem:Z-height-compliant}
    Let $\sigma$ be a packing of items $\items$ into one bin $\bin$, such that $h(\{i \in \items \mid x_{\sigma}(i) \leq x < x_\sigma(i)+w(i) \}) = \sum_{i \in \items_{\sigma,\bin}(x)} h(i) \leq 1-\eps$ $\forall x \in [0,1)$.
    Then $\sigma$ is $\Sizes$-half-compliant.
\end{lemma}
\begin{proof}
    Let $\hat{h}(i) = (1+\eps)h(i)$ for each $i \in \items$.
    For any $i \in \items$ with $h(i) \geq \delta$---analogously to the proof of \cref{lem:Z-width-compliant}---there exists a $k_i \in \mathbb{N}_{\geq 2}$ and an $\ell_i \in [1+\frac{1}{\eps}, \frac{1}{\eps^2}] \cap \mathbb{N}$, such that the relations $\eps^{k_i-2} \geq \delta$, $h(i) \in (\eps^{k_i-1},\eps^{k_i-2}]$, and
    $h(i) \leq h_{\Sizes}(i) \leq \ell_i \eps^{k_i} < h(i)+\eps^{k_i} < \hat{h}(i)$ 
    hold. 
    Hence, for each $x \in [0,1)$, it holds that $\sum_{i \in \items_{\sigma,\bin}(x): h(i) \geq \delta} h_{\Sizes}(i) + 
    \sum_{i \in \items_{\sigma,\bin}(x): h(i) < \delta} h(i) <
    \sum_{i \in \items_{\sigma,\bin}(x)} \hat{h}(i) =(1+\eps) \sum_{i \in \items_{\sigma,\bin}(x)} h(i) \leq (1+\eps)(1-\eps) < 1$, and the packing $\sigma$ is $\Sizes$-half-compliant.
\end{proof}

\subsubsection*{Preprocessing of the bins}
We present two preprocessing strategies that remove items from the bins to simplify proofs and calculations.
In the following lemma, we remove items contained completely in a vertical strip of width $\eps$ on the left or right side of a bin.

\begin{lemma}[Preprocessing 1] \label{lem:repacking:remove-narrow-left-and-right}
    Let $\sigma: \items \to [m]\times [0,1)$ be a packing of $\items$ into $m \in \mathbb{N}$ bins.
    There exists a subset $\items_{\rem} \subseteq \items$ with $\area(\items_{\rem}) \in O(\eps m)$ such that 
    for all $i \in \items \setminus \items_{\rem}$ it holds that $x_{\sigma}(i)< 1-\eps$ and $x_{\sigma}(i) +w(i) > \eps$.
\end{lemma}
\begin{proof}
    Define $\items_{\rem} = \{\, i \in \items \mid ( x_{\sigma}(i) +w(i)\leq \eps ) \vee ( x_{\sigma}(i) \geq 1 -\eps ) \,\}$. 
    It remains to show that $\area(\items_{\rem}) \in O(\eps m)$.
    Note that in each bin, the total area of items that end before $\eps$ is bounded by $\eps$. Further, the total area of items that start after $1-\eps$ is also bounded by $\eps$.
    The claim follows.
\end{proof}

Now, we would like to introduce a similar lemma to handle any potential items completely contained in the horizontal strips of height $\eps$.
While this is trivial for the Geometric Bin Packing problem (see, e.g., \cite{jansen2016new}), with the demand property that allows for vertical cuts in an item, more work is required to establish a comparable result:
We consider all items with height less than $\eps$ and introduce \cref{alg:remove-item-set-small} to systematically remove items until there is either a space of height $\eps$ available, or there are no more items to remove.
In \cref{lem:algorithm-to-remove-flat-items}, we prove that this procedure returns a set of bounded height depending on the input.

\cref{alg:remove-item-set-small} works by selecting items from a given set $\items$ one by one, starting at some position $x_t$ for $t=0$.
The procedure then selects items intersecting $x_t$ until the set of selected items has total height at least $\eps$, or there are no more unselected intersecting items.
It then moves to the next position $x_{t+1} \geq x_t$ where the set of selected items has a height less than $\eps$ and at least one unselected item intersects $x_{t+1}$, and again selects items until the set of intersecting selected items has total height at least $\eps$, or there are no more unselected intersecting items.
This process is repeated until no such position exists, in which case it holds that $x_{t+1} = 1$.

{
\renewcommand{\algorithmcfname}{Procedure}
\renewcommand{\algorithmautorefname}{Procedure}
\begin{algorithm}[ht]
    \caption{\texttt{sweep\_select\_flat\_items}}
    \label[proc]{alg:remove-item-set-small}
    \DontPrintSemicolon
    \SetAlgoLined
    \SetAlgoNoEnd
    \KwIn{bin $\bin$, packing $\sigma$, subset $\items$ of items contained in $\bin$ that may be removed, $\eps > 0$}
    \KwOut{$\mathcal{R} \subseteq \items$ set of items  to be removed }
    $\mathcal{R}_0 \leftarrow \emptyset$; \quad $t \leftarrow 0$; \quad $x_0 \leftarrow 0$ \label{alg:remove-item-set-small:x0} \;
    \While{$x_{t} < 1$ \label{alg:remove-item-set-small:loop1}}{
      $I_t \leftarrow \emptyset$\;
      \While{$(h(\mathcal{R}_{t}(x_{t}) \cup I_t) < \eps) \,\, \wedge \,\, (\items(x_{t}) \setminus (\mathcal{R}_{t}\cup I_t)\not = \emptyset)$ \label{alg:remove-item-set-small:loop2}}{
      choose $i' \in \arg \max \{x_{\sigma}(i)+w(i) \mid i \in \items(x_{t}) \setminus (\mathcal{R}_{t}\cup I_t)\}$\;
      $I_t \leftarrow I_t \cup \{i'\}$\;
      }
      $\mathcal{R}_{t+1} \leftarrow \mathcal{R}_t \cup I_t$\;
        $x_{t+1} \leftarrow \min ( \{ x \geq x_t \mid (h(\mathcal{R}_{t+1}(x)) < \eps) \, \wedge \, (\items(x) \setminus \mathcal{R}_{t+1} \not = \emptyset) \} \cup \{1\})$ \label{alg:remove-item-set-small:xt}\;
        $t \leftarrow t+1$\;
    }
    \Return $\mathcal{R} \leftarrow \mathcal{R}_t$\;
\end{algorithm}
}

\begin{lemma}
\label{lem:algorithm-to-remove-flat-items}
    Let $\eps > 0$ and $\items$ be a (sub)set of items that is placed into one bin $\bin$ according to $\sigma: \items \to \{\bin\}\times [0,1)$.
    \cref{alg:remove-item-set-small}, given input $\bin$, $\sigma$, $\items$, $\eps$, returns a set of items $\mathcal{R} \subseteq \items$ such that for all $x \in [0,1)$ either $h(\items(x)\setminus \mathcal{R}) = 0$ or $h(\mathcal{R}(x)) \geq \eps$.
    Further, $h(\mathcal{R}(x)) < 2\eps+2h_{\max}(\items)$ for each $x \in [0,1)$.
\end{lemma}
\begin{proof}
    Let $x_0=0<x_1<\dots<x_\ell=1$ be the points generated in \cref{alg:remove-item-set-small} (\cref{alg:remove-item-set-small:x0,alg:remove-item-set-small:xt}), and write $h_{\max}:=h_{\max}(\items)$.
    We first note three properties of an iteration~$t$.
    \begin{enumerate}
        \item[(P1)] $x_{t+1}>x_t$. When the loop in \cref{alg:remove-item-set-small:loop2} stops, either $h(\mathcal R_{t+1}(x_t))\ge\eps$ or $\items(x_t)\setminus\mathcal R_{t+1}=\emptyset$. 
        Hence, the point $x_t$ cannot be selected as the next point $x_{t+1}$.
        \item[(P2)] $h(\mathcal R_{t+1}(x_t))<\eps+h_{\max}$. For $t\ge1$, $h(\mathcal R_t(x_t))<\eps$ by the choice of $x_t$, and $\mathcal R_0=\emptyset$. 
        Items are added to $I_t$ only while the height at $x_t$ is below $\eps$, and each item has height at most $h_{\max}$.
        \item[(P3)] If an item $i\in\items(x_t)\setminus\mathcal R_{t+1}$ exists, then every item in $I_t$ ends at or after $x_\sigma(i)+w(i)$. 
        The item $i$ is a candidate in every iteration of the inner loop, which always selects a candidate with the latest endpoint, yet is never selected.
    \end{enumerate}
    Note that for $t\ge1$, at $x_t$ the height of $\mathcal R_t$ is below $\eps$ and an unselected item exists, so $I_t\neq\emptyset$. 
    This observation, together with (P1), shows that the procedure terminates.
    
    \textit{Bin property.}
    Let $x\in[0,1)$ and let $t$ be such that $x\in[x_t,x_{t+1})$.
    Since $x_{t+1}$ is the smallest point $y\ge x_t$ with $h(\mathcal R_{t+1}(y))<\eps$ and $\items(y)\setminus\mathcal R_{t+1}\neq\emptyset$, either $h(\mathcal R_{t+1}(x))\ge\eps$ or $\items(x)\setminus\mathcal R_{t+1}=\emptyset$.
    As $\mathcal R_{t+1}\subseteq\mathcal R$, either $h(\mathcal R(x))\ge\eps$ or $h(\items(x)\setminus\mathcal R)=0$.
    
    \textit{Height of $\mathcal R$.}
    Let $x\in[0,1)$ and $j:=\max\{t\mid x_t\le x\}$; it exists since $x_0=0$.
    We split $\mathcal R(x)$ into the set $E$ of items selected in earlier iterations $t\le j$ and the set $L$ of items selected in later iterations $t>j$.
    
    Every $i\in E\cap I_t$ covers $x_t$ and $x$, where $x_t\le x_j\le x$, so it covers $x_j$.
    Hence $E\subseteq\mathcal R_{j+1}(x_j)$ and $h(E)<\eps+h_{\max}$ by (P2).
    
    If $L\neq\emptyset$, let $t_1<\dots<t_k$ be the iterations after $j$ in which an item containing $x$ is selected.
    By (P1) and the choice of $j$, $x<x_{t_1}<\dots<x_{t_k}$.
    Fix $\hat \imath\in I_{t_k}$ with $x\in[x_\sigma(\hat \imath),x_\sigma(\hat \imath)+w(\hat \imath))$.
    Then $\hat \imath$ covers $x$ and $x_{t_k}$, and thus also every $x_{t_s}$ with $s<k$.
    Since $\hat \imath$ is selected only in iteration $t_k$, (P3) applied to iteration $t_s$ shows that every item of $I_{t_s}$ ends at or after $x_\sigma(\hat \imath)+w(\hat \imath)>x_{t_k}$.
    As such an item starts at or before $x_{t_s}<x_{t_k}$, it also covers $x_{t_k}$.
    Hence $L\subseteq\mathcal R_{t_k+1}(x_{t_k})$ and $h(L)<\eps+h_{\max}$ by (P2).
    
    Together, $h(\mathcal R(x))=h(E)+h(L)<2\eps+2h_{\max}$.
\end{proof}

For any constant $c \in [0,1]$, we denote by $\items_{h\leq c} := \{i \in \items \mid h(i) \leq c\}$ the set of items with a height of at most $c$.
Analogously, we denote by $\items_{w\geq c} := \{i\in \items \mid w(i) \geq c\}$ the set of items with a width of at least $c$.
Since \cref{alg:remove-item-set-small} and \cref{lem:algorithm-to-remove-flat-items} provide a way to systematically remove a subset of items in $\items_{h\leq \eps}$ whose total height is bounded at each $x$-position, we can present the following lemma.

\begin{lemma}[Preprocessing 2]
\label{lem:repacking:remove-flat-items-general}
    Let $\sigma: \items \to [m]\times [0,1)$ be a packing of the items $\items$ into $m \in \mathbb{N}$ bins.
    There exists a subset $\items_{\rem} \subseteq \items$ with $\area(\items_{\rem}) \in O(\eps m)$ such that for each bin $\bin \in [m]$ and each $x \in [0,1)$, either $h((\items_{\sigma,\bin}(x) \cap \items_{h\leq\eps}) \setminus \items_{\rem}) = 0$ or $h(\items_{\sigma,\bin}(x) \setminus \items_{\rem})\leq 1-\eps$.
\end{lemma}
\begin{proof}
    Let $\bin \in [m]$ and $\mathcal{R}_\bin$ be the set returned by \cref{alg:remove-item-set-small} when given input $\bin$, $\sigma$, $\items_{\sigma,\bin} \cap \items_{h\leq\eps}$, and $\eps$.
    By \cref{lem:algorithm-to-remove-flat-items}, for any $x \in [0,1]$ it holds that $h(\mathcal{R}_\bin(x)) \leq 2\eps+2 h_{\max}(\items_{\sigma,\bin} \cap \items_{h\leq\eps}) \leq 4 \eps$ and either $h(\mathcal{R}_\bin(x)) \geq \eps$ or $h((\items_{\sigma,\bin}(x) \cap \items_{h\leq\eps})\setminus \mathcal{R}_\bin) = 0$.
    As a consequence, when removing the items $\mathcal{R}_\bin$ from the bin $\bin$ it holds that either $h(\items_{\sigma,\bin}(x)\setminus \mathcal{R}_\bin)\leq 1-\eps$ or $h((\items_{\sigma,\bin}(x) \cap \items_{h\leq\eps})\setminus \mathcal{R}_\bin) = 0$. 
    Further, it holds that $\area(\mathcal{R}_\bin) \leq 4\eps$ and therefore, when defining $\items_{\rem} = \bigcup_{\bin \in [m]} \mathcal{R}_\bin$, it holds that $\area(\items_{\rem})\leq O(\eps m)$.
\end{proof}

With these preprocessing steps complete, we have created bins with desirable properties, and proceed to the main restructuring results.

\subsubsection*{Restructuring Bins}

We next prove that it is possible to reorder the packing $\sigma$ in each bin $\bin$ so that all items in $\ILarge$ can be rounded in at least one dimension.
For the reordering steps discussed below, we assume that for any given packing $\sigma$ and bin $\bin \in [m]$, the preprocessing steps from \cref{lem:repacking:remove-narrow-left-and-right} and \cref{lem:repacking:remove-flat-items-general} have been done, i.e., it holds that 
$\{i \in \items_{\sigma,\bin}\mid x_\sigma(i) +w(i) \leq \eps \} =  \{i \in \items_{\sigma,\bin}\mid  1-\eps \leq x_\sigma(i)\} =\emptyset$, and, 
for all $x \in [0,1)$, that either
$h(\{i \in \items_{\sigma,\bin}\mid h(i) \le \eps, x_{\sigma}(i)\leq x < x_{\sigma}(i) +w(i) \}) = 0$ or $h(\{i \in \items_{\sigma,\bin} \mid x_{\sigma}(i)\leq x < x_{\sigma}(i) +w(i) \}) \leq 1-\eps$.

In the following, we present a sequence of lemmas that (given one or a sequence of bins with a shared property) each describe a possibility to repack items $\items_{\sigma,\bin}$ from one bin $\bin$ into the same bin $\bin$ and a new half-filled bin $\bin'$, both of which are then $\Sizes$-half-compliant.
Each half-filled bin is of one of the three previously defined types (see \cref{fig:half-bins-2}).
Further, each half-bin $\bin'$ can be paired with another half-bin of the same type such that, on average, two original bins are repacked into three bins.
For the repacking, a set of items $\items_{\rem} \subseteq \items_{\sigma,\bin}$ with total area $\area(\items_{\rem}) \leq \eps$ may be discarded from each bin $\bin$. 
Since these items have small total area, they can be placed into a few additional bins at the very end.
Throughout this section, whenever the current lemma cannot be applied to repack a bin, this implies additional structure that can be exploited by subsequent lemmas.

When rearranging items in bins, it sometimes becomes necessary (e.g., when pairing half-bins) to repack the items in a bin so that they are mirrored across the vertical line at $\frac{1}{2}$.
Hence, we introduce the \emph{mirroring} of a packing as follows:
\begin{definition}[mirrored packing]
    Given a packing $\sigma: \items \to [m] \times [0,1), i \mapsto (\bin_{\sigma}(i), x_{\sigma}(i))$, we define the \emph{mirrored} packing as 
    $\bar{\sigma}: \items \to [m] \times [0,1), i \mapsto (\bin_{\sigma}(i), 1- x_{\sigma}(i)-w(i))$.
\end{definition}

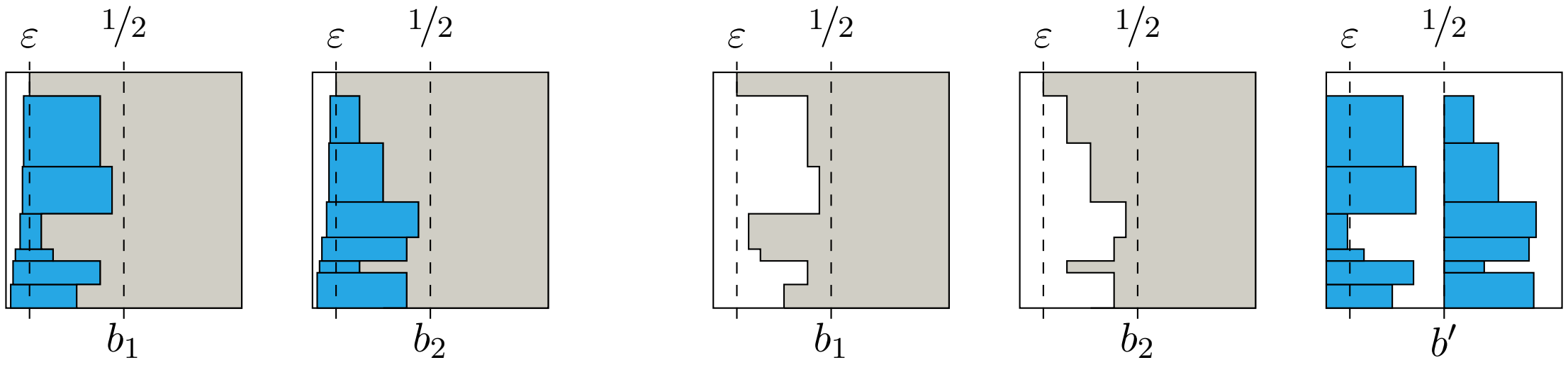
\begin{figure}[ht]
    \centering
    \input{figures/no-wide-items}%
    \caption{Example repacking for two bins $\bin_1$ and $\bin_2$ when $\wideItemsLeft[\bin_1]=\wideItemsLeft[\bin_2]=\emptyset$, as defined in \cref{lem:repacking:no-wide-items}.}
    \label{fig:no-wide-items}
\end{figure}

Given a packing $\sigma$, a bin $\bin$, and scalars $0 < \alpha_1 < \alpha_2 < 1$, we define the set 
$\items_{\sigma,\bin}^{\alpha_1,\alpha_2} := \{ i \in \items_{\sigma,\bin} \mid \alpha_2 -  w(i) < x_{\sigma}(i) \leq \alpha_1 \}$, which contains all items that intersect both $x$-positions $\alpha_1$ and $\alpha_2$.
We will consider the two pairs $(\alpha_1, \alpha_2) \in \{ (\eps, \frac{1}{2}), (\frac{1}{2}, 1-\eps) \}$.
The main idea of the upcoming restructuring lemmas is to consider different properties of the set of items that intersect either $x=\eps$ or $x=1-\eps$, while also intersecting $x=\frac12$.
These sets are, by the above definition, denoted as $\wideItemsLeft[\bin]$ and $\wideItemsRight[\bin]$.
As a first repacking step, we consider the case 
when the total height of items that simultaneously intersect $x=\eps$ and $x=\frac12$ is small, i.e., $h(\wideItemsLeft[\bin]) \leq \eps$ (see \cref{fig:no-wide-items}).

\begin{repackinglemma}{rep:no-wide-items}
\label{lem:repacking:no-wide-items}
    Let $\sigma: \items \to \{\bin\}\times [0,1)$ be a packing.
    If
    $h(\wideItemsLeft[\bin])\leq \eps$,
    there exists $\items_{\rem} \subseteq \items$ with $\area(\items_{\rem}) \in O(\eps)$ and a $\Sizes$-half-compliant packing $\hat{\sigma}:\items\setminus\items_{\rem} \to \{\bin,\bin'\}\times [0,1)$ 
    such that $\bin'$ is a new vertical half-bin.
\end{repackinglemma}
\begin{proof} 
    We define $\items_{\rem} = \wideItemsLeft[\bin]$ and $\hat{\sigma}: \items\setminus\items_{\rem} \to \{\bin,\bin'\}\times [0,1)$ as 
    \[
        \hat{\sigma}(i) = \begin{cases}
            (\bin',0), & \forall i \in \{i \in \items_{\sigma,\bin} \mid x_{\sigma}(i) < \eps \}, \\
            (\bin,x_{\sigma}(i)), & \forall i \in \{i \in \items_{\sigma,\bin} \mid x_{\sigma}(i) \geq \eps \}.
        \end{cases}
    \]
    As $\frac{1}{2} \in \Sizes$ and $w(i) \leq \frac{1}{2}$ for all $i \in \{i \in \items \setminus \wideItemsLeft[\bin] \mid x_\sigma(i) < \eps\}$, it is possible to round up the width of every item in $\{i \in \items_{\sigma,\bin}\mid x_{\sigma}(i) < \eps\}$ to a size from $\Sizes$ and bin $\bin'$ is a vertical half-bin.
    On the other hand, there is no item $i$ in the bin $\bin$ with $x_{\hat{\sigma}}(i) < \eps$. 
    Therefore, by \cref{lem:Z-width-compliant}, we can generate $\Sizes$-half-compliant packings for $\bin$ and $\bin'$.
\end{proof}

While \cref{lem:repacking:no-wide-items} only considers the case when $h(\wideItemsLeft[\bin]) \leq \eps$, by mirroring the packing, it holds that $\wideItemsRight[\bin] = \wideItemsLeft[\bin][\bar{\sigma}]$ and the lemma yields an analogous result for the case when $h(\wideItemsRight[\bin]) \leq \eps$.

\begin{figure}[ht]
    \centering
    \input{figures/repacking-two-subsets}%
    \caption{Example repacking for two bins $\bin_1$ and $\bin_2$ when there exist subsets $L_k \subseteq \wideItemsLeft[\bin_k]$ and $R_k \subseteq \wideItemsRight[\bin_k]$ with $h(L_k \cup R_k) \leq \frac{1}{2}$ and $L_k,R_k \not = \emptyset$ for $k \in \{1,2\}$, as defined in \cref{lem:repacking:two-subsets}.}
    \label{fig:repacking:two-subsets} 
\end{figure}
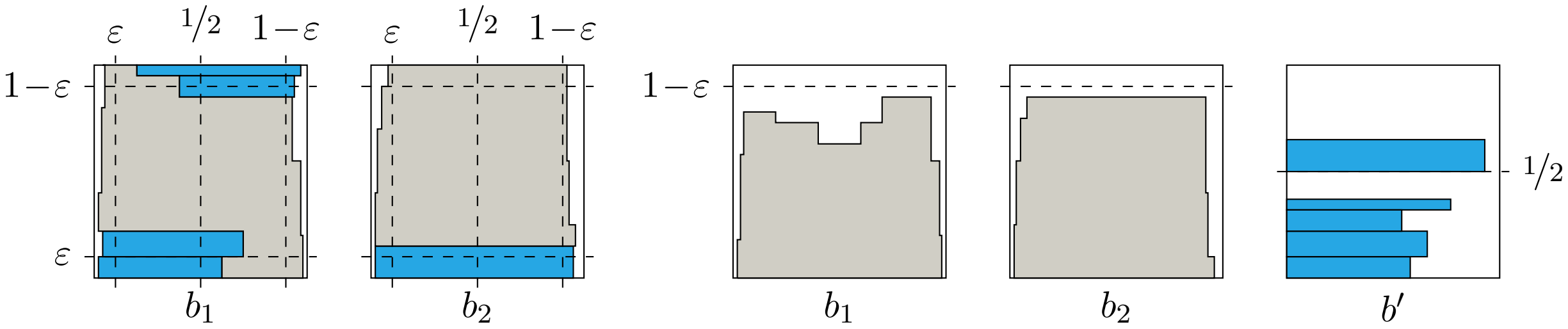

Now, we consider the instances of bins where there exists a subset of items from each of $\wideItemsLeft[\bin]$ and $\wideItemsRight[\bin]$ with a combined height which, when removed, is small enough to fit inside a horizontal half-bin, while simultaneously allowing the original bin to be rounded by height (see \cref{fig:repacking:two-subsets}).
Hence, we provide the following lemma.

\begin{repackinglemma}{rep:two-subsets}
\label{lem:repacking:two-subsets}
    Let $\sigma: \items \to \{\bin\}\times [0,1)$ be a packing.
    Assume that there exist non-empty subsets $L \subseteq \wideItemsLeft[\bin]$ and $R \subseteq \wideItemsRight[\bin]$ with $h(L \cup R) \leq \frac{1}{2}$. 
    Then, there exists a $\Sizes$-half-compliant packing $\hat{\sigma}: \items \to \{\bin,\bin'\}\times [0,1)$
    such that $\bin'$ is a horizontal half-bin.
\end{repackinglemma}

\begin{proof}
    We define $\hat{\sigma}: \items \to \{\bin,\bin'\}\times [0,1)$ as 
    \[
        \hat{\sigma}(i) = \begin{cases}
            (\bin',0), & \forall i \in L\cup R, \\
            (\bin,x_{\sigma}(i)), & \forall i \in \items_{\sigma,\bin}\setminus (L\cup R).
        \end{cases}
    \]
    Since $h(L\cup R) \leq \frac{1}{2}$, $\bin'$ is a horizontal half-bin for $\hat{\sigma}$.
    As every item in $\bin'$ has $x$-position~$0$, rounding its width up to the next larger size in $\Sizes$ preserves feasibility. 
    Hence, $\bin'$ can be made $\Sizes$-half-compliant.
    
    Recall that $\items_{\hat{\sigma},\bin}(x) = \{i \in \items_{\hat{\sigma},\bin} \mid x_{\hat{\sigma}}(i) \leq x < x_{\hat{\sigma}}(i) +w(i)\}$ and that $L \subseteq \items_{\sigma,\bin}(x)$ for each $x \in [\eps,\frac{1}{2}]$.
    If $h(L) < \eps$, then by \cref{lem:repacking:remove-flat-items-general} it holds that $h(\items_{\hat{\sigma},\bin}(x)) \leq 1-\eps$ for each $x \in [0,\frac{1}{2}]$.
    On the other hand, if $h(L) \geq \eps$, then
    for each $x \in [\eps,\frac{1}{2}]$ it holds that $h(\items_{\hat{\sigma},\bin}(x)) \leq h(\items_{\sigma,\bin}(x)) -h(L) \leq 1-\eps$ and for $x < \eps$ it holds that 
    $h(\items_{\hat{\sigma},\bin}(x))\leq h(\items_{\hat{\sigma},\bin}(\eps)) = h(\items_{\sigma,\bin}(\eps) \setminus (L \cup R)) \leq h(\items_{\sigma,\bin}(\eps))-h(L)\leq 1-\eps$.
    Analogous results can be shown for $x > \frac{1}{2}$. 
    Hence, by \cref{lem:Z-height-compliant}, $\hat{\sigma}$ can be transformed to be a $\Sizes$-half-compliant packing for $\bin$.
\end{proof}

For the next repacking strategy, we use \cref{alg:remove-item-set} to select items that will be repacked.
The selected items must fulfill properties that are summarized in \cref{lem:properties-of-algorithm-to-remove-large-items}, below.

\cref{alg:remove-item-set} works by selecting items placed after some predefined seed set of selected items.
In particular, the procedure starts with a seed of selected items $\items'$ from the bin $\bin$ with packing $\sigma$.
Then, the procedure considers the first point $x_0$, after some starting point $\hat{x}$, at which the height of non-selected items is greater than $1-\eps$.
This point can occur no earlier than when an item in the set of already selected items ends.
The procedure then selects the item with the lowest height that starts at this point $x_0$, and iteratively selects the next point $x_{t+1} \in [x_t,1]$ where the height of non-selected items is greater than $1-\eps$.
This is repeated until either there are no more points where the height of non-selected items is greater than $1-\eps$, or the procedure reaches the edge of the bin.

{
\renewcommand{\algorithmcfname}{Procedure}
\renewcommand{\algorithmautorefname}{Procedure}
\begin{algorithm}[ht]
    \caption{\texttt{seed\_select\_consecutive\_items}}
    \label[proc]{alg:remove-item-set}
    \DontPrintSemicolon
    \SetAlgoLined
    \SetAlgoNoEnd
    \KwIn{bin $\bin$, packing $\sigma$, seed set $\items' \subseteq \items_{\sigma,\bin}$, starting point $\hat{x}$}
    \KwOut{Set of items to be removed, $\mathcal{R}$}
    $\mathcal{R}_0 \leftarrow \items'$;\quad $t \leftarrow 0$\;
    $x_0 \leftarrow \min\Big(\{\, x' \in [\hat{x},1] \mid h(\items_{\sigma,\bin}(x') \setminus \mathcal{R}_0) > 1-\eps \,\} \cup \{1\}\Big)$\;
    \While{$x_{t} < 1$}{
      choose $i_t \in \arg\min\{\, h(i) \mid i \in \items_{\sigma,\bin}\setminus \mathcal{R}_t,\ x_\sigma(i)=x_{t} \,\}$\;
      $\mathcal{R}_{t+1} \leftarrow \mathcal{R}_t \cup \{i_t\}$\;
      $x_{t+1} \leftarrow \min\Big(\{\, x' \in [x_t,1] \mid h(\items_{\sigma,\bin}(x') \setminus \mathcal{R}_{t+1}) > 1-\eps \,\} \cup \{1\}\Big)$\;
      $t \leftarrow t+1$\;
    }
    \Return $ \mathcal{R} \leftarrow \mathcal{R}_t$\;
\end{algorithm}
}

\begin{lemma}
\label{lem:properties-of-algorithm-to-remove-large-items}
    Let $\sigma: \items \to \{\bin\}\times [0,1)$ be a packing of the items $\items$ into one bin $\bin$.
    Assume that at any point $x \in [0,1]$ in the packing it holds that either $h(\items_{\sigma,\bin}(x)) \leq 1-\eps$ or $\items_{\sigma,\bin}(x) \cap \items_{h \leq \eps} = \emptyset$.
    Given an input $\bin$, $\sigma$, $\items' \subseteq \items_{\sigma,\bin}$, and $\hat{x} \in [0,1]$ such that $h(\items_{\sigma,\bin}(\hat{x}) \setminus \items') \leq 1-\eps$, $\hat{x} = 0$, or $\hat{x} = x_{\sigma}(\hat{\imath}) +w(\hat{\imath})$ for some $\hat{\imath} \in \items$, \cref{alg:remove-item-set} returns a set $\mathcal{R}$, such that 
    \begin{enumerate}
        \item[(i)] $h(\items_{\sigma,\bin}(x) \setminus \mathcal{R}) \leq 1-\eps$ for each $x \in [\hat{x},1]$,
        \item[(ii)] each item $i \in \mathcal{R} \setminus \items'$ satisfies $x_\sigma(i) \geq \hat{x}$ and $h(i) > \eps$, and
        \item[(iii)] $|(\mathcal{R} \setminus \items')(x)| \leq 1$ for each $x \in [0,1]$.
    \end{enumerate}
\end{lemma}
\begin{proof}
    Let $t \in \mathbb{N}_0$.
    By the design of $x_0, \dots, x_t$ and as $\mathcal{R}_0 \subseteq \dots \subseteq \mathcal{R}_t$, it holds that 
    $h(\items_{\sigma,\bin}(x) \setminus \mathcal{R}_t) \leq 1-\eps$ for all $x \in [\hat{x}, x_t)$.
    Now consider iteration $t$ of the while loop, i.e., $x_t < 1$.
    As every item occupies a half-open interval, the minimum in the definition of $x_t$ is attained, and hence
    $h(\items_{\sigma,\bin}(x_t) \setminus \mathcal{R}_t) > 1-\eps$.
    In particular, $h(\items_{\sigma,\bin}(x_t)) > 1-\eps$, so by the assumption of \cref{lem:properties-of-algorithm-to-remove-large-items} (cf.\ the preprocessing step in \cref{lem:repacking:remove-flat-items-general}), it holds that $\items_{\sigma,\bin}(x_t) \cap \items_{h \leq \eps} = \emptyset$.
    As a consequence, every item intersecting $x_t$ has a height strictly greater than $\eps$.

    We next show that there exists an item in $\items_{\sigma,\bin} \setminus \mathcal{R}_t$ starting at $x_t$.
    As $h(\items_{\sigma,\bin}(x_t) \setminus \mathcal{R}_t) > 1-\eps$, it suffices to show that the items in $\items_{\sigma,\bin}(x_t) \setminus \mathcal{R}_t$ that start before $x_t$ have a total height of at most $1-\eps$.
    If $x_t > \hat{x}$, every such item also intersects all $x \in [\hat{x}, x_t)$ sufficiently close to $x_t$, and the claim follows from the bound above.
    Otherwise, $x_t = \hat{x}$, which can only happen for $t = 0$, as $x_t > x_{t-1} \geq \hat{x}$ for $t \geq 1$ (see below).
    Hence, $\mathcal{R}_t = \items'$ and $h(\items_{\sigma,\bin}(\hat{x}) \setminus \items') > 1-\eps$, so by the conditions on $\hat{x}$, either $\hat{x} = 0$ or $\hat{x} = x_{\sigma}(\hat{\imath}) + w(\hat{\imath})$ for some $\hat{\imath} \in \items$.
    If $\hat{x} = 0$, no item starts before $\hat{x}$.
    Otherwise, consider an $x < \hat{x}$ sufficiently close to $\hat{x}$ such that $\hat{\imath}$ and all items intersecting $\hat{x}$ that start before $\hat{x}$ also intersect $x$.
    If $h(\hat{\imath}) \geq \eps$, these items have a total height of at most $1 - h(\hat{\imath}) \leq 1-\eps$ as $\sigma$ is feasible.
    Otherwise, $\hat{\imath} \in \items_{h \leq \eps}$, and hence $h(\items_{\sigma,\bin}(x)) \leq 1-\eps$ by the assumption of \cref{lem:properties-of-algorithm-to-remove-large-items}.

    Consequently, in each iteration, \cref{alg:remove-item-set} selects an item 
    $i_t \in \items_{\sigma,\bin}(x_t) \setminus \mathcal{R}_t$ 
    with $x_\sigma(i_t) = x_t$ and $h(i_t) > \eps$, and adds it to $\mathcal{R}_t$.
    As $\sigma$ is feasible, for each $x \in [x_t, x_\sigma(i_t)+w(i_t))$ it holds that $h(\items_{\sigma,\bin}(x) \setminus \mathcal{R}_{t+1}) \leq h(\items_{\sigma,\bin}(x)) - h(i_t) < 1-\eps$.
    Hence, by the design of $x_{t+1}$, it holds that $x_{t+1} \geq x_\sigma(i_t)+w(i_t) > x_t$.

    As a new item is added in each iteration, the procedure terminates.
    As each selected item $i_t$ satisfies $x_\sigma(i_t) = x_t$ and $x_\sigma(i_t) + w(i_t) \leq x_{t+1}$, no two items added to $\mathcal{R}$ overlap horizontally,
    and for every $x \in [\hat{x},1]$ there exists at most one item 
    $i \in \mathcal{R} \setminus \items'$ with 
    $x_{\sigma}(i) \le x < x_{\sigma}(i) + w(i)$.
    
    Finally, let $T$ denote the iteration in which the procedure terminates, i.e., $x_T = 1$ and $\mathcal{R} = \mathcal{R}_T$.
    By the bound shown at the beginning of the proof, 
    $h(\items_{\sigma,\bin}(x) \setminus \mathcal{R}) \le 1 - \eps$
    for every $x \in [\hat{x}, 1)$. 
    Since no item intersects $x = 1$, this also holds for $x = 1$.
\end{proof}

With \cref{alg:remove-item-set}, we now have a reliable way to free a continuous horizontal space of height at least $\eps$.
Next, we consider the instances of bins where there exists an item that spans across almost the entire bin (see \cref{fig:huge-set}).

\begin{figure}[ht]
    \centering
    \input{figures/repackg-huge-set}%
    \caption{Example repacking for two bins $\bin_1$ and $\bin_2$ when $\wideItemsLeft[\bin_k] \cap \wideItemsRight[\bin_k] \not = \emptyset$ for $k \in \{1,2\}$, as defined in \cref{lem:repacking:huge-set}.}    \label{fig:huge-set}
\end{figure}

\begin{repackinglemma}{rep:huge-set}
\label{lem:repacking:huge-set}
    Let $\sigma: \items \to \{\bin\}\times [0,1)$ be a packing with $\wideItemsLeft[\bin] \cap \wideItemsRight[\bin] \not = \emptyset$.
    Then, there exists a subset $\items_{\rem} \subseteq \items$ with $\area(\items_{\rem}) \in O(\eps)$ and a $\Sizes$-half-compliant packing $\hat{\sigma}: \items\setminus \items_{\rem} \to \{\bin,\bin'\}\times [0,1)$, such that $\bin'$ is a half-bin.
\end{repackinglemma}
\begin{proof} 
    If there exists an $i \in \wideItemsRight[\bin] \cap \wideItemsLeft[\bin]$ with $h(i) \leq \frac{1}{2}$, \cref{lem:repacking:two-subsets} can be used to repack the items using $L = R = \{i\}$.
    Otherwise, $\wideItemsRight[\bin] \cap \wideItemsLeft[\bin]$ contains exactly one item $\hat{\imath}$ with height $h(\hat{\imath}) > \frac{1}{2}$.
    
    (i) If $h(\hat{\imath}) \geq 1-\eps$, define $\items_{\rem} = \items_{\sigma,\bin} \setminus \{\hat{\imath}\}$. %
    The residual packing $\sigma: \items_{\sigma,\bin} \setminus \items_{\rem}$ (of just $\hat{\imath}$) can be modified to be $\Sizes$-half-compliant and $\area(\items_{\rem}) \leq 1-\area(\hat{\imath}) \in O(\eps)$.
    
    (ii) If $h(\hat{\imath}) < 1-\eps$, 
    let $\tilde{\imath} = \arg \min \{x_{\sigma}(i) \mid h(i)>\eps, \ i \in \items \setminus \{\hat{\imath}\}\}$ and define $\items' = \{\tilde{\imath}\}$.
    By the choice of $\tilde\imath$, every item in $\items_{\sigma,\bin} \setminus \{\hat\imath\}$ that starts before $\tilde\imath$ has a height of at most $\eps$.
    Hence, by \cref{lem:repacking:remove-flat-items-general} and as $h(\hat\imath) < 1-\eps$, it holds that $h(\items_{\sigma,\bin}(x)) \leq 1-\eps$ for each $x \in [0, x_\sigma(\tilde\imath))$, i.e., the height first exceeds $1-\eps$ at or after $x_\sigma(\tilde\imath)$.
    Apply \cref{alg:remove-item-set} with input $\bin$, $\sigma$, $\items'$, and $\hat{x} =x_{\sigma}(\tilde{\imath})+w(\tilde{\imath})$, and let $\mathcal{R}$ be its output.
    As $x_{\sigma}(\hat{\imath}) \leq \eps$, and $\eps < x_{\sigma}(\tilde{\imath})+w(\tilde{\imath})$ by \cref{lem:repacking:remove-narrow-left-and-right}, it holds that $\hat{\imath} \not \in \mathcal{R}$.
    Again, by \cref{lem:repacking:remove-narrow-left-and-right}, each item $i \in \mathcal R$ overlaps $\hat \imath$ and hence each item in $\mathcal{R}$ has a height of at most $h(i) \leq 1-h(\hat \imath) < \frac{1}{2}$.
    Furthermore, the definition of $\mathcal{R}$ ensures that $h(\items_{\sigma,\bin}(x) \setminus \mathcal{R}) \leq 1-\eps$ for $x \in [\hat x, 1)$ by \cref{lem:properties-of-algorithm-to-remove-large-items}.

    For $x \in [x_\sigma(\tilde\imath), \hat x)$, it holds that $h(\items_{\sigma,\bin}(x) \setminus \mathcal{R}) \leq h(\items_{\sigma,\bin}(x)) - h(\tilde\imath) < 1-\eps$, as $\tilde\imath \in \mathcal{R}$ and $h(\tilde\imath) > \eps$.
    Together with \cref{lem:properties-of-algorithm-to-remove-large-items}, it follows that $h(\items_{\sigma,\bin}(x) \setminus \mathcal{R}) \leq 1-\eps$ for any $x \in [0,1)$.
    
    Define  $\items_{\rem} = \emptyset$ and
    $\hat{\sigma}: \items \to \{\bin,\bin'\}\times [0,1)$ as 
        \[
            \hat{\sigma}(i) = \begin{cases}
                (\bin',x_{\sigma}(i)), & \forall i \in \mathcal{R}, \\
                (\bin,x_{\sigma}(i)), & \forall i \in \items_{\sigma,\bin} \setminus (\mathcal{R} \cup \items_{\rem}).
            \end{cases}
        \]
    Further, 
    by the properties of $\mathcal{R}$, the bin $\bin'$ is a horizontal half-bin, and as $\frac{1}{2} \in \Sizes$, and $|\mathcal{R}(x)| \leq 1$ for each $x \in [0,1]$, the height of each item in $\bin'$ can be rounded to the next larger value in $\Sizes$. 
    Hence, the bin $\bin'$ can be modified to be $\Sizes$-half-compliant.
    Finally, since $h(\items_{\hat\sigma,\bin}(x) ) \leq 1-\eps$ for all $x \in [0,1)$, by \cref{lem:Z-height-compliant}, the original bin $\bin$ is $\Sizes$-half-compliant.
\end{proof}

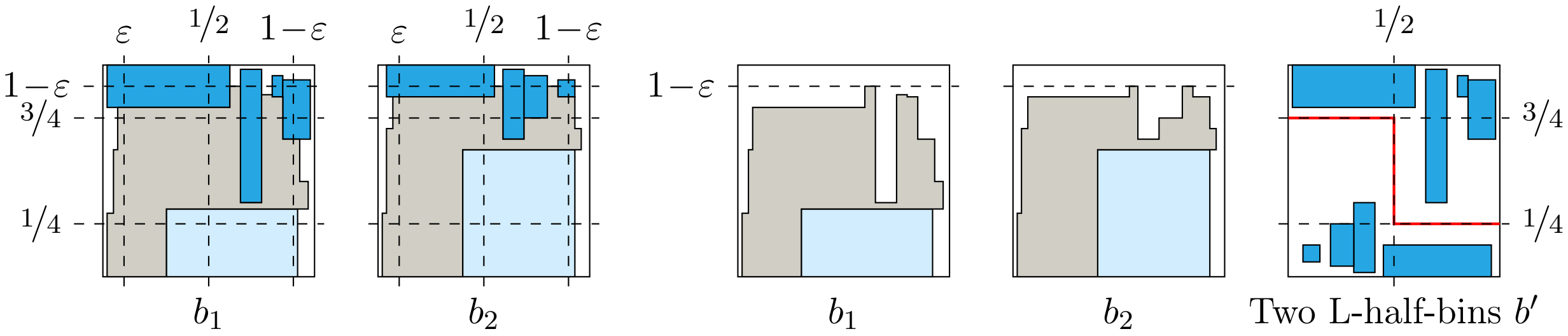
\begin{figure}[ht]
    \centering
    \input{figures/repacking-one-subset}%
    \caption{Example repacking for two bins $\bin_1$ and $\bin_2$ when $\hat{\imath}_k \in \wideItemsLeft[\bin_k]$ with $h(\hat{\imath}_k) \leq \frac{1}{4}$ for $k \in \{1,2\}$, as defined in \cref{lem:repacking:one-subset}.}
    \label{fig:one-subset}
\end{figure}

For the next repacking strategy, we consider the bins that have a sufficiently short item on one side of the bin, and remove a selection of items using \cref{alg:remove-item-set} to free a horizontal strip of height $\eps$ in the original bin (see \cref{fig:one-subset}).

\begin{repackinglemma}{rep:one-subset}
\label{lem:repacking:one-subset}
    Let $\sigma: \items \to \{\bin\}\times [0,1)$ be a packing such that there exists an item
    $\hat{\imath} \in \wideItemsLeft[\bin]$ with $h(\hat{\imath}) \leq \frac{1}{4}$.
    Then, there exists a subset $\items_{\rem} \subseteq \items$ with $\area(\items_{\rem}) \in O(\eps)$ and a $\Sizes$-half-compliant packing $\hat{\sigma}: \items\setminus \items_{\rem} \to \{\bin,\bin'\}\times [0,1)$, such that $\bin'$ is a half-bin.
\end{repackinglemma}
\begin{proof}
    If there exists $i \in \wideItemsRight[\bin]$ with $h(i) \leq \frac{1}{2} -h(\hat{\imath})$, use \cref{lem:repacking:two-subsets} with $L = \{\hat\imath\}$ and $R = \{i\}$ to repack the items. 
    As a consequence, we can assume that $h(i) > \frac{1}{2} -h(\hat{\imath}) \geq \frac14$ for all $i \in \wideItemsRight[\bin]$; in particular, $\hat\imath \notin \wideItemsRight[\bin]$.
    If $h(\wideItemsLeft[\bin]) \leq \eps$, use \cref{lem:repacking:no-wide-items}.
    If $\wideItemsRight[\bin] = \emptyset$, use \cref{lem:repacking:no-wide-items} on the mirrored packing $\bar\sigma$, as $\wideItemsLeft[\bin][\bar\sigma] = \wideItemsRight[\bin] = \emptyset$.
    Otherwise, $h(\wideItemsLeft[\bin]) > \eps$ and $h(\wideItemsRight[\bin]) > \frac14$.
    If $h(\wideItemsRight[\bin]) \geq 1-\eps$ as well, it has to hold that $\wideItemsLeft[\bin] \cap \wideItemsRight[\bin] \not = \emptyset$ and \cref{lem:repacking:huge-set} can be used.
    For the rest of the proof, we assume that $\frac14 < h(\wideItemsRight[\bin]) < 1-\eps$. 
    
    Define $\items' := \{\hat{\imath}\}$ and
    apply \cref{alg:remove-item-set} with input $\bin$, $\sigma$, $\items'$, and $\hat{x} = x_{\sigma}(\hat{\imath}) +w(\hat{\imath})$, and output $\mathcal{R}$. 
    Note that $\hat x > \frac12$, as $\hat\imath \in \wideItemsLeft[\bin]$.
    Define $\items_{\rem} = \emptyset$ and 
    $\hat{\sigma}: \items \setminus \items_{\rem} \to \{\bin,\bin'\}\times [0,1)$ as 
    \[
        \hat{\sigma}(i) = \begin{cases}
                (\bin',x_{\sigma}(i)), & \forall i \in \mathcal{R}, \\
                (\bin,x_{\sigma}(i)), & \forall i \in \items_{\sigma,\bin} \setminus (\mathcal{R}\cup \items_{\rem}).
            \end{cases}
    \]
    
    We show that $h(\items_{\sigma,\bin}(x) \setminus \mathcal{R}) \leq 1-\eps$ for each $x \in [0,1)$.
    For $x \in [x_\sigma(\hat\imath), \hat x)$, either $h(\hat\imath) \geq \eps$ and the bound follows from $\hat\imath \in \mathcal{R}$, or $\hat\imath \in \items_{h \leq \eps}$ intersects $x$ and $h(\items_{\sigma,\bin}(x)) \leq 1-\eps$ by \cref{lem:repacking:remove-flat-items-general}.
    For $x < x_\sigma(\hat\imath) \leq \eps$, every item intersecting $x$ ends after $\eps$ by \cref{lem:repacking:remove-narrow-left-and-right} and hence also intersects $\eps$, where $\hat\imath$ is present as well. 
    Thus, $h(\items_{\sigma,\bin}(x)) \leq h(\items_{\sigma,\bin}(\eps)) - h(\hat\imath) \leq 1-\eps$, using the previous case at $\eps$.
    For $x \in [\hat x, 1)$, the bound holds by \cref{lem:properties-of-algorithm-to-remove-large-items}.
    Since the only change in the packing for bin $\bin$ is the removal of items, the packing remains feasible for $\bin$.
    As a consequence, using \cref{lem:Z-height-compliant}, $\hat{\sigma}$ can be transformed to be $\Sizes$-half-compliant in bin $\bin$.
    
    We next show that $\bin'$ is an L-half-bin.
    By \cref{lem:properties-of-algorithm-to-remove-large-items}, every item $j \in \mathcal{R} \setminus \{\hat\imath\}$ starts at or after $\hat x$, and at most one such item intersects each $x$.
    As $j$ starts at or after the endpoint $\hat x$ of $\hat\imath$, it does not overlap $\hat\imath$, and hence $|\mathcal{R}(x)| \leq 1$ for each $x \in [0,1)$.
    For $x \in [0,\frac12)$, only $\hat\imath$ can intersect $x$, as $\hat x > \frac12$; hence $h(\mathcal{R}(x)) \leq h(\hat\imath) \leq \frac14$.
    For $x \in [\frac12, 1)$, $\mathcal{R}(x)$ contains either $\hat\imath$ or a single item $j \in \mathcal{R} \setminus \{\hat\imath\}$.
    By \cref{lem:repacking:remove-narrow-left-and-right}, $j$ starts at $x_\sigma(j) \in [\hat x, 1-\eps)$, where every item of $\wideItemsRight[\bin]$ is present.
    Hence, $h(j) \leq 1 - h(\wideItemsRight[\bin]) < \frac34$, and $h(\mathcal{R}(x)) \leq \frac34$ for each $x \in [\frac12,1)$; that is, $\bin'$ is an L-half-bin.
    Further, as $\frac{1}{4}, \frac{3}{4} \in \Sizes$ and $|\mathcal{R}(x)| \leq 1$ for each $x \in [0,1)$, the height of each item in $\bin'$ can be rounded to the next larger value in $\Sizes$. Hence, the bin $\bin'$ can be modified to be $\Sizes$-half-compliant.
\end{proof}

By mirroring the packing, \cref{lem:repacking:one-subset} can be used analogously with $\wideItemsLeft[\bin] = \wideItemsRight[\bin][\bar{\sigma}]$ and $\wideItemsRight[\bin] = \wideItemsLeft[\bin][\bar{\sigma}]$.
At this point, the previous restructuring lemmas provide significant coverage of the instances of $\wideItemsLeft[\bin]$ and $\wideItemsRight[\bin]$.
As such, we observe that the remaining instances have fairly restrictive properties and hence provide the following lemma (see \cref{fig:larger-one-half}).

\begin{figure}[ht]
    \centering
    \input{figures/repackg-larger-one-half}%
    \caption{Example repacking for two bins $\bin_1$ and $\bin_2$ when $h(\wideItemsLeft[\bin_k]) \geq \frac{1}{2}$ and $h(\wideItemsRight[\bin_k]) \geq \eps$ for $k \in \{1,2\}$, as defined in \cref{lem:repacking:larger-one-half}.}
    \label{fig:larger-one-half}
\end{figure}

\begin{repackinglemma}{rep:larger-one-half}
\label{lem:repacking:larger-one-half}
    Let $\sigma: \items \to \{\bin\}\times [0,1)$ be a packing with $h(\wideItemsLeft[\bin]) \geq \nicefrac{1}{2}$. 
    Then, there exists  $\items_{\rem} \subseteq \items$ with $\area(\items_{\rem}) \in O(\eps)$ and a $\Sizes$-half-compliant packing $\hat{\sigma}: \items\setminus \items_{\rem} \to \{\bin,\bin'\}\times [0,1)$ where $\bin'$ is a new half-bin.
\end{repackinglemma}
\begin{proof}
    If $\wideItemsLeft[\bin] \cap \wideItemsRight[\bin] \neq \emptyset$, use \cref{lem:repacking:huge-set} to repack the bin.
    Assume that $\wideItemsLeft[\bin] \cap \wideItemsRight[\bin] = \emptyset$.
    If $\wideItemsRight[\bin] = \emptyset$ or $h(\wideItemsRight[\bin]) \leq \frac{1}{4}$, use \cref{lem:repacking:no-wide-items} or \cref{lem:repacking:one-subset}, respectively, to repack the bin, using the mirrored packing $\bar{\sigma}$.
    As a consequence, we can assume that $h(\wideItemsRight[\bin]) > \frac{1}{4}$ and hence $h(\wideItemsLeft[\bin]) < \frac{3}{4}$.
    
    Let $\hat{\imath} \in \wideItemsRight[\bin]$ and let $\mathcal{R} \subseteq \items_{\sigma,\bin}$ be the set generated by \cref{alg:remove-item-set} given input $\bin$, the mirrored packing $\bar{\sigma}$, $\{\hat{\imath}\}$, $\hat x = x_{\bar \sigma}(\hat \imath) + w(\hat \imath)$.
    By \cref{lem:properties-of-algorithm-to-remove-large-items} applied to $\bar\sigma$, $h(\items_{\sigma,\bin}(x) \setminus \mathcal{R}) \leq 1-\eps$ for $x \in [0, x_\sigma(\hat\imath))$.
    Further, the items in $\mathcal{R} \setminus \{\hat\imath\}$ end at or before $x_\sigma(\hat\imath)$ and do not overlap; hence, $|\mathcal{R}(x)| \leq 1$ for all $x \in [0,1)$.
    The bound $h(\items_{\sigma,\bin}(x) \setminus \mathcal{R}) \leq 1-\eps$ also holds for $x \in [x_\sigma(\hat\imath),1)$.
    For $x_\sigma(\hat\imath) \leq x < x_\sigma(\hat\imath)+w(\hat\imath)$, either $h(\hat\imath) \geq \eps$ and the bound follows from $\hat\imath \in \mathcal{R}$, or $\hat\imath \in \items_{h\leq\eps}$ intersects $x$ and $h(\items_{\sigma,\bin}(x)) \leq 1-\eps$ by \cref{lem:repacking:remove-flat-items-general}.
    For $x \geq x_\sigma(\hat\imath)+w(\hat\imath)$, recall that $x_\sigma(\hat\imath)+w(\hat\imath) > 1-\eps$ and by \cref{lem:repacking:remove-narrow-left-and-right}, every item intersecting $x$ starts before $1-\eps$ and overlaps $\hat \imath$.
    Thus, $h(\items_{\sigma,\bin}(x) \setminus \mathcal R) \leq 1-\eps$ if $h(\hat \imath) \geq \eps$; otherwise $h(\items_{\sigma,\bin}(x)) \leq 1-\eps$ already holds by \cref{lem:repacking:remove-flat-items-general}.
    The items in $\mathcal R$ that start before $x_{\sigma}(\hat{\imath})$ have a height of at most $\frac{1}{2}$ each because they are placed parallel to all the items from $\wideItemsLeft[\bin]$,
    and $h(\hat\imath) \leq \frac12$ since $h(\wideItemsLeft[\bin]) \geq \frac{1}{2}$. 
    Hence, $h(\mathcal{R}(x)) \leq \frac{1}{2}$ for all $x \in [0,1)$.

    We define $\hat{\sigma} : \items \rightarrow \{\bin,\bin'\} \times [0,1)$ as  
    \[
        \hat{\sigma}(i) = \begin{cases}
            (\bin',x_{\sigma}(i)), & \forall\ i \in \mathcal{R}, \\
            (\bin,x_{\sigma}(i)), & \forall\ i \in \items_{\sigma, \bin} \setminus \mathcal{R}.
        \end{cases}
    \]
    The set of items $\mathcal{R}$ has a height of $h(\mathcal{R}(x)) \leq \frac{1}{2}$ and $|\mathcal{R}(x)| \leq 1$ for all $x \in [0,1)$.
    Thus, every item in $\mathcal{R}$ can be rounded up to the next larger height in $\Sizes$ (including $\frac{1}{2}$) and $\bin'$ is a $\Sizes$-half-compliant horizontal half-bin.
    Further, in the original bin, there is now a strip of (at least) $\eps$ free height.
    Thus, $\hat{\sigma}$ can be transformed to be $\Sizes$-half-compliant by \cref{lem:Z-height-compliant}.

\end{proof}

Again, by mirroring $\wideItemsRight[\bin] = \wideItemsLeft[\bin][\bar{\sigma}]$, \cref{lem:repacking:larger-one-half} can be used
to create a repacking when $h(\wideItemsLeft[\bin][\bar{\sigma}]) \geq \frac12$.

\begin{lemma}\label{lem:simple_repacking_separation}
Let $\sigma: \items \to \{\bin\}\times [0,1)$ be a packing. 
Bin $\bin$ can either be repacked by one of \cref{rep:no-wide-items,rep:two-subsets,rep:huge-set,rep:one-subset,rep:larger-one-half}
or it holds that 
$|\wideItemsLeft[\bin]| = |\wideItemsRight[\bin]| = 1$ where for $\iBotLeft \in \wideItemsLeft$ and $\iTopRight \in \wideItemsRight$,
it holds that $\iBotLeft \neq \iTopRight$, and $h(\iBotLeft),h(\iTopRight) \in (\frac{1}{4},\frac{1}{2})$.
\end{lemma}
\begin{proof}
Assume bin $\bin$ cannot be repacked by \cref{rep:no-wide-items,rep:two-subsets,rep:huge-set,rep:one-subset,rep:larger-one-half}.
    Since the bin cannot be repacked by \cref{lem:repacking:no-wide-items} (\cref{rep:no-wide-items}), $h(\wideItemsLeft),h(\wideItemsRight) > \eps$ and each set contains at least one item.
    Further, since it cannot be repacked by \cref{lem:repacking:one-subset} (\cref{rep:one-subset}) or \cref{lem:repacking:larger-one-half} (\cref{rep:larger-one-half}), $h(\wideItemsLeft), h(\wideItemsRight) < \frac12$ and for all $i \in \wideItemsLeft \cup \wideItemsRight$ it holds that $\ h(i) > \frac14$.
    Hence, by not being repacked by any of the three lemmas, $\wideItemsLeft$ and $\wideItemsRight$ must contain exactly one item with height in $(\frac14,\frac12)$ each.
    Additionally, by not being repacked by \cref{lem:repacking:huge-set} (\cref{rep:huge-set}), $\wideItemsLeft \cap \wideItemsRight= \emptyset$, implying that the items of the two sets are distinct.
\end{proof}

In the following, we will present repacking strategies that handle the presence of the items $\iBotLeft$ and~$\iTopRight$. 
These repacking strategies will lead to the proof of \cref{lem:simple_repacking_separation_second_part}, below. 
Note that here we can no longer guarantee that each bin will have a repacking that is $\Sizes$-half-compliant. 
Instead, we have to introduce more sizes, to which the items are rounded.

\begin{restatable}{lemma}{LemLargeItemsOverview}\label{lem:simple_repacking_separation_second_part}
Let $\sigma: \items \to [m]\times [0,1)$ be a packing where for each bin $\bin \in [m]$ it holds that $|\wideItemsLeft[\bin]| = |\wideItemsRight[\bin]| = 1$ and for $\iBotLeft_{\bin} \in \wideItemsLeft[\bin]$ and $\iTopRight_{\bin} \in \wideItemsRight[\bin]$,
it holds that $\iBotLeft_{\bin} \neq \iTopRight_{\bin}$, and $h(\iBotLeft_{\bin}),h(\iTopRight_{\bin}) \in (\frac{1}{4},\frac{1}{2})$.
Then there exists $\SSizes \subset \Sizes \cup \ISizes$ with $|\SSizes| = O(\frac{1}{\eps^4} + \log(\frac{1}{\delta})\frac{1}{\eps})$, a subset $\items_{\rem} \subseteq \items$ with $\area(\items_{\rem}) \in O(\eps m)$ and an $\SSizes$-half-compliant packing $\hat{\sigma} : \items\setminus \items_{\rem} \to [2m] \times [0,1)$ where $m$ of the bins are half-bins.
\end{restatable}

Let us assume that the bin cannot be repacked by \cref{rep:no-wide-items} to \cref{rep:larger-one-half}.
By \cref{lem:simple_repacking_separation}, there exist two items $\iBotLeft, \iTopRight \in \items, \iBotLeft \neq \iTopRight$ where $\wideItemsLeft[\bin] = \{\iBotLeft\}$ and $\wideItemsRight[\bin] = \{\iTopRight\}$ with $h(\iBotLeft), h(\iTopRight) \in (\frac14,\frac12)$.
Additionally, by \cref{lem:repacking:remove-narrow-left-and-right} no item ends before $x_{\sigma}(\iBotLeft)$ and no item starts after $x_{\sigma}(\iTopRight) + w(\iTopRight)$.
Thus, w.l.o.g., we assume $x_{\sigma}(\iBotLeft) = 0$ (by extending the width of item $\iBotLeft$) and figures will represent it in the bottom-left corner of the bin. 
Similarly, we assume $x_{\sigma}(\iTopRight) +w(\iTopRight) = 1$ and figures will represent it in the top-right corner of the bin.
We define \[
    \itemsTallLeft = \left\{i \in \items_{\sigma,\bin} : (x_{\sigma}(i)+w(i) < x_{\sigma}(\iTopRight)) \land (h(i) > {\textstyle \frac{1}{2}}) \right\} 
    \]
\[ \text{ and } \quad \itemsTallRight = \left\{i \in \items_{\sigma,\bin}: (x_{\sigma}(i) > x_{\sigma}(\iBotLeft) +w(\iBotLeft) ) \land (h(i) > {\textstyle \frac{1}{2}}) \right\}.\]
We first consider the case in which the total width of items in $\itemsTallLeft$ or $\itemsTallRight$ is small (see \cref{fig:repackg-two-large-items-no-tall}), and present the following lemma.

\begin{figure}[ht]
    \centering
    \input{figures/repackg-two-large-items-no-tall}%
    \caption{Example repacking when $w(\itemsTallRight) \leq \eps$, as defined in \cref{lem:repackg-two-large-items-no-tall}.}
    \label{fig:repackg-two-large-items-no-tall}
\end{figure}

\begin{repackinglemma}{rep:two-large-items-no-tall}
\label{lem:repackg-two-large-items-no-tall}
    Let $\sigma: \items \to \{\bin\}\times [0,1)$ be a packing with
    $\wideItemsLeft[\bin] = \{\iBotLeft\}$, 
    $\wideItemsRight[\bin] = \{\iTopRight\}$ 
    and $h(\iBotLeft), h(\iTopRight) \in (\frac{1}{4},\frac{1}{2})$.
    Further, let $w(\itemsTallLeft) \leq \eps$ or $w(\itemsTallRight) \leq \eps$.
    There exists $\items_{\rem} \subseteq \items$ with $\area(\items_{\rem}) \in O(\eps)$ and a $\Sizes$-half-compliant repacking $\hat{\sigma}:\items\setminus\items_{\rem} \to \{\bin,\bin'\}\times [0,1)$ for a new bin $\bin'$, where $\bin'$ is a horizontal half-bin.
\end{repackinglemma}
\begin{proof}
    W.l.o.g., let $w(\itemsTallRight) \leq \eps$.
    Hence, the items $\itemsTallRight$ occupy an area of at most $O(\eps)$.
    We define $\items_{\rem} = \itemsTallRight$ and remove $\items_{\rem}$ from the packing.
    Let $\mathcal{R}$ be the set of items found by \cref{alg:remove-item-set} with input $\bin = \bin$, $\sigma=\sigma$, $\items' =\{\iBotLeft\}$, $\hat{x}=x_\sigma(\iBotLeft) + w(\iBotLeft)$.
    The items in $\mathcal{R}$ are non-overlapping, and as we have removed $\itemsTallRight$, each of them has a height of at most $\frac{1}{2}$. 
    As such, the removed items fit into a horizontal half-bin where each item can be rounded to a height of $\frac{1}{2}$, and thus the new bin $\bin'$ is $\Sizes$-half-compliant.
    Additionally, after the removal of these items, there exists an $\eps$-tall horizontal gap in the original bin, and by \cref{lem:Z-height-compliant}
    the original bin can be made $\Sizes$-half-compliant.  
\end{proof}

\begin{figure}[ht]
    \centering
    \input{figures/overview-graphical-regions}%
    \caption{
        Illustration of the instances of bins covered by \crefrange{rep:two-large-items-tall-close-to-border}{rep:two-large-items-tall-one-big-tall-2} 
        (\cref{lem:repackg-two-large-items-tall-close-to-border,lem:repackg-two-large-items-tall-one-tall-in-middle,lem:repackg-two-large-items-tall-all-tall-in-middle,lem:repackg-two-large-items-tall-one-big-tall-1,lem:repackg-two-large-items-tall-one-big-tall-2}).
        The colored intervals depict the case-specific ranges for $\tallEdgesLeft \neq \emptyset$ and $\tallEdgesRight \neq \emptyset$, i.e., the ranges that contain the edge of a tall item.
        In \cref{rep:two-large-items-tall-one-big-tall-1,rep:two-large-items-tall-one-big-tall-2}, the bin contains a single tall item, $i_{\ell}$ (or $i_r$ in the mirrored case), which has one edge in each colored region.
    }
    \label{fig:overview-cases-two-large-items}
\end{figure}
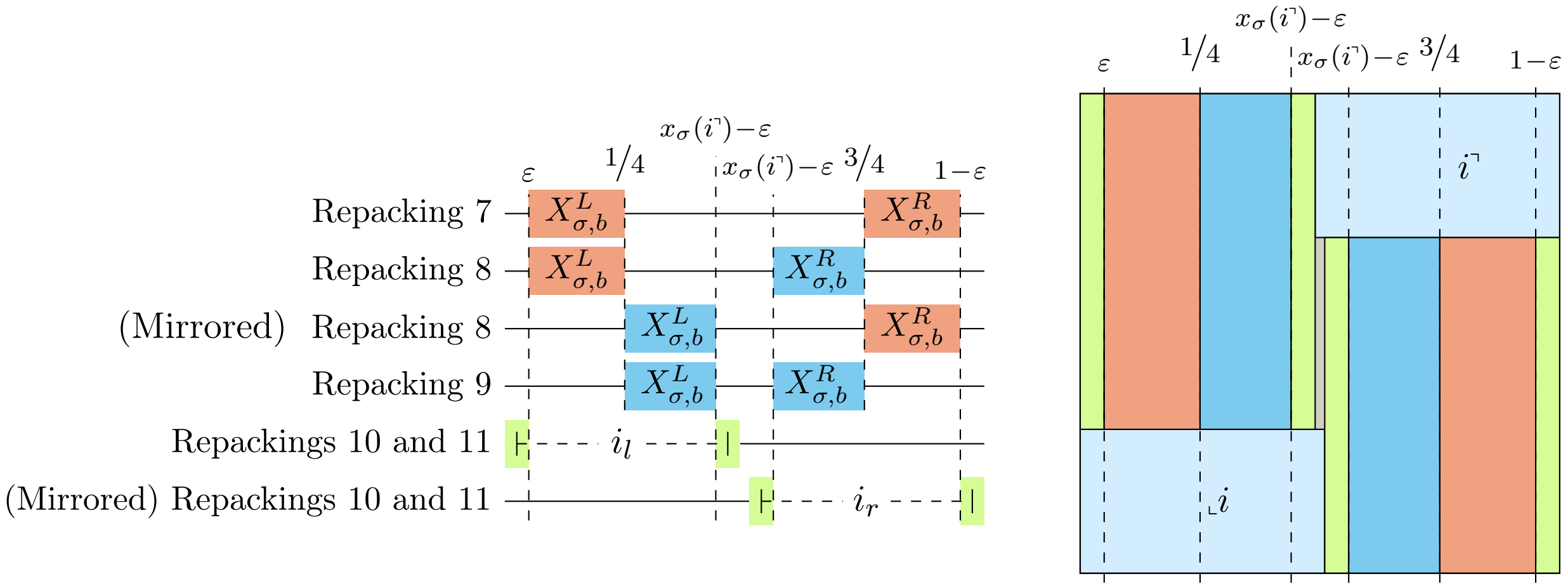

Having considered the case where one of the sets $\itemsTallLeft$ and $\itemsTallRight$ is thin, it remains to consider the cases where the total width of the tall items in each set exceeds~$\eps$.
For these sets, we distinguish several cases based on the left and right boundaries of the tall items of each set.
To this end, let
\[
    \tallEdgesLeft = \left \{x_{\sigma}(i),\, x_{\sigma}(i)+w(i)\mid i\in \itemsTallLeft \right\}
    \quad \text{ and } \quad 
    \tallEdgesRight = \left\{ x_{\sigma}(i),\, x_{\sigma}(i)+w(i)\mid i\in \itemsTallRight \right\}
\]
denote the sets of $x$-positions of left and right boundaries of the items 
in $\itemsTallLeft$ and $\itemsTallRight$, respectively.
The repacking strategy depends on whether the sets
$\tallEdgesLeft \cap [\eps,\frac14]$,
$\tallEdgesLeft \cap [\frac14,x_{\sigma}(\iTopRight)-\eps]$,
$\tallEdgesRight \cap [x_{\sigma}(\iBotLeft)+w(\iBotLeft)+\eps,\frac34]$, and
$\tallEdgesRight \cap [\frac34,1-\eps]$
are empty or non-empty; see \cref{fig:overview-cases-two-large-items}.
Note that if $\tallEdgesLeft \cap [\eps,x_{\sigma}(\iTopRight)-\eps] = \emptyset$, there must be an item in $\itemsTallLeft$ that starts before $\eps$ and ends after $x_{\sigma}(\iTopRight)-\eps$ because $w(\itemsTallLeft) > \eps$, and all items that start before $\eps$ must end after $\eps$.
The following observation will be used repeatedly in the analysis of the remaining repacking cases.

\begin{observation}
    For each $x \in \tallEdgesLeft \cup \tallEdgesRight$ it holds that $h(\{i \in \items_{\sigma,\bin}\mid x_{\sigma}(i) < x < x_{\sigma}(i) +w(i)\}) < \frac{1}{2}$, as an item $i$ with $h(i)> \frac12$ starts or ends at $x$.
\end{observation}

In the following, we present a restructuring lemma which provides a repacking in the case where some item from each of $\itemsTallLeft$ and $\itemsTallRight$ is placed in the outer quarters of the bin (see \cref{fig:repackg-two-large-items-tall-close-to-border}):

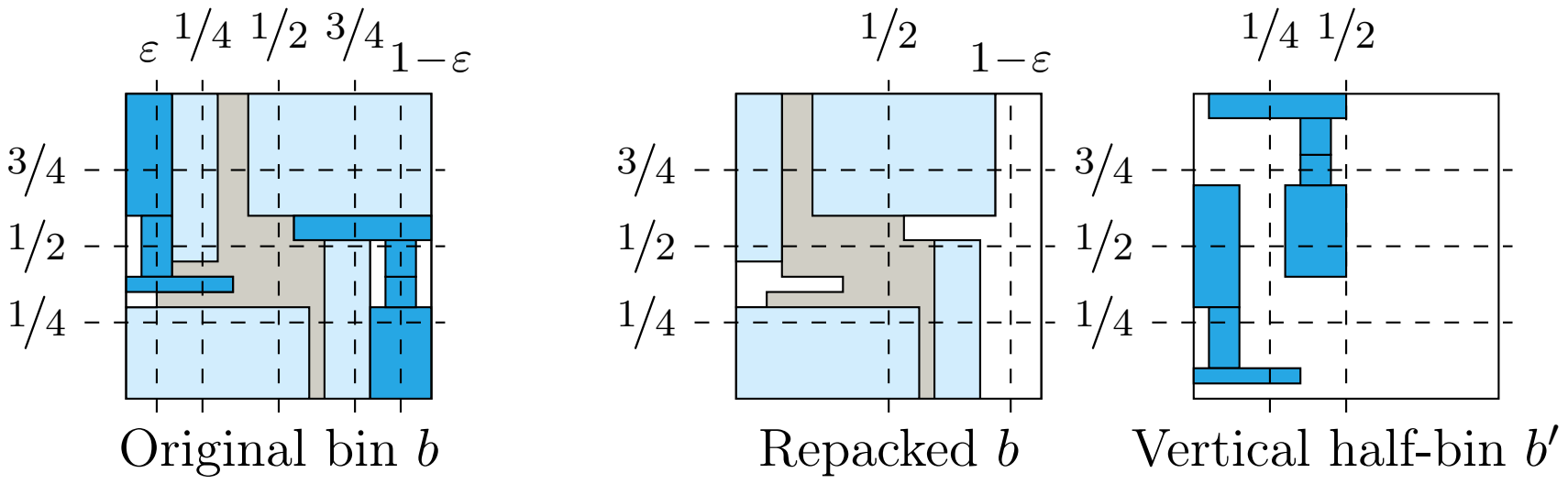
\begin{figure}[ht]
    \centering
    \input{figures/repackg-two-large-items-tall-close-to-border}%
    \caption{Example repacking when there are items in $\itemsTallLeft$ and $\itemsTallRight$ close to the border of the bin, as defined in \cref{lem:repackg-two-large-items-tall-close-to-border}.}
    \label{fig:repackg-two-large-items-tall-close-to-border}
\end{figure}

\begin{repackinglemma}{rep:two-large-items-tall-close-to-border}
\label{lem:repackg-two-large-items-tall-close-to-border}
    Let $\sigma: \items \to \{\bin\}\times [0,1)$ be a packing with
    $\wideItemsLeft[\bin]= \{\iBotLeft\}$, 
    $\wideItemsRight[\bin] = \{\iTopRight\}$ 
    and $h(\iBotLeft), h(\iTopRight) \in (\frac{1}{4},\frac{1}{2})$, $w(\itemsTallLeft) > \eps$, $w(\itemsTallRight) > \eps$ and $\tallEdgesLeft\cap [\eps,\frac{1}{4}] \neq \emptyset$ and $\tallEdgesRight \cap [\frac{3}{4},1-\eps] \neq \emptyset$.
    There exists a subset $\items_{\rem} \subseteq \items$ with $\area(\items_{\rem}) \in O(\eps)$ and a $\Sizes$-half-compliant repacking $\hat{\sigma}:\items\setminus \items_{\rem} \to \{\bin,\bin'\}\times [0,1)$ where $\bin'$ is a new vertical half-bin.
\end{repackinglemma}

\begin{proof}
    Let $\caseEdgeLeft \in \tallEdgesLeft \cap [\eps,\frac{1}{4}]$ and $\caseEdgeRight \in \tallEdgesRight \cap [\frac{3}{4},1-\eps]$, and let
    $L^{\eps}=\items_{\sigma,\bin}(\eps)\setminus\{\iBotLeft\}$
    and
    $R^{\eps}=\items_{\sigma,\bin}(1-\eps)\setminus\{\iTopRight\}$.
    We will show that after removing all items in $L^{\eps} \cup R^{\eps}$ from the bin, the remaining items can be repacked in the original bin, leaving an $\eps$-wide empty strip on the right, while the removed items fit into a new vertical half-bin.
    
    Since item $\iBotLeft$ intersects the vertical line at $\eps$, it follows that
    $h(L^\eps)\le 1-h(\iBotLeft) ~<~ \frac34$.
    Analogously, it holds that
        $h(R^\eps)\le 1-h(\iTopRight) ~<~ \frac34$.
    We define $\items_{\caseEdgeLeft} = \{i \in \items_{\sigma,\bin} \mid x_{\sigma}(i) < \caseEdgeLeft < x_{\sigma}(i) +w(i)\}$.
    Since $\caseEdgeLeft\in \tallEdgesLeft$, it holds that $h(\items_{\caseEdgeLeft}) ~<~ \frac12$.
    Moreover, $\iBotLeft\in\items_{\caseEdgeLeft}$ and $L^\eps_{w>\nicefrac14} ~\subset~ \items_{\caseEdgeLeft}$, where $L^\eps_{w>\nicefrac14} = L^\eps \cap \{i \in \items \mid w(i) > \frac14\}$.
    Hence,
    $h(L^\eps_{w>\nicefrac14}) ~<~ \frac14$.
    Analogously,
    $h(R^\eps_{w>\nicefrac14}) ~<~ \frac14$.

    By \cref{lem:repacking:remove-narrow-left-and-right}, there is a set of items $\items_{\rem} \subseteq \items$ with $\area(\items_{\rem}) \in O(\eps)$, such that
    $\forall i \in \items \setminus \items_{\rem}$, $x_{\sigma}(i) < 1-\eps$ and $x_{\sigma}(i) +w(i) \geq \eps$ hold.
    Therefore, removing $L^\eps \cup \items_{\rem}$ from the bin creates a vertical strip of width~$\geq \eps$ on the left side of the bin that contains part of item $\iBotLeft$ but nothing else.
    Analogously, removing $R^\eps \cup \items_{\rem}$ creates a vertical strip of width~$\geq \eps$ on the right side of the bin that only contains part of item $\iTopRight$.
    We use these strips to shift a part of the remaining packing to the left and thereby create a completely empty strip of width~$\eps$ at the right boundary of the bin.
    
    More precisely, every item $i\in \items_{\sigma,\bin}\setminus(L^\eps\cup R^\eps \cup \items_{\rem})$ with
    $\eps \leq x_\sigma(i) < x_{\sigma}(\iBotLeft) +w(\iBotLeft)$ is shifted left by~$\eps$. Note that, as $L^{\eps}$ was removed, $\iBotLeft$ is the only item with $ x_\sigma(i) < x_{\sigma}(\iBotLeft) +w(\iBotLeft)$ that stays fixed.
    Furthermore, note that $x_{\sigma}(\iTopRight) \leq x_{\sigma}(\iBotLeft) +w(\iBotLeft)$ and therefore $\iTopRight$ is shifted.
    For each item $i\in \items_{\sigma,\bin}$ we define a new packing $\hat{\sigma}: \items \setminus \items_{\rem} \to \{\bin,\bin'\}\times [0,1)$ as
    \[
        \hat{\sigma}(i)=
        \begin{cases}
            (\bin',0), & 
                \text{if } i \in L^\eps \cup R^\eps_{w>\nicefrac14}, \\
            (\bin',\frac14), & 
                \text{if } i \in R^\eps\setminus R^\eps_{w>\nicefrac14}, \\
            (\bin,x_\sigma(i)-\eps), & 
                \text{if } i\in  \items_{\sigma,\bin} \setminus (L^\eps\cup R^\eps) \text{ and }\eps \leq x_{\sigma}(i) < x_{\sigma}(\iBotLeft) + w(\iBotLeft),\\
            (\bin,x_\sigma(i)), & 
                \text{otherwise.}
        \end{cases}
    \]
    
    We show feasibility by proving that $h(\items_{\hat{\sigma},\bin}(x))\le 1$ for every $x\in[0,1)$. The choice of shifted items ensures that the shift creates no new overlaps: whenever several items intersect a vertical line after the shift, these items already intersected a common vertical line in the original packing.
    First consider $x \in [0,x_{\sigma}(\iBotLeft)+w(\iBotLeft)-\eps)$. 
    Every item $i\in \items \setminus (\{\iBotLeft\}\cup L^{\eps} \cup R^{\eps})$ with $x_{\sigma}(i) \leq x_{\sigma}(\iBotLeft)+w(\iBotLeft)$ was shifted left by~$\eps$ and therefore $\items_{\hat{\sigma},\bin}(x)\setminus(\{\iBotLeft\}\cup L^{\eps} \cup R^{\eps}) = \items_{\sigma,\bin}(x+\eps)\setminus(\{\iBotLeft\}\cup L^{\eps} \cup R^{\eps})$. 
    Moreover, $\iBotLeft$ intersects $x+\eps$. Hence $h(\items_{\hat{\sigma},\bin}(x)) \le h(\items_{\sigma,\bin}(x+\eps)) \le 1$. 
    
    For $x \in [x_{\sigma}(\iBotLeft) +w(\iBotLeft) -\eps,x_{\sigma}(\iBotLeft) +w(\iBotLeft))$, it holds that each $i \in \items_{\hat{\sigma},\bin}(x) \setminus \{\iBotLeft\}$ must have been shifted. 
    Hence  $x_{\sigma}(i) < x_{\sigma}(\iBotLeft) +w(\iBotLeft)$ and $x_{\sigma}(i)+w(i) > x_{\sigma}(\iBotLeft) +w(\iBotLeft)$. 
    As all these items overlap $x_{\sigma}(\iBotLeft) +w(\iBotLeft)$ in the original packing, and as $\iBotLeft$ ends there, it must hold that $h(\items_{\hat{\sigma},\bin}(x)) \leq 1$.
    
    For $x \in [x_{\sigma}(\iBotLeft) +w(\iBotLeft),1]$, it holds that 
    $\items_{\hat{\sigma},\bin}(x) \subseteq \items_{\sigma,\bin}(x)$, as items that are not shifted are contained in both sets, and items that are shifted and are contained in $\items_{\sigma,\bin}(x)$ might no longer be contained in $\items_{\hat{\sigma},\bin}(x)$. 
    Further, no new item can overlap $x$, since all shifted items that are contained in $\items_{\hat{\sigma},\bin}(x)$ must also overlap $x_{\sigma}(\iBotLeft) +w(\iBotLeft)$. Hence $h(\items_{\hat{\sigma},\bin}(x))
    \le
    h(\items_{\sigma,\bin}(x))
    \le 1$.
    
    Since, for $\hat{\sigma}$, the bin $\bin$ has an empty strip of width $\eps$, by \cref{lem:Z-width-compliant}, the packing in $\bin$ can be transformed to be $\Sizes$-half-compliant.
    
    Finally, we show that the packing into $\bin'$ is feasible within the rectangle $[0,\frac12)\times[0,1]$.
    For $x\in[0,\frac14)$, the only items intersecting $x$ are those in
    $L^\eps\cup R^\eps_{w>\nicefrac14}$.
    Using the bounds established above, we obtain
    \[
        h(L^\eps\cup R^\eps_{w>\nicefrac14})
        \le h(L^\eps)+h(R^\eps_{w>\nicefrac14})
        \textstyle \le \frac34+\frac14=1.
    \]
    For $x\in[\frac14,\frac12)$, the only items intersecting $x$ are those in
    $R^\eps\cup L^\eps_{w>\nicefrac14}$.
    Again, by the bounds above,
    \[
        h(R^\eps\cup L^\eps_{w>\nicefrac14})
        \le h(R^\eps)+h(L^\eps_{w>\nicefrac14})
        \textstyle \le \frac34+\frac14=1.
    \]
    Thus, the removed items fit into the vertical half-bin $\bin'$.
    Finally, rounding the widths of all items in $L^\eps\cup R^\eps$ up to the next value in $\{\frac14,\frac12\}\subseteq\Sizes$ preserves the feasibility of this half-bin packing, making the packing $\Sizes$-half-compliant.
\end{proof}

Similar to \cref{lem:repackg-two-large-items-tall-close-to-border}, we state a restructuring lemma for the case when one item in $\itemsTallLeft$ lies in the leftmost quarter of the bin, and one item in $\itemsTallRight$ lies in the center region of the bin (see \cref{fig:repackg-two-large-items-tall-one-tall-in-middle}):

\begin{figure}[ht]
    \centering
    \input{figures/repackg-tall-items-one-in-middle}%
    \caption{
        Example repacking when there are items in $\itemsTallLeft$ close to the border of the bin and an item in $\itemsTallRight$ in the center, as defined in \cref{lem:repackg-two-large-items-tall-one-tall-in-middle}.
    }
    \label{fig:repackg-two-large-items-tall-one-tall-in-middle}
\end{figure}
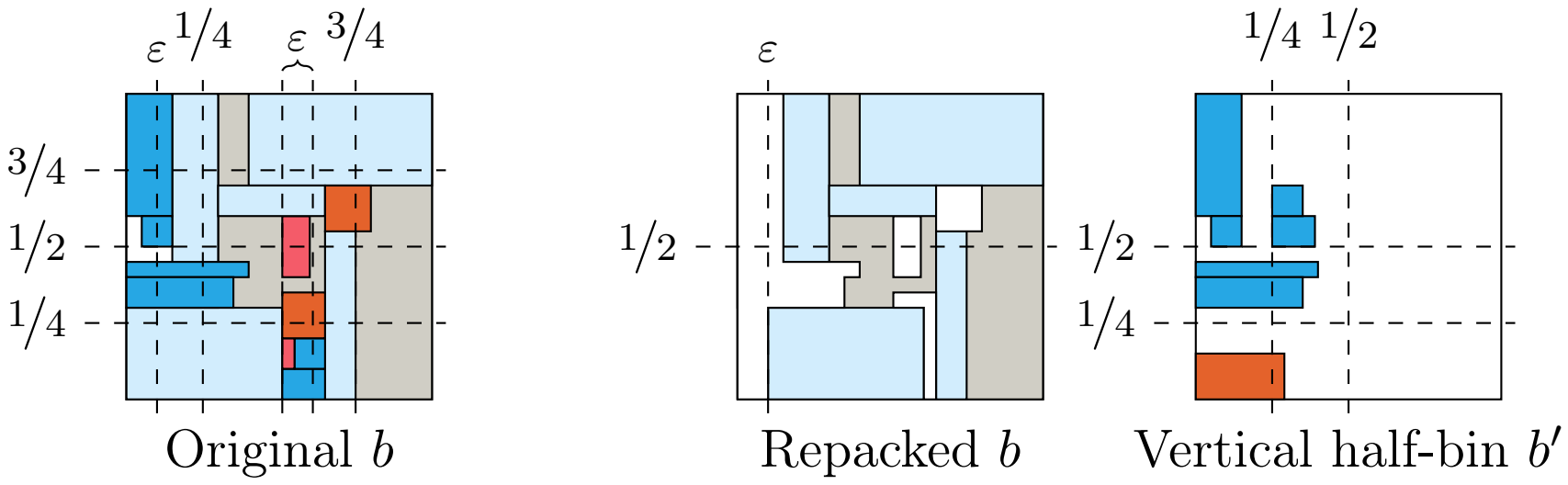

\begin{repackinglemma}{rep:two-large-items-tall-one-tall-in-middle}
\label{lem:repackg-two-large-items-tall-one-tall-in-middle}
    Let $\sigma: \items \to \{\bin\}\times [0,1)$ be a packing with
    $\wideItemsLeft[\bin]= \{\iBotLeft\}$, $\wideItemsRight[\bin] = \{\iTopRight\}$ and $h(\iBotLeft), h(\iTopRight) \in (\frac{1}{4},\frac{1}{2})$.
    Further, assume that $\tallEdgesLeft\cap [\eps,\frac{1}{4}] \neq \emptyset$ and $\tallEdgesRight \cap [x_{\sigma}(\iBotLeft) + w(\iBotLeft) + \eps,\frac{3}{4}] \neq \emptyset$.
    There exists $\items_{\rem} \subseteq \items$ with $\area(\items_{\rem}) \in O(\eps)$ and a $\Sizes$-half-compliant repacking $\hat{\sigma}:\items\setminus \items_{\rem} \to \{\bin,\bin'\}\times [0,1)$ for a new bin $\bin'$, where $\bin'$ is a vertical half-bin.
\end{repackinglemma}
\begin{proof}
Let $\caseEdgeLeft = \min \tallEdgesLeft\cap [\eps,\frac{1}{4}]$ and $\caseEdgeRight = \min \tallEdgesRight \cap [x_{\sigma}(\iBotLeft) + w(\iBotLeft) + \eps,\frac{3}{4}]$.
Further, let
    $L^{\eps} =  \items_{\sigma,\bin}(\eps) \setminus \{\iBotLeft\}$ be the set 
    containing all items that intersect the vertical line $\eps$ except the item $\iBotLeft$.
    By \cref{lem:repacking:remove-narrow-left-and-right}, we can assume that for all items $i \in \items$ it holds that $x_{\sigma}(i) +w(i) > \eps$.
    
    Consider the set $\mathcal{R} = \{i \in \items_{\sigma,\bin} \mid x_{\sigma}(i) \in [x_{\sigma}(\iBotLeft) + w(\iBotLeft), \ x_{\sigma}(\iBotLeft) + w(\iBotLeft) +\eps)\}$.
    Note that for each $x \in [x_{\sigma}(\iBotLeft) + w(\iBotLeft),\ x_{\sigma}(\iBotLeft) + w(\iBotLeft) +\eps)$ it holds that $h(\items_{\sigma,\bin}(x) \setminus  \mathcal{R}) \leq 1-h(\iBotLeft)$, as $\items_{\sigma,\bin}(x) \setminus  \mathcal{R}$ only contains items that start strictly before $x_{\sigma}(\iBotLeft) + w(\iBotLeft)$, and hence there exists an $x< x_{\sigma}(\iBotLeft) + w(\iBotLeft)$ where the item $\iBotLeft$ intersects the same vertical line as all items from $\items_{\sigma,\bin}(x) \setminus  \mathcal{R}$.
    Let $\items_{\rem} = \{i \in \items_{\sigma,\bin} \mid x_{\sigma}(i) \in [x_{\sigma}(\iBotLeft) + w(\iBotLeft),\ x_{\sigma}(\iBotLeft) + w(\iBotLeft) +\eps),\ x_{\sigma}(i) +w(i) \leq x_{\sigma}(\iBotLeft) + w(\iBotLeft) +\eps\}$ denote the set of items that are completely contained in the vertical interval $[x_{\sigma}(\iBotLeft) + w(\iBotLeft),\ x_{\sigma}(\iBotLeft) + w(\iBotLeft) +\eps)$. Note that the total area of these items is bounded by $O(\eps)$. 
    
    We define a new packing for each $i \in \items \setminus \items_{\rem}$ by shifting $\iBotLeft$ to the right by $\eps$ and placing the items from $L^{\eps} \cup (\mathcal{R}\setminus \items_{\rem})$ into the new bin $\bin'$.
    We define the new packing $\hat{\sigma}: \items \setminus \items_{\rem} \to \{\bin,\bin'\}\times [0,1)$ as
    \[
        \hat{\sigma}(i) = \begin{cases}
            (\bin,x_{\sigma}(i)), & \forall\ i \in \items \setminus (\items_{\rem} \cup L^{\eps} \cup \mathcal{R} \cup \{\iBotLeft\}), \\
            (\bin,x_{\sigma}(i)+\eps) , & i = \iBotLeft, \\
            (\bin',0), & \forall\ i \in L^{\eps} \cup ((\mathcal{R}\setminus \items_{\rem}) \cap \items_{w> \nicefrac{1}{4}}), \\
            (\bin',\frac{1}{4}) , & \forall\ i \in \mathcal{R}\setminus (\items_{\rem} \cup\items_{w> \nicefrac{1}{4}}).
        \end{cases}
    \]
    Note that the packing is feasible for bin $\bin$, because, for $x \in [x_{\sigma}(\iBotLeft) + w(\iBotLeft),\ x_{\sigma}(\iBotLeft) + w(\iBotLeft) +\eps)$ it holds that $h(\items_{\sigma,\bin}(x) \setminus  \mathcal{R}) \leq 1-h(\iBotLeft)$, and hence shifting $\iBotLeft$ to the right by $\eps$ does not destroy the feasibility.
    As each item in $\bin$ starts after $\eps$, it can be transformed to a $\Sizes$-half-compliant packing by \cref{lem:Z-width-compliant}.

    To show feasibility for $\bin'$, we consider the vertical segments $[0,\frac{1}{4})$ and $[\frac{1}{4},\frac{1}{2})$ independently.
    The only items intersecting $[0,\frac{1}{4})$ in $\bin'$ are the items from $L^{\eps} \cup ((\mathcal{R}\setminus \items_{\rem})  \cap \items_{w> \nicefrac{1}{4}})$.
    Recall that $h(L^{\eps}) \leq 1-h(\iBotLeft) < \frac{3}{4}$. 
    Further, as $\caseEdgeRight \in  \tallEdgesRight \cap [x_{\sigma}(\iBotLeft) + w(\iBotLeft) + \eps,\frac{3}{4}]$, it holds that $h(\{i \in \items_{\sigma,\bin} \mid x_{\sigma}(i)< \caseEdgeRight < x_{\sigma}(i) +w(i)\} \setminus \{\iTopRight\}) \leq 1- h(\iTopRight) -\frac{1}{2} \leq \frac{1}{4}$.
    As $\mathcal{R}\cap \items_{\sigma,\bin}(\caseEdgeRight) \subseteq \{i \in \items_{\sigma,\bin} \mid x_{\sigma}(i)< \caseEdgeRight < x_{\sigma}(i) +w(i)\} \setminus \{\iTopRight\}$, it holds that $h(\mathcal{R}(\frac{3}{4}))\leq h(\mathcal{R}(\caseEdgeRight)) \leq \frac{1}{4}$.
    As the items from $\mathcal{R}(\frac{3}{4})$ are the only items that can have a width larger than $\frac{1}{4}$, it holds that
    $h(\items_{\hat{\sigma},\bin'}(x)) \leq h(L^{\eps} \cup ((\mathcal{R}\setminus \items_{\rem}) \cap \items_{w> \nicefrac{1}{4}})) \leq 1$ for each $x \in [0,\frac{1}{4})$.
    On the other hand, the only items intersecting the interval $[\frac{1}{4},\frac{1}{2})$ are the items from $\mathcal{R}\setminus \items_{\rem}$ and the items from $L^{\eps} \cap \items_{w>\nicefrac{1}{4}}$.
    Note that $h(\{i \in \items_{\sigma,\bin} \mid x_{\sigma}(i) < \caseEdgeLeft < x_{\sigma}(i) +w(i)\} \setminus \{\iBotLeft\}) \leq 1-h(\iBotLeft) -\frac{1}{2} \leq \frac{1}{4}$.
    As $\caseEdgeLeft \in \tallEdgesLeft\cap [\eps,\frac{1}{4}]$, it holds that $L^{\eps} \cap \items_{w> \nicefrac{1}{4}} \subseteq \{i \in \items_{\sigma,\bin} \mid x_{\sigma}(i) < \caseEdgeLeft < x_{\sigma}(i) +w(i)\} \setminus \{\iBotLeft\}$ and hence $h(L^{\eps} \cap \items_{w> \nicefrac{1}{4}}) \leq \frac{1}{4}$.
    As $h(\mathcal{R}\setminus \items_{\rem}) \leq 1-h(\iTopRight) \leq \frac{3}{4}$ and $h(L^{\eps} \cap \items_{w> \nicefrac{1}{4}}) \leq \frac{1}{4}$, it holds that
    $h(\items_{\hat{\sigma},\bin'}(x)) \leq h((\mathcal{R} \setminus\items_{\rem}) \cup (L^{\eps} \cap \items_{w> \nicefrac{1}{4}})) \leq 1$ for each $x \in [\frac{1}{4},\frac{1}{2})$. 
    Finally, to transform $\hat{\sigma}$ to a $\Sizes$-half-compliant packing, the widths of all items in $L^{\eps} \cup \mathcal{R}\setminus \items_{\rem}$ are rounded to the next larger value in $\left\{ \frac{1}{4}, \frac{1}{2} \right\}$.
    As the items in $L^{\eps} \cup \mathcal{R}\setminus \items_{\rem}$ all have a width of at most $\frac{1}{2}$, the bin $\bin'$ is a vertical half-bin.
\end{proof}

\begin{figure}[htbp]
    \centering
    \input{figures/repackg-tall-items-close-to-center}%
    \caption{
        Example repacking when items in $\itemsTallLeft$ and $\itemsTallRight$ are in the center,
        as defined in \cref{lem:repackg-two-large-items-tall-all-tall-in-middle}.
        Case 1 shows the repacking when a wide item lies partially outside the boundary of tall items, and
        Case 2 shows the repacking when a short item lies outside the boundary of tall items.
    }
    \label{fig:repackg-two-large-items-tall-all-tall-in-middle}
\end{figure}
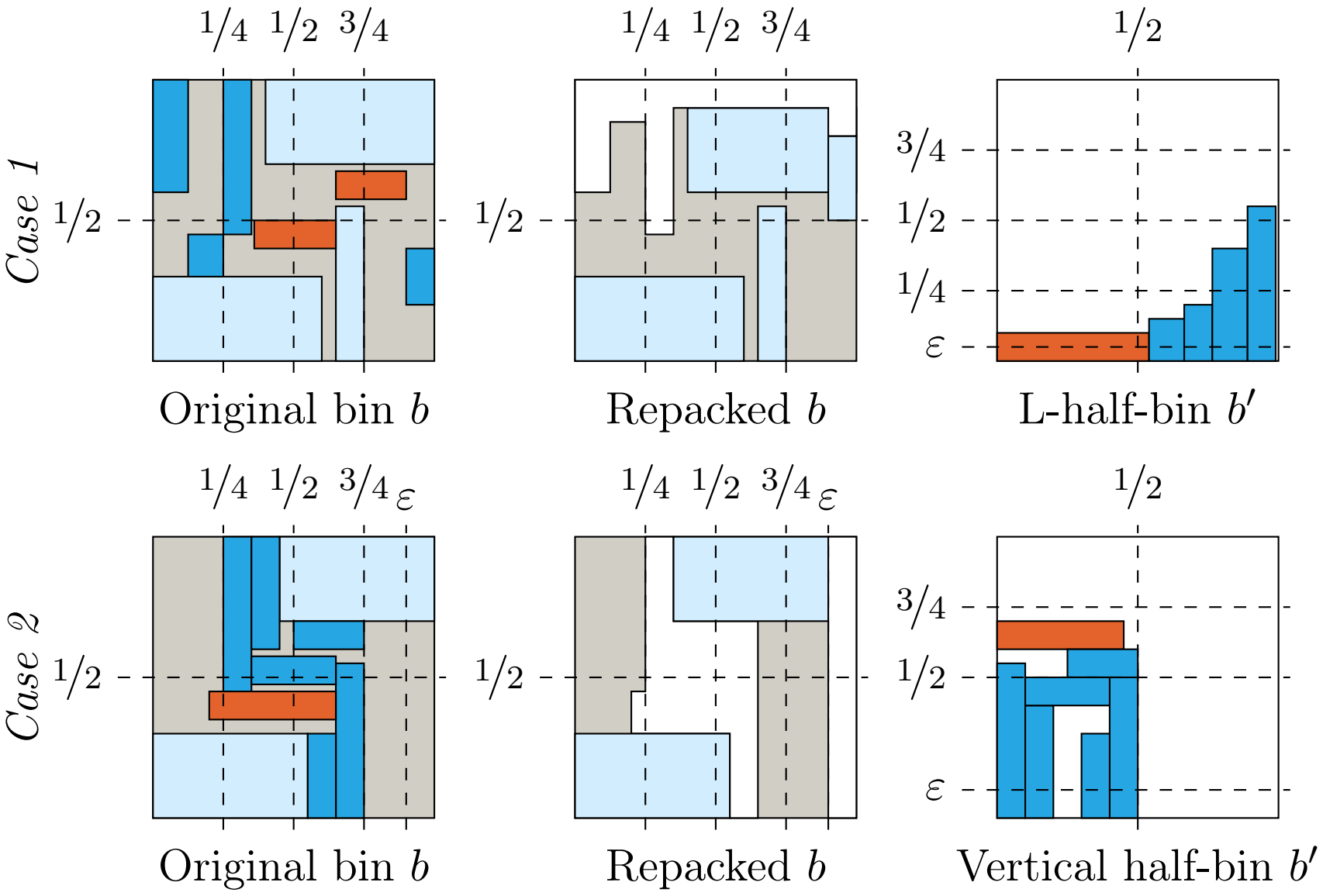

Now, we present a restructuring lemma for the case where there exists a region in the center of the bin bounded by items from both $\itemsTallLeft$ and $\itemsTallRight$ (see \cref{fig:repackg-two-large-items-tall-all-tall-in-middle}).
This region has enough width such that its removal enables the rounding of the original bin, while the set of removed items fits within one of the defined types of half-bins.

\begin{repackinglemma}{rep:two-large-items-tall-all-tall-in-middle}
\label{lem:repackg-two-large-items-tall-all-tall-in-middle}
    Let $\sigma: \items \to \{\bin\}\times [0,1)$ be a packing with
    $\wideItemsLeft[\bin]= \{\iBotLeft\}$, $\wideItemsRight[\bin] = \{\iTopRight\}$ and $h(\iBotLeft), h(\iTopRight) \in (\frac{1}{4},\frac{1}{2})$.
    Further, assume that there exist $\caseEdgeLeft = \min \big\{ \tallEdgesLeft \cap (\frac{1}{4}, x_{\sigma}(\iTopRight) - \eps] \big\}$ and $\caseEdgeRight = \max \big\{ \tallEdgesRight \cap [x_{\sigma}(\iBotLeft) + w(\iBotLeft) + \eps, \frac{3}{4}) \big\}$ and assume that $\tallEdgesLeft \cap [\eps,\frac{1}{4}]= \tallEdgesRight \cap [\frac{3}{4},1-\eps] = \emptyset$.
    Then, there exists $\items_{\rem} \subseteq \items$ with $\area(\items_{\rem}) \in O(\eps)$ and a $\Sizes$-half-compliant repacking $\hat{\sigma}:\items\setminus \items_{\rem} \to \{\bin,\bin'\}\times [0,1)$ for a new bin $\bin'$, where $\bin'$ is either an L-half-bin or a vertical half-bin.
\end{repackinglemma}
\begin{proof}
    The idea is to remove items that are completely contained in the interval $[\caseEdgeLeft,\caseEdgeRight]$, and then shift the items that start after $\caseEdgeLeft$ by $\eps$ to the left, in order to create an empty vertical strip of width $\eps$ at the right boundary of $\bin$.
    If every item that starts before $\caseEdgeLeft$ also ends before $\caseEdgeRight-\eps$, and every item that ends after $\caseEdgeRight$ also starts after $\caseEdgeLeft+\eps$, then such a shift can be made without violating feasibility, as shown later.
    However, this may not be possible if there exists an item $i \in \items_{\sigma, \bin}$ satisfying 
    \begin{equation}
    \label{eq:problematic-item-property}
        \bigl( (x_{\sigma}(i) < \caseEdgeLeft) \ \land \ (\caseEdgeRight-\eps < x_{\sigma}(i)+w(i)) \bigr) \lor 
        \bigl( (x_{\sigma}(i) < \caseEdgeLeft+\eps) \ \land \ (\caseEdgeRight < x_{\sigma}(i)+w(i)) \bigr).
    \end{equation}
    In other words, the item $i$ is a wide item that spans the interval $[\caseEdgeLeft,\caseEdgeRight]$ such that one side of the item lies strictly outside the interval, while the other side is either close to, or also beyond, the opposite boundary. 
    We define the set of such items as $\items_{\mathrm{wide}}=(\items_{\sigma,\bin}(\caseEdgeLeft) \cap \items_{\sigma,\bin}(\caseEdgeRight -\eps)) \cup (\items_{\sigma,\bin}(\caseEdgeLeft+\eps) \cap \items_{\sigma,\bin}(\caseEdgeRight))$.
    Note that for any item $i_w \in \items_{\mathrm{wide}}$ it holds that $h(i_w) \leq \frac{1}{4}$, as either $i_w \in \{i \in \items_{\sigma,\bin} \mid x_{\sigma}(i_w) < \caseEdgeLeft < x_{\sigma}(i_w) +w(i_w)\} \setminus \{\iBotLeft\}$ or $i_w \in \{i \in \items_{\sigma,\bin} \mid x_{\sigma}(i_w) < \caseEdgeRight < x_{\sigma}(i_w) +w(i_w)\}\setminus \{\iTopRight\}$ and $h(\{i \in \items_{\sigma,\bin} \mid x_{\sigma}(i_w) < \caseEdgeLeft < x_{\sigma}(i_w) +w(i_w)\} \setminus \{\iBotLeft\}) \leq \frac{1}{4}$ as well as $h(\{i \in \items_{\sigma,\bin} \mid x_{\sigma}(i_w) < \caseEdgeRight < x_{\sigma}(i_w) +w(i_w)\}\setminus \{\iTopRight\}) \leq \frac{1}{4}$.
  
    \textbf{Case 1}: If $\items_{w> \nicefrac{1}{2}} \cap \items_{\mathrm{wide}} \not = \emptyset$, 
    let $i_w \in \items_{w> \nicefrac{1}{2}} \cap \items_{\mathrm{wide}}$.
    In this case, the idea is to remove $i_w$, and at most one item per vertical line to the left and right of $i_w$, using \cref{alg:remove-item-set}.
    If $h(i_w) < \eps$, it holds that $h(\items_{\sigma,\bin}(x))\leq 1-\eps$ for each $x \in [x_{\sigma}(i_w), x_{\sigma}(i_w) +w(i_w))$ by \cref{lem:repacking:remove-flat-items-general}.
    Let $\mathcal{R}_R$ be the set returned by \cref{alg:remove-item-set} with input $\bin$,  $\sigma$, $\emptyset$, $x_{\sigma}(i_w) +w(i_w)$ and $\mathcal{R}_L$ be the set returned by \cref{alg:remove-item-set} with input $\bin$,  the mirrored packing $\bar{\sigma}$, $\emptyset$, $1-x_{\sigma}(i_w)$, and define $\mathcal{R} = \mathcal{R}_L \cup \mathcal{R}_R \cup \{i_w\}$.
    As $\mathcal{R}_L \cup \mathcal{R}_R$ does not contain any item that overlaps with the interval $[x_{\sigma}(i_w),x_{\sigma}(i_w) +w(i_w))$, by \cref{lem:properties-of-algorithm-to-remove-large-items} it holds that $h(\items_{\sigma,\bin}(x) \setminus \mathcal{R}) \leq 1-\eps$  and $|\mathcal{R}(x)| \leq 1$ for all $x \in [0,1)$. 
    Note that the items in $\mathcal{R}$ do not overlap, i.e.,  $w(\mathcal{R}) \leq 1$.
    Additionally, each item in $\mathcal{R}_R$ starts in $[x_{\sigma}(i_w)+w(i_w), 1-\eps)$ by \cref{lem:repacking:remove-narrow-left-and-right}, where $x_{\sigma}(i_w)+w(i_w) > \frac{1}{2}$ as $w(i_w) > \frac{1}{2}$.
    Hence, it overlaps $\iTopRight \notin \mathcal{R}_R$ and has a height of at most $1-h(\iTopRight) < \frac{3}{4}$.
    Symmetrically, each item in $\mathcal{R}_L$ ends in $(\eps, x_{\sigma}(i_w)]$ with $x_{\sigma}(i_w) < \frac{1}{2}$, overlaps $\iBotLeft \notin \mathcal{R}_L$, and has a height of at most $1-h(\iBotLeft) < \frac{3}{4}$.
    Further, $h(i_w) \leq \frac{1}{4}$.
    Now place the items of $\mathcal{R}$ next to each other in non-decreasing order of height, starting at $0$.
    Every item placed before $i_w$ has a height of at most $h(i_w) \leq \frac{1}{4}$, and $i_w$ ends at a point larger than $w(i_w) > \frac{1}{2}$.
    Hence, every item intersecting $[0,\frac{1}{2})$ has a height of at most $\frac{1}{4}$, and every other item has a height less than $\frac{3}{4}$.
    Hence, the resulting packing is an L-half-bin.

    To define the packing formally, let $(i_1,i_2,\dots,i_{|\mathcal{R}|})$ be a sequence of the items in $\mathcal{R}$ such that
    $h(i_1) \le h(i_2) \le \dots \le h(i_{|\mathcal{R}|})$.
    That is, the sequence lists all items in non-decreasing order of height.
    We define $\hat{\sigma}: \items \to \{\bin,\bin'\} \times [0,1)$ as
    \[
        \hat{\sigma}(i) = \begin{cases}
            (\bin, x_\sigma(i)), & \forall \ i \in \items \setminus \mathcal{R}, \\ 
            (\bin', 0), & i= i_1, \\
            (\bin', x_{\hat{\sigma}}(i_{j-1})+w(i_{j-1})), & \forall\ j= 2,\dots, |\mathcal{R}|.
        \end{cases}
    \]
    In $\bin$, it holds that $h(\items_{\hat{\sigma},\bin}(x))\leq 1-\eps$ for each $x \in [0,1)$, and therefore it can be made $\Sizes$-half-compliant by \cref{lem:Z-height-compliant}. Further, as $|\items_{\hat{\sigma},\bin'}(x)| \leq 1$ for each $x \in [0,1)$, it can be made $\Sizes$-half-compliant as well since $\frac{1}{4}, \frac{1}{2}, \frac34 \in \Sizes$.
    
    \textbf{Case 2:} If $\items_{w> \nicefrac{1}{2}} \cap \items_{\mathrm{wide}} = \emptyset$, let $\mathcal{R}$ be the set of items contained entirely in the interval $[\caseEdgeLeft,\caseEdgeRight]$, i.e., the items $\{i \in \items_{\sigma,\bin} \mid x_{\sigma}(i), x_{\sigma}(i)+w(i) \in [\caseEdgeLeft,\caseEdgeRight]\}$.
    Further, we define a set of items $\items_{\rem}$ to be discarded,
    where $\items_{\rem} = \{i \in \items_{\sigma,\bin} \mid x_{\sigma}(i), x_{\sigma}(i)+w(i) \in [\caseEdgeLeft, \caseEdgeLeft+\eps] \} \cup \{i \in \items_{\sigma,\bin} \mid x_{\sigma}(i), x_{\sigma}(i)+w(i) \in [\caseEdgeRight - \eps, \caseEdgeRight] \}$, i.e., $\items_{\rem}$ contains all items that are completely contained in one of the intervals $[\caseEdgeLeft, \caseEdgeLeft+\eps]$ or $[\caseEdgeRight - \eps, \caseEdgeRight]$.
    
    We define $\hat{\sigma}: \items\setminus \items_{\rem} \to \{\bin,\bin'\} \times [0,1)$ as 
    \[
        \hat{\sigma}(i) =\begin{cases}
            (\bin,x_\sigma(i)), & \forall\ i \in \{i\in \items : x_\sigma(i) \leq \caseEdgeLeft\} \setminus (\mathcal{R} \cup \items_{\rem} \cup \items_{\mathrm{wide}}), \\ 
             (\bin,x_\sigma(i)-\eps), & \forall\ i \in  \{i\in \items: x_\sigma(i) > \caseEdgeLeft\} \setminus (\mathcal{R} \cup \items_{\rem} \cup \items_{\mathrm{wide}}), \\
            (\bin', x_\sigma(i) - \caseEdgeLeft), & \forall \ i \in \mathcal{R} \setminus (\items_{\mathrm{wide}} \cup \items_{\rem}), \\
            (\bin', 0), & \forall \ i \in \items_{\mathrm{wide}}.
        \end{cases}
    \]
    Since $\caseEdgeLeft \geq \frac{1}{4}$ and $\caseEdgeRight \leq \frac{3}{4}$, it holds that $x_{\hat{\sigma}}(i)+w(i) \leq \frac{1}{2}$ for all $i \in \mathcal{R} \setminus (\items_{\mathrm{wide}} \cup \items_{\rem})$.
    Further, for each $x \in [\caseEdgeLeft+\eps,\caseEdgeRight-\eps]$ it holds that $\items_{\mathrm{wide}} \subseteq \items_{\sigma,\bin}(x)$.
    As $\mathcal{R} \setminus \items_{\rem}$ does not contain any item that ends before $\caseEdgeLeft+\eps$ or starts after $\caseEdgeRight-\eps$ and as $\{\iBotLeft, \iTopRight\} \cap \items_{\sigma,\bin}(x) \not = \emptyset$ for each $x \in [\eps,1-\eps]$, it holds that $h(\items_{\hat{\sigma},\bin'}(x)) \leq \frac{3}{4}$ for each $x \in [0,\frac{1}{2})$ and $h(\items_{\hat{\sigma},\bin'}(x)) =0$ for each $x \in [\frac{1}{2},1)$.
    As a consequence, the vertical half-bin $\bin'$ can be made  $\Sizes$-half-compliant by rounding the heights of the items.
    
    By definition it holds that $\caseEdgeRight - \caseEdgeLeft \geq x_{\sigma}(\iBotLeft) + w(\iBotLeft) +\eps -(x_{\sigma}(\iTopRight) -\eps)\geq 2\eps$, i.e., $\caseEdgeRight - \eps \geq \caseEdgeLeft + \eps$.
    Consider the set $\hat\items = \items \setminus (\mathcal{R} \cup \items_{\rem} \cup \items_{\mathrm{wide}})$ of items that remain in $\bin$.
    For every $i \in \hat\items$ with $x_\sigma(i) \leq \caseEdgeLeft$ it holds that $x_\sigma(i) + w(i) \leq \caseEdgeRight - \eps$, since $i \notin\items_{\mathrm{wide}}$.
    In particular, $x_\sigma(i) < \caseEdgeLeft$, since an item with $x_\sigma(i) = \caseEdgeLeft$ and $x_\sigma(i)+w(i) \leq \caseEdgeRight-\eps$ is contained in $\mathcal{R}$.
    Additionally, for every $i \in \hat\items$ with $x_\sigma(i) > \caseEdgeLeft$ it holds that $x_\sigma(i)+w(i) > \caseEdgeRight$, as $i \notin \mathcal{R}$.
    As above, $x_\sigma(i) > \caseEdgeLeft + \eps$, since $i \notin\items_{\mathrm{wide}}$.
    Hence, in $\hat\sigma$, every unshifted item ends at or before $\caseEdgeRight-\eps$, and every shifted item starts after $\caseEdgeLeft$.
    Consequently, on $[0,\caseEdgeLeft)$ the bin $\bin$ only contains items packed as in $\sigma$, and on $[\caseEdgeRight-\eps,1)$ it only contains items shifted by $\eps$ to the left. 
    In particular, no item in $\bin$ ends after $1-\eps$.
    It remains to consider $x \in [\caseEdgeLeft,\caseEdgeRight-\eps)$.
    Every unshifted item intersecting $x$ satisfies $x_\sigma(i) < \caseEdgeLeft < x_\sigma(i)+w(i)$.
    Every shifted item intersecting $x$ in $\hat\sigma$ intersects $x+\eps < \caseEdgeRight$ in $\sigma$, and hence satisfies $x_\sigma(i) < \caseEdgeRight < x_\sigma(i)+w(i)$.
    As an item of height larger than $\frac12$ starts or ends at $\caseEdgeLeft$, it holds that $h(\{i \in \items_{\sigma,\bin} \mid x_\sigma(i) < \caseEdgeLeft < x_\sigma(i)+w(i)\}) \leq \frac12$, and similarly for $\caseEdgeRight$.
    Thus, $h(\items_{\hat\sigma,\bin}(x)) \leq \frac12 + \frac12 = 1$.  
    As there is no item $i \in \items_{\hat{\sigma},\bin}$ with $x_{\hat{\sigma}}(i) + w(i) > 1-\eps$, by \cref{lem:Z-width-compliant} the original packing can be made $\Sizes$-half-compliant.
\end{proof}

Finally, we provide two lemmas to handle the last possible packings.
In these lemmas, we consider a packing into a bin $\bin$ where at least three large items exist: $\iTopRight$, $\iBotLeft$, and an item $i_{\ell}$ that starts before $\eps$, ends after $x_{\sigma}(\iTopRight) -\eps$ and has a height larger than $\frac{1}{2}$. 
The existence of this item prevents the width of $\iTopRight$ from being rounded to a size in $\Sizes$, since in this setting it may be that $w(i_{\ell}) + w(\iTopRight) > 1-\eps$. 
Similarly, when tall enough, the item $i_{\ell}$ can block the height of $\iBotLeft$ from being rounded to a value from $\Sizes$.
Therefore, in the following two lemmas, we allow additional sizes for the half-compliant packing. 
The number of sizes will later be reduced using a grouping step (see \cref{lem:linear-grouping}). 

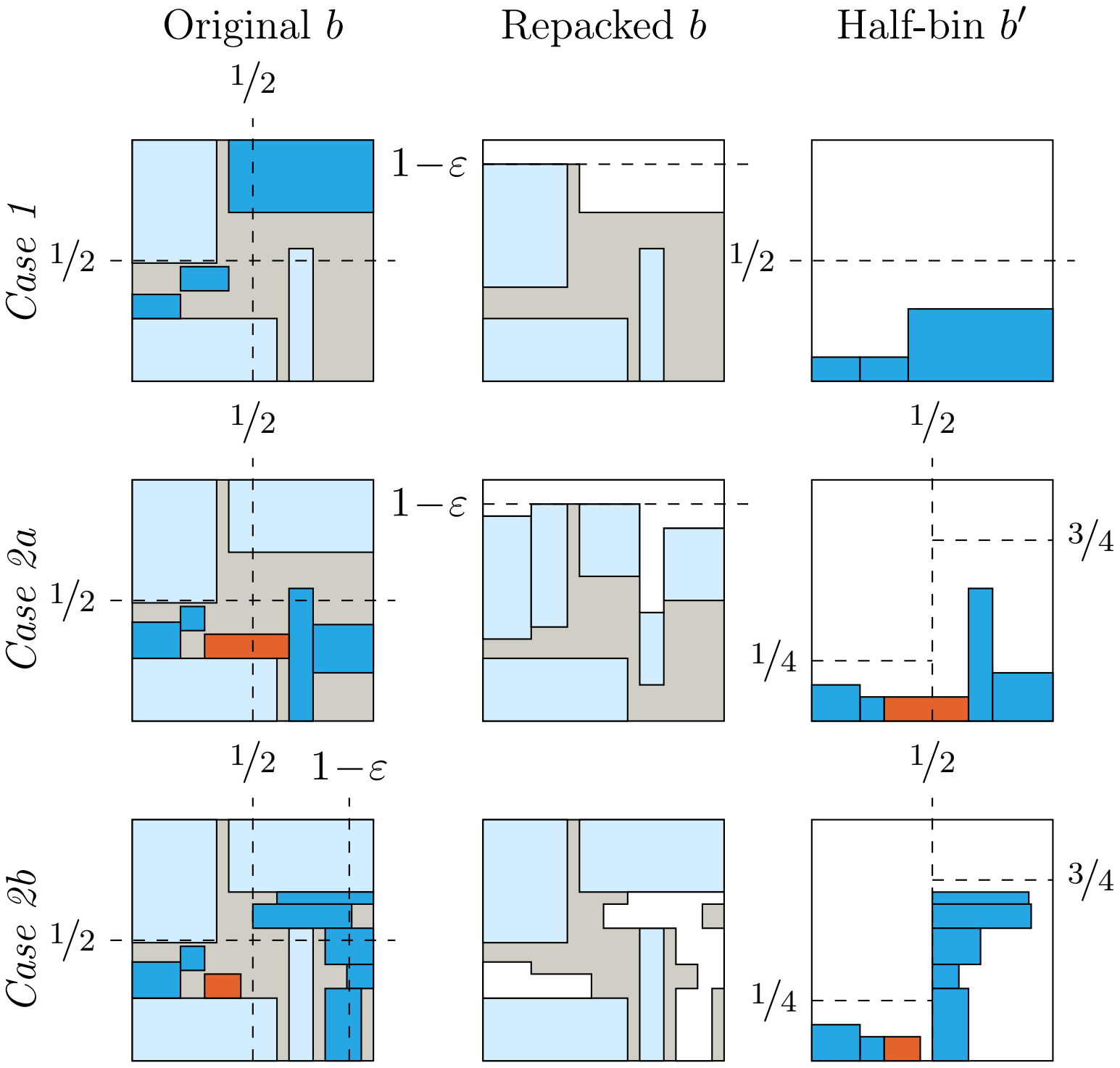
\begin{figure}[ht]
    \centering
    \input{figures/repackg-lhs-gap-items}%
    \caption{
        Example repacking for the cases when the item $i_{\ell}$ is wide, and there is at least an $\eps$-tall gap between $i_{\ell}$ and $\iBotLeft$, as defined in \cref{lem:repackg-two-large-items-tall-one-big-tall-1}. 
        Case 1 shows the repacking when the set of items which lie partly in the gap and end after $x_\sigma(\iTopRight)$ is small,
        Case 2a shows when the latest item in this set (highlighted in orange) ends at or after $\frac12$,
        and Case 2b shows when this item ends strictly before~$\frac12$.
    }
    \label{fig:repackg-two-large-items-tall-one-big-tall-1-ex1}
\end{figure}

We first show a feasible repacking when the gap between the items $i_{\ell}$ and $\iBotLeft$ is large, thus forcing the removal of some items from that gap.
This is done by a case distinction dependent on different items present in the gap, and the height of gap items which end after $x_\sigma(\iTopRight)$ (see \cref{fig:repackg-two-large-items-tall-one-big-tall-1-ex1}).

\begin{repackinglemma}{rep:two-large-items-tall-one-big-tall-1}
\label{lem:repackg-two-large-items-tall-one-big-tall-1}
    Let $\sigma: \items \to \{\bin\}\times [0,1)$ be a packing with
    $\wideItemsLeft[\bin]= \{\iBotLeft\}$, $\wideItemsRight[\bin] = \{\iTopRight\}$, $h(\iBotLeft), h(\iTopRight) \in (\frac{1}{4},\frac{1}{2})$, and $w(\itemsTallLeft), w(\itemsTallRight) > \eps$.
    Assume there exists $ i_{\ell} \in \itemsTallLeft : (x_{\sigma}(i_{\ell}) < \eps) \land (x_{\sigma}(\iTopRight) - \eps < x_{\sigma}(i_{\ell}) + w(i_{\ell}) \leq x_{\sigma}(\iTopRight))$ with $1 - h(i_{\ell}) - h(\iBotLeft) \geq \eps$.
    Then, there exists $\items_{\rem} \subseteq \items$ with $\area(\items_{\rem}) \in O(\eps)$ and a repacking $\hat{\sigma}:\items\setminus\items_{\rem} \to \{\bin,\bin'\}\times [0,1)$ for a new bin $\bin'$, where either
    \begin{itemize}
        \item  $\hat \sigma$ is $\Sizes$-half-compliant and $\bin'$ is a horizontal half-bin, or 
        \item  $\hat \sigma$ is $\Sizes$-half-compliant and $\bin'$ is an L-half-bin, or
        \item  $\hat \sigma$ is $\Sizes\cup \{w(i_{\ell}), 1-w(i_{\ell})\}$-half-compliant, and $\bin'$ is an L-half-bin, the width of item $\iTopRight$ is rounded to $1-w(i_{\ell})$ and the height of $i_{\ell}$ and width of $\iBotLeft$ can be rounded to a value in $\Sizes$.
    \end{itemize}
\end{repackinglemma}
\begin{proof}
    W.l.o.g., we assume that $x_\sigma(i_{\ell}) = 0$ as there is no item that ends before $\eps$, and hence $i_{\ell}$ can be extended to the left to start at $0$ without destroying the feasibility.
    Consider the items that are completely contained in the vertical strip spanning the interval $[x_{\sigma}(i_{\ell}) + w(i_{\ell}), x_{\sigma}(\iTopRight)]$, i.e., the set $\items_{\rem} =\{i \in \items_{\sigma,\bin} \mid (x_{\sigma}(i_{\ell}) + w(i_{\ell}) \leq x_{\sigma}(i)) \land (x_{\sigma}(i)+w(i) \leq x_{\sigma}(\iTopRight)) \}$. 
    Since $x_{\sigma}(\iTopRight) - ( x_{\sigma}(i_{\ell}) + w(i_{\ell}) ) < \eps$, these occupy an area of at most $\eps$. 
    After removing all items in $\items_{\rem}$, all items that start at or after $x_{\sigma}(i_{\ell})+w(i_{\ell})$ end after $x_{\sigma}(\iTopRight)$.
    For simpler notation in the remainder of the proof, we assume that the items in $\items_\rem$ have been removed from the original bin $\bin$.
    
    Let $\mathcal{G}$ be the set of items which lie partly (or entirely) inside the vertical gap between $i_{\ell}$ and $\iBotLeft$, i.e., $\mathcal{G} = \{i\in \items \setminus \{i_{\ell}, \iBotLeft\} : x_{\sigma}(i) < x_{\sigma}(i_{\ell}) + w(i_{\ell}) \}$.
    Let $g:= 1- h(i_\ell) - h(\iBotLeft)$ denote the height of the gap; note that $g < \frac14$.
    By the strict inequalities defining $\mathcal G$, we choose a point $p$ such that $ x_{\sigma}(i) < p < x_{\sigma}(i_{\ell}) + w(i_{\ell}) $ for all $i \in \mathcal G$.
    Now, we further separate the items which end after $i_\ell$ into two sets,
    \[
        G_1 = \{i \in \mathcal G \mid x_\sigma(i)+w(i) \in [x_\sigma(i_\ell)+w(i_\ell),\, x_\sigma(\iTopRight)]\}
    \]
    and
    \[
        G_2  = \{i \in \mathcal G  \mid x_\sigma(i) + w(i) > x_\sigma(\iTopRight) \}.
    \]
    In this separation, $G_1$ is the set of items in the gap which end at or between $i_\ell$ and $\iTopRight$, while $G_2$ is the set of items in the gap which end strictly after $\iTopRight$ begins.
    By our choice of $p$, every item $i \in G_1\cup G_2$ starts before $p$ and ends at or after $x_\sigma(i_\ell)+ w(i_\ell)> p$, hence they all intersect $p$ together with the items $i_\ell$ and $\iBotLeft$.
    As such, since the packing is feasible, it holds that $h(G_1\cup G_2) \leq 1- h(i_\ell) - h(\iBotLeft) = g < \frac 14$.
    Now, to prove this lemma, we separate this proof into two cases depending on the height of items ending strictly after $\iTopRight$ begins. 
    This case distinction comes from different requirements on the resulting half-bin $\bin'$ depending on items present in $G_2$.
    
    \textbf{Case 1:} $h(G_2) \leq g - \eps$.
    In this case, the items in the gap which end strictly after $\iTopRight$ have a small combined height.
    We handle this case by selecting items to free an $\eps$-tall horizontal strip across the original bin $\bin$.

    Let $\mathcal I' = \{\iTopRight\} \cup G_1$ and 
    let $\mathcal{R}$ be the set returned by \cref{alg:remove-item-set} 
    with input $\bin$, 
    the mirrored packing $\bar{\sigma}$, 
    $\mathcal I'$, 
    $\hat x = 1-x_\sigma(\iTopRight)$.
    By \cref{lem:properties-of-algorithm-to-remove-large-items}, applied to $\bar\sigma$, every item in $\mathcal R \setminus \mathcal I'$ ends at or before $x_\sigma(\iTopRight)$.
    Since this is also true for any item in $G_1$, every item in $\mathcal R \setminus \{\iTopRight\}$ ends at or before $x_\sigma(\iTopRight)$.
    Additionally, the items $i_\ell$, $\iBotLeft$ and any item $i \in G_2$ cannot be selected by \cref{alg:remove-item-set}.
    For $\iBotLeft$ or any item $G_2$, they end after $x_\sigma(\iTopRight)$ and are not seeded items, so they cannot be selected.
    While $i_\ell$ ends at or before $x_\sigma(\iTopRight)$, it can only be selected at $1-x_\sigma(i_\ell)-w(i_\ell)$; however, at that point the items available for selection lie in $\{i_\ell, \iBotLeft\} \cup G_1 \cup G_2$.
    But since $G_1$ is already in the seed, the height of the remaining items is at most $h(i_\ell) + h(\iBotLeft)  + h(G_2) \leq (1-g)+(g-\eps) = 1-\eps$.
    Hence, the threshold for selection is not exceeded and $i_\ell$ cannot be selected.

    We define the new packing $\hat{\sigma}: \items \to \{\bin,\bin'\}\times [0,1)$ as
    \[
        \hat{\sigma}(i) = \begin{cases}
            (\bin, x_\sigma(i)), & \forall \ i \in \items \setminus  \mathcal R \\
            (\bin', x_\sigma(i)), & \forall \ i \in \mathcal R \\
        \end{cases}
    \]
    For the repacked bin $\bin$, the packing is still feasible as items have only been removed.
    Further, on $x \in [0, x_\sigma(\iTopRight))$,  by \cref{lem:properties-of-algorithm-to-remove-large-items} the height of items is at most $1-\eps$.
    Then, on $x \in [x_\sigma(\iTopRight), 1)$, since $\iTopRight \in \mathcal R$, the height of items is at most $1-h(\iTopRight) < \frac34$.
    Hence, by \cref{lem:Z-height-compliant} the bin $\bin$ can be transformed to be $\Sizes$-half-compliant.
    For $\bin'$, the items in $\mathcal R$ are placed at their original position, hence the packing is feasible.
    Further, on $x \in [0, x_\sigma(i_\ell) + w(i_\ell))$, it holds that $h(\mathcal R(x)) \leq g$ since $i_\ell, \iBotLeft \notin \mathcal R$ while both items still overlap this interval.
    Then, on $x \in [x_\sigma(i_\ell) + w(i_\ell), x_\sigma(\iTopRight))$, after removing $\items_\rem$, the only items in $\mathcal R(x)$ are items from $G_1$ and $h(\mathcal R(x)) \leq h(G_1) \leq g$.
    Finally, on $x \in [ x_\sigma(\iTopRight), 1)$, $\mathcal R(x) = \{\iTopRight\}$ and thus $h(\mathcal R(x)) \leq \frac12$.
    Collectively,
    for $x \in [0, x_\sigma(\iTopRight))$, $h(\mathcal R(x)) \leq g < \frac14$, and the items can be rounded by height to sizes in $\Sizes$ as in the proof of \cref{lem:Z-height-compliant} giving $\sum_{i \in \mathcal R(x)} h_{\Sizes}(i) < (1+\eps)g < \frac12$.
    For $x \in [x_\sigma(\iTopRight),1)$, $\mathcal R(x)$ consists only of $\iTopRight$, which can be rounded by height to $\frac12 \in \Sizes$.
    Hence, $\bin'$ is a horizontal half-bin where each item can be made $\Sizes$-half-compliant.

    
    \textbf{Case 2:} $h(G_2) > g - \eps$.
    In this case, the items in the gap which end strictly after $\iTopRight$ have a large combined height.
    We will later divide this case into two sub-cases, but we start with an observation about $G_1$.

    Consider the height of items in $\bin$ intersecting $p$, $h(i_\ell) + h(\iBotLeft) + h(G_1) + h(G_2)  > (1-g)+(g-\eps) = 1-\eps$.
    By \cref{lem:repacking:remove-flat-items-general}, this implies that every item present at $p$ has height strictly greater than $\eps$.
    However, by the case assumption, $h(G_1) \leq g - h(G_2) < \eps$, which implies $G_1 = \emptyset$.
    So any item in the gap intersecting $x_\sigma(i_\ell) + w(i_\ell)$ must also intersect $x_\sigma(\iTopRight)$.
    Additionally, since $h(G_2) > 0$ we have that $G_2 \neq \emptyset$.

    Let $i_g = \arg \max \{x_\sigma(i) + w(i) \mid i \in G_2\}$ be the item in the gap which ends latest,  and let $\mathcal R_L$ be the set returned by \cref{alg:remove-item-set} 
    with input $\bin$, 
    the mirrored packing $\bar{\sigma}$, 
    $\{i_g\}$, 
    $\hat x = 1-x_\sigma(i_g)$.
    \cref{alg:remove-item-set} selects items on $[0,x_\sigma(i_g)]$ where each selected item ends at or before $x_\sigma(i_g)$, and lies in the gap $\mathcal G$.
    Hence, we know that $i_\ell, \iBotLeft \notin \mathcal R_L$ and that no other item from $G_2$ can be present in $\mathcal R_L$.
    Since each item is also selected from the gap, $h(i) \leq  g$ for any $i \in \mathcal R_L$.

    We now divide this case into two sub-cases, depending on whether $i_g$ ends before or after $\frac12$.
    The chosen $i_g$ and the set $\mathcal R_L$ are the same in these two sub-cases. 
    
    
    \textbf{Case 2a:} $x_\sigma(i_g)+w(i_g) \geq \frac12$.
    Let $\mathcal R_R$ be the set returned by \cref{alg:remove-item-set} 
    with input $\bin$, 
    the regular packing $\sigma$, 
    $\{i_g\}$, 
    $\hat x = x_\sigma(i_g)+w(i_g)$.
    We denote $\mathcal R = \mathcal R_L \cup \{i_g\} \cup \mathcal R_R$ and
    define the new packing $\hat{\sigma}: \items \to \{\bin,\bin'\}\times [0,1)$ as
    \[
        \hat{\sigma}(i) = \begin{cases}
            (\bin, x_\sigma(i)), & \forall \ i \in \items \setminus  \mathcal R \\
            (\bin', x_\sigma(i)), & \forall \ i \in \mathcal R \\
        \end{cases}
    \]
    For $\bin$, the packing is still feasible as items have only been removed.
    Further, on $x\in [0, x_\sigma(i_g) + w(i_g))$, the height of items is strictly less than $1-\eps$ by the removal of $\mathcal R_L$ and $i_g$.
    Similarly, on $x\in [x_\sigma(i_g) + w(i_g), 1)$, the height of items is strictly less than $1-\eps$ by removal of $\mathcal R_R$.
    Hence, by \cref{lem:Z-height-compliant} the bin $\bin$ can be transformed to be $\Sizes$-half-compliant.
    For $\bin'$, the items in $\mathcal R$ are placed at their original position, hence the packing is feasible. 
    We note that, since $x_\sigma(i_g)+w(i_g) \geq \frac12$, for $x \in [x_\sigma(i_g)+w(i_g), 1), \ h(\mathcal R_R(x)) \leq 1-h(\iTopRight) < \frac34$.
    As such, on $x\in [0, \frac12)$, $\mathcal R(x)$ consists of only $\mathcal R_L$ and $i_g$, with no item overlapping and each item with height $\leq g$. 
    Hence, $h(\mathcal R(x)) \leq g < \frac 14$.
    Similarly, on $x \in [\frac12, 1)$, $\mathcal R(x)$ consists of items from $\mathcal R_R$ and $i_g$, none of the items overlap, and all items in $\mathcal R_R$ start in $[x_\sigma(i_g)+w(i_g), 1-\eps)$, and thus overlap $\iTopRight$. 
    Hence, $h(\mathcal R(x)) < \frac34$. 

    As such, there is at most one item per $x$, and the height of each item can be rounded to one of $\frac14, \frac34 \in \Sizes$, so $\bin'$ can be made a $\Sizes$-half-compliant L-half-bin.


    \textbf{Case 2b:} $x_\sigma(i_g)+w(i_g) < \frac12$.
    Let $\mathcal R_R = \items(1-\eps) \setminus \{\iTopRight\}$, that is, all items intersecting $1-\eps$ except for $\iTopRight$.
    Note that every item $i \in \mathcal R_R$ starts after $\frac12$, as otherwise $i$ intersects both $\frac12$ and $1-\eps$, i.e., $i \in \wideItemsRight[\bin] = \{\iTopRight\}$.
    Similarly, $\iBotLeft$ does not intersect $1-\eps$, as it intersects $\frac12$ and $\iBotLeft \neq \iTopRight$.
    Hence, $w(i) < \frac12$ for each $i\in \mathcal R_R$.
    As all items of $\mathcal R_R$ intersect $1-\eps$ together with $\iTopRight$, it holds that $h(\mathcal R_R) \leq 1-h(\iTopRight) < \frac34$.
    Additionally, $h(\mathcal R_R) \leq 1-h(\iTopRight) < \frac34$.
    
    We define the new packing $\hat{\sigma}: \items  \to \{\bin,\bin'\}\times [0,1)$ as
   \[
    \hat{\sigma}(i) = \begin{cases}
        (\bin, w(i_{\ell})), & i = \iTopRight, \\
        (\bin, (1+\eps)\, x_\sigma(i)), & \forall\ i \in \items \setminus (\mathcal  R_L \cup \{i_g\} \cup \mathcal R_R \cup \{\iTopRight\}), \\
        (\bin', x_\sigma(i)), & \forall\ i \in \mathcal{R}_L \cup \{i_g\}, \\
        (\bin', \frac12), & \forall\ i \in \mathcal{R}_R.
    \end{cases}
    \]
    For $\bin$, let $\mathcal I^S := \items_{\sigma,\bin} \setminus (\mathcal R_L \cup \{i_g\} \cup \mathcal R_R \cup \{i_\ell, \iTopRight\})$ be the shifted items.
    Note that while $\iBotLeft \in \mathcal I^S$, it stays at $x_\sigma(\iBotLeft ) = 0$, as it cannot cross $1-\eps$.
    We round the height of $i_\ell$ and the widths of all items in $ \mathcal I^S$ up to sizes in $\Sizes$, and the width of $\iTopRight$ up to $1-w(i_\ell)$.
    Recall that $h_{\Sizes}(i) < (1+\eps)h(i)$ and $w_{\Sizes}(i) < (1+\eps)w(i)$ for any given item $i$.
    We next show that this rounding remains feasible.

    Note that every $i \in  \mathcal I^S$ ends at or before $1-\eps$, as all items crossing $1-\eps$ other than $\iTopRight$ are in $\mathcal R_R$.
    Hence, $(1+\eps)x_\sigma(i) + w_{\Sizes}(i) < (1+\eps)(1-\eps) < 1$ and all items stay inside the bin after rounding.
    Further, if $i \in \mathcal I^S$ intersects  $\hat y$ in $\hat\sigma$, then $(1+\eps)x_\sigma(i) \leq \hat y < (1+\eps)(x_\sigma(i)+w(i))$, i.e., $i$ intersects $y := \frac{\hat y}{1+\eps}$ in the original packing $\sigma$.
    Thus, the height of items at $\hat y$ is at most $h( \mathcal I^S(y)) + h_{\Sizes}(i_\ell)$ if $\hat y < w(i_\ell)$, or $h( \mathcal I^S(y)) + h(\iTopRight)$ if $\hat y \geq w(i_\ell)$.
    Recall that $h(i_\ell) + h( \mathcal I^S(y)) \leq 1-\eps$ for $y < w(i_\ell)$, by the removal of $\mathcal R_L \cup \{i_g\}$.
    Now, 
    \begin{itemize}
        \item If $\hat y < w(i_\ell)$, the load is less than $(1+\eps)h(i_\ell) + h( \mathcal I^S(y)) \leq 1-\eps+\eps h(i_\ell) < 1$.
        \item If $y < w(i_\ell) \leq \hat y$, the load is at most $h(\iTopRight) + h( \mathcal I^S(y)) < h(i_\ell) + h( \mathcal I^S(y)) \leq 1-\eps$, as $h(\iTopRight) < \frac12 < h(i_\ell)$.
        \item If $w(i_\ell) \leq y < x_\sigma(\iTopRight)$, each $i \in  \mathcal I^S(y)$ also intersects $x_\sigma(\iTopRight)$:
        if $x_\sigma(i) < w(i_\ell)$, then $i = \iBotLeft$ or $i \in G_2$ (as $G_1 = \emptyset$), and otherwise $i \notin \items_{\rem}$.
        Hence, the load is at most $h(\iTopRight) + h( \mathcal I^S(x_\sigma(\iTopRight))) \leq 1$.
        \item If $y \geq x_\sigma(\iTopRight)$, then $\iTopRight$ intersects $y$ in $\sigma$, and the load is at most $h(\iTopRight) + h( \mathcal I^S(y)) \leq 1$.
    \end{itemize}
    Hence, $\bin$ is $\Sizes \cup \{w(i_\ell), 1-w(i_\ell)\}$-half-compliant, where the height of $i_\ell$ and the width of $\iBotLeft$ are rounded to values in $\Sizes$.

    For $\bin'$, the packing is feasible since items in $\mathcal R_L$ and $i_g$ retain their original position, and the items in $\mathcal R_R$ are placed at $\frac12$ with $w(i) < \frac12$ for each $i \in \mathcal R_R$.
    Further, on $x\in [0, \frac12)$, only items from $\mathcal R_L$ and $i_g$ exist, with one item per $x$ each of height $\leq g < \frac14$. 
    Hence, these items can be rounded to height $\frac14 \in \Sizes$.
    Then, on $x\in [\frac12, 1)$, only items from $\mathcal R_R$ exist, where each item can be rounded to width $\frac12 \in \Sizes$. 
    Since we have that $h(\mathcal R_R) < \frac34$ on $[\frac12,1)$, and the items in $\mathcal R_L$ and $i_g$ are rounded to height $\frac14$ on $[0,\frac12)$, $\bin'$ is a $\Sizes$-half-compliant L-half-bin.
\end{proof}

\begin{figure}[ht]
    \centering
    \input{figures/repackg-lhs-no-gap}%
    \caption{Example repacking when the item $i_{\ell}$ is wide and there is no $\eps$-tall gap between $i_{\ell}$ and $\iBotLeft$, as defined in \cref{lem:repackg-two-large-items-tall-one-big-tall-2}.}
    \label{fig:repackg-two-large-items-tall-one-big-tall-2}
\end{figure}
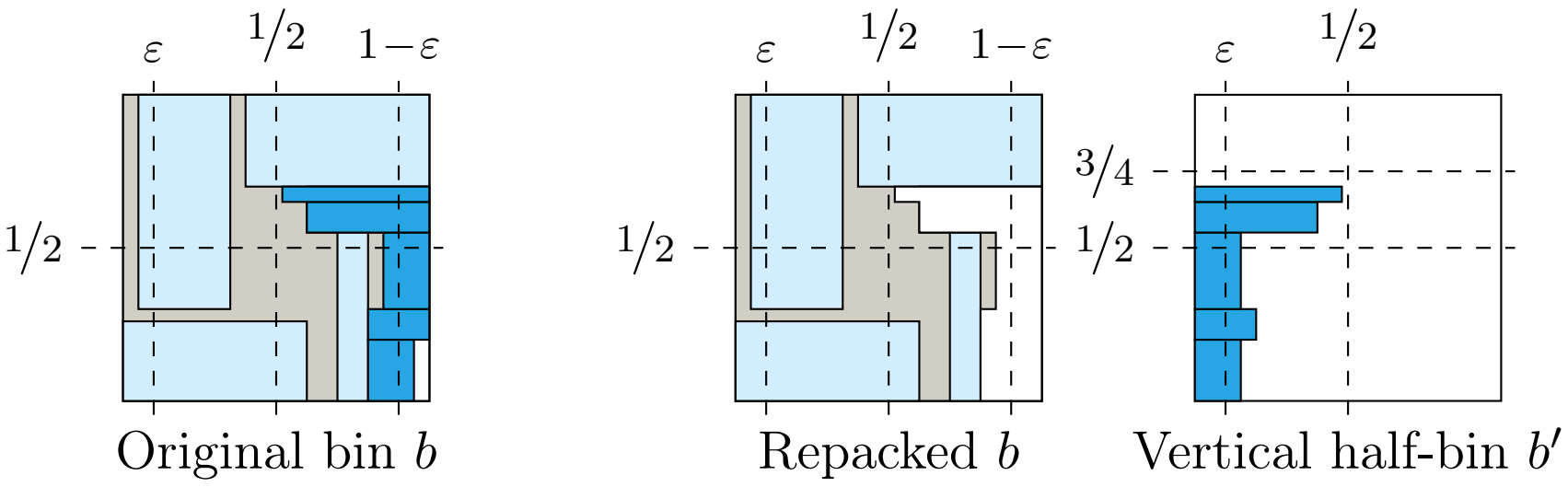

For the final remaining case, we present a repacking when the gap between the item $i_{\ell}$ and $\iBotLeft$ is flat (see \cref{fig:repackg-two-large-items-tall-one-big-tall-2}).

\begin{repackinglemma}{rep:two-large-items-tall-one-big-tall-2}
\label{lem:repackg-two-large-items-tall-one-big-tall-2}
    Let $\sigma: \items \to \{\bin\}\times [0,1)$ be a packing with
    $\wideItemsLeft[\bin]= \{\iBotLeft\}$, $\wideItemsRight[\bin] = \{\iTopRight\}$, $h(\iBotLeft), h(\iTopRight) \in (\frac{1}{4},\frac{1}{2})$, and $w(\itemsTallLeft), w(\itemsTallRight) > \eps$.
    Assume there exists $ i_{\ell} \in \itemsTallLeft : (x_{\sigma}(i_{\ell}) < \eps) \land  (x_{\sigma}(\iTopRight) - \eps < 
    x_{\sigma}(i_{\ell}) + w(i_{\ell}) \leq x_{\sigma}(\iTopRight))$ and 
    $1 - h(i_{\ell}) - h(\iBotLeft) < \eps$.
    Then, there exists $\items_{\rem} \subseteq \items$ with $\area(\items_{\rem} ) \in O(\eps)$ and a $\Sizes\cup \{w(i_{\ell}), 1-w(i_{\ell})\}$-half-compliant repacking $\hat{\sigma}:\items \setminus \items_{\rem}  \to \{\bin,\bin'\}\times [0,1)$ for a new bin $\bin'$, where $\bin'$ is a vertical half-bin, the width of $\iTopRight$ is rounded to $1-w(i_{\ell})$, and the height of $i_{\ell}$ is rounded to $1-h(\iBotLeft)$.
\end{repackinglemma}
\begin{proof}
    W.l.o.g., we assume that $x_\sigma(i_{\ell}) = 0$ as there is no item that ends before $\eps$ (\cref{lem:repacking:remove-narrow-left-and-right}), and hence $i_{\ell}$ can be shifted to the left to start at $0$ without destroying the feasibility.
    Consider the items that are completely contained in the vertical strip spanning the interval $[x_{\sigma}(i_{\ell}) + w(i_{\ell}), x_{\sigma}(\iTopRight)]$, i.e., the set $\items_{\rem} =\{i \in \items_{\sigma,\bin} \mid (x_{\sigma}(i_{\ell}) + w(i_{\ell}) \leq x_{\sigma}(i)) \land (x_{\sigma}(i)+w(i) \leq x_{\sigma}(\iTopRight)) \}$. 
    These occupy, by the conditions on this case, an area of at most $\eps$. 
    
    As $1 - h(i_{\ell}) - h(\iBotLeft) < \eps$, there exists no item $i \in \items \setminus \{\iBotLeft, i_{\ell}\}$ with $x_{\sigma}(i) < x_{\sigma}(i_{\ell})+w(i_{\ell})$, due to \cref{lem:repacking:remove-flat-items-general}.
    Hence, the height of item $i_{\ell}$ can be rounded up to $1-h(\iBotLeft)$, while the packing remains feasible.
    Further, all items that start at or after $x_{\sigma}(i_{\ell})+w(i_{\ell})$ will end after $x_{\sigma}(\iTopRight)$, as the items $\items_{\rem}$ have been removed.
    Therefore, the width of $\iTopRight$ can be rounded up to $1-w(i_{\ell})$, as $x_\sigma(i_{\ell})= 0$. 
    
    Let $\mathcal{R}$ be the set of items, except $\iTopRight$, which intersect the line $x=1-\eps$, i.e., $\mathcal{R} = \items_{\sigma,\bin}(1-\eps) \setminus \{\iTopRight\}$. The width of each item in $\mathcal{R}$ is bounded by $\frac{1}{2}$ and hence, they fit into a vertical half-bin.
    By the removal of the items in $\mathcal{R}$, there is an $\eps$-wide free strip of height $1-h(\iTopRight)$ below $\iTopRight$ on the right-hand side of the original bin.
    As such, it is possible to round any of the items in the bin, excluding $i_{\ell}$ and $\iTopRight$, by width to values in $\Sizes$ using a modified version of \cref{lem:Z-width-compliant}. 
    Notably, this includes $\iBotLeft$.
    Further, the width of the items $i_{\ell}$ and $\iTopRight$ can be rounded to $w(i_{\ell})$ and $1-w(i_{\ell})$, respectively.
    We define the new packing $\hat{\sigma}: \items\setminus\items_{\rem}  \to \{\bin,\bin'\} \times [0,1)$ of the rounded items as
    \[
        \hat{\sigma}(i) = \begin{cases}
            (\bin, 0 ), & \forall \ i\in \{\iBotLeft, i_{\ell}\}, \\
            (\bin, w(i_{\ell}) ), & \forall \ i = \iTopRight, \\
            (\bin, (1+\eps)x_\sigma(i) ), & \forall \ i\in \items \setminus (\mathcal{R} \cup \items_{\rem}\cup \{\iBotLeft, i_{\ell}, \iTopRight\}), \\
            (\bin', 0), & \forall \ i \in \mathcal{R}.
        \end{cases}
    \]
    The resulting packing $\hat{\sigma}$ is $\Sizes\cup \{w(i_{\ell}), 1-w(i_{\ell})\}$-half-compliant.
\end{proof}

In the reordering strategies in \cref{lem:repackg-two-large-items-tall-one-big-tall-1,lem:repackg-two-large-items-tall-one-big-tall-2}, the width of $\iTopRight$ and the height of $i_{\ell}$ are not necessarily in $\Sizes$. Furthermore, if the original packing has more than $O(\frac{1}{\eps^4})$ bins that fulfill the requirements of either of \cref{lem:repackg-two-large-items-tall-one-big-tall-1,lem:repackg-two-large-items-tall-one-big-tall-2}, the total number of rounded sizes for large items is too large.
We address this problem by
rounding the heights of $\iBotLeft$ and the widths of $i_{\ell}$ using linear grouping (see \cref{lem:linear-grouping}).

\begin{lemma}[Linear Grouping \cite{fernandez1981bin}]
\label{lem:linear-grouping}
    Let $\eps \in (0,\frac{1}{3})$, $\items$ be a set of items and $\sigma:\items \to [m] \times [0,1)$ be a feasible packing of the items $\items$ into $m$ bins. Further, let $\emptyset \not =\items' \subseteq \items$ be a subset of items that all have the same width $w' \in [0,1)$. 
    
    There exists a rounding of the item heights in $\items'$ 
    to at most $O(\frac{1}{\eps})$ sizes, 
    a subset $\items'' \subseteq \items'$ with $|\items''| \leq O(\eps)|\items'|$, and a packing $\sigma': \items\setminus \items'' \to [m] \times [0,1)$ that feasibly packs the rounded items.
    The same statement holds for swapped heights and widths.
\end{lemma}
For the sake of completeness, the proof of \cref{lem:linear-grouping} can be found in the appendix.
In the proof of \cref{lem:simple_repacking_separation_second_part}, we apply this linear grouping to bins that have been repacked using \cref{lem:repackg-two-large-items-tall-one-big-tall-1,lem:repackg-two-large-items-tall-one-big-tall-2}, in order to round the huge items $\iBotLeft_b$, $\iTopRight_b$, and $i_{\ell,\bin}$.
We show that, across any $m$ such bins, applying linear grouping to these huge items requires discarding only $O(\eps)m$ items in total.

\LemLargeItemsOverview*
\begin{proof}

Let $\bin \in [m]$. 
It holds that $|\wideItemsLeft[\bin]| = |\wideItemsRight[\bin]| = 1$ and for $\iBotLeft_{\bin} \in \wideItemsLeft[\bin]$ and $\iTopRight_{\bin} \in \wideItemsRight[\bin]$,
it holds that $\iBotLeft_{\bin} \neq \iTopRight_{\bin}$, and $h(\iBotLeft_{\bin}),h(\iTopRight_{\bin}) \in (\frac{1}{4},\frac{1}{2})$.
Remember that $\itemsTallLeft = \{i \in \items_{\sigma,\bin} : (x_{\sigma}(i)+w(i) < x_{\sigma}(\iTopRight)) \land (h(i) > \frac{1}{2}) \}$, $\itemsTallRight = \{i \in \items_{\sigma,\bin}: (x_{\sigma}(i) > x_{\sigma}(\iBotLeft) +w(\iBotLeft) ) \land (h(i) > \frac{1}{2}) \}$,  
$\tallEdgesLeft=\{x_{\sigma}(i),\, x_{\sigma}(i)+w(i)\mid i\in \itemsTallLeft\}$,
and
$\tallEdgesRight=\{x_{\sigma}(i),\, x_{\sigma}(i)+w(i)\mid i\in \itemsTallRight\}$.

If $w(\itemsTallLeft) \leq \eps$ or $w(\itemsTallRight) \leq \eps$,
then by \cref{lem:repackg-two-large-items-no-tall} (\cref{rep:two-large-items-no-tall}) there exists $\items_{\bin,\rem} \subseteq \items_{\sigma,\bin}$ with $\area(\items_{\bin,\rem}) \in O(\eps)$ and a packing $\sigma'_{\bin}: \items_{\sigma,\bin} \setminus \items_{\bin,\rem} \to \{\bin,\bin'\}\times [0,1)$ which is $\Sizes$-half-compliant and $\bin'$ is a horizontal half-bin.

Otherwise, $w(\itemsTallLeft) > \eps$ and $w(\itemsTallRight) > \eps$.
If $\tallEdgesLeft\cap [\eps,x_{\sigma}(\iTopRightB) - \eps] \neq \emptyset$ and $\tallEdgesRight \cap [x_{\sigma}(\iBotLeft_{\bin}) + w(\iBotLeft_{\bin}) + \eps,1-\eps] \neq \emptyset$, let $\caseEdgeLeft = \min \tallEdgesLeft\cap [\eps,x_{\sigma}(\iTopRightB) - \eps]$ and $\caseEdgeRight = \max \tallEdgesRight \cap [x_{\sigma}(\iBotLeft_{\bin}) + w(\iBotLeft_{\bin}) + \eps,1-\eps]$.
There exist $\items_{\bin,\rem} \subseteq \items_{\sigma,\bin}$ with $\area(\items_{\bin,\rem}) \in O(\eps)$
and a $\Sizes$-half-compliant packing $\sigma'_{\bin}: \items_{\sigma,\bin} \setminus \items_{\bin,\rem} \to \{\bin,\bin'\}\times [0,1)$ where $\bin'$ is a half-bin:
If $\caseEdgeLeft \leq \frac{1}{4}$ and $\caseEdgeRight \geq \frac{3}{4}$, the existence is proven by 
\cref{lem:repackg-two-large-items-tall-close-to-border} (\cref{rep:two-large-items-tall-close-to-border}); if $\caseEdgeLeft \leq \frac{1}{4}$ and $\caseEdgeRight \leq \frac{3}{4}$ or $\caseEdgeLeft \geq \frac{1}{4}$ and $\caseEdgeRight \geq \frac{3}{4}$, the existence is proven by  \cref{lem:repackg-two-large-items-tall-one-tall-in-middle} (\cref{rep:two-large-items-tall-one-tall-in-middle}) (mirroring the packing for $\bin$ in the second case);
and if $\caseEdgeLeft \geq \frac{1}{4}$ and $\caseEdgeRight \leq \frac{3}{4}$ the existence is proven by \cref{lem:repackg-two-large-items-tall-all-tall-in-middle} (\cref{rep:two-large-items-tall-all-tall-in-middle}).

Otherwise, $\tallEdgesLeft\cap [\eps,x_{\sigma}(\iTopRightB) - \eps] = \emptyset$ or $\tallEdgesRight \cap [x_{\sigma}(\iBotLeft_{\bin}) + w(\iBotLeft_{\bin}) + \eps,1-\eps] = \emptyset$.
W.l.o.g., assume that $\tallEdgesLeft \cap [\eps, x_{\sigma}(\iTopRightB) - \eps] = \emptyset$ and mirror the packing of this bin otherwise.
As $w(\itemsTallLeft) > \eps$ and the width of the interval $(x_{\sigma}(\iTopRightB) - \eps,x_{\sigma}(\iTopRightB)]$ is strictly smaller than $\eps$, some tall item from $\itemsTallLeft$ must start in the interval $[0,\eps)$.
However, by Preprocessing 1 (\cref{lem:repacking:remove-narrow-left-and-right}) no item ends in $[0,\eps)$.
Thus, there must exist an item $i_{\ell,\bin} \in \itemsTallLeft $ with $x_\sigma(i_{\ell,\bin}) < \eps $ and $ (x_{\sigma}(\iTopRightB) - \eps <x_\sigma(i_{\ell,\bin}) + w(i_{\ell,\bin}) < x_{\sigma}(\iTopRightB)) $.
   
If $1 - h(i_{\ell,\bin}) - h(\iBotLeft_{\bin}) \geq \eps$, then by \cref{lem:repackg-two-large-items-tall-one-big-tall-1} (\cref{rep:two-large-items-tall-one-big-tall-1})
there exists a packing  $\sigma'_{\bin}: \items_{\sigma,\bin} \setminus \items_{\bin,\rem} \to \{\bin,\bin'\}\times [0,1)$, where $\area(\items_{\bin,\rem}) \in O(\eps)$, which is
either
\begin{itemize}
    \item $\Sizes$-half-compliant and $\bin'$ is either an L-half-bin or a horizontal half-bin, or
    \item $\Sizes\cup \{w(i_{\ell,\bin}), 1-w(i_{\ell,\bin})\}$-half-compliant, $\bin'$ is an L-half-bin and the width of $\iTopRightB$ is rounded to $1-w(i_{\ell,\bin})$.
\end{itemize}

If instead $1 - h(i_{\ell,\bin}) - h(\iBotLeft_{\bin}) < \eps$, then by \cref{lem:repackg-two-large-items-tall-one-big-tall-2} (\cref{rep:two-large-items-tall-one-big-tall-2}) there exists a packing  $\sigma'_{\bin}: \items_{\sigma,\bin} \setminus \items_{\bin,\rem} \to \{\bin,\bin'\}\times [0,1)$ which is $\Sizes\cup \{w(i_{\ell,\bin}), 1-w(i_{\ell,\bin})\}$-half-compliant, $\bin'$ is a vertical half-bin, $\area(\items_{\bin,\rem}) \in O(\eps)$, the width of $\iTopRightB$ is rounded to $1-w(i_{\ell,\bin})$, and the height of $i_{\ell,\bin}$ is rounded to $1-h(\iBotLeft_{\bin})$.

\textit{Rounding the residual items:}
We combine the packings $\sigma'_{\bin}$ into one packing $\sigma': \items \setminus \items_{\rem,B} \to [2m]\times [0,1)$ by $\sigma'(i) = \sigma'_{\bin}(i)$ for $i \in \items_{\sigma,\bin}\setminus\items_{\rem,\bin}$ and each $\bin \in [m]$, where for any given bin $\bin$ we define $\bin' = \bin+m$.
Define $\items_{\rem,B} = \bigcup_{b \in [m]} \items_{\rem,b}$. Note that $\area(\items_{\rem,B}) \in O(\eps m)$.
Note that bins $\bin$ that are repacked with \cref{rep:two-large-items-tall-one-big-tall-1} or \cref{rep:two-large-items-tall-one-big-tall-2} into $\Sizes\cup \{w(i_{\ell,\bin}), 1-w(i_{\ell,\bin})\}$-half-compliant bins contain items, namely $\iTopRightB$ and $i_{\ell,\bin}$, where
it is not guaranteed that any of their sides can be rounded to a value in $\Sizes$. 
Let $\mathcal{B}$ denote the set of bins that are repacked using  \cref{lem:repackg-two-large-items-tall-one-big-tall-1} or \cref{lem:repackg-two-large-items-tall-one-big-tall-2} and their mirrored cases into $\Sizes\cup \{w(i_{\ell,\bin}), 1-w(i_{\ell,\bin})\}$-half-compliant bins.
For the following, assume that all packings of individual bins $\bin \in \mathcal{B}$ are mirrored, such that there exists a tall and wide item $i_{\ell,\bin}$ with $x_{\sigma'}(i_{\ell,\bin}) = 0$ and $w(i_{\ell,\bin}) \geq x_{\sigma'}(\iTopRight) -2\eps$\footnote{Note the extra $-\eps$, as $x_{\sigma}(i_{\ell,\bin}) \leq \eps$ or $x_{\bar{\sigma}}(i_{\ell,\bin}) \leq \eps$ and the new start position is $x_{\sigma'}(i_{\ell,\bin}) =0$.}.
Based on this, we define the sets $\items_{\bot} := \{\iBotLeft_{\bin} \mid \bin \in \mathcal{B}\}$, $\items_{\ell} = \{i_{\ell,\bin} \mid \bin \in \mathcal{B}\}$, and $\items_{\top} := \{\iTopRightB \mid \bin \in \mathcal{B}\}$ and $\ISizes_{\ell} = \{w(i), 1-w(i) \mid i \in \items_{\ell} \}$.
Note that $|\items_{\bot}|, |\items_{\ell}|, |\items_{\top}| \leq m$ and each bin in the packing is $\Sizes \cup \ISizes_{\ell}$-half-compliant.

As the widths of the items in $\items_{\bot}$ can be rounded to a value from $\Sizes$ without destroying feasibility, we will round their heights as well.
For this, define $\items_{\bot,z} := \{\iBotLeft_{\bin} \mid w_{\Sizes}(\iBotLeft_{\bin}) = z, {\bin}\in \mathcal{B}\}$. 
Note that by definition of $\Sizes$ there are at most $O(\frac{1}{\eps^2})$ sizes $z \in \Sizes$ with $z > \frac{1}{2}$.
For each set $\items_{\bot,z}$, we perform one linear grouping step to reduce the number of different heights of the items in $\items_{\bot,z}$ to $O(\frac{1}{\eps})$.
Using the rounded item widths, by \cref{lem:linear-grouping}, there exists $\SSizes_z \subseteq \ISizes$ with $|\SSizes_z | \in O(\frac{1}{\eps})$, a set $\items_{\rem,z} \subseteq \items_{\bot,z}$ with $|\items_{\rem,z}|  \leq O(\eps |\items_{\bot,z}|)$ and a packing 
$\sigma''_z: \items \setminus (\items_{\rem,z} \cup \items_{\rem,B}) \to [m]\times [0,1)$, that is $\Sizes \cup \ISizes_{\ell}$-half-compliant and stays feasible, if the heights of items in $\items_{\bot,z}$ are rounded up to the next larger size in $\SSizes_z$.  
Note that all items in $\items_{\bot}$ start at
$x_{\sigma'}(i)=0$.
Therefore, the linear-grouping procedure only changes the bin assignments of these items, while the placements of all other items remain unchanged.
Consequently, the grouping operations for the different size classes can be combined into a single feasible packing.
Let $\items_{\rem,Z} = \bigcup_{z \in \Sizes} \items_{\rem,z}$ and $\sigma''(i) = \sigma''_z(i)$ if $i \in \items_{\bot,z} \setminus \items_{\rem,z}$ for any $z \in \Sizes$ and $\sigma''(i) = \sigma'(i)$ if $i \in \items \setminus(\items_{\bot} \cup \items_{\rem,B})$.
Note that $|\items_{\rem,Z}| \leq \sum_{z \in \Sizes} |\items_{\rem,z}| \leq O(\eps m)$ and hence $\area(\items_{\rem,Z}) \leq O(\eps m)$.
Let $\ISizes_1= \bigcup_{z \in \Sizes} \SSizes_z$ be the set of rounded heights for items in $\items_{\bot}$. 
Note that $|\ISizes_1| \in O(\frac{1}{\eps^3})$.

Next, we round the heights and widths of the items $\items_{\ell}$.
Remember, we shifted all these items to the left, such that they start at $0$.
If the bin $\bin \in \mathcal{B}$ was repacked using \cref{rep:two-large-items-tall-one-big-tall-1} (\cref{lem:repackg-two-large-items-tall-one-big-tall-1}), the height of the item $i_{\ell,\bin}$ can be rounded to the next larger value in $\Sizes$, and
otherwise it was repacked by \cref{rep:two-large-items-tall-one-big-tall-2}  (\cref{lem:repackg-two-large-items-tall-one-big-tall-2}) and can be rounded to the next larger size in $\ISizes_2 = \{1-s\mid s \in \ISizes_1\}$ without destroying feasibility.
Let $\SSizes_1 = \Sizes \cup \ISizes_1 \cup \ISizes_2$.
For each $s \in \SSizes_1$, we apply a linear grouping step to each set $\items_{\ell,s} = \{i_{\ell,{\bin}} \in \items_{\ell} \mid h_{\SSizes_1}(i_{\ell,{\bin}})=s\}$, thereby rounding the widths of these items to $O(\frac{1}{\eps})$ sizes.
By \cref{lem:linear-grouping}, 
    there exists $\ISizes_{3,s} \subseteq \ISizes$ with $|\ISizes_{3,s}| \in O(\frac{1}{\eps})$, a set $\items_{\rem,s} \subseteq \items_{\ell,s}$ with $|\items_{\rem,s}|  \leq O(\eps |\items_{\ell,s}|)$ and a packing 
    $\sigma'''_s: \items \setminus (\items_{\rem,s} \cup \items_{\rem,Z} \cup \items_{\rem,B}) \to [m]\times [0,1)$, that is $\Sizes \cup \ISizes_{\ell}$-half-compliant and stays feasible, if the widths of items in $\items_{\ell,s}$ are rounded up to the next larger size in $\ISizes_{3,s}$ and the heights of items in $\items_{\bot,z}$ are rounded up to the next larger size in $\SSizes_z$.
    Let $\items_{\rem,S} = \bigcup_{s \in \SSizes_1} \items_{\rem,s}$.
    As before, we combine the new packings into one by defining $\sigma'''(i) = \sigma'''_s(i)$ for $i \in \items_{\ell,s} \setminus \items_{\rem,s}$ and $\sigma'''(i) = \sigma''(i)$ for $i \in \items \setminus{\items_{\rem,B} \cup \items_{\rem,Z} \cup \items_{\ell}}$.
    Note that $|\items_{\rem,S}| \in O(\eps m)$ and hence $\area(\items_{\rem,S}) \in O(\eps m)$.
    Let $\ISizes_3 \subseteq \ISizes \cup \Sizes$ be the set of rounded widths for items $\items_{\ell}$.
    Note that as $|\SSizes_1| \in O(\frac{1}{\eps^3})$ it holds that $|\ISizes_3| \in O(\frac{1}{\eps^4})$.

    Finally, we round the widths of the items in $\items_{\top}$.
    Consider an item $\iTopRight_{\sigma,\bin_1}$. There are two cases. 
    Either there exists an item $i_{\ell,{\bin_2}}$, that is assigned to bin $\bin_1$ in $\sigma'''$, or that item slot is empty in $\sigma'''$. 
    If there exists such an item $i_{\ell,{\bin_2}}$, it holds that $x_{\sigma}(\iTopRight_{\sigma,\bin_1}) \geq x_{\sigma'''}(i_{\ell,{\bin_2}}) +w_{\ISizes_3}(i_{\ell,{\bin_2}}) = w_{\ISizes_3}(i_{\ell,{\bin_2}})$.
    As a consequence, we can define $\hat{\sigma}(\iTopRight_{\sigma,\bin_1}) = (\bin_1,w_{\ISizes_3}(i_{\ell,{\bin_2}}))$ and round the width of $\iTopRight_{\sigma,\bin_1}$ to $1-w_{\ISizes_3}(i_{\ell,{\bin_2}})$ without destroying feasibility. Otherwise, if there is no such item, the packing height left of the start of $\iTopRight_{\sigma,\bin_1}$ is bounded by $1-h(\iTopRight_{\sigma,\bin_1})$ and hence we can define $\hat{\sigma}(\iTopRight_{\sigma,\bin_1}) = (\bin_1,1-w_{\Sizes}(\iTopRight_{\sigma,\bin_1}))$ and round $\iTopRight_{\sigma,\bin_1}$ to the next larger value in $\Sizes$. Define $\hat{\sigma}(i) = \sigma'''(i)$ for all $i \in \items \setminus (\items_{\top}\cup \items_{\rem,S} \cup \items_{\rem,Z}\cup \items_{\rem,B})$. Further, let $\ISizes_4 = \{1-s \mid s \in \ISizes_3\}$, $\SSizes = \Sizes\cup \ISizes_1 \cup \ISizes_2 \cup \ISizes_3 \cup \ISizes_4$, and $\items_{\rem} = \items_{\rem,S} \cup \items_{\rem,Z} \cup \items_{\rem,B}$. The packing $\hat{\sigma}: \items \setminus \items_{\rem} \to [2m]\times [0,1)$ is $\SSizes$-half-compliant, $m$ of the bins are half-bins, $|\SSizes| = O(\frac{1}{\eps^4} + \log(\frac{1}{\delta})\frac{1}{\eps})$ and $\area(\items_{\rem}) \in O(\eps m)$
    \end{proof}

We now have all the necessary restructuring lemmas and present the main restructuring theorem, which follows from \cref{lem:simple_repacking_separation} and \cref{lem:simple_repacking_separation_second_part} and an observation on how to pair half-bins.

\ThmSHalfCompliantPackings*
\begin{proof}
    In this proof, we combine all the restructuring steps from \cref{lem:simple_repacking_separation} and \cref{lem:simple_repacking_separation_second_part}.
    Given $\sigma$, by \cref{lem:repacking:remove-narrow-left-and-right},
    there exists a set $\items_{\rem,1} \subseteq \items$ with $\area(\items_{\rem,1}) \in O(\eps m)$ such that for all $i \in \items \setminus \items_{\rem,1}$ it holds that $x_{\sigma}(i) +w(i) > \eps$ and $x_{\sigma}(i) < 1-\eps$.
    Similarly, by \cref{lem:repacking:remove-flat-items-general} there exists a subset $\items_{\rem,2} \subseteq \items$ with $\area(\items_{\rem,2}) \in O(\eps m)$ such that for each $\bin \in [m]$ and each $x\in [0,1)$ it holds that either $h(\items_{\sigma,\bin}(x) \setminus \items_{\rem,2}) \leq 1-\eps$ or $\items_{\sigma,\bin}(x) \cap \items_{h\leq\eps} \setminus \items_{\rem,2}=\emptyset$.
    
    In the following, we consider the packing $\sigma: \items \setminus (\items_{\rem,1}\cup \items_{\rem,2}) \to [m] \times [0,1)$. 
    For ease of notation, we assume that $\items = \items \setminus (\items_{\rem,1}\cup \items_{\rem,2})$ and handle the sets $\items_{\rem,1}$ and $\items_{\rem,2}$ in a later step.
    We partition the set of bins into the set $B_1 \subseteq [m]$ that contains all bins $\bin$ with $|\wideItemsLeft[\bin]| = |\wideItemsRight[\bin]| = 1$ and for $\iBotLeft_{\bin} \in \wideItemsLeft[\bin]$ and $\iTopRight_{\bin} \in \wideItemsRight[\bin]$,
    it holds that $\iBotLeft_{\bin} \neq \iTopRight_{\bin}$, and $h(\iBotLeft_{\bin}),h(\iTopRight_{\bin}) \in (\frac{1}{4},\frac{1}{2})$ and $B_2 = [m] \setminus B_1$.
    By \cref{lem:simple_repacking_separation} and by removing a set $\items_{\rem,\bin} \subset \items_{\sigma,\bin}$, the content of each bin $\bin \in B_2$ can be repacked into two bins $\bin$ and $\bin'$, where $\bin'$ is a half-bin.
    On the other hand, \cref{lem:simple_repacking_separation_second_part} proves that there exists $\SSizes \subset \Sizes \cup \ISizes$ with $|\SSizes| = O(\frac{1}{\eps}^4 + \log(\frac{1}{\delta})\frac{1}{\eps})$, a subset $\items_{\rem,B_1} \subseteq \items \setminus \bigcup_{\bin \in B_2} \items_{\sigma,\bin}$ with $\area(\items_{\rem,B_1}) \in O(\eps |B_1|)$ and an $\SSizes$-half-compliant packing $\tilde{\sigma} : \items\setminus (  \bigcup_{\bin \in B_2} \items_{\sigma,\bin} \cup \items_{\rem,B_1} ) \to [2|B_1|] \times [0,1)$ where $|B_1|$ of the bins are half-bins.

    Define $\items_{\rem} = \items_{\rem,1}\cup \items_{\rem,2} \cup \items_{\rem,B_1} \cup \left(\bigcup_{\bin \in B_2} \items_{\rem,\bin} \right)$.
    Note that $\area(\items_{\rem}) \in O(\eps m)$.
    Further, let $B$ be the set of created half-bins. Note that $|B| = m$.
    
    We construct the repacking $\hat{\sigma}$ by taking all the repacked bins and pairing the constructed half-bins:
    Each introduced half-bin $\bin' \in B$ is one of three types: vertical, horizontal, or L-half-bin. 
    We pair the half-bins with other half-bins of the same type.
    In the end, there is at most one half-bin of each type that cannot be paired.
    If there is only one unpaired half-bin, the number of bins is odd, and hence we need at most $\lceil \frac{3}{2} m\rceil$ bins. 
    If there are two unpaired half-bins, the number of bins is even, and there are at most $\frac{m}{2} -1$ pairs. Hence, the number of bins needed is bounded by $\lceil \frac{3}{2} m\rceil +1$. 
    Finally, if there are three unpaired half-bins, $m$ is odd, and the number of pairs is at most $\lfloor \frac{m}{2}\rfloor -1$. 
    Hence, the number of bins needed is bounded by $\lceil \frac{3}{2} m\rceil +1$.
\end{proof}

%
%
%

\subsection{\texorpdfstring{$ \SSizes$}{S}-half-compliant packings to \texorpdfstring{$(k,\SSizes)$}{(k,S)}-container packings}
\label{sec:compliant-packings}

In this subsection, we prove that an $\SSizes$-half-compliant packing $\sigma$ can be transformed into a $(k,\SSizes)$-container packing
while only removing a subset of items $\items_{\rem}$ with a small total area of $O(\eps)$ from each bin. 
These removed items will be placed in a later step into new bins. 
First, for all items $i \in \items$, we round their heights $h(i)$ and widths $w(i)$ if they are larger than $\delta$ such that they have a size in $\SSizes \subseteq \ISizes \cup \Sizes$, where $|\SSizes| \in O(\frac{1}{\eps^7})$.
By this rounding, we introduce fractional items and fractional packings.
These fractional packings are then transformed into a fractional $(\frac{1}{\eps\delta}, \SSizes)$-container packing.
In the final step, the fractional packing is transformed into a non-fractional 
$(\frac{1}{\eps\delta},\SSizes)$-container packing.
Note that only the step that makes the packing non-fractional depends on $\mu \leq \eps^2\delta$, while all other steps are independent of the size of $\mu$.

\subsubsection{Fractional packings and rounded item sizes}
In this subsection, we round the sizes of items further. 
More precisely, if one dimension of an item is larger than $\delta$, by the end of this subsection, this side will be rounded.
Hence, only items from the sets of large items $\ILarge$, horizontal items $\IHor$, and vertical items $\IVer$ will be rounded.
To round the items, we will initially place some of them fractionally. 
This fractional placement will be fixed in \cref{lem:fractional-layout-to-non-fractional-layout}.
Specifically, we will only allow vertical, horizontal, and small items to be fractionally packed. 
We say vertical (horizontal) items are \emph{fractionally} packed if they are allowed to be cut vertically (horizontally) and the vertical (horizontal) slices may be placed independently of each other.
Hence, they are only allowed to be cut perpendicular to the side that is not rounded.
A fractionally placed small item may be cut vertically and horizontally.
A packing that adheres to these restrictions is called a \emph{fractional packing} in the context of this paper.
By packing the items fractionally, it may happen that fractions of an item will be placed into several bins. 
However, for fractional packings, we also need to consider the set of items contained in a single bin $\bin$.
For ease of notation, we still denote these sets as $\items_{\sigma,\bin}$ and write $\items_{\sigma,\bin} \subset \items$, but the reader needs to be aware that this set may only contain fractional parts of the items instead of complete items.
We will call these sets \emph{fractional subsets} to distinguish them from normal subsets.

\cref{DBP1:lem:rounding-item-sizes} summarizes how many sizes we need to add such that all large, horizontal, and vertical items can be rounded while only a set of items with a small area has to be discarded.
Remember that given sets of sizes $\SSizes_{\ILarge},\SSizes_{\IVer},\SSizes_{\IHor} \subseteq \SSizes \cup \ISizes$ and $\hat{\SSizes} = (\SSizes_{\ILarge},\SSizes_{\IVer}, \SSizes_{\IHor})$ and some set of items $\items' \subseteq \items$, we define $\area_{\hat{\SSizes}}(\items') = \sum_{i \in \ILarge \cap \items'} h_{\SSizes_{\ILarge}}(i) w_{\SSizes_{\ILarge}}(i) + \sum_{i \in \IVer \cap \items'} h_{\SSizes_{\IVer}}(i) w(i) + \sum_{i \in \IHor \cap \items'} h(i) w_{\SSizes_{\IHor}}(i)  + \sum_{i \in \items' \setminus (\ILarge \cup \IVer \cup \IHor)} h(i)w(i)$.

\begin{lemma}
\label{DBP1:lem:rounding-item-sizes}
    Let $\SSizes \subset [0,1]$ be a set of sizes, and $\sigma: \items \to [m] \times [0,1)$ be an $\SSizes$-half-compliant packing.
    Then there exists $\hat{\SSizes} =(\SSizes_{\ILarge},\SSizes_{\IVer},\SSizes_{\IHor})$ with $\SSizes_{\ILarge},\SSizes_{\IVer},\SSizes_{\IHor}\subseteq (\SSizes \cup \ISizes \cup \Sizes)$, $|\SSizes_{\ILarge}| \in O(|\SSizes\cup \Sizes|\cdot \frac{1}{\eps}\log(\frac{1}{\delta}))$, $|\SSizes_{\IVer}|,|\SSizes_{\IHor}| \in O(\frac{1}{\eps}\log(\frac{1}{\delta}))$ such that for each set $\items' \subseteq \items$ it holds that $\area_{\hat{\SSizes}}(\items') \in O(\area(\items'))$, a set $\items_{\rem} \subseteq \IVer\cup\IHor\cup\ILarge$ with $\area_{\hat{\SSizes}}(\items_{\rem}) \in O(\eps \area(\items))$
    and a fractional $\hat{\SSizes}$-compliant packing $\hat{\sigma}: \items \setminus \items_{\rem} \to [m] \times [0,1)$, where $\hat{\SSizes} = (\SSizes_{\ILarge},\SSizes_{\IVer}, \SSizes_{\IHor})$.
\end{lemma}

We will prove this lemma in two steps. 
First, we round the dimensions of large items using geometric grouping (\cref{lem:rounding-large-items}). 
Second, we apply a generalized geometric grouping procedure to the vertical and horizontal items (\cref{lem:fractional-geometric-grouping}). 
Finally, the proof of \cref{DBP1:lem:rounding-item-sizes} combines the statements of \cref{lem:rounding-large-items,lem:fractional-geometric-grouping}.

Both rounding strategies are based on the geometric grouping technique introduced by~\cite{karmarkar1982efficient} for one-dimensional Bin Packing. 
Similar grouping arguments have been used extensively in geometric packing problems. 
We nevertheless include the proofs for completeness, as our setting requires a fractional repacking interpretation that is tailored to compliant packings.

\paragraph{Rounding large items}
We start with the rounding of large items. 
These items will be rounded by using a grouping step (\cref{lem:linear-grouping}) for each set of items that is rounded to the same size in the $ \SSizes$-half-compliant packing.

\begin{lemma}
\label{lem:rounding-large-items}
    Let $\SSizes \subset [0,1]$ be a set of sizes 
    such that $w_\SSizes(i) \in O(w(i))$ and $h_\SSizes(i) \in O(h(i))$ for each item $i \in \ILarge$.
    Let $\ILarge_{\mathrm{h}},\ILarge_{\mathrm{w}} \subseteq \ILarge$ with $\ILarge_{\mathrm{h}} \cap \ILarge_{\mathrm{w}}= \emptyset$ and
    let $\sigma: \items \to [m] \times [0,1)$ be a packing where simultaneously all heights of items in $\ILarge_{\mathrm{h}}$ and all widths of items in $\ILarge_{\mathrm{w}}$ can be rounded up to the next larger value in $\SSizes$ without destroying feasibility.  
    There exists a set $\hat{\SSizes} \subseteq \SSizes \cup \ISizes$ with $|\hat{\SSizes} | \in O(\frac{1}{\eps}|\SSizes| \log(\frac{1}{\delta}))$ such that for all subsets $\ILarge' \subseteq \ILarge$ it holds that $\area_{\hat{\SSizes}}(\ILarge') \in O(\area(\ILarge'))$,  a set $\items_{\rem} \subseteq \ILarge$ with $\area_{\hat{\SSizes}}(\items_{\rem}) \in O(\eps)\area(\ILarge_{\mathrm{h}}\cup\ILarge_{\mathrm{w}})$, 
    and a packing $\hat{\sigma}: \items \setminus{\items_{\rem}} \to [m] \times [0,1)$ such that simultaneously all heights and widths of all items in $\ILarge_{\mathrm{h}}\cup\ILarge_{\mathrm{w}}$ can be rounded to the next larger value in $\hat{\SSizes}$ without destroying feasibility.
\end{lemma}
\begin{proof}
    
    We partition the sets $\ILarge_{\mathrm{h}},\ILarge_{\mathrm{w}}$ by the rounded size.
    Recall that for each item $i \in \items$ we defined $w_{\SSizes}(i) = \min\{s \in \SSizes\mid s \geq w(i)\}$ and $h_{\SSizes}(i) = \min\{s \in \SSizes\mid s \geq h(i)\}$.
    We introduce for each rounded size $s \in \SSizes$ the sets
    $\ILarge_{\mathrm{h},s} := \{i \in \ILarge_\mathrm{h} \mid h_{\SSizes}(i) = s\}$ and $\ILarge_{\mathrm{w},s} := \{i \in \ILarge_\mathrm{w} \mid w_{\SSizes}(i) = s\}$.
    For each of these sets, we do a geometric grouping step as follows:
    Given a set $\ILarge_{\mathrm{h},s}$, we partition it even further into subsets $\ILarge_{\mathrm{h},s,k} := \{i \in \ILarge_{\mathrm{h},s} \mid w(i) \in (\frac{1}{2^{k+1}},\frac{1}{2^{k}}]\}$, for $k \in \mathbb{N}_0 \cap [0, \lfloor\log(\frac{1}{\delta})\rfloor]$ and define analogously $\ILarge_{\mathrm{w},s,k} := \{i \in \ILarge_{\mathrm{w},s} \mid h(i) \in (\frac{1}{2^{k+1}},\frac{1}{2^{k}}]\}$, for $k \in \mathbb{N}_0 \cap [0, \lfloor\log(\frac{1}{\delta})\rfloor]$. 
    For each of the sets $\ILarge_{\mathrm{h},s,k}$, we sort the items by width. 
    We iteratively use \cref{lem:linear-grouping} to round the widths of the items in $\ILarge_{\mathrm{h},s,k}$ and the heights in $\ILarge_{\mathrm{w},s,k}$ to sizes $\hat{\SSizes}_{\mathrm{h},s,k}$ and $\hat{\SSizes}_{\mathrm{w},s,k}$ with $|\hat{\SSizes}_{\mathrm{h},s,k}|, |\hat{\SSizes}_{\mathrm{w},s,k}| \in O(\frac{1}{\eps})$ sizes each. 
    Note that we only need to round if the corresponding set contains more than $\frac{1}{\eps}$ items.
    We define $\hat{\SSizes} = \SSizes \cup \big(\bigcup_{s,k} \hat{\SSizes}_{\mathrm{h},s,k}\big) \cup \big(\bigcup_{s,k} \hat{\SSizes}_{\mathrm{w},s,k}\big)$.
    It holds that $|\hat{\SSizes}| \in  O(|\SSizes| \frac{1}{\eps} \log(\frac{1}{\delta}))$, as $s \in \SSizes$ and $k \leq \lfloor\log(\frac{1}{\delta})\rfloor$.

    Applying the rounding, at most $O(\eps)|\ILarge_{\mathrm{h},s,k}|$ items are discarded from the set $ \ILarge_{\mathrm{h},s,k}$.
    Let $\ILarge_{\mathrm{h},s,k,\rem}$ denote the set of items discarded from the set $\ILarge_{\mathrm{h},s,k}$, and analogously, let $\ILarge_{\mathrm{w},s,k,\rem}$ denote the set of items discarded from the set $\ILarge_{\mathrm{w},s,k}$.
    
    Next, we bound the rounded area of the discarded items. Remember that for any $i \in \items$, we define $\area_{\hat{\SSizes}}(i) = h_{\hat{\SSizes}}(i)w_{\hat{\SSizes}}(i)$ and analogously $\area_{\hat{\SSizes}}(\items') = \sum_{i \in \items'} \area_{\hat{\SSizes}}(i)$ for any $\items' \subseteq \items$.
    Note that $\area_{\hat{\SSizes}}(\ILarge_{\mathrm{h},s,k,\rem}) \in O(\eps \area(\ILarge_{\mathrm{h},s,k}))$ as the widest items from $\ILarge_{\mathrm{h},s,k}$ have a width that is at most twice the width of the smallest items in $\ILarge_{\mathrm{h},s,k}$ while for the height it holds that $h_\SSizes(i) \in O(h(i))$.
    As a consequence, it holds that  
    \begin{align*}
        \sum_{s \in \SSizes}\sum_{k= 0}^{\lfloor\log(\nicefrac{1}{\delta})\rfloor} \big( \area_{\hat{\SSizes}}(\ILarge_{\mathrm{h},s,k,\rem}) + \area_{\hat{\SSizes}}(\ILarge_{\mathrm{w},s,k,\rem}) \big) 
        &\leq \sum_{s \in \SSizes} \sum_{k= 0}^{\lfloor\log(\nicefrac{1}{\delta})\rfloor} \big( O( \eps \area(\ILarge_{\mathrm{h},s,k})) + O(\eps \area(\ILarge_{\mathrm{w},s,k})) \big)\\
         &\leq O(\eps)\area(\ILarge_{\mathrm{h}}\cup\ILarge_{\mathrm{w}}).
    \end{align*} 
    
    Since one side of each large item is rounded within its size class 
$(2^{-(k+1)},2^{-k}]$ and the other side is rounded to a size in 
$\SSizes$, the former increases by a factor of at most $2$ and 
the latter by a constant factor by assumption; hence, 
$\area_{\hat{\SSizes}}(\items') \in O(\area(\items'))$ 
for every subset $\items' \subseteq \items$.
\end{proof}

\paragraph{Rounding vertical and horizontal items}
We will use geometric grouping to round horizontal and vertical items and define the following generalization of the lemma for geometric rounding.
Let $\Heights := \{h(i) \mid i \in \IVer\}$ and $\Widths := \{w(i) \mid i \in \IHor\}$.

\begin{lemma}[Fractional Geometric Grouping]
\label{lem:fractional-geometric-grouping}
    Let $\sigma: \items \to [m] \times [0,1)$ be a (fractional) packing of all items into $m$ bins. 
    For any subset $R \subseteq \IVer$ or $R \subseteq \IHor$, there exist subsets $\SSizes \subseteq \Heights$ (or $\SSizes\subseteq \Widths$, respectively) with $|\SSizes| \in O(\frac{1}{\eps} \log(\frac{1}{\delta}))$ such that for any set $R' \subseteq R$ it holds that $\area_{\SSizes}(R') \in O(\area(R'))$, a fractional set $\items_{\rem} \subset R$ with $\area_{\SSizes} (\items_{\rem}) \in O(\eps \area(R))$ and a fractional packing $\hat{\sigma}: \items\setminus \items_{\rem} \to [m] \times [0,1)$, where all heights (widths) of items in $R$ can simultaneously be rounded up to sizes in $\SSizes$ without destroying feasibility.
\end{lemma}

\begin{proof}
    Assume w.l.o.g.\ $R \subseteq \IVer$. The case $R \subseteq \IHor$ follows analogously by exchanging widths and heights.
    We round the heights of the items using geometric grouping.
    We partition $R$ into sets $R_k := \{i \in R \mid \frac{1}{2^{k+1}} < h(i) \leq \frac{1}{2^k}\}$.
    Note that for each non-empty set $R_k$ it holds that $\frac{1}{2^{k}}\geq \delta$, and hence $0 \leq k \leq \log(\frac{1}{\delta})$, and because $k$ is a natural number $k \leq \lfloor\log(\frac{1}{\delta})\rfloor$.

    For each $k\leq\log(\frac1\delta)$, index the set
    $R_k=\{i_1,\ldots,i_{|R_k|}\}$ such that $h(i_1)\ge h(i_2)\ge \cdots \ge h(i_{|R_k|})$, where ties are broken arbitrarily.
    For each $q\in[|R_k|]$, define the cumulative width
    $w_k(i_q)=\sum_{s=1}^{q} w(i_s)$.
    We partition $R_k$ into $\frac1\eps$ groups by setting, for each
    $j\in[\frac1\eps]$,
    \[
        R_{k,j}
        =
        \left\{
        i_q\in R_k \mid
        (j-1)\eps \cdot w(R_k)
        <
        w_k(i_q)
        \le
        j\eps \cdot w(R_k)
        \right\}.
    \]
    By construction, $w(R_{k,1})\le \eps \cdot w(R_k)$, because no item can cross the left boundary of the first interval.
    We define $h_{k,j} = \max \{h(i)\mid i \in R_{k,j}\}$ and $\SSizes = \{ h_{k,j} \mid k \in  \{0,\dots,\lfloor\log(\frac1\delta) \rfloor\}, j\in[\frac1\eps], R_{k,j} \not = \emptyset\}$. 
    Note that $|\SSizes| \leq O(\frac{1}{\eps} \log(\frac{1}{\delta} ))$.
    
    We now define a fractional packing $\hat{\sigma}$ for the rounded items.
    To obtain groups of exact width $\eps w(R_k)$, 
    for each $k$, we split the ordered sequence of items in $R_k$ at the
    positions $j\eps w(R_k)$, for $j\in[\frac1\eps]$.
    This yields fractional groups
    $R'_{k,1},\ldots,R'_{k,\nicefrac1\eps}$, where $R'_{k,j}$ consists of
    the fractional item parts between
    $(j-1)\eps w(R_k)$ and $j\eps w(R_k)$ in the ordering.
    
    The item parts in $R'_{k,1}$ are collected in the set $\items_{\rem}$, i.e., we define $\items_{\rem} = \bigcup_{k=0}^{\lfloor \log(1/\delta)\rfloor} R'_{k,1}$.
    For each $j>1$, the rounded item parts in $R'_{k,j}$ are packed
    fractionally in the positions occupied by the item parts of
    $R'_{k,j-1}$ in the original packing.
    This is feasible because the items were ordered by non-increasing height.
    
    Indeed, for every $i\in R'_{k,j}$ with $j>1$, the rounded height of $i$ is
    $h_{\SSizes}(i)=h_{k,j}$.
    Moreover, every item part in $R'_{k,j-1}$ has height at least
    $h_{k,j}$, by the ordering of the items. Hence, every rounded item
    part from $R'_{k,j}$ fits into the position of an item part from
    $R'_{k,j-1}$.
    
    Next, we bound the area of the discarded items $\items_{\rem} = \bigcup_{k=0}^{\lfloor \log(1/\delta)\rfloor}R'_{k,1}$.
    Since all items in $R_k$ have heights in
    $(2^{-(k+1)},2^{-k}]$, their heights differ by at most a factor of two.
    Together with
    $w(R'_{k,1}) \le \eps w(R_k)$,
    this implies $\area_{\SSizes}(R'_{k,1}) \le 2\eps\,\area(R_k)$.
    As a consequence, $\area_{\SSizes}(\items_{\rem}) \in O( \eps \area(R))$.

    Since for each item $i \in R_k$ we have 
$h_{\SSizes}(i) \leq 2^{-k} < 2h(i)$ and its width 
remains unchanged, summing over the items of any subset 
$R' \subseteq R$ yields 
$\area_{\SSizes}(R') \leq 2\area(R')$.
\end{proof}

Having established rounding procedures for large, vertical, and horizontal items, we can now prove \cref{DBP1:lem:rounding-item-sizes}. The statement follows by combining \cref{lem:rounding-large-items} with two applications of \cref{lem:fractional-geometric-grouping}, one for the vertical items and one for the horizontal items.

\begin{proof}[Proof of \cref{DBP1:lem:rounding-item-sizes}]    
By \cref{obs:LargerSetOfSizes}, $\sigma$ is also 
$(\SSizes \cup \Sizes)$-half-compliant; hence, we replace $\SSizes$ by $\SSizes \cup \Sizes$. 
For every size $x \geq \delta$, rounding to $\Sizes$ gives a value 
strictly smaller than $(1+\eps)x$ (see the proof of 
\cref{lem:Z-height-compliant}). 
As both sides of a large item are at least $\delta$, it follows that
$w_{\SSizes}(i) < (1+\eps)w(i)$ and
$h_{\SSizes}(i) < (1+\eps)h(i)$ for each $i \in \ILarge$,
as required by \cref{lem:rounding-large-items}.
    
    As the packing is $ \SSizes$-half-compliant, at the same time, one side of each item $i \in \ILarge$ can be rounded up to the next larger value in $\SSizes$ without destroying feasibility.  
    We partition the large items into two sets: the set $\ILarge_{\mathrm{h}}$ of items whose height can be rounded up to the next larger size in $\SSizes$, and the set $\ILarge_{\mathrm{w}} := \ILarge \setminus \ILarge_{\mathrm{h}}$ of items whose width, but not height, can be rounded up to the next larger value in $\SSizes$.
    
    By \cref{lem:rounding-large-items}, there exists a set of sizes
    $\SSizes_{\ILarge}\subseteq \SSizes\cup\ISizes$ with
    $|\SSizes_{\ILarge}|
    \in
    O(|\SSizes|\frac1\eps\log\frac1\delta)$, a set of items $\items_{\rem,\ILarge}$
    with $\area_{\SSizes_{\ILarge}}(\items_{\rem,\ILarge}) \in O(\eps \area(\ILarge))$ and a packing
    $\sigma_1: \items \setminus \items_{\rem,\ILarge} \to [m]\times [0,1)$ in which all widths and heights of items in $\ILarge$ can be rounded up to sizes in $\SSizes_{\ILarge}$ while staying feasible. Consider the packing $\sigma_{1,\SSizes_{\ILarge}}:\items_{\SSizes_{\ILarge}} \setminus \items_{\rem,\ILarge} \to [m]\times [0,1)$, where $\items_{\SSizes_{\ILarge}}$ denotes the set of items where all items from $\ILarge$ have been replaced by the rounded counterparts, and $\sigma_{1,\SSizes_{\ILarge}}$ maps to the same positions as $\sigma(i)$.
 
    Next, we apply \cref{lem:fractional-geometric-grouping} to
    $R=\IVer$ and $\sigma_{1,\SSizes_{\ILarge}}$. 
    This yields a set of heights
    $\SSizes_{\IVer}\subseteq\Heights\subseteq\ISizes$ with
    $|\SSizes_{\IVer}|
    \in
    O(\frac1\eps\log\frac1\delta)$, a set $\items_{\rem,\IVer} \subseteq \IVer$ with $\area_{\SSizes_{\IVer}}(\items_{\rem,\IVer}) \in O(\eps \area(\IVer))$,
    and a fractional packing $\sigma_2: \items_{\SSizes_{\ILarge}}\setminus (\items_{\rem,\IVer} \cup \items_{\rem,\ILarge})\to [m] \times [0,1)$ in which the heights of all items in
    $\IVer$ can be rounded up to sizes in $\SSizes_{\IVer}$.
    Similarly, define $\items_{\SSizes_{\ILarge}, \SSizes_{\IVer}}$ as the set of items where each item from $\ILarge$ and $\IVer$ is replaced with the rounded counterpart. Further, let $\sigma_{2,\SSizes_{\ILarge}, \SSizes_{\IVer}}: \items_{\SSizes_{\ILarge}, \SSizes_{\IVer}}\setminus (\items_{\rem,\IVer} \cup \items_{\rem,\ILarge})\to [m] \times [0,1)$ denote the corresponding packing generated from $\sigma_2$. 
    Analogously, applying \cref{lem:fractional-geometric-grouping} to
    $R=\IHor$ and $\sigma_{2,\SSizes_{\ILarge}, \SSizes_{\IVer}}$ yields a set of widths
    $\SSizes_{\IHor}\subseteq\Widths\subseteq\ISizes$ with
    $|\SSizes_{\IHor}|
    \in
    O(\frac1\eps\log\frac1\delta)$,
    a set $\items_{\rem,\IHor} \subseteq \IHor$ with $\area_{\SSizes_{\IHor}}(\items_{\rem,\IHor}) \in O(\eps \area(\IHor))$,
    and a fractional packing $\sigma_3: \items_{\SSizes_{\ILarge}, \SSizes_{\IVer}}\setminus (\items_{\rem,\IHor} \cup \items_{\rem,\IVer} \cup \items_{\rem,\ILarge})\to [m] \times [0,1)$ in which the width of all items in
    $\IHor$ can be rounded up to sizes in $\SSizes_{\IHor}$ simultaneously, while staying feasible.

    Define $\items_{\rem} := \items_{\rem,\IHor} \cup \items_{\rem,\IVer} \cup \items_{\rem,\ILarge}$.
    Using $\sigma_3$, we can create a packing $\hat{\sigma}: \items \setminus \items_{\rem} \to [m] \times [0,1)$
    that is $\hat{\SSizes}$-compliant,
    for
    $\hat{\SSizes}
    =
    (\SSizes_\ILarge, \SSizes_{\IVer}, \SSizes_{\IHor})$
    by using the original items instead of the rounded items in $\ILarge \cup \IVer$. 
    The total area of the items in $\items_{\rem}$ is bounded by
    $
    \area_{\hat{\SSizes}}(\items_{\rem}) \in O(\eps (\area(\ILarge)+\area(\IVer) +\area(\IHor)))=O(\eps\area(\items))$.
\end{proof}

We have now established that every $\SSizes$-half-compliant packing admits a fractional $\hat{\SSizes}$-compliant packing using only a bounded number of rounded sizes. 
In the next subsection, we show that the packing in each bin can be transformed to have 
a bin layout.

%
%
%

\subsubsection{Transformation into bin layout}

The main result of this subsection is the following lemma, which states that each $\SSizes$-compliant packing into a single bin can be transformed into a $(k,\SSizes)$-layout that packs all items except for a set of items with total area in $O(\eps)$.
Note that a $(k,\SSizes)$-layout does not contain medium items.
As a consequence, for the remainder of this section, we assume that the considered set of items does not contain medium items.

\begin{restatable}{lemma}{lmaBinLayout}
\label{lem:create-layout}
    Let $\SSizes = (\SSizes_{\ILarge},\SSizes_{\IVer},\SSizes_{\IHor})$ and $\sigma: \items \to \{\bin\} \times [0,1) $ be a (fractional) $\SSizes$-compliant packing with $\items \cap \IMed= \emptyset$. 
    There exists a fractional subset $\items_{\rem} \subseteq \items$ with $\area_{\SSizes}(\items_\rem) \in O(\eps)$, and
    a fractional packing $\hat{\sigma}: \items\setminus \items_{\rem} \to \{\bin\} \times [0,1)$ that has a $(|\SSizes_{\IVer}| + |\SSizes_{\IHor}| +\frac{1}{\eps\delta},\SSizes)$-layout.
\end{restatable}

This lemma is proven in several steps. 
First, the vertical and small items are separated from the large and horizontal items by a profile (see \cref{def:profile-alt}) that only has a constant number of steps (see \cref{lem:separate_ver_small_from_large_hor}). 
Afterward, we introduce a constant number of containers for small and vertical items (\cref{lem:chains-for-vertical-items}); 
then we reduce the quantity of different starting points for horizontal and large items to a constant number (\cref{lem:bound-on-starting-point-possibilities}); 
and finally, we introduce a constant number of containers for horizontal items (\cref{lem:bound-on-number-of-starting-points}). 
Note that similar restructuring techniques have been used in \cite{DBLP:journals/algorithmica/DeppertJKRT23} for Demand Strip Packing.
However, as Demand Strip Packing allows the height of the packing to increase, we modify these techniques to fit our requirements. 
Notably, we reduce the number of containers for small and vertical items by a factor of at least $1/\eps$, compared to the approach in \cite{DBLP:journals/algorithmica/DeppertJKRT23}.

\paragraph{Profile to separate large and horizontal from vertical and small items}
We aim to repack vertical and small items independently from horizontal and large items.
The first step is to introduce a profile $P$ that has only a constant number of steps and separates vertical and small items from large and horizontal items.
To achieve this, a (fractional) subset of the items has to be removed.

We consider a type of profile that is generated by the packing of a subset of items:
Given a (fractional) $\SSizes$-compliant packing $\sigma: \items \to [m]\times[0,1)$, a bin $\bin \in [m]$ and a subset of items $\items' \subseteq \items$, we define  
$P_{\sigma,\bin,\SSizes}^{\items'}: [0,1) \to [0,1], x \mapsto h_{\SSizes}(\{i \in \items' \mid x_{\sigma}(i)\leq x < x_{\sigma}(i) + w_{\SSizes}(i)\})$, where $h_{\SSizes}(\items'') = \sum_{i \in \items''} h_{\SSizes}(i)$ for any $\items'' \subseteq \items$.
Observe that $P_{\sigma,\bin,\SSizes}^{\items'}$ indeed defines a profile with at most $2|\items'_{\sigma,\bin}|+1$ steps.

Given an interval $[a,b)$ and a profile $P$, we say $P$ varies more than $y$ in the interval $[a,b)$, if $\max_{x \in [a,b)} P(x) - \min_{x \in [a,b)} P(x) > y$.
  
\begin{lemma}
\label{lem:separate_ver_small_from_large_hor}
    Let $\sigma: \items \to  \{\bin\} \times [0,1)$ be a (fractional) $\SSizes$-compliant packing of (fractional) items $\items$.
    There exists a set $\items_{\rem} \subseteq \items$ of fractional items with $\area_{\SSizes}(\items_{\rem}) \in O(\eps)$, a profile $P$ with $\mathcal{X}_P \subseteq \{j \eps^2 \delta \mid j \in \mathbb{N}_0, \ j \leq \frac{1}{\eps^2\delta}\}$, and $|\mathcal{X}_P|\in O(\frac{1}{\eps\delta})$ such that for each $x \in [0,1)$ it holds that $P(x) \in (\eps \mathbb{Z} \cap [0,1])\cup \SSizes_{\ILarge}^{\oplus\nicefrac{1}{\eps}}$, $P(x) \geq P_{\sigma,\bin,\SSizes}^{(\ILarge \cup \IHor)\setminus \items_{\rem}}(x)$, and $1-P(x) \geq P_{\sigma,\bin,\SSizes}^{(\IVer \cup \ISmall)\setminus \items_{\rem}}(x)$.
\end{lemma}

\begin{proof}
    We construct the separating profile in two stages. 
    First, we remove a small area of large and horizontal items. 
    This creates enough slack to define a profile that separates the remaining large and horizontal items from the vertical and small items. 
    Second, we will remove a small area of vertical and small items in order to move the breakpoints of this profile to multiples of~$\eps^2\delta$.
    
    We start with the first stage. 
    Let $\mathcal{R}$ be the set returned by \cref{alg:remove-item-set-small} on input
    $\bin,\sigma,\,
    (\ILarge\cup\IHor)\cap \items_{h\le \eps},\,
    2\eps$.
    Thus, $\mathcal{R}$ consists only of items in $\ILarge\cup\IHor$ of height at most~$\eps$.
    By \cref{lem:algorithm-to-remove-flat-items},
    $\area(\mathcal{R})\le 6\eps$,
    and for every $x\in[0,1)$ either
    $h(\mathcal{R}(x))\ge 2\eps$
    or
    $\bigl((\ILarge\cup\IHor)\cap\items_{h\le\eps}\bigr)(x)\setminus\mathcal{R}
    =
    \emptyset$.
    In the following, we define $\items_{\mathrm{flat}} =(\ILarge\cup\IHor)\cap\items_{h\le\eps}\setminus\mathcal{R}$.

    Consider the profile $\hat{P} =P_{\sigma,\bin,\SSizes}^{(\ILarge \cup \IHor)\setminus \mathcal{R}}$ with $\mathcal{X}_{\hat P}=(x_1,\ldots,x_{|\mathcal{X}_{\hat P}|})$.
    In the following, we construct a subset $\hat{\mathcal{X}} \subseteq \mathcal{X}_{\hat{P}}$ that captures the relevant changes of the profile $\hat{P}$. 
    The set $\hat{\mathcal{X}}$ will have the following three properties:
    first, $|\hat{\mathcal{X}}| \in O(\frac{1}{\eps\delta})$, 
    second, for each consecutive pair of values $a, b\in \hat{\mathcal{X}}$ it holds that 
    \[\max_{x \in [a, b)} \hat{P}(x) - \min_{x \in [a, b)} \hat{P}(x) \leq \eps,\]
    and third, for each consecutive pair of values $a, b\in \hat{\mathcal{X}}$ with $\items_{\mathrm{flat}}(a) = \emptyset$, it holds that $\hat P(x) = \hat P(x')$ for each pair $x,x' \in [a, b)$. 
    
    First, we construct a set $\hat{\mathcal{X}}_1$ satisfying the second property.
    Since every item in $\ILarge\cup\IHor$ has width at least $\delta$ and the total area in the bin is at most~$1$, we have
    $h(\ILarge\cup\IHor)\le\frac{1}{\delta}$.
    Moreover, the profile $\hat P$ changes only when an item starts or ends.
    Hence,
    $\sum_{i=1}^{|\mathcal{X}_{\hat P}|} |\hat P(x_i)-\hat P(x_{i+1})| \le \frac{2}{\delta}$.
    Therefore, we can greedily select a subset
    $\hat{\mathcal{X}}_1\subseteq\mathcal{X}_{\hat P}$
    of size
    $O(\frac1{\eps\delta})$
    such that between every two consecutive values
    $a,b\in\hat{\mathcal{X}}_1$
    the accumulated change of the profile is at most~$\eps$.
    Consequently,
    $\max_{x\in[a,b)}\hat P(x) - \min_{x\in[a,b)}\hat P(x) \leq \eps$.
    Clearly, adding further values to $\hat{\mathcal{X}}_1$ preserves this property.

    Next, we construct two sets $\hat{\mathcal{X}}_2$ and $\hat{\mathcal{X}}_3$  that together ensure the third property.
    Consider the inclusion-maximal intervals
    $[a,b)\subseteq[0,1)$ satisfying
    $\items_{\mathrm{flat}}(x)
    \neq\emptyset$
    for every $x\in[a,b)$.
    Each such interval starts either at the left boundary of the bin or at the
    start of an item in $\items_{\mathrm{flat}}$, and ends either at the right boundary of the bin or at
    the end of an item in $\items_{\mathrm{flat}}$.
    Since every flat item has a width of at least~$\delta$, there are only
    $O(\frac1\delta)$ such intervals.
    We define $\hat{\mathcal{X}}_2$ as the set containing the start and end
    points of all these intervals.
    Consequently,
    $|\hat{\mathcal{X}}_2|\in O(\frac1\delta)$.
    
    Inside an inclusion-maximal interval containing no remaining flat item, the
    profile $\hat P$ can only change when a large item of height greater than
    $\eps$ starts or ends.
    Therefore, we define
    $\hat{\mathcal{X}}_3
    =
    \{x_\sigma(i),\,x_\sigma(i)+w_{\SSizes_{\ILarge}}(i)
    \mid
    i\in\ILarge\cap\items_{h>\eps}\}$.
    Since every such item has area at least $\eps\delta$ and the total area of
    the bin is at most~$1$, there are only
    $O(\frac1{\eps\delta})$ such items.
    Hence,
    $|\hat{\mathcal{X}}_3|
    \in
    O(\frac1{\eps\delta})$.

    We define
    $\hat{\mathcal{X}}
    =
    \hat{\mathcal{X}}_1
    \cup
    \hat{\mathcal{X}}_2
    \cup
    \hat{\mathcal{X}}_3 \cup \{1\}$.
    Since
    $|\hat{\mathcal{X}}_1|,
    |\hat{\mathcal{X}}_2|,
    |\hat{\mathcal{X}}_3|
    \in O(\frac{1}{\eps\delta})$,
    it follows that
    $|\hat{\mathcal{X}}|
    \in O(\frac{1}{\eps\delta})$.
    Furthermore, adding values to $\hat{\mathcal{X}}_1$ cannot increase the variation of $\hat P$ between consecutive values.
    Hence, the second property also holds for $\hat{\mathcal{X}}$.
    Finally, by the construction of $\hat{\mathcal{X}}_2$ and $\hat{\mathcal{X}}_3$, the third property holds for $\hat{\mathcal{X}}$.

    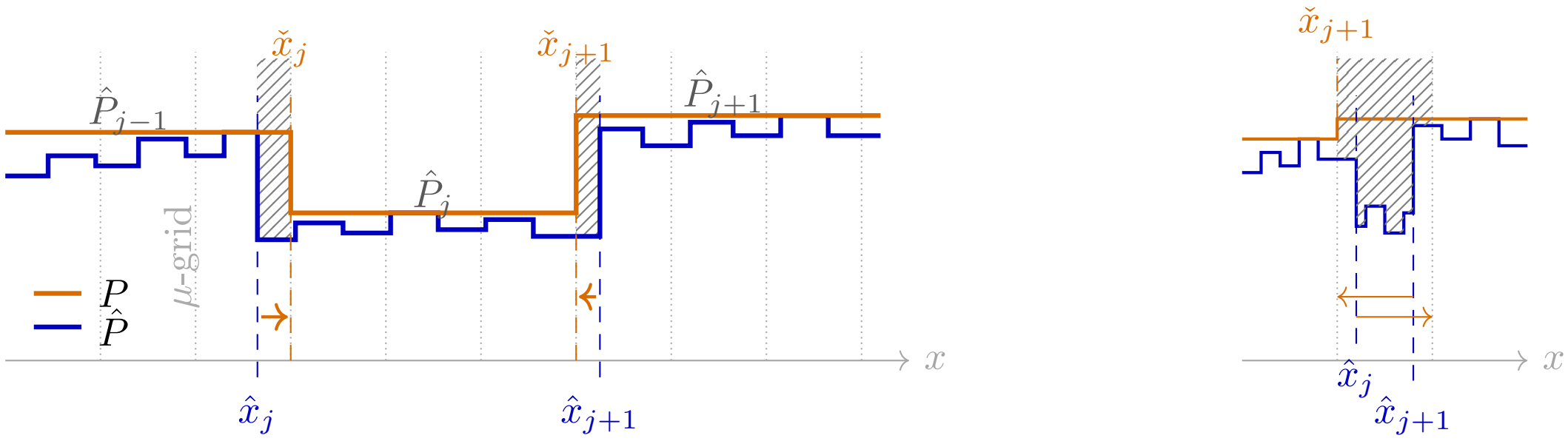
\begin{figure}[ht]
        \input{figures/profile_separation}
        \caption{
        Illustration of the construction of the separating profile $P$
        (orange) from the original profile $\hat P$ (blue).
        The breakpoints $\hat x_j$ and $\hat x_{j+1}$ are shifted
        to multiples of $\mu=\eps^2\delta$, extending the intervals with larger
        profile values.
        The hatched regions indicate where fractions of vertical
        and small items are removed.
        On the left, the shifted breakpoints preserve their order.
        On the right, they cross, and the breakpoint corresponding
        to the smaller profile value is discarded.
        }
        \label{fig:profile_separation}
    \end{figure}
        
    In the next step, we remove a small set of vertical and small items in order
    to round the positions in $\hat{\mathcal{X}}$ to multiples of~$\eps^2\delta$.
    Let
    $\hat{\mathcal{X}}=\{\hat x_1,\ldots,\hat x_t\}$,
    where $0=\hat x_1<\cdots<\hat x_t=1$.
    For each $j\in[t-1]$, define
    $\hat P_j
    =
    \max_{x\in[\hat x_j,\hat x_{j+1})}\hat P(x)$.
    For every $j\in\{2,\ldots,t-1\}$, define
    \[
        \check x_j=
        \begin{cases}
            \lceil\hat x_j\rceil_{\eps^2\delta},
            &
            \text{if }
            \hat P_{j-1}\ge \hat P_j,
            \\[1ex]
            \lfloor\hat x_j\rfloor_{\eps^2\delta},
            &
            \text{otherwise,}
        \end{cases}
    \]
    where $\lfloor x\rfloor_{\eps^2\delta}$ and $\lceil x\rceil_{\eps^2\delta}$ denote the largest and
    smallest multiples of ${\eps^2\delta}$ not exceeding and not smaller than $x$,
    respectively.
    For each $j\in\{2,\ldots,t-1\}$, we remove all fractions of vertical and small items
    that intersect the interval between $\hat x_j$ and $\check x_j$ (see \cref{fig:profile_separation}).
    Since there are $t-2\in O(\frac1{\eps\delta})$ such intervals, each with
    width at most~${\eps^2\delta}$, the
    total area of the removed fractional items is bounded by
    $O(\frac{{\eps^2\delta}}{\eps\delta})=O(\eps)$.
    We denote the removed set by
    $\items_{\mathrm{rem},v}\subseteq\IVer\cup\ISmall$ and define $\items_{\rem} = \items_{\mathrm{rem},v} \cup \mathcal{R}$.
    Note that $\area_{\SSizes}(\items_{\rem}) \in O(\eps)$.
    Observe that by definition of $\check{x}$ it can happen that $\check{x}_j\geq\check{x}_{j+1}$ (see \cref{fig:profile_separation}, right). 
    In this case, in the profile, we discard the point with the smaller profile value, i.e., if $\hat P_j \leq \hat P_{j+1}$ we discard $\check{x}_j$; otherwise, we discard $\check{x}_{j+1}$.
    
    Next, we use the values $0=\check{x}_1,\check{x}_2, \dots, \check{x}_{t-1}, \check{x}_{t}=1$ to define the profile $P$.
    On intervals containing flat items, we round the profile up to the next multiple of $\eps$; otherwise, we keep its exact value.
    For each $j \in \{1,\dots,t-1\}$ and each $x \in [\check{x}_j,\check{x}_{j+1})$ we define 
    \begin{align*}
        P(x) = 
        \begin{cases}
            \hat P_j, 
            & \text{ if } \items_{\mathrm{flat}}(\hat{x}_j) = \emptyset, \\
            \big\lceil \hat P_j \big\rceil_{\eps}, 
            & \text{ otherwise.}
        \end{cases}
    \end{align*}

    Next, we prove that the profile $P$ fulfills the conditions from the lemma. 
    It holds that $\mathcal{X}_P = \{\check{x}_1, \dots, \check{x}_{t-1}\}$ and hence $|\mathcal{X}_P| \in O(\frac{1}{\eps\delta})$.
    Further, each value $P(x)$ is either a multiple of $\eps$ or the sum of at most $\frac{1}{\eps}$ rounded heights of large items. 
    Therefore, $P(x) \in (\eps \mathbb{Z} \cap [0,1])\cup \SSizes_{\ILarge}^{\oplus\nicefrac{1}{\eps}}$ for each $x \in [0,1)$. 
    To see that the profile fulfills the property
    $P(x) \geq P_{\sigma,\bin,\SSizes}^{(\ILarge \cup \IHor)\setminus \items_{\rem}}(x)$, note that for each integer $j < t$ and each position $x \in [\hat{x}_j, \hat{x}_{j+1}) \cap [\check{x}_j, \check{x}_{j+1})$ it holds that $P(x) \geq \hat{P}_j \geq P_{\sigma,\bin,\SSizes}^{(\ILarge \cup \IHor)\setminus \items_{\rem}}(x)$.
    For each $x \in [\hat{x}_j, \hat{x}_{j+1}) \setminus [\check{x}_j, 1)$ it holds that $P(x) \geq \hat{P}_{j-1} \geq \hat{P}_{j}  \geq P_{\sigma,\bin,\SSizes}^{(\ILarge \cup \IHor)\setminus \items_{\rem}}(x)$.
    For each $x \in [\hat{x}_j, \hat{x}_{j+1}) \setminus [0,\check{x}_{j+1})$ it holds that $P(x)  \geq \hat{P}_{j+1} \geq \hat{P}_{j} \geq P_{\sigma,\bin,\SSizes}^{(\ILarge \cup \IHor)\setminus \items_{\rem}}(x)$.
    Combining these statements, for all $x \in [0,1)$ it holds that $P(x) \geq P_{\sigma,\bin,\SSizes}^{(\ILarge \cup \IHor)\setminus \items_{\rem}}(x)$.
    It remains to prove that for all $x \in [0,1)$ it holds that $1-P(x) \geq P_{\sigma,\bin,\SSizes}^{(\IVer \cup \ISmall)\setminus \items_{\rem}}(x)$.
    Note that if $x \in [\hat{x}_j,\check{x}_j]$ or $x \in [\check{x}_j,\hat{x}_j]$, this claim is trivially true, as these intervals do not contain small or vertical items.
    Therefore, let us focus on the case that $x \in [\hat{x}_j, \hat{x}_{j+1}) \cap [\check{x}_j, \check{x}_{j+1})$. 
    In this case, it either holds that $P(x) = \hat{P}_j$ or $P(x) = \lceil \hat{P}_j \rceil_{\eps}$. If $P(x) = \hat{P}_j$, then it holds that the interval $[\hat{x}_j, \hat{x}_{j+1})$ does not contain items in $\items_{\mathrm{flat}}$. Therefore, $P(x) = \hat{P}(x)$ and $1-P(x) = 1 -\hat{P}(x) \geq P_{\sigma,\bin,\SSizes}^{(\IVer \cup \ISmall)\setminus \items_{\rem}}(x)$, as the packing is $\SSizes$-compliant. 
    Otherwise, $P(x)=\lceil \hat P_j\rceil_\eps$.
    Since $\lceil \hat P_j\rceil_\eps\le \hat P_j+\eps$, we obtain
    $P(x)\le \hat P(x)+2\eps$.
    On the other hand, in this case the interval contains a remaining flat item.
    By \cref{lem:algorithm-to-remove-flat-items}, this implies that
    $h(\mathcal{R}(x))\ge 2\eps$ at the corresponding point before the removal.
    The removal of $\mathcal{R}$ therefore creates slack of at least $2\eps$ at
    this point. 
    Hence,
    $P_{\sigma,\bin,\SSizes}^{(\IVer\cup\ISmall)\setminus\items_{\rem}}(x)
    \le
    1-\hat P(x)-2\eps$.
    Together with $P(x)\le \hat P(x)+2\eps$, this yields
    $1-P(x)
    \ge
    P_{\sigma,\bin,\SSizes}^{(\IVer\cup\ISmall)\setminus\items_{\rem}}(x)$.
\end{proof}

\paragraph{Containers for vertical items}

To prove the following lemma, we need the concept of configurations.
Configurations of vertical (resp.\ horizontal) items describe multisets of item sizes 
that can be placed above each other (resp.\ next to each other) in a bin.
Let $\SSizes$ be a finite set of rounded sizes.
A \emph{configuration} for $\SSizes$ is a multiset
$C : \SSizes \to \mathbb{N}_{\ge 0}$.
We denote by $|C| := \sum_{s\in \SSizes} C(s)$
the number of items in the configuration, and define the
\emph{size} of $C$ as
$\size(C) := \sum_{s\in \SSizes} s C(s)$.
Note that in the context of this paper, only configurations with size at most $1$ are relevant.
Furthermore, since we assume that $\min_{s\in \SSizes} s \ge \delta$, configurations typically contain at most $\frac{1}{\delta}$ items.
Let $\mathcal{C}(\SSizes)$ denote the set of all configurations for $\SSizes$ with $\size(C)\le 1$, 
and let $\mathcal{C}(\SSizes,\varsigma)$ denote the set of all configurations with $\size(C)\le \varsigma$. 

The next step is, given a (fractional) packing 
$\sigma: \items_\bin \to \{\bin\} \times  [0,1)$ of (fractional) items $\items_\bin$,
to structure the vertical items $\IVer_\bin = \items_\bin \cap \IVer$ contained in $\bin$, such that they are organized in a small number of containers.
Let $P$ be a profile that separates vertical and small items from horizontal and large items in $\bin$ such that $P(x) \geq P_{\sigma,\bin,\SSizes}^{(\ILarge\cup \IHor)\cap \items_\bin}(x)$ and $1-P(x) \geq P_{\sigma,\bin,\SSizes}^{(\IVer\cup \ISmall)\cap \items_\bin}(x)$.
In the following, we describe a polytope that depends on $P$ and whose feasible solutions assign items from $\IVer_\bin$ to configurations that fit above the profile $P$.
Let $\mathcal{X}_P = \{x_1,\dots, x_{|\mathcal{X}_P|}\}$ be the steps of $P$ as defined in \cref{def:profile-alt}, i.e., the set of $x$-positions where the profile $P$ changes, ordered such that $x_\ell < x_{\ell+1}$, and define $x_{|\mathcal{X}_P|+1} = 1$.
Recall that $x_1 = 0$.
For each $\ell \in \{1,\dots,|\mathcal{X}_P|\}$ and each configuration $C \in \mathcal{C}$, we introduce a variable $X_{\ell,C}$ to denote the total width of configuration $C$ in the interval $[x_\ell,x_{\ell+1})$. 
For each $s \in \SSizes$, let $w(s)$ denote the total width of items $i \in \IVer_\bin$ that have height $h_{\SSizes}(i) = s$.
We define the polytope $\mathcal{P}_{\mathrm{ver}}(P,\IVer_\bin,\SSizes)$ by the following system of linear constraints.
\begin{subequations}
\begin{align}
        \sum_{C \in \mathcal{C}(\SSizes_{\IVer},1-P(x_{\ell}))} X_{\ell,C} 
        & \leq x_{\ell+1}-x_{\ell},
        && \forall \ell \in \{1, \dots, |\mathcal{X}_P|\}, \label{eq:conf-LP-ver-1} \\
        \sum_{\ell = 1}^{|\mathcal{X}_P|} \ \sum_{C \in \mathcal{C}(\SSizes_{\IVer},1-P(x_{\ell}))} C(s) X_{\ell,C} & = w(s),
        && \forall s \in \SSizes_{\IVer}, \label{eq:conf-LP-ver-2} \\
        X_{\ell,C} &\geq 0, && \forall \ell \in \{1,\dots, |\mathcal{X}_P|\}, C \in \mathcal{C}(\SSizes_{\IVer},1-P(x_{\ell})).
\end{align}
\end{subequations}
Each constraint in \eqref{eq:conf-LP-ver-1} ensures that the total width of configurations in the interval $[x_\ell,x_{\ell+1})$ does not exceed the width of the interval, while the constraints \eqref{eq:conf-LP-ver-2} ensure that all configurations combined reserve a total width of $w(s)$ for items with height $s \in \SSizes$.

\begin{lemma}
\label{lem:chains-for-vertical-items}

    Let $\sigma: \items \to \{\bin\} \times [0,1) $ be a (fractional) $\SSizes$-compliant packing and let $P$ be a profile with $1-P(x) \geq P_{\sigma,\bin}^{\IVer \cup \ISmall}(x)$. 

    There exists a set $\mathcal{K}_{\IVer}$ of vertical and a set $\mathcal{K}_{\ISmall}$ of small containers with 
    $|\mathcal{K}_{\IVer}| \in O(\frac{(|\mathcal{X}_P|+ |\SSizes_{\IVer}|)}{\delta})$,  $h(\mathcal{K}_{\IVer}) \in O(|\mathcal{X}_P|+ |\SSizes_{\IVer}|)$,  $\area(\mathcal{K}_{\ISmall}) \geq \area(\items \cap \ISmall)$, $w(\mathcal{K}_{\ISmall}) \leq 1$ and $|\mathcal{K}_{\ISmall}| \in O(|\mathcal{X}_P|+ |\SSizes_{\IVer}|)$.
    Further, there exists a packing $\hat{\sigma}: \mathcal{K}_{\IVer} \cup \mathcal{K}_{\ISmall} \ \to \{\bin\} \times [0,1)$ with $1-P(x) \geq P_{\hat{\sigma},\bin}^{\mathcal{K}_{\IVer} \cup \mathcal{K}_{\ISmall}}(x)$ and a feasible fractional assignment from vertical items to containers.
\end{lemma}
\begin{proof}   
    Let $\IVer_\bin$ denote the set of vertical items that are (fractionally) contained in the bin $\bin$. 
    We show that $\mathcal{P}_{\mathrm{ver}}(P,\IVer_\bin,\SSizes_{\IVer})$ has at least one feasible solution. 
    It can be constructed from the packing $\sigma$ as follows. 
    Partition the packing into vertical slices at the left and right borders of items in $\IVer$ as well as the steps of the profile $\mathcal{X}_P$. 
    The fractional part of vertical items in each vertical slice defines a configuration, and the slice's width is the corresponding width of the configuration. 
    Summing the widths of all slices creating the same configuration $C$ in the interval $[x_\ell,x_{\ell+1})$ defines the value for the variable $X_{\ell,C}$.
    
    In a basic feasible solution to $\mathcal{P}_{\mathrm{ver}}(P,\IVer_\bin,\SSizes_{\IVer})$, the number of non-zero components is bounded by $|\SSizes_{\IVer}|+|\mathcal{X}_P|$.
    We assign an $x$-position, denoted as  $x(X_{\ell,C})$, 
    to each variable with $X_{\ell,C} > 0$:
    For each $\ell \in \{1,\dots,|\mathcal{X}_P|\}$, we order the variables with $X_{\ell,C} > 0$ arbitrarily and set the $x$-position of the first variable to $x_\ell$, while the residual variables add the value of the previous variables to $x_{\ell}$.
    For each configuration with $X_{\ell,C} > 0$ and each $s \in \SSizes_{\IVer}$, create $C(s)$ containers with height $s$ and width $X_{\ell,C}$.
    Further, we create one container for small items with width $X_{\ell,C}$ and height $1-P(x_{\ell}) - \size(C)$.
    We denote the set of all vertical containers as $\mathcal{K}_{\IVer}$ and the set of all small containers as $\mathcal{K}_{\ISmall}$.
    To define $\hat{\sigma}$, we set $x_{\hat{\sigma}}(k) = x(X_{\ell,C})$ for each container $k \in \mathcal{K}_{\IVer} \cup \mathcal{K}_{\ISmall}$ created because of $X_{\ell,C}$.
    
    As each configuration contains at most $\frac{1}{\delta}$ items and the number of non-zero components in the basic feasible solution is bounded by $|\SSizes_{\IVer}|+|\mathcal{X}_P|$, the number of containers for vertical items is bounded by $\frac{(|\SSizes_{\IVer}|+|\mathcal{X}_P|)}{\delta}$. 
    Furthermore, their total height is bounded by the total height of the configurations. 
    As each configuration has a height of at most $1$, it holds that $h(\mathcal{K}_{\IVer}) \leq O(|\SSizes_{\IVer}|+|\mathcal{X}_P|)$.
    Furthermore, as the small containers use the entire residual height of $1-P(x)$, it has to hold that $\area(\mathcal{K}_{\ISmall}) \geq \area(\items_{\sigma,\bin} \cap \ISmall)$.
    
    Finally, we prove that a fractional assignment of items to containers exists:
    For each $X_{\ell,C} > 0$ and item height $s \in \SSizes_{\IVer}$ with $C(s) > 0$, we greedily select a subset of non-assigned items with rounded height $s$ that has a total width in $[C(s)(X_{\ell,C} -\mu),C(s)X_{\ell,C}]$. 
    This is possible as each item in $\IVer$ has a width of at most $\mu$.
    Finally, the configurations are filled up by placing the residual items of that size fractionally.
\end{proof}

\paragraph{Containers for horizontal items}

In two steps, we will reduce the number of starting points for the horizontal items. 
In the first step (see \cref{lem:bound-on-starting-point-possibilities}), we shift the items to the left as far as possible without increasing the profile $P$ that separates vertical items from large and horizontal items.
This left shift will reduce the set of possible starting points to $(\mu \mathbb{Z} \cap [0,1]) \oplus \SSizes^{\oplus\nicefrac{1}{\delta}}$, as all items either start at the changing points of the profile $P$ or at the end of another large or horizontal item.
In the second step (see \cref{lem:bound-on-number-of-starting-points}), the number of actually used starting points is further reduced by applying another geometric grouping step for the starting points of horizontal items.

\begin{lemma}
\label{lem:bound-on-starting-point-possibilities}
    Let $\sigma: \items \to \{\bin\} \times  [0,1)$ be a (fractional) $\SSizes$-compliant packing, and let $P$ be a profile with $P(x) \geq P_{\sigma,\bin, \SSizes}^{\ILarge\cup \IHor}(x)$ and $1-P(x) \geq P_{\sigma,\bin,\SSizes}^{\IVer \cup \ISmall}(x)$. 
    There exists a (fractional) $\SSizes$-compliant packing $\hat{\sigma}: \items \to \{\bin\} \times  [0,1)$ with $P(x) \geq P_{\hat{\sigma},\bin, \SSizes}^{\ILarge\cup \IHor}(x)$ and for each $i \in \ILarge\cup\IHor$ it holds that $x_{\hat{\sigma}}(i) \in (\SSizes_{\ILarge}\cup \SSizes_{\IHor})^{\oplus\nicefrac{1}{\delta}} \oplus \mathcal{X}_P$.
\end{lemma}
\begin{proof}
    The idea of this proof is to shift the large and horizontal items to the left until they either start at a point $x \in \mathcal{X}_P$ or start at an endpoint of another item from the set $\IHor\cup \ILarge$.
    
    Formally, we define $\hat{\sigma}$ using the following algorithm. Consider the (fractional) items $i \in (\ILarge\cup \IHor)\cap \items$ in the order of $x_{\sigma}(i)$ using arbitrary tie-breaking and define 
    $x_{\hat{\sigma}}(i) = \max\{x \leq x_{\sigma}(i) \mid (x \in \mathcal{X}_P) \vee (x = x_{\hat{\sigma}}(i') + w_{\SSizes}(i'), \, i' \in (\ILarge\cup \IHor)\cap \items ) \}$.
    On the other hand, for items $i \in \items \setminus (\ILarge\cup \IHor)$, we define $x_{\hat{\sigma}}(i) = x_{\sigma}(i)$.
    It remains to prove that $\hat{\sigma}$ is feasible. 
    Note that, as 
    $x_{\hat{\sigma}}(i) = \max\{x \leq x_{\sigma}(i) \mid ( x \in \mathcal{X}_P ) \vee ( x = x_{\hat{\sigma}}(i') + w_{\SSizes}(i'), \, i' \in (\ILarge\cup \IHor) \cap \items ) \}$, 
    no pair of large and horizontal items overlaps vertically unless they already overlapped before. 
    Further, no item overlaps a new segment defined by $P$ in $\hat{\sigma}$ compared to $\sigma$. As a consequence, it has to hold that $P(x) \geq P_{\hat{\sigma},\bin,\SSizes}^{\ILarge\cup \IHor}(x)$. Therefore, the packing $\hat{\sigma}$ has to be feasible. 
\end{proof}

After this step, the number of valid $x$-positions is bounded by $(|\SSizes_{\ILarge}|+|\SSizes_{\IHor}|)^{\nicefrac{1}{\delta}} \cdot |\mathcal{X}_P|$, which translates to 
$O(  (\frac{1}{\eps})^{\nicefrac{7}{\delta}} \cdot \frac{1}{\eps \delta})$ 
for the later application in this paper. 
This is in $O_{\eps}(1)$, and hence we can bound the number of containers for horizontal items by $|\SSizes_{\IHor}| \cdot (|\SSizes_{\ILarge}|+|\SSizes_{\IHor}|)^{\nicefrac{1}{\delta}} \cdot |\mathcal{X}_P|$. 
However, to avoid a tower of exponents of height at least $\frac{1}{\eps}$ (caused by $\delta$ appearing in the exponent), we reduce the number of starting points used by horizontal items further, such that the number of containers can be bounded by $O(\frac{1}{\eps\delta} +|\SSizes_{\IHor}|)$.

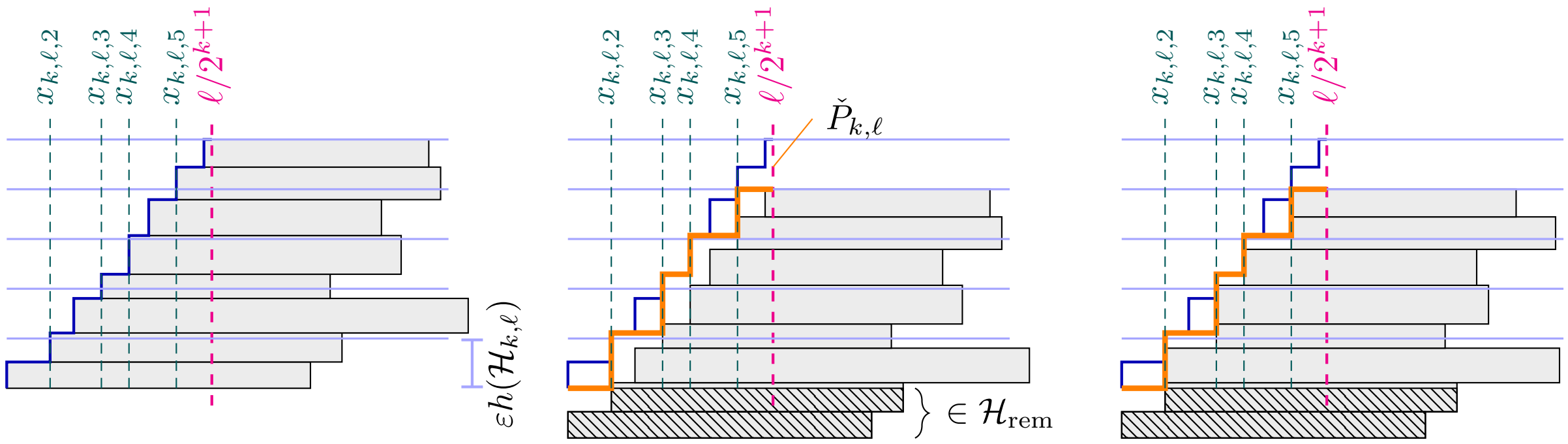
\begin{figure}[t]
    \centering
    \input{figures/subfigure-profiles}
    \caption{The set $\IHor_{k,\ell}$ with the first half of the rounded profile $\check{P}_{k,\ell}$ (orange) for $\frac{1}{\eps} = 5$.}
    \label{fig:rounding-horizontal-items}
\end{figure}

\begin{lemma}
\label{lem:bound-on-number-of-starting-points}
    Let $\sigma: \items \to \{\bin\} \times [0,1) $ be a (fractional) packing, where the widths of horizontal items are rounded to sizes in $\SSizes$. 
    There exists 
    a (fractional) subset $\IHor_{\rem} \subseteq \IHor$ with $\area_{\SSizes}(\IHor_{\rem}) \in O(\eps)$,
    a set of horizontal containers $\mathcal{K}_{\IHor}$ with $|\mathcal{K}_{\IHor}| \in O(\frac{1}{\eps\delta}+|\SSizes_{\IHor}|)$, $w(\mathcal{K}_{\IHor}) \in O(\log(\frac{1}{\delta}) \cdot \frac{1}{\eps} + |\SSizes_{\IHor}|)$ and $w(k) \in \SSizes_{\IHor}$ for each $k \in \mathcal{K}_{\IHor}$, 
    a packing $\hat{\sigma}: \mathcal{K}_{\IHor} \to \{\bin\} \times [0,1)$ with $P_{\sigma,\bin,\SSizes}^{\IHor} \geq P_{\hat{\sigma},\bin}^{\mathcal{K}_{\IHor}}$,
    and a fractional assignment of all items in $(\items_{\sigma,\bin}\cap\IHor)\setminus \IHor_{\rem}$ to containers $\mathcal{K}_{\IHor}$.
\end{lemma}

\begin{proof}
    For every $k\in \mathbb N_0$, let
    \[
        \IHor_k := \{i\in \IHor \mid 2^{-(k+1)
        } < w_{\SSizes_{\IHor}}(i) \le 2^{-k}\}.
    \]
    Since the width of each horizontal item is at least $\delta$, only values
    $k \leq \log_2(\frac{1}{\delta})$ occur. 
    For every such $k$, and
    $\ell\in \{1,\dots,2^{k+1}\}$, define
    \[ 
        \IHor_{k,\ell} := \big\{ i\in \IHor_k \,\big|\, 2^{-(k+1)}(\ell-1) \le x_\sigma(i) < 2^{-(k+1)} \ell \big\}.
    \]
    In the following, we only consider non-empty sets $\IHor_{k,\ell}$.
    Each item in $\IHor_{k,\ell}$ intersects the point
    $2^{-(k+1)}\ell$ as its width is at least $2^{-(k+1)}$. 
In the next steps, we will remove some items $\IHor_{\rem}$ from $\IHor$. 
The objective is to create for each $k$ and $\ell$ a profile $\check{P}_{k,\ell}$ with $P_{\sigma,\bin}^{\IHor_{k,\ell}}(x) \geq \check{P}_{k,\ell}(x) \geq P_{\sigma,\bin}^{\IHor_{k,\ell} \setminus \IHor_{\rem}}(x)$ and 
    $\big| \mathcal{X}_{\check{P}_{k,\ell}} \big| \in O(\frac{1}{\eps})$; 
    see \cref{fig:rounding-horizontal-items}. 
    
Fix $k$ and $\ell$. We order the items of $\IHor_{k,\ell}$ by non-decreasing start position and view them as a single stack of total
    height $h(\IHor_{k,\ell})$. 
    Assuming $\frac{1}{\eps} \in \mathbb{N}$, we cut this stack at the heights
    $j \eps \cdot h(\IHor_{k,\ell})$, for $j=1,\dots,\frac{1}{\eps}$.
    This gives fractional sets
    $\IHor_{k,\ell,1},\dots,\IHor_{k,\ell,\nicefrac{1}{\eps}}$.
    We discard the first set $\IHor_{k,\ell,1}$ and denote by
    $\IHor_{\rem,\mathrm{start}}$ the union of all discarded sets $\IHor_{k,\ell,1}$ over all $k = 0,\dots, \lfloor\log_2(\frac{1}{\delta})\rfloor$ and $\ell = 1,\dots, 2^{k+1}$.

For every remaining set $\IHor_{k,\ell,j}$ with $j>1$, we define
    $x_{k,\ell,j} := \min\{x_\sigma(i) \mid i\in \IHor_{k,\ell,j}\}$ and $\mathcal{X}_{k,\ell}^{\mathrm{start}} = \{x_{k,\ell,j} \mid j = 2,\dots,\frac{1}{\eps} \}$.
As the profile is non-decreasing up to $2^{-(k+1)}\ell$, for each $j \in \{2,\dots,\frac{1}{\eps}-1\}$ and $x \in [x_{k,\ell,j},x_{k,\ell,j+1})$, and as $h(\IHor_{k,\ell,1})=\eps h(\IHor_{k,\ell})$ it holds that \[P_{\sigma,\bin}^{\IHor_{k,\ell}}(x) 
    \geq P_{\sigma,\bin}^{\IHor_{k,\ell}}(x_{k,\ell,j})
    \geq P_{\sigma,\bin}^{\IHor_{k,\ell}}(x_{k,\ell,j+1}) - \eps h(\IHor_{k,\ell})
    \geq P_{\sigma,\bin}^{\IHor_{k,\ell} \setminus \IHor_{\rem,\mathrm{start}}}(x).\]
    
    Similar to the start positions, we round the end positions. 
    We order the items of $\IHor_{k,\ell} \setminus \IHor_{\rem,\mathrm{start}}$ by
    non-decreasing end position and view them as a single stack of total
    height $h(\IHor_{k,\ell} \setminus \IHor_{\rem,\mathrm{start}})$. 
    We cut this stack at the heights
    $j\eps h(\IHor_{k,\ell} \setminus \IHor_{\rem,\mathrm{start}})$, for $j=1,\dots, \frac{1}{\eps}-1$.
    This gives fractional sets
    $\IHor_{k,\ell,1,\mathrm{end}},\dots,\IHor_{k,\ell,\nicefrac{1}{\eps},\mathrm{end}}$.
    We discard the last set $\IHor_{k,\ell,\nicefrac{1}{\eps},\mathrm{end}}$ and denote by
    $\IHor_{\rem,\mathrm{end}}$ the union of all discarded slices and define $\IHor_{\rem} = \IHor_{\rem,\mathrm{start}} \cup \IHor_{\rem,\mathrm{end}}$.
    
    The total area of discarded items is small. Indeed, every discarded slice
    $\IHor_{k,\ell,1}$ or $\IHor_{k,\ell,\nicefrac{1}{\eps},\mathrm{end}}$ has height at most $\eps \cdot h(\IHor_{k,\ell})$, and every
    item in $\IHor_{k,\ell}$ has width at most $2^{-k}$. Therefore
    \[
    \begin{aligned}
        \area_{\SSizes}(\IHor_{\rem})
        &\le
        \sum_{k=0}^{\lceil \log_2(\nicefrac{1}{\delta})\rceil}
        \sum_{\ell=1}^{2^{k+1}}
            2^{-k} \cdot {2 \eps} \cdot h(\IHor_{k,\ell})       
        =
        4\eps
        \sum_{k=0}^{\mathclap{\lceil \log_2(\nicefrac{1}{\delta})\rceil}}
            2^{-(k+1)} h(\IHor_k)
        \le
        4\eps
        \sum_{k=0}^{\mathclap{\lceil \log_2(\nicefrac{1}{\delta})\rceil}}
            \area(\IHor_k)
        \in O(\eps).
    \end{aligned}
    \]
    
    For every remaining set $\IHor_{k,\ell,j,\mathrm{end}}$ with $j<\frac{1}{\eps}$, we define
    $x_{k,\ell,j,\mathrm{end}} := \max\{x_\sigma(i) + w_{\SSizes_{\IHor}}(i) \mid i\in \IHor_{k,\ell,j,\mathrm{end}}\}$ and $\mathcal{X}_{k,\ell}^{\mathrm{end}} = \{x_{k,\ell,j,\mathrm{end}} \mid j = 1,\dots,\frac{1}{\eps}-1\}$.
    By the ordering of the items by their end positions,
all items with end positions strictly between
$x_{k,\ell,j,\mathrm{end}}$ and
$x_{k,\ell,j+1,\mathrm{end}}$
belong to $\IHor_{k,\ell,j+1,\mathrm{end}}$
and hence have total height at most
$\eps h(\IHor_{k,\ell}\setminus\IHor_{\rem,\mathrm{start}})$.
    As the profile is non-increasing after $2^{-(k+1)}\ell$, for each $j=1,\dots, \frac{1}{\eps}-1$ and $x \in [x_{k,\ell,j,\mathrm{end}},x_{k,\ell,j+1,\mathrm{end}})$ it holds that 
    \[P_{\sigma,\bin}^{\IHor_{k,\ell}}(x) 
    \geq P_{\sigma,\bin}^{\IHor_{k,\ell}}(x_{k,\ell,j,\mathrm{end}}) - \eps h(\IHor_{k,\ell} \setminus \IHor_{\rem,\mathrm{start}})
    \geq P_{\sigma,\bin}^{\IHor_{k,\ell} \setminus \IHor_{\rem}}(x_{k,\ell,j,\mathrm{end}})
    \geq P_{\sigma,\bin}^{\IHor_{k,\ell} \setminus \IHor_{\rem}}(x).\]

    Note that for any $x \in \mathcal{X}_{k,\ell}^{\mathrm{start}}$ and $y \in \mathcal{X}_{k,\ell}^{\mathrm{end}}$ it holds that $x \leq 2^{-(k+1)}\ell< y$.
    We define $\check{P}_{k,\ell}$ on the steps $\mathcal{X}_{k,\ell}^{\mathrm{start}} \cup \mathcal{X}_{k,\ell}^{\mathrm{end}}$ as
    \[
    \check{P}_{k,\ell}(x) =
    \begin{cases}
       P_{\sigma,\bin}^{\IHor_{k,\ell}}(x_{k,\ell,j}), 
       & \text{ if } x \in [x_{k,\ell,j},x_{k,\ell,j+1}) \text{ for } j = 2,\dots,\frac{1}{\eps}-1, \\
       h(\IHor_{k,\ell} \setminus \IHor_{\rem,\mathrm{start}}), 
       & \text{ if } x \in [x_{k,\ell,\nicefrac{1}{\eps}} , x_{k,\ell,1,\mathrm{end}}) \\
       P_{\sigma,\bin}^{\IHor_{k,\ell}}(x_{k,\ell,j,\mathrm{end}}) - \eps h(\IHor_{k,\ell} \setminus \IHor_{\rem,\mathrm{start}}), 
       & \text{ if } x \in [x_{k,\ell,j,\mathrm{end}},x_{k,\ell,j+1,\mathrm{end}}),\\
       & \text{ for }  j = 1,\dots,\frac{1}{\eps}-2, \\
       0, & \text{ if } x < x_{k,\ell,2} \text{ or } x \geq x_{k,\ell,\nicefrac{1}{\eps}-1,\mathrm{end}}.
    \end{cases}
    \] 
    Note that $\big| \mathcal{X}_{\check{P}_{k,\ell}} \big| \in O(\frac{1}{\eps})$.
    
    In the next step, we use the profiles $\check{P}_{k,\ell}$ to reduce the number of starting positions of horizontal items.
    Fix $k$. Let $\SSizes_k := \{w_{\SSizes}(i)\mid i\in \IHor_k\setminus \IHor_{\rem}\}$,
    and for every $s\in\SSizes_k$ define
    \[
        H_{k,s}
        :=
        h\bigl(\{i\in \IHor_k\setminus \IHor_{\rem}
        \mid w_{\SSizes}(i)=s\}\bigr).
    \]
    For each $\ell \in \{1,\dots,2^{k+1}\}$, each $x\in \mathcal{X}^{\mathrm{start}}_{k,\ell}$, and each
    $s\in\SSizes_k$ with $x+s\le 1$, we introduce a variable
    $y_{k,\ell,x,s}$, denoting the total height of items of
    rounded width $s$ assigned to the profile $\check{P}_{k,\ell}$ and starting
    at $x$. 
    Consider the polytope defined by
    \begin{subequations} \label{eq:hor-LP-ver}
    \begin{align}
        \sum_{\ell= 1}^{2^{k+1}} \
        \sum_{x\in \mathcal{X}^{\mathrm{start}}_{k,\ell} \cap [0, 1-s]}
            y_{k,\ell,x,s}
        &= H_{k,s},
        && s\in\SSizes_k,\label{eq:hor-LP-ver-1} \\
        \sum_{s\in\SSizes_k} \
        \sum_{x\in\mathcal{X}^{\mathrm{start}}_{k,\ell} \cap (z-s, z] }
            y_{k,\ell,x,s}
        &\le \check{P}_{k,\ell}(z),
        && z\in  \mathcal{X}^{\mathrm{start}}_{k,\ell} \cup \mathcal{X}^{\mathrm{end}}_{k,\ell}, \
        \ell \in \{1,\dots,2^{k+1}\}, \label{eq:hor-LP-ver-2}\\
        y_{k,\ell,x,s}
        &\ge 0,
        &&  x\in\mathcal{X}^{\mathrm{start}}_{k,\ell} \cap [0, 1-s], \
            s \in \SSizes_k , \  
            \ell\in \{1,\dots,2^{k+1}\}. \label{eq:hor-LP-ver-3}
    \end{align}
    \end{subequations}
    The constraints \eqref{eq:hor-LP-ver-1} ensure that all remaining horizontal items of rounded width $s$ are assigned, while
    the constraints \eqref{eq:hor-LP-ver-2} ensure that, for each profile $\check{P}_{k,\ell}$ and each step point $z$, the total
    height of items assigned to this profile and intersecting $z$ does not
    exceed the available height $\check{P}_{k,\ell}(z)$.
    
    By the construction of the profiles, the polytope defined by \eqref{eq:hor-LP-ver} is non-empty, as we can shift all items in $\IHor_{k,\ell} \setminus \IHor_{\rem}$ to the left, such that they start at values in $\mathcal{X}^{\mathrm{start}}_{k,\ell}$ without exceeding the profile $\check{P}_{k,\ell}$. 
    Since the polytope has
    $|\SSizes_k| + \sum_{\ell=1}^{2^{k+1}} |\mathcal{X}_{\check{P}_{k,\ell}}|$
    constraints, apart from the non-negativity constraints in \eqref{eq:hor-LP-ver-3}, any basic feasible solution has at most this number of positive variables.
    
    We repeat the construction for all relevant values of $k$. For every
    positive variable $y_{k,\ell,x,s}$, we create one horizontal container $K$
    of width $s$, height $y_{k,\ell,x,s}$, and start position
    $x_{\hat\sigma}(K)=x$. 
    Let $\mathcal{K}_{\IHor}$ denote the set of all containers introduced in this way. 
    Each positive variable naturally defines the fractional assignment of items of rounded width $s$ and total height $y_{k,\ell,x,s}$ to $K$. 
    Hence all items in
    $\IHor\setminus \IHor_{\rem}$ are fractionally assigned to containers.
    
    For fixed $k$ and $\ell$, the capacity constraints of the assignment
    polytope imply that the containers associated with $\check P_{k,\ell}$
    have a profile that is dominated by $\check P_{k,\ell}$. 
    Therefore,
    \[
        P_{\hat\sigma,\bin}^{\mathcal{K}_{\IHor}}
        \le
        \sum_{k=0}^{\log(\nicefrac{1}{\delta})}\sum_{\ell=1}^{2^{k+1}}\check P_{k,\ell}
        \le
        \sum_{k=0}^{\log(\nicefrac{1}{\delta})}\sum_{\ell=1}^{2^{k+1}}P_{\sigma,\bin}^{\IHor_{k,\ell}}
        =
        P_{\sigma,\bin}^{\IHor}.
    \]
    
    It remains to bound the number of containers and their total width. For each fixed $k$, the
    basic feasible solution has at most
    $|\SSizes_k| + \sum_{\ell=1}^{2^{k+1}} |\mathcal{X}_{\check P_{k,\ell}}|$
    positive variables. Thus
    \[
       |\mathcal{K}_{\IHor}|
       \le
       \sum_{k=0}^{\log(\nicefrac{1}{\delta})}
       \left(
          |\SSizes_k|
          +
          \sum_{\ell =1}^{2^{k+1}}
          |\mathcal{X}_{\check{P}_{k,\ell}}|
       \right)
       \in
       O\left(|\SSizes_{\IHor}|
       +
       \frac1\eps
       \sum_{k=0}^{\log(\nicefrac{1}{\delta})}
          2^{k+1}\right)
       \subseteq
       O\left(|\SSizes_{\IHor}|+\frac1{\eps\delta}\right).
    \]
    Further, for each fixed $k$, the width of each container is bounded by $2^{-k}$. Hence
    \[
       w(\mathcal{K}_{\IHor})
       \le
       \sum_{k=0}^{\log(\nicefrac{1}{\delta})}
       \left(
          \frac{|\SSizes_k|}{2^{k}}
          +
          \frac1{2^{k}} \sum_{\ell =1}^{2^{k+1}}
          |\mathcal{X}_{\check{P}_{k,\ell}}|
       \right)
       \in
       O\left(|\SSizes_{\IHor}|
       +
       \frac1\eps
       \sum_{k=0}^{\log(\nicefrac{1}{\delta})}
          2\right)
       \subseteq
       O\left(|\SSizes_{\IHor}|+\frac1{\eps} \log\left(\frac{1}{\delta}\right)\right).
    \] 
    Together with the bound $\area_{\SSizes}(\IHor_{\rem})\in O(\eps)$ established above, this proves the lemma.
\end{proof}

\begin{lemma}
\label{lem:to-aligned-layout}
    If $\mu \cdot k\in O(\eps)$, then by removing a (fractional) set $\items_{\rem}$ of items with
    $\area_{\SSizes}(\items_{\rem}) \in O(\eps)$, any (fractional) packing
    $\sigma:\items \to \{\bin\}\times[0,1)$
    with a $(k,\SSizes)$-layout
    can be transformed into a (fractional) packing
    $\hat{\sigma}:\items\setminus\items_{\rem}\to\{\bin\}\times[0,1)$
    with a $\mu$-aligned
    $(k,\SSizes)$-layout.
\end{lemma}
\begin{proof}
    To make the packing $\mu$-aligned, we reduce the height of each horizontal and small container by at most $\mu$ and remove items accordingly.
    For horizontal items, we greedily select items until the height of the items in the container is bounded by the new height of the container. 
    Note that when removing items non-fractionally, the total height of the removed items is bounded by $2\mu$.
    To remove small items from a container $c$, we can use \cref{alg:remove-item-set-small}. A simple way to see this is to stretch the container and its items to a $1\times1$ bin and to set the input $\epsilon$ to $\mu/h(c)$. When scaling back, by \cref{lem:algorithm-to-remove-flat-items}, the maximum height in the container is at most $h(c) - \mu$ and the removed area is bounded by $(2\mu + 2\mu)w(c)$, as each item inside the container has a height of at most $\mu$. 
    Since containers for horizontal items and containers for small items have a total width of at most $O(k)$, the total removed area is bounded by $O(\mu k)=O(\eps)$.
    Note that this bound also holds if the items are removed non-fractionally.   
    
    Next, we align the vertical and small containers by reducing their widths by at most $2\mu$. 
    For the vertical containers, the total height is bounded by $O(k)$. Hence, due to reducing the width of each vertical container by at most $2\mu$, vertical items of total area at most $O(\mu k)=O(\eps)$ have to be removed. Again, this bound also holds for removing the items non-fractionally, as their width is bounded by $\mu$.
    Further, there are at most $k$ small containers of height at most $1$, so reducing their widths by at most $2\mu$ removes small items of area $O(\mu k)$, by removing all small items that extend over the cut-off sides of the container (i.e., they start before the new boundary or end after the new boundary of the container).
    
    Finally, we iterate over the packing from left to right and shift the horizontal containers and the large items to the left, until they either start at a multiple of $\mu$ or at the end of another item or container.
\end{proof}

With the previous lemmas, we are now ready to prove this subsection's main result.

\lmaBinLayout*
\begin{proof}
    To create the packing $\hat{\sigma}$, we combine the lemmas from this subsection.
    First, we use \cref{lem:separate_ver_small_from_large_hor} to create a profile $P$ that separates the large and horizontal items from the vertical and small items.
    We have to remove a set $\items_{\rem,P} \subseteq \items$ of fractional items with area bounded by $\area(\items_{\rem,P}) \in O(\eps)$, to create a profile $P$ with $\mathcal{X}_P \subseteq \{j\mu \mid j \in \mathbb{N}_0, j \leq \frac{1}{\mu}\}$, $|\mathcal{X}_P| \in O(\frac{1}{\eps\delta})$ as well as 
    $P(x) \in (\eps \mathbb{Z} \cap [0,1])\cup \SSizes_{\ILarge}^{\oplus\nicefrac{1}{\eps}}$, 
    $P(x) \geq P_{\sigma,\bin}^{(\ILarge \cup \IHor)\setminus \items_{\rem,P}}(x)$, and 
    $1-P(x) \geq P_{\sigma,\bin}^{(\IVer \cup \ISmall)\setminus \items_{\rem,P}}(x)$, for each $x \in [0,1)$.
    Let $\items_{\bin,1} := \items_\bin \setminus \items_{\rem,P}$ be the set of residual items and $\sigma_1 : \items_{\bin,1} \to \{\bin\} \times  [0,1)$ be the packing $\sigma$ reduced to the (fractional) items in $\items_{\bin,1}$.

    Given $\sigma_1$ and $P$, we use \cref{lem:chains-for-vertical-items} to create containers for small and vertical items using the profile $P(x)$.
    By \cref{lem:chains-for-vertical-items}, there exists a set $\mathcal{K}_{\IVer}$ of vertical and a set $\mathcal{K}_{\ISmall}$ of small containers with $|\mathcal{K}_{\IVer}| \in O(\frac{(|\mathcal{X}_P|+ |\SSizes_{\IVer}|)}{\delta})$,  $h(\mathcal{K}_{\IVer}) \in O(|\mathcal{X}_P|+ |\SSizes_{\IVer}|) = O(|\SSizes_{\IVer}|+ \frac{1}{\eps\delta})$,  $\area(\mathcal{K}_{\ISmall}) \geq \area(\items_{\bin,1} \cap \ISmall)$, and $|\mathcal{K}_{\ISmall}| \in O(|\mathcal{X}_P|+ |\SSizes_{\IVer}|) = O(|\SSizes_{\IVer}|+ \frac{1}{\eps\delta})$.
    Further, there exists a packing $\hat{\sigma}_1: \mathcal{K}_{\IVer} \cup \mathcal{K}_{\ISmall} \ \to \{\bin\} \times [0,1)$ with $1-P(x) \geq P_{\hat{\sigma}_1,\bin}^{\mathcal{K}_{\IVer} \cup \mathcal{K}_{\ISmall}}(x)$ and a feasible fractional assignment from vertical items to containers.
    
    Next, we bound the possible starting points for items from $\IHor \cup \ILarge$.
    By \cref{lem:bound-on-starting-point-possibilities}, given $\sigma_1$ and $P$,
    there exists a (fractional) packing $\sigma_2: \items_{\bin,1}\cap(\ILarge \cup \IHor) \to \{\bin\} \times  [0,1)$ with $x_{\sigma_2}(i) \in (\SSizes_{\ILarge} \cup \SSizes_{\IHor})^{\oplus\nicefrac{1}{\delta}} \oplus \mathcal{X}_P$ and $P(x) \geq P_{\sigma_2,\bin,\SSizes}^{\ILarge\cup \IHor}(x)$.
    This packing is further transformed to reduce the number of containers for horizontal items.
    
    By \cref{lem:bound-on-number-of-starting-points}, given $\sigma_2$,
    there exists 
    a subset $\IHor_{\rem} \subseteq \IHor$ with $\area(\IHor_{\rem}) \in O(\eps)$,
    a set of horizontal containers $\mathcal{K}_{\IHor}$ with $|\mathcal{K}_{\IHor}| \in O(|\SSizes_{\IHor}|+ \frac{1}{\eps\delta})$, 
    a packing $\hat{\sigma}_2: \mathcal{K}_{\IHor} \to \{\bin\} \times [0,1)$ with $P_{\sigma_2,\bin}^{\IHor} \geq P_{\hat{\sigma}_2,\bin}^{\mathcal{K}_{\IHor}}$,
    and a fractional assignment of all items in $(\items_{\sigma_2,\bin}\cap\IHor)\setminus \IHor_{\rem}$ to containers $\mathcal{K}_{\IHor}$.
    
    Defining $\items_{\rem} = \IHor_{\rem} \cup  \items_{\rem,P}$, the packings $\hat{\sigma}_1$, $\hat{\sigma}_2$, and $\sigma_2$, as well as the fractional assignment of vertical and horizontal items to containers can be combined into a packing $\hat{\sigma}: \items\setminus \items_{\rem} \to \{b\}\times [0,1)$ that has a
    $(|\SSizes_{\IVer}| + |\SSizes_{\IHor}|+\frac{1}{\eps\delta},\SSizes)$-layout. 
    The small items can be packed densely into their containers by slicing them arbitrarily vertically and horizontally.
    The total area of removed items $\items_{\rem}$ is bounded by $\area(\items_{\rem}) \in O(\eps)$.
\end{proof}

Finally, we have the desired layout of our bins.
What remains is to repack the fractional bins into non-fractionally packed bins.

%
%
%

\subsubsection*{Fractional to non-fractional packings}

The purpose of this subsection is to provide a solution to the fractionally packed bins obtained from the previous restructuring steps, and to show the main result of this section, \cref{thm:structural-theorem}.
As such, we present two lemmas.
The first (\cref{lem:fractional-layout-to-non-fractional-layout}) transforms a fractional packing into a non-fractional packing by removing a set of items with area at most $O(\eps m)$.
The second (\cref{lem:greedy-bin-layout}) then shows that the residual set of items can be placed into a small set of additional bins that also follow a bin layout.

To prove \cref{lem:halfcompliant-to-compliant-citeable-lemma} and \cref{thm:structural-theorem}, the removed items have to be placed into bins. 
We use a variant of the Next-Fit-Decreasing-Height algorithm (NFDH). 
It sorts the items by height and places them next to each other on shelves that are as high as the first item placed on the shelf. 
It is known that items with small height and width relative to the container's dimensions can be packed quite densely.
\begin{lemma}[NFDH \cite{coffman1980performance}]
\label{NFDH}
    Let $\items$ be a set of items with $w_{\max}(\items) =\max_{i \in \items} w(i) \leq w$ and $h_{\max}(\items) = \max_{i \in \items} h(i) \leq h$. 
    If the NFDH algorithm is used to pack these rectangles into a rectangular region of width $w$ and height $h$, then either all the rectangles are packed or the area of the rectangles that are packed is at least $(w-w_{\max}(\items))(h-h_{\max}(\items))$.
\end{lemma}

In the following proof, we use the NFDH algorithm to assign small items to their containers non-fractionally.

\begin{lemma}
\label{lem:fractional-layout-to-non-fractional-layout}
    Consider a (fractional) set $\items_{\rem_0} \subset \items$ and let $\sigma: \items\setminus\items_{\rem_0} \to [m] \times [0,1)$ be a fractional packing where each bin has a ($\mu$-aligned) $(k,\SSizes)$-layout.

    There exists a non-fractional set $\items_{\rem}$ with $\area_{\SSizes}(\items_{\rem}) \in O(\mu \cdot k \cdot m + \area_{\SSizes}(\items_{\rem_0}))$ and
    a non-fractional ($\mu$-aligned) $(k,\SSizes)$-container packing $\hat{\sigma}: \items\setminus \items_{\rem} \to [m]\times [0,1)$.
\end{lemma}
\begin{proof}
    Note that large items are never placed fractionally; hence, for large items $i \in \ILarge \subset \items \setminus \items_{\rem_0}$, we define $\hat{\sigma}(i) := \sigma(i)$ and only have to repack the vertical, horizontal, and small items. 
    For each $s \in \SSizes$, define $\IHor_s \subseteq \items$ as the set of horizontal items with rounded width $s$ and $\IVer_s \subseteq \items$ as the set of vertical items with rounded height $s$.
    Let $\Khor^s \subseteq [m] \times [0,1) \times [0,1)$ denote the set of all horizontal containers with width $s$, defined by the bin layout and let $\Kver^s \subseteq [m] \times [0,1) \times [0,1)$ denote the set of all vertical containers with rounded height $s$ defined by the bin layout over all bins in $[m]$.
    
    To extend the packing $\hat{\sigma}$ to vertical, horizontal, and small items, we greedily assign items from $\IHor_s$ to horizontal containers $\Khor^s$, such that the total height of the assigned items does not exceed the height of the container. 
    If horizontal items remain unassigned, the unused height
    in each horizontal container is less than $\mu$, since
    each horizontal item has height at most $\mu$.
    Similarly, we assign items from $\IVer_s$ greedily to $\Kver^s$ without exceeding the width of any vertical container.
    Analogously, if vertical items remain unassigned, in each vertical container the unused width is bounded by $\mu$, since the vertical items have width at most $\mu$.
    
    Remember that per bin the total height of vertical containers is bounded by $O(k)$.
    Therefore, the total area of vertical items that cannot be packed compared to the vertical items packed in $\sigma$ is bounded by 
    $\sum_{s \in \SSizes} \sum_{c \in \Kver^s}  h(c) \cdot \mu \leq O(\mu \cdot k \cdot m)$.
    Similarly, since the total width of horizontal containers per bin is bounded by $O(k)$, the total area of horizontal items that cannot be packed, relative to the horizontal items packed in $\sigma$, is bounded by $O(\mu \cdot k \cdot m)$.
    
    We place small items into the containers by using the NFDH algorithm. If not all small items can be placed into the containers, we know by \cref{NFDH} that the free area in each container $c$ is bounded by $\mu \cdot w(c) + \mu \cdot h(c)$, as each small item has a height and a width of at most $\mu$. Therefore, the area of small items that cannot be placed into the containers is bounded by $O(k \cdot \mu \cdot m) + \area(\items_{\rem,0})$.

    Let $\items_{\rem}$ consist of the large and medium items of $\items_{\rem_0}$ and the items that could not be greedily assigned to the containers. 
    From the above it follows that $\area_{\SSizes}(\items_{\rem}) \leq O(\mu \cdot k \cdot m + \area_{\SSizes}(\items_{\rem_0}))$.
The greedy assignments define a non-fractional assignment of all items in  $\items\setminus\items_{\rem}$ to their corresponding containers. 
Together with the unchanged placement of the large items, this yields a 
non-fractional $(k,\SSizes)$-container packing 
$\hat{\sigma}$ of $\items\setminus\items_{\rem}$.
As the sizes and positions of the containers do not change, the packing remains $\mu$-aligned if it was $\mu$-aligned before.
\end{proof}

The above lemma gives us the final required component to prove \cref{lem:halfcompliant-to-compliant-citeable-lemma}.

\halfCompliantToCompliant*
\begin{proof}
By \cref{DBP1:lem:rounding-item-sizes},
there exist sets of sizes $\SSizes_{\ILarge}, \SSizes_{\IVer}, \SSizes_{\IHor} \subseteq (\SSizes \cup \ISizes \cup \Sizes)$ with $|\SSizes_{\ILarge}| \in O(|\SSizes \cup \Sizes|\frac{1}{\eps} \log(\frac{1}{\delta}))$, $|\SSizes_{\IHor}|,|\SSizes_{\IVer}| \in O(\frac{1}{\eps} \log(\frac{1}{\delta}))$, a fractional set $\items_{\rem,1} \subseteq \IVer\cup\IHor\cup\ILarge$ with $\area_{\hat{\SSizes}}(\items_{\rem,1}) \in O(\eps m)$,
and a fractional $\hat{\SSizes}$-compliant packing $\sigma_1 : \items\setminus\items_{\rem,1} \to [m] \times [0,1)$, where $\hat{\SSizes}=(\SSizes_{\ILarge}, \SSizes_{\IVer},\SSizes_{\IHor})$.

Next, we remove all medium items $\IMed$ from the packing $\sigma_1$.
By \cref{lem:create-layout}, for each individual bin $\bin$ there exists a set of containers $\mathcal{K}_{\ISmall,\bin}$ such that the packing can be transformed into a packing that has a $(|\SSizes_{\IVer}| + |\SSizes_{\IHor}| +\frac{1}{\eps\delta},\hat{\SSizes})$-layout by removing items $\items_{\rem,2,\bin}$ with a total area of at most $\area_{\hat\SSizes}(\items_{\rem,2,\bin}) \in O(\eps)$ from the bin.
Note that $|\SSizes_{\IVer}| + |\SSizes_{\IHor}| +\frac{1}{\eps\delta} \in O(\frac{1}{\eps\delta})$, and hence the bin has a $(\frac{1}{\eps\delta},\hat{\SSizes})$-layout by the definition of layout.
Let $\items_{\rem,2} = \bigcup_{\bin \in [m]}\items_{\rem,2,\bin}$ denote the set of items that have been removed from the bins.
Note that $\area_{\hat{\SSizes}}(\items_{\rem,2}) \in O(\eps m)$.

Further let $\sigma_2: \items \setminus(\items_{\rem,1} \cup \items_{\rem,2} \cup \IMed) \to [m]\times[0,1)$ denote the transformed packing, where each bin has a $(\frac{1}{\eps\delta},\hat{\SSizes})$-layout.

As $\mu \cdot \frac{1}{\eps\delta} \in O(\eps)$, by \cref{lem:to-aligned-layout}, each bin layout can be transformed to be $\mu$-aligned, by removing an additional set of items $\items_{\rem,\bin,3}$ with $\area_{\hat{\SSizes}}(\items_{\rem,\bin,3})\in O(\eps)$.
Let $\items_{\rem,3} = \items_{\rem,1} \cup \items_{\rem,2} \cup \IMed \cup \bigcup_{\bin \in [m]} \items_{\rem,\bin,3}$ and let $\sigma_3: \items\setminus \items_{\rem,3} \to [m]\times[0,1)$ denote the packing where each bin has a $\mu$-aligned $(\frac{1}{\eps\delta},\hat{\SSizes})$-layout.
Note that $\area_{\hat{\SSizes}}(\items_{\rem,3}) \in O(\eps m)$.

By \cref{lem:fractional-layout-to-non-fractional-layout}, there exists a non-fractional set $\items_{\rem,4}$ with $\area_{\hat{\SSizes}}(\items_{\rem,4}) \in O(\mu\cdot \frac{1}{\eps\delta} \cdot m+\area_{\hat{\SSizes}}(\items_{\rem,3})) = O(\eps m)$ such that the packing $\sigma_3: \items \setminus \items_{\rem,3} \to [m]\times[0,1)$ can be transformed into a non-fractional packing $\sigma_4: \items \setminus \items_{\rem,4} \to [m]\times[0,1)$  where each bin has a $\mu$-aligned $(\frac{1}{\eps\delta},\hat{\SSizes})$-layout.
Remember that each bin that has a $(\frac{1}{\eps\delta},\hat{\SSizes})$-layout cannot contain any medium item by the definition of a layout. 
Hence $\IMed \subseteq \items_{\rem,4}$.

Define $\items_{\rem} = \items_{\rem,4}$.
As $\area(\items_{\rem}) \leq \area_{\hat{\SSizes}}(\items_{\rem}) \in O(\eps m)$, this concludes the proof.

\end{proof}

A direct consequence of \cref{NFDH} is that the number of bins needed to place any set of items can be upper bounded by a function of the total item area, which immediately helps to place the medium items into few bins.
Note that a corresponding insight was also made in \cite{martello1998exact}.

\begin{lemma}
\label{lem:placing-medium-items}
    Any set of items $\items$ can be placed into at most $\lfloor4\area(\items)\rfloor +2$ bins.
\end{lemma}
\begin{proof}
    Partition the items into $\items_{N} =\items \cap \items_{w\leq\nicefrac{1}{2}}$, $\items_{F} =\items \cap \items_{h\leq\nicefrac{1}{2}} \setminus \items_{w\leq\nicefrac{1}{2}}$, and $\items_{w> \nicefrac{1}{2},h>\nicefrac{1}{2}}$.
    Place each item in $\items_{w> \nicefrac{1}{2},h>\nicefrac{1}{2}}$ in an individual bin. As each item has an area of at least $\frac14$, we need at most $\lfloor4\area(\items_{w> \nicefrac{1}{2},h>\nicefrac{1}{2}})\rfloor$ bins to place these items.
    
    The items in $\items_{N}$ are sorted by height. 
    The items with height greater than $\frac12$ are placed next to each other, opening new bins when required.
    The residual items in $\items_{N}$ are placed using NFDH in the residual free space, starting from the empty rectangular box next to the last item of height larger than $\frac12$. 
    As the items have a width of at most $\frac12$, by \cref{NFDH}, the area occupied by the items in each closed bin is at least $\frac{1}{2} \cdot \frac12$. 
    The number of bins used is bounded by $\lfloor4\area(\items_{N})\rfloor +1$.
    
    We do the same for $\items_{F}$, only rotated by 90 degrees. As a consequence, only $\lfloor4\area(\items_{F})\rfloor +1$ bins are needed. In total, the items require at most $\lfloor4\area(\items)\rfloor +2$ bins.
\end{proof}

However, to create a $\mu$-aligned packing, extra space between groups of items with the same height might be needed.
We show that if $\mu$ is small enough, the extra space can be added without increasing the number of bins too much.

\begin{lemma}
\label{lem:greedy-bin-layout}
    Let $\eps,\mu,\delta \in(0,1/8)$ with $\mu = \eps^2\delta$ and $\items$ be a set of items and let $\SSizes =(\SSizes_{\ILarge},\SSizes_{\IVer}, \SSizes_{\IHor})$ be a set of sizes
    with $\mu \cdot |\SSizes_X| \leq \frac{1}{8}$ for each $X = \IVer,\IHor$.
    There exists a polynomial-time algorithm that creates a non-fractional packing $\sigma: \items\setminus \IMed \to \mathbb{N} \times [0,1)$ that uses at most $\lfloor 4 \area_{\SSizes}(\items\setminus \IMed)\rfloor +3$ bins, and each bin has a $\mu$-aligned $(|\SSizes| + \frac{1}{\eps\delta},\SSizes)$-layout.
\end{lemma}

\newcommand{\itemsHalfWidth}{\items_{w \geq \nicefrac{1}{2}}}
\newcommand{\itemsHalfHeight}{\items_{h \geq \nicefrac{1}{2}}}

\begin{proof}
    First, consider the items $\itemsHalfHeight$ where $h_{\SSizes}(i) \geq \frac12$ for each $i \in \itemsHalfHeight$.
    Note that $\itemsHalfHeight \cap (\IHor\cup \IMed \cup \ISmall) = \emptyset$.
    First, we sort the items in $\itemsHalfHeight \cap \ILarge$ by width and greedily assign them to bins by placing them adjacent to one another based on the rounded widths of the items.
    Each such bin (except maybe for the last) contains an area of at least $\frac14$, because a new bin is only opened when the previous item does not fit, which means that the (rounded) width of items inside the bin is at least $\frac12$.
    Next, we sort the items in $\itemsHalfHeight \cap \IVer$ by height, place them into the open bins next to the large items, and open new bins as needed.
    We do so by introducing containers that start at multiples of $\mu$ and have widths that are multiples of $\mu$. 
    As each bin can contain each rounded item height at most once, the empty width is at most $\mu \cdot |\SSizes_{\IVer}| \leq \frac14$.
    As a consequence, each bin containing vertical items (except for the last) contains items with an area of at least $\frac34 \cdot \frac12 > \frac14$.
    Hence, for items in $\itemsHalfHeight$, we use at most $\lfloor4\area_{\SSizes}(\itemsHalfHeight)\rfloor +1$ bins.
    Similarly, the items in $\items_{w \geq \nicefrac12} = \{i \in \items \mid w_{\SSizes}(i) \geq \frac12, h_{\SSizes}(i)< \frac12\}$ need at most $\lfloor4\area_{\SSizes}(\itemsHalfWidth)\rfloor +1$ bins.

    The residual large items are placed using the NFDH algorithm.
    First, we place the large items using NFDH.
    By \cref{NFDH}, the area used in each bin for large items (except for the last) is at least $\frac14$, as they have heights and widths of at most $\frac12$. 
    Note that if there exists a bin for the items in $\itemsHalfHeight$ that uses a width $W_{\nicefrac12} \leq \frac12$, we can start with this bin and use the empty side for the residual large items.
    This side will be filled with items having an area of at least $\frac12 \cdot ((1-W_{\nicefrac12}) - \frac12)$.
    As a consequence, the bin contains items with a total area of at least $\frac12 \cdot W_{\nicefrac12} + \frac12 \cdot ((1-W_{\nicefrac12}) - \frac12) = \frac14$, or there are no more large items.
    Hence we need at most $\lfloor4\area_{\SSizes}(\itemsHalfWidth \cup \itemsHalfHeight \cup \ILarge)\rfloor +2$ bins to place the items in $\itemsHalfWidth \cup \itemsHalfHeight \cup \ILarge$.
    
    The vertical items are sorted by height and placed with NFDH, such that the first item of each rounded height starts at a multiple of $\mu$.
    Therefore, the empty width per shelf is bounded by $\mu \cdot |\SSizes_{\IVer}| \leq \frac14$. Additionally, since each item has height at most $\frac12$, by \cref{NFDH}, each bin for vertical items contains items with area at least $\frac12 \cdot \frac34 > \frac14$.
    Therefore, the items $\itemsHalfWidth \cup \itemsHalfHeight \cup \ILarge \cup \IVer$ can be placed into $\lfloor 4\area_{\SSizes}(\itemsHalfWidth \cup \itemsHalfHeight \cup \ILarge \cup \IVer)\rfloor +3$ bins.
    
    Similarly, the horizontal items can be placed and combined with the items in $\itemsHalfWidth$ using NFDH. Each closed bin contains an area of at least $1/4$. Hence the items $\itemsHalfWidth \cup \itemsHalfHeight \cup \ILarge \cup \IVer \cup \IHor$ can be placed into $\lfloor 4\area_{\SSizes}(\itemsHalfWidth \cup \itemsHalfHeight \cup \ILarge \cup \IVer \cup \IHor)\rfloor +3$ bins.
    
    Note that the number of vertical containers per bin is bounded by $\frac{1}{\delta} + |\SSizes_{\IVer}|$, as there can be at most $\frac{1}{\delta}$ shelves on top of each other, and per shelf a new container is opened only if all items from the previous rounded size are used up.
    The same holds for the horizontal items.
    
    The small items $\ISmall$ are also placed using NFDH. If there is a bin with an area less than $\frac14$ from the previous step that contains only horizontal items and might contain items from $\itemsHalfWidth$, we start with this bin.
Consider a bin that contains horizontal items and possibly items from $\itemsHalfWidth$, of total area less than $1/4$ (there is at most one such bin). 
This bin then contains at most large items that have a width larger than $1/2$.
Let $h_{1/2}$ be the height of the items with width larger than $1/2$. 
Note that $h_{1/2} \leq 1/2$ as otherwise the bin would contain items with area at least $1/4$.
Note that there can be at most $1/\delta$ shelves created for horizontal items, as they have a width of at least $\delta$. 
Further, as the items have at most $|\SSizes_{\IHor}|$ different widths, the profile $P^{\IHor}$ for horizontal items has at most $1/\delta +|\SSizes_{\IHor}|$ steps $\mathcal{X}_{P^{\IHor}}$. 
We create containers for small items that follow these steps, i.e., the containers have a total width of $1$, and each container spans the width of the step $x \in \mathcal{X}_{P^{\IHor}}$, and has the height $1 - P^{\IHor}(x) - h_{1/2}$. As the profile of the items with width larger than $1/2$ is monotonically non-increasing, the created containers do not violate the feasibility of the packing.
Next, the containers are shrunk to be $\mu$-aligned. This loses an area of at most $\mu \cdot 1 + 2\mu (1/\delta + |\SSizes_{\IHor}|)(1-h_{1/2})$, as the total width of the containers is bounded by 1 and their total height is bounded by $(1/\delta + |\SSizes_{\IHor}|)(1-h_{1/2})$.
After filling the containers with small items either we have no small items left, or the empty space in the containers can be bounded by $\mu \cdot 1 + \mu (1/\delta +|\SSizes_{\IHor}|)(1-h_{1/2})$.
As a consequence, the total remaining empty area
is bounded by
\[
\begin{aligned}
&\frac12 h_{1/2}
+2\mu
+3\mu\left(
    \frac1\delta
    +|\SSizes_{\IHor}|
\right)(1-h_{1/2})\\
&\quad\le
\frac12 h_{1/2}
+2\mu
+\left(3\eps^2+\frac38\right)(1-h_{1/2})\\
&\quad\le
\frac7{16}+2\mu+\frac32\eps^2
\le \frac34,
\end{aligned}
\]
where we use
$\mu/\delta\le\eps^2$,
$h_{1/2}\le 1/2$,
$\eps<1/8$, and
$\eps+\mu/\eps\le 1/4$.
    
On the other hand, if $\mu \leq \frac12$, all additional bins for small items contain an area of at least $\frac14$.
As a consequence, the items $\ILarge \cup \IVer \cup \IHor \cup \ISmall$ can be placed into $\lfloor 4\area_{\SSizes}(\ILarge \cup \IVer \cup \IHor \cup \ISmall)\rfloor + 3$ bins.
\end{proof}

Next, we have to show that we can find $\delta$ and $\mu$ such that the total area of the medium items is small. 
Although this is a standard technique (see, e.g.,~\cite{jansen2007new}), we include the proof below for the sake of completeness:

\begin{restatable}{lemma}{itemCassification}
\label{lem:creation-medium-items}
    One can find $\delta \in (\eps^{O(\nicefrac{1}{\eps})}, \eps]$ and $\mu = \eps^2\delta$ with 
    $\area(\IMed) \leq \eps \cdot \area(\items)$ in polynomial time.
\end{restatable}

\begin{proof}
    Consider the sequence $\{ \delta_k \}$, defined by $\delta_{1} = \eps^{8}$ and $\delta_{k+1}= \frac{\eps^{3}\delta_k}{2}$ for each $k \in \mathbb{N}_{\geq 1}$ and define the sets $\items_k = \{ i \in \items \mid (\delta_{k+1} \leq h(i) < \delta_k)  \vee  (\delta_{k+1} \leq w(i) < \delta_k) \}$.
    By the definition of $\items_k$, each item $i \in \items$ is contained in at most two sets $\items_{k'}$, $\items_{k''}$.
    Hence, it holds that $\sum_{k = 1}^{\nicefrac{2}{\eps}} \area(\items_k) \leq 2 \area(\items)$. By the pigeonhole principle, there has to exist one $k \in [\frac{2}{\eps}]$ with $\area(\items_k) \leq \eps \area(\items)$.
    Define $\delta$ and $\mu$ accordingly.
    Note that $\delta \geq \delta_{\nicefrac{2}{\eps}} \geq (\frac{\eps}{2})^{\nicefrac{6}{\eps} +c}$ for some constant $c \in \mathbb{R}_{>0}$.
\end{proof}

The above lemma finalizes all the ingredients we need to prove our main structural result.

\ThmkDeltaSCompliantPackings*
\begin{proof}
    Consider $\hat{\eps} > 0$ with $\hat{\eps} \in O(\eps)$.
    By \cref{lem:creation-medium-items}, it is possible to choose $\delta \in [\hat{\eps}^{O(\nicefrac{1}{\hat{\eps}})}, \hat{\eps}]$ and $\mu = \hat{\eps}^2\delta$, such that the resulting set $\IMed$ has an area of $\area(\IMed) \leq \hat{\eps} m$. 
    By \cref{lem:S-height-or-width-compliant-packings}, given $\sigma: \items \to [m]\times [0,1)$, there exists a subset $\SSizes \subseteq \ISizes \cup \Sizes$ with $|\SSizes| \in O(\frac{1}{\hat{\eps}^4})$, a subset $\items_{\rem,1}$ with $\area(\items_{\rem,1}) \in O(\hat{\eps} m)$ and an $\SSizes$-half-compliant packing $\sigma_2: \items\setminus \items_{\rem,1} \to [m_2]\times[0,1)$ where $m_2 = \lceil \frac{3}{2} m\rceil +1$.
    
    Note that $|\SSizes|\cdot \frac{1}{\hat{\eps}}\log(\frac{1}{\delta}) \in O(\frac{1}{\hat{\eps}^7})$ and that
    $\frac{\mu}{\hat{\eps}\delta} \in O(\hat{\eps})$.
    Hence, by \cref{lem:halfcompliant-to-compliant-citeable-lemma} there exist sizes 
    $\hat{\SSizes}= (\SSizes_{\ILarge},\SSizes_{\IVer},\SSizes_{\IHor})$ with $\SSizes_{\ILarge},\SSizes_{\IVer},\SSizes_{\IHor} \subseteq \ISizes \cup \Sizes$ (as $\SSizes \subseteq \ISizes \cup \Sizes$) such that for any subset $\items' \subseteq \items \setminus \items_{\rem,1}$ it holds that $\area_{\hat{\SSizes}}(\items') \in O(\area(\items'))$, $|\SSizes_{\ILarge}| \in O(|\SSizes\cup \Sizes|\cdot \frac{1}{\hat{\eps}}\log(\frac{1}{\delta}))$, $\items_{\rem,2} \subseteq \items$ with $\area_{\hat{\SSizes}}(\items_{\rem,2}) \in O(\hat{\eps} m)$, and $|\SSizes_{\IVer}|,|\SSizes_{\IHor}| \in O(\frac{1}{\hat{\eps}}\log(\frac{1}{\delta}))$ such that
    the packing $\sigma_2: \items\setminus \items_{\rem,1} \to [m_2]\times [0,1)$ can be transformed into a $\mu$-aligned $(\frac{1}{\hat{\eps}\delta},\hat{\SSizes})$-container packing $\sigma_3: \items\setminus (\items_{\rem,1} \cup \items_{\rem,2}) \to [m_2]\times [0,1)$. Note that $\frac{1}{\hat{\eps}\delta} \in O(\frac{\eps}{\mu})$, as $\mu = \hat{\eps}^2\delta$ and $\hat{\eps} \in O(\eps)$; and hence $\sigma_3$ is a $\mu$-aligned $(\frac{\eps}{\mu},\hat{\SSizes})$-container packing.
    Note that we can create the property $\area_{\hat{\SSizes}}(\items_{\rem,1}) \in O(\area(\items_{\rem,1}))$ by joining $\Sizes$ to $\SSizes_{\ILarge}$ and using the rounding from \cref{lem:fractional-geometric-grouping} on the vertical and horizontal items in $\items_{\rem,1}$ and joining them to $\SSizes_{\IVer}$ and $\SSizes_{\IHor}$, which at most doubles the size of the set.

    Note that $\mu(|\SSizes_{\IVer}|+|\SSizes_{\IHor}|) \in O(\frac{\mu}{\hat{\eps}}\log(\frac{1}{\delta})) = O(\hat{\eps}\delta\log(\frac{1}{\delta})) \subseteq O(\hat{\eps})$.
    By choosing $\hat{\eps} \in O(\eps)$ small enough, it holds that $\mu |\SSizes_{\IHor}| \leq 1/8$ and $\mu |\SSizes_{\IVer}| \leq 1/8$. Hence it is possible to combine \cref{lem:greedy-bin-layout} and \cref{lem:placing-medium-items} to place the items in $\items_{\rem,1} \cup \items_{\rem,2} \setminus \IMed$ and $\IMed$ respectively. They are placed into at most $\lfloor4 \area_{\hat{\SSizes}}(\items_{\rem,1} \cup \items_{\rem,2})\rfloor + 5 = \lfloor4 O(\hat{\eps} m)\rfloor + 5$ bins.
    By choosing $\hat{\eps} \in O(\eps)$ small enough, the total number of used bins is bounded by $\lceil \frac{3}{2} m\rceil + \lfloor \eps m \rfloor + 6$.
\end{proof}

%
%
%

\section{Packing into \texorpdfstring{$(\frac{3}{2}+\eps)\opt + O(1)$}{(3/2+ε)OPT + O(1)} bins}
\label{sec:three-half-asymptotic-approximation}

\begin{definition}[Bin configuration]
    Consider a $\mu$-aligned $(k,\SSizes)$-container packing
    $\sigma : \items \to [m]\times[0,1)$.
    For a bin $\bin\in[m]$, the \emph{$\SSizes$-bin configuration} of $\bin$
    is the vector
    $C=(C_{(s,s')},C_{v,s},C_{h,s},C_{\ISmall})_{s,s'\in\SSizes}$,
    whose entries are defined as follows.
    For every $s,s'\in\SSizes$, the entry
        $C_{(s,s')}$ is the number of large items $i$ in $\bin$
        with $h_{\SSizes}(i) = s$ and $w_{\SSizes}(i) = s'$.
    For every $s\in\SSizes$, the entry
        $C_{v,s}$ satisfies that the total width of containers for vertical items with height $s$ is given by $\mu C_{v,s}$.
    For every $s\in\SSizes$, the entry
        $C_{h,s}$ satisfies that the total height of containers of horizontal items
        with widths $s$ is given by $\mu C_{h,s}$.
    The entry $C_{\ISmall}$ defines the total area of small containers to be $\mu^2 C_\ISmall$.
    Denote by $\mathcal{C}_{\SSizes}$ the set of all $\SSizes$-bin configurations.

    Each configuration has $|\SSizes|^2+2|\SSizes|+1=O(|\SSizes|^2)$ entries.
    Since there are $|\SSizes|^2$ rounded types of large items and every large
    item has area at least $\delta^2$, each entry $C_{(s,s')}$ is bounded by
    $\frac{1}{\delta^2}$.
    Moreover, the total width (respectively height) of vertical
    (respectively horizontal) items with a fixed rounded size is at most $\frac{1}{\delta}$,
    while each unit in the corresponding entry represents $\mu$ width
    (respectively height). Hence,
    $C_{v,s},C_{h,s}\le \frac{1}{\delta\mu}$.
    Consequently, the number of possible bin configurations is bounded by
    $|\mathcal{C}_{\SSizes}| \leq \left(\frac{1}{\delta^2}\right)^{|\SSizes|^2}
    \left(\frac{1}{\delta\mu}\right)^{2|\SSizes|}\cdot \frac{1}{\mu^2}
    \le
    \left(\frac{1}{\delta\mu}\right)^{O(|\SSizes|^2)}$.

\end{definition}

\begin{lemma}
    The number of $\mu$-aligned $(k,\SSizes)$-layouts is bounded by $(\nicefrac{|\SSizes|}{\mu})^{O(\nicefrac{k}{\delta^2} + \nicefrac{1}{\delta^3})}$.
\end{lemma}
\begin{proof}
Assume $\SSizes = (\SSizes_{\ILarge},\SSizes_{\IVer},\SSizes_{\IHor})$ and denote $|\SSizes| = |\SSizes_{\ILarge}|+|\SSizes_{\IVer}|+|\SSizes_{\IHor}|$.
There are at most $O(\frac{k}{\delta})$ vertical and horizontal containers, at most $O(k)$ small containers, and at most $\frac{1}{\delta^2}$ large items.
The width of each vertical container is a multiple of $\mu$, and it can have a width of at most $1$, i.e., the container can have one of $O(\frac{1}{\mu})$ different widths.
Each container also has a height in $\SSizes_{\IVer}$.
Further, each vertical container starts at a multiple of $\mu$. 
As a consequence, each layout has one of $\left(\frac{|\SSizes_{\IVer}|}{\mu^2}\right)^{O(\nicefrac{k}{\delta})} = \left(\frac{|\SSizes_{\IVer}|}{\mu}\right)^{O(\nicefrac{k}{\delta})}$ possibilities to distribute the vertical items.
    
The small containers have a width and a height that are multiples of $\mu$. 
Further, they start at multiples of $\mu$.
Hence, there are at most $(\frac{1}{\mu^3})^{O(k)} = \frac{1}{(\mu^{O(k)})}$ possibilities to distribute the containers of small items.

The large items and horizontal containers start at values from $\SSizes^{\oplus \nicefrac{1}{\delta}} \oplus (\mu \mathbb{Z} \cap [0,1])$.
Note that $|\SSizes^{\oplus \nicefrac{1}{\delta}} \oplus (\mu \mathbb{Z} \cap [0,1])| \in O(\frac{|\SSizes|^{\nicefrac{1}{\delta}}}{\mu})$.
As a consequence, for each container for horizontal items, we make one of $|\SSizes_{\IHor}|\cdot O(\frac{1}{\mu}) \cdot O(\frac{|\SSizes|^{\nicefrac{1}{\delta}}}{\mu}) = \frac{|\SSizes|^{O(\nicefrac{1}{\delta})}}{\mu^2}$ choices to place it.

Finally, the large items have $|\SSizes|^2$ possible size configurations, and we have to select $\frac{1}{\delta^2}$ of them. As they start at one of $O(\frac{|\SSizes|^{\nicefrac{1}{\delta}}}{\mu})$ positions, the number of choices for large items is bounded by 
$\left(|\SSizes|^2\cdot O(\frac{|\SSizes|^{\nicefrac{1}{\delta}}}{\mu})\right)^{O(\nicefrac{1}{\delta^2})}$

    Therefore, the total number of $\mu$-aligned $(k,\SSizes)$-layouts is bounded by 
    $\left(\frac{|\SSizes|}{\mu}\right)^{O(\nicefrac{k}{\delta^2} + \nicefrac{1}{\delta^3})}$.
\end{proof}

We denote the set of all $\mu$-aligned $(k,\SSizes)$-layouts as $\Lambda_{k,\SSizes}$
and
say a bin configuration $C \in \mathcal{C}_{\SSizes}$ admits a $\mu$-aligned $(k,\SSizes)$-layout if there exists a layout in $\Lambda_{k,\SSizes}$ that can be transformed into the same bin configuration by adding up the corresponding container numbers, heights, widths, and areas.
Denote by $\mathcal{C}_{k,\SSizes}$ the set of all bin configurations that admit a $\mu$-aligned $(k,\SSizes)$-layout.
We say that a multiset $\mathcal{C} \subseteq \mathcal{C}_{k,\SSizes}$ of bin configurations covers $\items$ if
(i) for each type of $\SSizes$-rounded large item, the configurations reserve at least as many slots as there are such items in $\items$;
(ii) for each $s\in\SSizes$, the configurations provide at least the total width of vertical items with rounded height $s$ and the total height of horizontal items with rounded width $s$; and
(iii) the configurations provide at least the total area of the small items.

\begin{lemma}
\label{lem:Conf_lp-solution-to-packing}
    Let $k \in \mathbb{N}$ with $\mu k \in O(\eps)$, let $\items$ be a set of items, and $\SSizes = (\SSizes_{\ILarge},\SSizes_{\IVer},\SSizes_{\IHor})$ be a size vector with $\mu|\SSizes_{\IVer}|, \mu|\SSizes_{\IHor}| \leq 1/8$.
    Further, let $\mathcal{C}$ be a multiset of bin configurations from
    $\mathcal{C}_{k,\SSizes}$.
    Suppose that there exists a subset $\items' \subseteq \items$ such that
    the configurations in $\mathcal{C}$ cover $\items'$, and
    $\area(\items\setminus\items') \in O(\eps |\mathcal{C}|)$.
    
    Then, in polynomial time, the items in $\items$ can be packed into the
    bin layouts corresponding to the configurations in $\mathcal{C}$ and
    at most $O(\eps |\mathcal{C}|) +O(1)$ additional bins.
\end{lemma}
\begin{proof}
    We iterate over the configurations and greedily fill the containers in the corresponding 
    layouts with items from $\items$.
    Note that any container $c$ for vertical items has an empty width of at most $\mu$, or all vertical items with rounded height $h(c)$ can be packed.
    Similarly, the empty height in any container $c$ for horizontal items is bounded by $\mu$ or all horizontal items with rounded width $w(c)$ can be packed.
    Remember that in the $(k,\SSizes)$-layout, the total height of vertical containers and the total width of horizontal containers are bounded by $O(k)$.
    Hence, the total area of vertical items and horizontal items that cannot be packed is bounded by $O(k \cdot \mu \cdot |\mathcal{C}| +\eps |\mathcal{C}|) = O(\eps |\mathcal{C}|)$.
    Note that all covered large items can be packed.
    It remains to pack the small items. 
    They are placed into their containers using NFDH. 
    As a consequence, by \cref{NFDH}, each small container $c$ contains small items with total area at least $(h(c)-\mu)(w(c) -\mu)$ or all small items can be packed.
    As $h(c) \leq 1$ and $w(c) \leq 1$ and there are at most $k$ containers per bin layout,
    the total area of small items that cannot be packed is bounded by $O(\mu \cdot k \cdot |\mathcal{C}| + \eps |\mathcal{C}|) = O(\eps |\mathcal{C}|)$. 
    
    We use the algorithm from \cref{lem:placing-medium-items} and \cref{lem:greedy-bin-layout} to place the medium and other residual items with area at most $O(\eps |\mathcal{C}|)$ into $O(\eps |\mathcal{C}|) +O(1)$ bins.
\end{proof}

The algorithm described in the proof of \cref{lem:Conf_lp-solution-to-packing} is the essential ingredient for the proof of the next two theorems.

\ThmRoundingBasedAlgorithm*

\begin{proof}
    Given $\items$ and $\eps$, the algorithm first determines suitable values for $\delta$ and $\mu$ and computes the partition of $\items$ into $\ILarge, \IHor, \IVer, \IMed$, and $\ISmall$. 
    It enumerates all possible sets $\SSizes = (\SSizes_{\ILarge},\SSizes_{\IVer},\SSizes_{\IHor})$ with $|\SSizes_{\ILarge}|,|\SSizes_{\IVer}|,|\SSizes_{\IHor}| \in O_{\eps}(1)$.
    For each of them, it computes the sets $\Lambda_{\frac{\eps}{\mu},\SSizes}$ and $\mathcal{C}_{\frac{\eps}{\mu},\SSizes}$, which can be done in polynomial time.
    Then it finds the smallest multiset $\mathcal{C}$ of bin configurations from $\mathcal{C}_{\frac{\eps}{\mu},\SSizes}$ that covers all items except for a set $\items'$ with $\area(\items') \in O(\eps \area(\items))$. 
    This can be done by simply enumerating all possible sets of configurations or using a configuration LP.
    Note that $|\mathcal{C}| \leq \alpha \opt(\items) +\beta$ by the properties of the lemma statement.
    
    Then it computes the packing using the algorithm described in the proof of \cref{lem:Conf_lp-solution-to-packing}. 
    Note that this algorithm works if $\eps$ is small enough and also places the medium items.
    The size of the resulting packing is bounded by $(1 + O(\eps))(\alpha \opt(\items) +\beta)$. By scaling $\eps$ down suitably before the first step, the size of the solution can be bounded by $(\alpha +\eps)\opt(\items) +O(\beta)$.
\end{proof}

Note that in the structural result \cref{thm:structural-theorem}, the number of additional bins increases because the medium items cannot be paired with the residual items due to the definition of a bin layout. 
In the algorithm, however, we can utilize \cref{lem:placing-medium-items} directly and pair medium items with others, resulting in a smaller additive constant. 

\ThmRoundingBasedAlgorithmThreeHalf*
\begin{proof}
    Combining \cref{lem:S-height-or-width-compliant-packings} and \cref{lem:halfcompliant-to-compliant-citeable-lemma}, we know that for suitable values of $\delta$ and $\mu$ any packing $\sigma: \items \to [m]\times [0,1)$ can be transformed into a $(\frac{1}{\eps\delta},\SSizes)$-container packing $\sigma_2: \items \setminus \items_{\rem} \to [m_2]\times [0,1)$ where $\area(\items_{\rem}) \in O(\eps m)$ and $m_2 \leq \lceil \frac{3}{2} m\rceil +1$.
    Note that for any feasible packing it holds that $m \geq \area(\items)$.

    In the first step, the algorithm uses a suitable scalar $c \in \mathbb{N}$ and scales $\hat{\eps} = \frac{\eps}{c}$. 

    Next, the algorithm finds suitable values for $\delta, \mu$ with $\mu = \hat{\eps}^2\delta$, and $\delta < \hat{\eps}$ small enough, such that after the corresponding partitioning into large, vertical, horizontal, medium and small items, it holds that $\area(\IMed) \in O(\eps \area(\items))$.
    Next, the algorithm finds in polynomial time the smallest multiset of configurations $\mathcal{C}$ with $|\mathcal{C}| \in [\area(\items),4\area(\items) +2] \cap \mathbb{N}$ such that all items except for a subset of items with total area at most $\hat{\eps}|\mathcal{C}|$ (note that $|\mathcal{C}| \geq \area(\items)$) can be placed inside the configurations. 
    This can be done by enumerating all possible sets of configurations $\mathcal{C}$. As the largest possible multiset of configurations has size $n$ and there are at most $O_{\eps}(1)$ different configurations, this can be done in time $n^{O_{\eps}(1)}$.

    By \cref{lem:halfcompliant-to-compliant-citeable-lemma} and \cref{thm:structural-theorem}, for the minimal such $\mathcal{C}$ it holds that $|\mathcal{C}| \leq \lceil \frac{3}{2} \opt(\items)\rceil +1$. 
    The non-placed items, which have an area of $O(\hat{\eps}|\mathcal{C}|)$, can be placed into $\lfloor O(\hat{\eps}|\mathcal{C}|)\rfloor + 2 \leq \lfloor \eps \opt(\items)\rfloor + 2$ bins by \cref{lem:placing-medium-items} using the right scalar $c$.
    As a consequence, the algorithm places all items into $\lceil\frac{3}{2}\opt(\items)\rceil + \lfloor \eps \opt(\items)\rfloor + 3 \leq (\frac{3}{2} + \eps)\opt + 4$ bins.
\end{proof}

\section{Demand Knapsack}
\label{sec:demand-knapsack}
To distinguish the optimum of the Demand Knapsack problem from the optimum of the Demand Bin Packing problem, we write $\opt_{DKP}$ to denote the optimum of the Demand Knapsack problem.
Our result for Demand Knapsack relies mainly on the fact that the structural result can be transferred to a single bin, as stated in \cref{lem:demand-knapsack-restructuring}.

\begin{lemma}
\label{lem:demand-knapsack-restructuring}
    Let $\sigma: \items \to [m] \times [0,1)$ be a packing of items $\items$ into $m$ bins and $\eps > 0$. 
    There exist $\delta,\mu$ with $\delta > \eps^{O(\nicefrac{1}{\eps})}$, a set of sizes $\SSizes_{\ILarge},\SSizes_{\IVer},\SSizes_{\IHor} \subseteq \ISizes \cup \Sizes$ with $|\SSizes_{\ILarge}| \leq \frac{2 m}{\delta^2}$ and $|\SSizes_{\IHor}|,|\SSizes_{\IVer}| \in O(\frac{1}{\eps} \log(\frac{1}{\delta}))$, a subset $\items_{\rem} \subseteq \items$ with $\area(\items_{\rem}) \in O(\eps m)$, and a packing $\hat{\sigma}: \items\setminus\items_{\rem} \to [m] \times [0,1)$ that has a $\mu$-aligned $(\frac{1}{\delta\eps},(\SSizes_{\ILarge},\SSizes_{\IVer},\SSizes_{\IHor}))$-layout.
\end{lemma}
\begin{proof}
    Consider the sequence $\delta_0 = \eps^2$, $\delta_{j} = \eps^2\delta_{j-1}$ for $j \in \mathbb{N}_+$.
    By the pigeonhole principle, there exists an index $j \in [0, \frac{2}{\eps}-1] \cap \mathbb{N}$ with $\area(\{i \in \items \mid (w(i) \in (\delta_{j+1},\delta_{j}]) \lor (h(i) \in (\delta_{j+1},\delta_{j}] ) \}) \leq \eps \area(\items) \subseteq O(\eps m)$.
    Define $\delta = \delta_{j}$ and $\mu = \delta_{j+1}$ and partition the set $\items$ into $\ILarge$, $\IHor$, $\IVer$, $\IMed$, and $\ISmall$ accordingly, and remove the medium items from the bin. 
    Note that $\mu \geq \eps^{2+\nicefrac{4}{\eps}}$.
    
    By \cref{lem:fractional-geometric-grouping}, the heights of $\IVer$ and the widths of $\IHor$ can be rounded to $O(\frac{1}{\eps} \log(\frac{1}{\delta})) = O(\frac{1}{\eps^2}\log(\frac{1}{\eps}))$ sizes, 
    such that all items can be placed fractionally into the bins $[m]$, except for $\items_{\rem,1} \subseteq \IVer \cup \IHor$ with $\area(\items_{\rem,1}) \in O(\eps \area(\IVer \cup \IHor)) \subseteq O(\eps m)$.
    Let $\sigma_2$ denote this fractional packing.
    Let $\SSizes_{\IVer}$ and $\SSizes_{\IHor}$ denote the set of rounded heights and rounded widths, respectively.
    Further, define $\SSizes_{\ILarge} = \{w(i),h(i) \mid i \in \ILarge\}$.
    Since each bin can contain items with a total area of at most $1$ and each large item has an area of at least $\delta^2$, the number of large items per bin is bounded by $\frac{1}{\delta^2}$.
    As a consequence, it holds that $|\SSizes_{\ILarge}| \leq \frac{2m}{\delta^2}$, as each item contributes at most two sizes.
    As each item in $\ILarge\cup \IHor\cup\IVer$ is rounded up to a value in $ \SSizes_{\ILarge},\SSizes_{\IVer}$, or $\SSizes_{\IHor}$, the packing $\sigma_2$ is $(\SSizes_{\ILarge},\SSizes_{\IVer},\SSizes_{\IHor})$-compliant.
    
    By \cref{lem:create-layout}, there exists a fractional subset $\items_{\rem,2} \subseteq \items$ with $\area(\items_{\rem,2}) \in O(\eps m)$, and
    a fractional packing $\sigma_3: \items\setminus(\IMed\cup  \items_{\rem,1} \cup \items_{\rem,2})  \to [m]\times [0,1)$ that has a $(|\SSizes_{\IVer}| + |\SSizes_{\IHor}|+\frac{1}{\eps\delta},\SSizes)$-layout.
    As $|\SSizes_{\IVer}|,|\SSizes_{\IHor}| \in O(\frac{1}{\eps\delta})$, the bin in fact has a $(\frac{1}{\eps\delta},\SSizes)$-layout. Using \cref{lem:to-aligned-layout}, the layout can be transformed to be $ \mu$-aligned. 
    This removes another set of items $\items_{\rem,3}$ with $\area(\items_{\rem,3}) \in O(\eps m)$.
    
    Next, the packing $\sigma_3$ is transformed into a non-fractional packing $\hat{\sigma}$: 
    As $\mu \cdot (|\SSizes_{\IVer}| + |\SSizes_{\IHor}| +\frac{1}{\eps\delta}) = O(\eps )$, by \cref{lem:fractional-layout-to-non-fractional-layout}, 
    there exists a set $\items_{\rem,4} \subseteq \items$ with $\area(\items_{\rem,4}) \in O( m\eps)$ and a packing $\hat{\sigma} : \items\setminus(\IMed\cup 
    \items_{\rem,1} \cup \items_{\rem,2}\cup \items_{\rem,3} \cup \items_{\rem,4}) \to [m] \times [0,1)$ that is non-fractional.
    Defining $\items_{\rem} = \IMed\cup \items_{\rem,1} \cup \items_{\rem,2}\cup \items_{\rem,3} \cup \items_{\rem,4}$ concludes the proof of the lemma.
\end{proof}

The idea of the algorithm is to guess the values in the sets $\SSizes_{\ILarge},\SSizes_{\IHor}$, and $\SSizes_{\IVer}$, as well as to iterate over all possible layouts for these guesses. 
The layouts are then filled greedily with the most profitable items; see \cref{alg:2D-knapsack-algorithm}.

\begin{algorithm}[ht]
    \caption{The knapsack algorithm}
    \label{alg:2D-knapsack-algorithm}
    \DontPrintSemicolon
    \SetAlgoLined
    \SetAlgoNoEnd
    \KwIn{set of items $\items$, $\eps > 0$, $r> 1$}
    \KwOut{A packing with profit at least $\opt_{DKP}(\items)-\eps$}
    Choose $\hat{\eps} \leq c \frac{\eps}{r}$, for a small enough constant $c$ such that $\frac{1}{\hat{\eps}} \in \mathbb{N}$\;
    Find $\delta_0 \leftarrow \hat{\eps}^2$\; 
    \ForEach{$k = 1$ to $\frac{2}{\hat{\eps}}$}{%
        $\delta_k \leftarrow \hat{\eps}^{2} \delta_{k-1}$; $\delta \gets \delta_{k-1}$; $\mu \gets \delta_k$ \;
        Compute the partition of $\items$ into $\ILarge, \IHor, \IVer, \IMed$, and $\ISmall$ using $\delta$ and  $\mu$\;
        \ForEach{$\ILarge' \subseteq \ILarge$ with $|\ILarge'| \leq \frac{1}{\delta_k^2}$}{
            \ForEach{$\SSizes_{\IHor} \subseteq \Widths$ and $\SSizes_{\IVer} \subseteq\Heights$ with $|\SSizes_{\IHor}|, |\SSizes_{\IVer}| \in O(\frac{1}{\hat{\eps}^3})$}{%
                Round up heights of items in $\IVer$ to the next larger value in $\SSizes_{\IVer}$\;
                Round up widths of items in $\IHor$ to the next larger value in $\SSizes_{\IHor}$\;
                Define $\SSizes = (\{w(i),h(i)\mid i \in \ILarge'\},\SSizes_{\IVer},\SSizes_{\IHor})$\;
                \ForEach{$\mu$-aligned $(\frac{1}{\hat{\eps}\delta_k}, \SSizes)$-layout $\ell$}{
                    Find $\hat{\items} \subseteq \items$ and a packing $\sigma:\hat{\items} \to \{\bin\} \times [0,1)$ into the layout $\ell$ with profit at least $p(\hat{\items}) \geq \opt(\ell) -O(r \hat{\eps})$ and save the one with the largest profit, where $\opt(\ell)$ denotes the largest profit that can be packed when using the layout $\ell$ given items $\items$.
                }
            }
        }
    }
    \Return $\sigma$
\end{algorithm}

\KnapsackTheorem*
\begin{proof}
    We will prove that \cref{alg:2D-knapsack-algorithm} is such an algorithm.
    Let $\items' \subseteq \items$ be a set with $\sum_{i \in \items'}p(i) = \opt_{DKP}(\items)$ such that a feasible packing $\sigma: \items' \to [m]\times [0,1)$ exists.
    By \cref{lem:demand-knapsack-restructuring}, for each $\hat{\eps} > 0$, there exist $\delta,\mu >0$, a subset $\items_{\rem} \subseteq \items'$ with $\area(\items_{\rem}) \in O(\hat{\eps})$, and  a packing 
    $\sigma': \items'\setminus \items_{\rem} \to [1]\times [0,1)$ 
    that has a $(\frac{1}{\hat{\eps}\delta},\SSizes)$-layout $\ell$ for sizes $\SSizes =  (\SSizes_{\ILarge},\SSizes_{\IVer},\SSizes_{\IHor})$ with $\SSizes_{\ILarge},\SSizes_{\IVer},\SSizes_{\IHor} \subseteq \ISizes \cup \Sizes$, $|\SSizes_{\IVer}|,|\SSizes_{\IHor}| \in O(\frac{1}{\hat{\eps}}\log(\frac{1}{\delta}))$, and $|\SSizes_{\ILarge}| \leq \frac{1}{\delta^2}$.
    Denote $\items'' = \items'\setminus \items_{\rem}$.
    For any choice of $\hat{\eps}$, it holds that 
    \begin{align*}
        p(\items'') &= \sum_{i \in \items''} p(i) \geq \opt_{DKP}(\items) - \sum_{i \in \items_{\rem}} p(i)
        \geq \opt_{DKP}(\items) - \sum_{i \in \items_{\rem}} r \area(i) \\
        &\geq \opt_{DKP}(\items) - r \area(\items_{\rem})
        \quad \geq \quad \opt_{DKP}(\items) - O(r\hat{\eps}).
    \end{align*}

    Note that the heights of the vertical items and the widths of the horizontal items are rounded to at most $O\left(\frac{1}{\hat{\eps}^2}
       \log\left(\frac{1}{\hat{\eps}}\right)\right)$ sizes. 
    Further, each layout can contain at most $\frac{1}{\delta^2}$ large items. 
    Therefore, \cref{alg:2D-knapsack-algorithm} will find the correct sizes and large items for the $(\frac{1}{\hat{\eps}\delta},\SSizes)$-layout $\ell$ in polynomial time. 
    
    To determine the items to be placed in the layout, we consider $s \in \SSizes$ from small to large and iteratively select vertical and horizontal items that have not yet been selected. 
    For each $s \in \SSizes_{\IHor}\cup\SSizes_{\IVer}$, let $\mathcal{K}_{s,\IHor,\ell}$ denote the set of horizontal containers with width $s$ and analogously denote by $\mathcal{K}_{s,\IVer,\ell}$ the set of vertical containers with height $s$.
    For each $s\in \SSizes_{\IVer}$ and each $c \in \mathcal{K}_{s,\IVer,\ell}$,
    we greedily select the most profitable items $i \in \IVer$ with height $h_{\SSizes_\IVer}(i) = s$, i.e., the items with the largest value $\frac{p(i)}{\area_{\SSizes_\IVer}(i)}$, until we reach a width in $[w(c)-\mu, w(c)]$ (and do the same for horizontal items).
    Note that if we fill the residual empty space in each container with fractional items, for the correct guess of containers, it holds that the profit of the selected vertical and horizontal items is at least as large as the profit of the vertical and horizontal items in $\items''$ in the container packing.

    Let $\IVer_{\ell}$ denote the set of non-fractional items selected for the vertical items and $\IHor_{\ell}$ be the set of selected non-fractional horizontal items.
    As the total height of the vertical containers is bounded by $O(\frac{1}{\hat{\eps}\delta})$, the rounded area of the fractional items in the containers is bounded by $\mu O(\frac{1}{\hat{\eps}\delta}) = O(\hat{\eps})$ and similarly the rounded area of the fractional items in the horizontal containers is bounded by $\mu O(\frac{1}{\hat{\eps}\delta}) = O(\hat{\eps})$. 
    As $p(i) \leq r \area(i) \leq r \area_{\SSizes_{\IHor}}(i)$ for horizontal and $p(i) \leq r \area(i) \leq r \area_{\SSizes_{\IVer}}(i)$ for vertical items, the profit lost due to the fractional items is bounded by $O(r\hat{\eps})$.
    As in each step the most profitable items have been selected, it holds that $p(\IVer_{\ell} \cup \IHor_{\ell}) \geq p(\items''\cap (\IVer \cup \IHor)) - O(r\hat{\eps})$.
    
    Let $\mathcal{K}_{\ISmall,\ell}$ denote the set of containers for small items.
    For each container $c \in \mathcal{K}_{\ISmall,\ell}$, we greedily select from the remaining small items in non-increasing order of $\frac{p(i)}{\area(i)}$ until we have collected items with a total area of $\area(c) - \mu (h(c) + w(c))$, and place them with the NFDH algorithm. 
    In each container, there remains an empty area of at most $\mu (h(c)+w(c))$. 
    Denote by $\ISmall_{\ell}$ the set of selected small items.
    As the small containers have a total height and width of at most $O(\frac{1}{\hat{\eps}\delta})$, it holds that 
    $p(\items'' \cap \ISmall) \leq p(\ISmall_{\ell}) + r\mu O(\frac{1}{\hat{\eps}\delta})$.
    Hence, we lose a total profit of at most $O(r \hat{\eps})$ for the small items.
    
    Therefore, in total, we place items with a profit of at least \[p(\items'') - O(r \hat{\eps}) \geq \opt_{DKP}(\items) - O(r \hat{\eps}) = \opt_{DKP}(\items) -  \hat{c} \cdot r \hat{\eps}\] for some constant $\hat{c}\geq 1$. 
    As a consequence, there exists a small enough constant $c \in (0,1)$ such that $\hat{c} \cdot r \hat{\eps} \leq \eps$ when defining $\hat{\eps} = c \frac{\eps}{r}$.
\end{proof}

\section{Packing into \texorpdfstring{$(1+\ln(\frac32)+\eps)\opt + O_{\eps}(1)$}{(1+ln(3/2)+ε)OPT + Oε(1)} bins}
\label{sec:improved-asymptotic-algorithm}

In this section, we describe the details of the Round-and-Approx framework. 
Here, an event occurs \emph{with high probability} (w.h.p.) if it
occurs with probability at least $1-\exp(-\Omega_\eps(\opt(\items)))$.

\subsection {Configuration LP for Demand Bin Packing}
A {\em configuration} is a feasible (demand) packing of a bin.
Let $\calC$ be the set of all configurations for an input instance $\items$.
We define the standard configuration LP, $\CLP(\items)$, as 
\begin{equation}
\label{confLP}
    \min \left\{\, \sum_{C \in \mathcal{C}} x_C \ : \  \sum_{C \ni i} x_C \ge 1 \ \forall i \in \items,\ x_C \ge 0 \ \forall C \in \mathcal{C} \,\right\}.
\end{equation}
Here, the packing problem is formulated as a
set covering problem, with constraints ensuring that each item is covered by at least one configuration.
A similar LP is standard in classical (1D) Bin Packing \cite{karmarkar1982efficient}. 
As the number of configurations can be exponential in the size of the input, typically one uses a separation oracle for its LP dual, which is defined as
\[
    \max \left\{\, \sum_{i \in \items} p_i \ : \ \sum_{i \in C} p_i \le 1 \ \forall C \in \mathcal{C},\ p_i \ge 0 \ \forall i \in \items \,\right\}.
\]
For classical Bin Packing, the separation problem for the dual is the standard Knapsack problem. However, for Demand Bin Packing, the separation problem is the Demand Knapsack problem, for which we do not know any PTAS.
Inspired by a similar approach for 2D Bin Packing and the 2D Knapsack problem \cite{bansal2009structural}, we show that using an asymptotic PTAS for a variant of Demand Knapsack (see \cref{sec:demand-knapsack}), we can solve the configuration LP within $(1+\eps)$ accuracy.  

%
%
%

\subsubsection{Solving the LP}
\label{sec:proving-aptas}

In this subsection, we prove \cref{thm:confLPptas}.

\confLPptas*

In order to prove the above theorem, we impose an additional upper bound on the dual variables, thus considering a slightly modified dual LP
\begin{equation}
\label{primal-LP}
    \max \left\{\, \sum_{i \in \items} p_i \ : \ \sum_{i \in C} p_i \le 1 \ \forall C \in \mathcal{C},\ 0\le p_i \le 4\area(i) \ \forall i \in \items \,\right\},
\end{equation}
where $a(i)=w(i) h(i)$ denotes the area of item $i$. 
The corresponding primal problem is
\begin{equation}
\label{confLP-new}
    \min \left\{\, \sum_{C \in \mathcal{C}} x_C +\sum_{i\in \items} 4a(i)y_i \ : \  y_i+\sum_{C \ni i} x_C \ge 1 \ \forall i \in \items, \,\, x_C \ge 0 \ \forall C \in \mathcal{C}, \,\, y_i \ge 0 \ \forall i \in \items \,\right\}.
\end{equation}
We first show the following.
\begin{lemma}
\label{lem:ptas-for-conf-lp}
    There exists a PTAS for solving \eqref{confLP-new}.
\end{lemma}
\begin{proof}
    In order to obtain a PTAS for \eqref{confLP-new}, we need a dual separation oracle, i.e., given $p_i \in [0,4\area(i)]$, $i\in \items$, such that $\max_{C\in \mathcal{C}} \sum_{i\in C} p_i \ge 1+\epsilon$, we need to compute a configuration $\overline{C}\in \mathcal{C}$ such that $\sum_{i\in \overline{C}} p_i >1$. 
    Interpreting the $p_i$'s as the profits of the items for a Demand Knapsack instance satisfying $\opt_{\textsc{DKP}}(\items)\ge 1+\epsilon$ with item set $\items^{\ast} \subseteq \items$, our goal is to compute a solution of profit $>1$. 
    Let $\gamma = \frac{\eps}{3}$. 
    From $\items$, discard all items $i$ such that $p_i\le \gamma \area(i)$. 
    The profit loss in the optimal solution is $\leq \gamma$, since $\sum_{i\in \items^{\ast}} \area(i)\le 1$. 
    For the remaining items, the profit-to-area ratio lies in the range $[\gamma,4]$. 
    Applying \cref{thm:profit-area-ptas} to this instance with parameter $\eps^2$ will return a solution of profit $\geq (\opt_{\textsc{DKP}}(\items)\tightminus\gamma\tightminus\eps^2)>1$, and we are done.
\end{proof}

Before proving \cref{thm:confLPptas}, we need another lemma from \cite{bansal2009structural}.

\begin{lemma}[\cite{bansal2009structural}]
\label{lem:nfdh-more-than-two-bins}
    Consider a packing $\sigma: \items \to [m]\times [0,1)$ that is created using NFDH.
    If $m>2$, it holds that $\max\{\area(\items_{\sigma,1}),\area(\items_{\sigma,2})\}\ge \frac{1}{4}$. 
\end{lemma}

We are now ready to prove \cref{thm:confLPptas}.

\begin{proof}[Proof of \cref{thm:confLPptas}]
    Let $\opt$ denote the optimal value of \eqref{confLP}. 
    Since \eqref{primal-LP} is obtained by imposing additional constraints on the LP dual of \eqref{confLP}, its optimal value is at most $\opt$. 
    Therefore, the optimal value of \eqref{confLP-new} is also at most $\opt$. 
    
    Using \cref{lem:ptas-for-conf-lp}, we obtain a $(1+\eps)$-approximate solution $(x_C^*,y_i^*)$ for \eqref{confLP-new}. 
    Let $\items^* = \{i\in \items \mid y^*_i>0\}$. We pack the items of $\items^*$ into bins using NFDH. If there exists a bin containing a subset $\items'\subseteq \items^*$ with $\area(\items')\ge \frac{1}{4}$, we let $\alpha = \min_{i\in \items'} y^*_i$, and define a new solution where $y^*_i$ is decreased by $\alpha$ for all $i \in \items'$, and $x_{\items'}$ is increased by $\alpha$. It is easy to verify that the new solution is feasible and is not worse than the original solution. At the end of this iteration, at least one $y^*_i$ is decreased to $0$ from a positive value.
    
    We continue this process until we obtain a set $\items^*$ such that when $\items^*$ is packed using NFDH, all bins have area strictly less than $\frac{1}{4}$. 
    But then by \cref{lem:nfdh-more-than-two-bins}, it follows that $\items^*$ can be packed into at most $2$ bins using NFDH. 
    Let $\items'_1,\items'_2$ be the sets of items packed in the first and second bins, respectively. 
    Consider the new solution of \eqref{confLP-new} where $y^*_i$ is set to $0$ for all $i\in \items'_1\cup \items'_2$ (and therefore for all $i\in \items$), and $x_{\items'_1}, x_{\items'_2}$ are increased by $1$. 
    This is clearly a feasible solution for \eqref{confLP-new}, and hence for \eqref{confLP} since all $y_i$'s have been set to $0$, and has objective value at most $2$ larger than the previous solution. 
    Thus, we obtain an APTAS for solving \eqref{confLP}.
\end{proof} 

%
%
%

\subsection{Rounding-based Algorithms}
\label{subsec:rounding}
Now we present the framework of rounding-based algorithms for demand packing. 
Informally, most known approximation algorithms for bin packing and its generalizations are rounding-based algorithms that replace items with possibly larger items of fewer types so that the rounded-up items can be packed in a nice {\em structured} way which can be found near-optimally. 
We describe this more formally below.

\paragraph{Classification of items.}
In a rounding-based algorithm $\mathcal{A}$, given an accuracy parameter $\eps \in (0,1)$, one first defines two parameters $\lrg$ and $\sml$ with
$\eps \ge \lrg \gg \sml >0$ and classifies the items into five types: 
\begin{itemize} \parskip -0.18em
    \item \bbig: if both width and height of the item are at least $\lrg$; 
    \item \tinn:  if both width and height of the item are at most $\sml$; 
    \item \horz: if width is at least $\lrg$ and height is at most $\sml$; 
    \item \verl: if height is at least $\lrg$ and width is at most $\sml$; 
    \item \medm: if either height or width is in the range $(\sml, \lrg)$.
\end{itemize}
Note that the described $(\frac{3}{2}+\eps)$-approximation uses exactly this distribution of items.

\paragraph{Packing of medium items.}
Now, using a standard shifting argument, one can find $\lrg$ and $\sml$ such that the total area of medium items $\IMed$ is at most $\eps \area(\items)$, and thus they can be packed into $O(\eps \opt(\items))$ additional bins. 
In our case, we pack medium items using \cref{lem:placing-medium-items}. 

\paragraph{Rounding of large dimensions of other items.}
Then, the rounding-based algorithm rounds the large dimensions of the items in $\items \setminus \IMed$ (i.e., widths of \bbig and \horz items, and heights of \bbig and \verl items) to $O_{\eps}(1)$ values. 
Furthermore, these $O_{\eps}(1)$ values come from a set of $n^{O_{\eps}(1)}$ possible values. 
Thus, one can {\em guess} the appropriate rounding values (by brute-force enumeration) in polynomial time. 

Now assume \bbig items are rounded to sizes $\SSizes_{\ILarge}$, the widths of \horz items are rounded to sizes $\SSizes_{\IHor}$, and the heights of \verl items are rounded to sizes $\SSizes_{\IVer}$. 
Here $|\SSizes_{\ILarge}|, |\SSizes_{\IVer}|,  |\SSizes_{\IHor}| \in O_\eps(1)$. 
The sizes of \tinn items are kept unchanged.
Let us denote the set of (rounded-up) items from $\items \setminus \IMed$ by $\Itl$. 
In our case, we first convert the original packing into an $\SSizes$-half-compliant packing using \cref{lem:S-height-or-width-compliant-packings} for some set $\SSizes$ with $|\SSizes|\in O(\frac{1}{\epsilon^4})$, and then finally obtain a packing where each item width or height that is larger than $\delta$ is rounded up to some size in a set $\SSizes_2 = (\SSizes_{\ILarge},\SSizes_{\IVer},\SSizes_{\IHor})$, with $|\SSizes_{\ILarge}|,|\SSizes_{\IVer}|,|\SSizes_{\IHor}|\in O_{\eps}(1)$, using \Cref{DBP1:lem:rounding-item-sizes}.

\paragraph{Existence of structured packing.}
Next, one shows the existence of a {\em structured}
packing of $\Itl$ into regions called {\em containers}.
The structure of the bins is restricted in such a way
that there are only $O_{\eps}(1)$ possible bin
configurations, which can be enumerated in polynomial
time.
Furthermore, the structure ensures that a fractional
packing into $m$ bins, where \horz and \verl items
are sliced along their longer dimension and \tinn
items are sliced along either axis, can be transformed
in polynomial time into a non-fractional packing
using at most $(1+O(\eps))m+O_{\eps}(1)$ bins.
For a $\rho$-approximation rounding-based algorithm,
one shows the existence of such a structured packing
of $\Itl$ into at most
$\rho(1+O(\eps))\opt(\items)+O_{\eps}(1)$ bins
for at least one of the enumerated sets of sizes
$\SSizes$.

In our case, the existence of such a structured
packing (with $\rho=\frac{3}{2}$) is established in
\cref{thm:structural-theorem}.

\paragraph{Packing of items.}
As there are only a constant number, $|\SSizes_{\ILarge}|^2$, of types of rounded-up large items and $O_{\eps}(1)$ types of containers, one can {\em guess} the structure (the configurations of containers and large items) of the optimal packing for $\Itl$. 
Then, the algorithm uses a subroutine $\Apack$ to find a near-optimal packing of $\Itl$ using standard LP techniques (or dynamic programming), such that $\Apack(\Itl) \le (1+\eps)\opt(\Itl) +O_{\eps}(1) \le (1+O(\eps))\rho \cdot \opt(\items)+O_{\eps}(1)$. 
In our case, each item width or height that is larger than $\delta$ is rounded to values in a set $\SSizes = (\SSizes_{\ILarge},\SSizes_{\IVer},\SSizes_{\IHor})$, the set of layouts is guessed, and the items are filled greedily into the guessed layouts (see \cref{sec:three-half-asymptotic-approximation}). 
Together with the packing of medium items, we obtain that the number of bins used by algorithm $\mathcal{A}$ to pack all items in $\items$ is:

\begin{equation}
    \label{eq-round}
    \mathcal{A}(\items) \le \Apack(\Itl)+ O(\eps) \opt(\items)+ O_{\eps}(1) \le \rho(1+O(\eps)) \opt(\items)+O_{\eps}(1) 
\end{equation}
One can see that our proposed $(\frac{3}{2}+\eps)$-approximation algorithm is a rounding-based algorithm.

%
%
%

\subsubsection{Properties of Rounding-based Algorithms}
Now we relate $\mathcal{A}(\items)$ with a configuration LP on instance $\Itl$.
Let $\mathcal{C}$ be the set of configurations of the rounding-based algorithm (for our algorithm, 
$\mathcal{C} = \mathcal{C}_{k,\SSizes}$ with 
$k = \lceil \eps/\mu \rceil$, see the proof of 
\cref{thm:theorem1}).
Let $\ILarge_{(s,s')}$ denote the set of \bbig items with rounded height $s$ and rounded width $s'$ for $s,s' \in \SSizes_{\ILarge}$, let $\IHor_s$ denote the set of horizontal items with rounded width $s \in \SSizes_{\IHor}$ and let $\IVer_s$ denote the set of vertical items with rounded height $s \in \SSizes_{\IVer}$.
Let $n_{(s,s')}^C$ be the number of \bbig items from $\ILarge_{(s,s')}$ in configuration $C$ for $s,s' \in \SSizes_{\ILarge}, C \in \mathcal{C}$.  
Similarly, let $h_{s}^C$ be the total height of items in $\IHor_s$ in configuration $C\in \mathcal{C}$ and $h(\IHor_s)$ be the total height of items with rounded width $s \in \SSizes_{\IHor}$.
Let $w_{s}^C$ be the total width of items from $\IVer_{s}$ in configuration $C \in \mathcal{C}$, for $s \in \SSizes_{\IVer}$, and $w(\IVer_{s})$ be the total width of items from $\IVer_{s}$ for $s \in \SSizes_{\IVer}$.
Further, let $\ISmall$ be the set of \tinn items. 
Let $a_{\ISmall}^C$ be the total area of \tinn items in configuration $C \in \mathcal{C}$.
Let $t:= (|\SSizes_{\ILarge}|^2+|\SSizes_{\IHor}|+|\SSizes_{\IVer}|+1) \in O_\eps(1)$. 
Then consider the following configuration LP $\LP(\Itl)$:
\begin{subequations} \label{confLP-rounding}
\begin{align}
    \mathrm{minimize} && \sum_{C \in \mathcal{C}} x_C &, \\
    \mathrm{subject~to}~
    && \sum_{C \in \mathcal{C}} n_{(s,s')}^C x_C & \ge |\ILarge_{(s,s')}|, &&  \forall s,s'\in \SSizes_{\ILarge}, \\
    && \sum_{C \in \mathcal{C}} h_{s}^C x_C & \ge h(\IHor_{s}), &&  \forall s\in \SSizes_{\IHor}, \\
    && \sum_{C \in \mathcal{C}} w_{s}^C x_C & \ge w(\IVer_{s}), && \forall s\in \SSizes_{\IVer}, \\
    && \sum_{C \in \mathcal{C}} a_{\ISmall}^C x_C & \ge \area(\ISmall), \\
    && x_C & \ge 0, && \forall C \in \mathcal{C}. && && &&
\end{align}
\end{subequations}
Let $\LP^*(\Itl)$ and $\ILP^*(\Itl)$
be the objective values of optimal fractional and integral solutions  
to the LP \eqref{confLP-rounding}, respectively. 
We do not compute $\LP^*(\Itl)$ within the Round-and-Approx framework,
but we use the LP to relate $\mathcal{A}(\items)$ with $\opt(\items)$.
As a basic feasible solution to the LP has a constant number of non-zero components $t = |\SSizes_{\ILarge}|^2 + |\SSizes_{\IHor}| + |\SSizes_{\IVer}| + 1$, we obtain the inequality
\begin{equation}
    \label{eq-clp}
    \ILP^*(\Itl) \le \LP^*(\Itl)+t.
\end{equation}

%
%
%

\subsection{Round-and-Approx Framework}
\label{sec:round-and-approx-packing}
The Round-and-Approx framework uses a three-stage packing approach. 
First, it packs medium items using \cref{lem:placing-medium-items}. 
Then, it packs some bins using a few iterations of randomized rounding of the configuration LP. 
In the last stage, it uses the rounded instance produced by a rounding-based ($\rho$-approximation) algorithm to pack the residual items that were not packed so far. 

Given a rounding-based algorithm with asymptotic ratio $\rho$ that rounds the items to one set of sizes $\SSizes=(\SSizes_{\ILarge}, \SSizes_{\IVer},\SSizes_{\IHor})$ from an enumerable collection $\Sigma$ of rounding sizes, do:
\begin{enumerate} \parskip -0.2em
    \item Classify the items: Pack the medium items using a simple area-based algorithm (\cref{lem:placing-medium-items}). 
    \item Solve 
    $\CLP(\items)$ in \eqref{confLP-nr1} using the APTAS for the configuration LP, which relies on the Demand Knapsack problem (\Cref{thm:confLPptas}) to obtain a (near-)optimal solution  $x^*$ with objective value $z^*=\sum_{C \in \mathcal{C}} x^*_C$.
    \item \label{rand-round-2} Randomized Rounding: For $\lceil (\ln \rho) z^* \rceil$ iterations, select a configuration $C' \in \mathcal{C}$ at random with probability $\frac{\left(x_{C'}^*\right)}{z^*}$ and pack all (the unpacked) items in $C'$ into a bin according to $C'$.
    \item Rounding-based Algorithm:  
    Let ${\items}_{\rem} \subset \items$ be the set of items not packed at the end of step~\ref{rand-round-2}.
    For each set of sizes $\SSizes =(\SSizes_{\ILarge}, \SSizes_{\IVer},\SSizes_{\IHor}) \in \Sigma$,  
    round the items in ${\items}_{\rem}$ according to $\SSizes$, i.e., for each item, any side $\geq \delta$ is rounded to a value in $\SSizes$. 
    We call the resulting rounded set ${\items}_{\rem}^{\SSizes}$.
    Then find a near-optimal packing for the set ${\items}_{\rem}^{\SSizes}$. Over all possible $\SSizes$, choose the packing of the corresponding set ${\items}_{\rem}^{\SSizes}$ that requires the minimum number of bins.
\end{enumerate}

Now we show some properties of the Round-and-Approx framework.
\begin{lemma}
\label{lem-rho}
    For any item $i \in \items$, $\mathbb{P}(i \in \items_{\rem})\le \frac{1}{\rho}$. 
\end{lemma}
\begin{proof}
    The proof follows a template similar to that in \cite{bansal2014improved}. 
    An item $i \in \items$ is in $\items_{\rem}$ if none of the configurations containing $i$ are selected in any of the $\lceil (\ln \rho) z^* \rceil$ iterations. 
    Thus, 
    \begin{align*}
        \mathbb{P}(i \in \items_{\rem})
        \le  \left( 1 - \sum_{C \ni i} \frac{x_C^*}{z^*} \right)^{\lceil (\ln \rho) z^* \rceil}  
        \le  \left( 1-\frac{1}{z^*} \right)^{(\ln \rho) z^* } 
        \le  e^{-(\ln \rho)}=\frac{1}{\rho}. 
    \end{align*}
    Here, the second inequality follows from the constraint in $\CLP(\items)$: $\sum_{C \ni i} \frac{x_C^*}{z^*} \ge \frac{1}{z^*}$, and the third inequality follows  from the fact that $\left( 1-\frac{1}{x} \right)^{xy} \le e^{-y}$ for $x\geq 1$ and $y \geq 0$.
\end{proof}

Now consider the following configuration LP $\LP(\items_{\rem}^{\SSizes})$:
\begin{subequations}
\begin{align}
    \mathrm{minimize} && \sum_{C \in \mathcal{C}} x_C &, \\
    \mathrm{subject~to}~
    && \sum_{C \in \mathcal{C}} n_{(s,s')}^C x_C & \ge |\ILarge_{(s,s')}\cap \items_{\rem}^{\SSizes}|, &&  \forall s,s'\in \SSizes_{\ILarge}, \\
    && \sum_{C \in \mathcal{C}} h_{s}^C x_C & \ge h(\IHor_{s}\cap \items_{\rem}^{\SSizes}), &&  \forall s\in \SSizes_{\IHor}, \\
    && \sum_{C \in \mathcal{C}} w_{s}^C x_C & \ge w(\IVer_{s}\cap \items_{\rem}^{\SSizes}), && \forall s\in \SSizes_{\IVer}, \\
    && \sum_{C \in \mathcal{C}} a_{\ISmall}^C x_C & \ge \area(\ISmall \cap \items_{\rem}^{\SSizes}), \\
    && x_C & \ge 0, && \forall C \in \mathcal{C}. && && &&
\end{align}
\end{subequations}

We will show that the objective value of $\LP^*(\items_{\rem}^{\SSizes})$ can be nearly bounded by $\opt(\items)$ due to the construction of $\items_{\rem}^{\SSizes}$, see \cref{lem:RnAscale}. 
We use the following lemma to show that the residual quantities (numbers of large items, heights, widths and areas per class in $\items_{\rem}^{\SSizes}$) are concentrated around their expectations, which are bounded by \cref{lem-rho}.

\begin{lemma}[Independent Bounded Difference Inequality \cite{mcdiarmid1989method}] 
\label{lem:IndBoundDiffInequality}
    Let $X_1, X_2, \dots, X_n$ be independent random variables taking values in sets
    $\mathcal{X}_1, \mathcal{X}_2, \dots, \mathcal{X}_n$, respectively.
    Let $f : \mathcal{X}_1 \times \cdots \times \mathcal{X}_n \to \mathbb{R}$
    be a function such that for each $i \in [n]$,
    \[
        \sup_{x_1,\dots,x_n,x_i'}
        \left|
        f(x_1,\dots,x_i,\dots,x_n)
        -
        f(x_1,\dots,x_i',\dots,x_n)
        \right|
        \le c_i .
    \]
    Then, for every $\tau > 0$,
    \[
        \Pr
        (
        f(X_1,\dots,X_n) - \mathbb{E}[f(X_1,\dots,X_n)] \ge \tau
        )
        \le
        \exp
        {\left(
        -\frac{2\tau^2}{\sum_{i=1}^n c_i^2}
        \right)}.
    \]
\end{lemma}

\begin{lemma}
\label{lem:RnAscale}
    With high probability, there exists a set
    $\items_{\rem,0}\subseteq\items_{\rem}^{\SSizes}$
    with
    $\area_{\SSizes}(\items_{\rem,0})
    \in O(\eps\opt(\items))+O_\eps(1)$
    such that
    $\LP^*(\items_{\rem}^{\SSizes}
        \setminus\items_{\rem,0})
        \leq \frac{1}{\rho}\LP^*(\Itl).$

\end{lemma}
\begin{proof}
    Let $\lambda = \eps/t$. From \cref{lem-rho}, for each item $i\in \items$, $\mathbb{P}(i \in \items_{\rem}) \le \frac{1}{\rho}$.
    This yields the inequalities $\mathbb{E}[|\ILarge_{(s,s')} \cap \items_{\rem}^{\SSizes}|] \le \frac{|\ILarge_{(s,s')}|}{\rho}$ for each $s,s' \in \SSizes_{\ILarge}$, 
    $\mathbb{E}[h(\IHor_s \cap \items_{\rem}^{\SSizes})] \le \frac{h({\IHor_s})}{\rho}$ for each $s \in \SSizes_{\IHor}$, 
    $\mathbb{E}[w(\IVer_s \cap \items_{\rem}^{\SSizes})] \le \frac{w({\IVer_s})}{\rho}$ for each $s \in \SSizes_{\IVer}$, 
    and 
    $\mathbb{E}[\area(\ISmall \cap \items_{\rem}^{\SSizes})] \le \frac{\area(\ISmall)}{\rho}$.
    We also show that these values are concentrated near the expectations. 
    For concentration, we use the independent bounded difference inequality, i.e., \cref{lem:IndBoundDiffInequality}.

    Note that the items present in ${\items}_{\rem}$ (and thus in $\items_{\rem}^{\SSizes}$) are a function of the selected configurations in the randomized rounding part of the Round-and-Approx framework.  Let us define $X_k$ to be the random variable corresponding to the configuration selected in the $k$-th iteration for $k \in [\lceil (\ln \rho) z^* \rceil]$.
    For each pair $s,s' \in \SSizes_{\ILarge}$, we define the following function: $f_{(s,s')}:=|\ILarge_{(s,s')} \cap \items_{\rem}^{\SSizes}|$, i.e., the number of \bbig items of type $\ILarge_{(s,s')}$ in $\items_{\rem}^{\SSizes}$. 
    Here, $f_{(s,s')}:(X_1, X_2, \dots, X_{\lceil (\ln \rho) z^* \rceil}) \rightarrow \mathbb{Z}$.
    To use the independent bounded difference inequality, let $x$ and $x'$ be ${\lceil (\ln \rho) z^* \rceil}$-dimensional vectors that differ only in one coordinate, i.e., they have selected identical configurations in all but one iteration. 
    Then, $f_{(s,s')}(x)-f_{(s,s')}(x') \le \frac{1}{\lrg^2}$ as each bin contains at most $\frac{1}{\lrg^2}$ \bbig items. 
    Hence, 
    \begin{subequations}
    \begin{equation}
        \mathbb{P}[|\ILarge_{(s,s')} \cap \items_{\rem}^{\SSizes}| - \mathbb{E}(|\ILarge_{(s,s')} \cap \items_{\rem}^{\SSizes}|)\ge \lambda z^*] \le \exp \left( \frac{-2 (\lambda z^*)^2}{\nicefrac{\lceil (\ln \rho) z^* \rceil}{\lrg^4}} \right).
    \end{equation}
    
    Similarly, we define $f_{\IVer_s}=w(\IVer_s \cap \items_{\rem}^{\SSizes}), f_{\IHor_s}=h(\IHor_s \cap \items_{\rem}^{\SSizes})$.
    As previously, $f_{\IVer_s}(x)-f_{\IVer_s}(x')\le \frac{1}{\lrg}$ as each bin contains \verl items of total width at most $\frac{1}{\lrg}$. 
    Hence, 
    \begin{equation}
        \mathbb{P}[w(\IVer_s \cap \items_{\rem}^{\SSizes}) - \mathbb{E}(w(\IVer_s \cap \items_{\rem}^{\SSizes}))\ge \lambda z^*] \le \exp \left( \frac{-2 (\lambda z^*)^2}{\nicefrac{\lceil (\ln \rho) z^* \rceil}{\lrg^2}} \right)
    \end{equation}
    and  
    \begin{equation}
        \mathbb{P}[h(\IHor_s \cap \items_{\rem}^{\SSizes}) - \mathbb{E}(h(\IHor_s \cap \items_{\rem}^{\SSizes})) \ge \lambda z^*] \le \exp \left( \frac{-2 (\lambda z^*)^2}{\nicefrac{\lceil (\ln \rho) z^* \rceil}{\lrg^2}} \right).
    \end{equation}
    \end{subequations}
    Finally, for \tinn items, define $f_{\ISmall}=\area(\ISmall \cap \items_{\rem}^{\SSizes})$; then $f_{\ISmall}(x)-f_\ISmall(x')\le 1$ as the total area of a bin is~$1$. 
    Thus,
    \begin{equation}
        \mathbb{P}[\area(\ISmall \cap \items_{\rem}^{\SSizes}) - \mathbb{E}(\area(\ISmall \cap \items_{\rem}^{\SSizes})) \ge \lambda z^*] \le \exp \left( \frac{-2 (\lambda z^*)^2}{\lceil (\ln \rho) z^* \rceil} \right).
    \end{equation}
Taking a union bound over all $t$ size classes, the probability that the
deviation exceeds $\lambda z^*$ for at least one size class is bounded by
$t \exp\left( -\frac{2(\lambda z^*)^2}{\nicefrac{\lceil(\ln \rho)z^*\rceil}{\lrg^4}}\right)$,
where we use the weakest of the above concentration bounds.
Hence, in the asymptotic case, for sufficiently large\footnote{Note that for smaller $z^*$ the objective value is in $O_{\eps}(1)$, and hence any constant approximation to the instance is absorbed into the additive term $O_{\eps}(1)$.} $z^* \gg \frac{\ln \rho \ln t}{\lambda^2\lrg^4}$,
the realized values differ from their expected values by at most
$\lambda z^*$ simultaneously for all size classes with high probability.

To compensate for the deviation from the expected values, it suffices to remove
a set of items $\items_{\rem,0} \subseteq \items_{\rem}^{\SSizes}$ that contains, from each size class, 
either all items of the class or
$\lceil \lambda z^* \rceil$ large items,
vertical items of total width in $[\lambda z^*,\lambda z^*+\mu]$,
horizontal items of total height in $[\lambda z^*,\lambda z^*+\mu]$, or
small items of total area in $[\lambda z^*,\lambda z^*+\mu^2]$, respectively.
Since the rounded width and height of each item are 
bounded by $1$ and there are $t$ size classes, the total 
rounded area of the removed items is bounded by
    $\area_{\SSizes}(\items_{\rem,0})
    \leq t(\lambda z^* + 1)
    = t\lambda z^* + t$.
Hence, as $\lambda = \eps/t$ and $t \in O_\eps(1)$, we obtain
$\area_{\SSizes}(\items_{\rem,0})
    \in O(\eps z^*) + O_\eps(1)$. Since $z^*\leq (1+\eps)\opt(\items) +2$, we obtain
$\area_{\SSizes}(\items_{\rem,0})
    \in O(\eps\opt(\items))+O_\eps(1)$.

After removing these items, with high probability, 
the right-hand side of each constraint of 
$\mathrm{LP}(\items_{\rem}^{\SSizes}\setminus\items_{\rem,0})$ 
is at most $\frac{1}{\rho}$ times the right-hand side 
of the corresponding constraint of 
$\mathrm{LP}(\items^{\SSizes})$. 
Hence, scaling an optimal solution to $\LP(\Itl)$
by $\frac{1}{\rho}$ yields a feasible solution to
$\LP(\items_{\rem}^{\SSizes}\setminus\items_{\rem,0})$.
Thus, we obtain
\[
    \LP^*(\items_{\rem}^{\SSizes}
    \setminus\items_{\rem,0})
    \leq \frac{1}{\rho}\LP^*(\Itl).
\]
\end{proof}

Next, we show that the Round-and-Approx framework achieves an asymptotic ratio of $1+\ln \rho$ for any rounding-based algorithm that satisfies the following assumptions.
\begin{theorem}
\label{thm:round-and-approx}
Let $\rho \ge 1$ and let $\Sigma$ be a collection of size vectors that can be enumerated in polynomial time. Suppose that
\begin{enumerate}[label=(\roman*),ref=(\roman*)]
    \item \label{ass:rounding-structured-packing}
    there is an $\SSizes \in \Sigma$ with
    $\LP^*(\Itl) \le \rho(1+O(\eps))\opt(\items)+O_\eps(1)$,
    \item \label{ass:rounding-packing-algorithm}
    for each $\SSizes \in \Sigma$, there is a polynomial-time algorithm
    $\Apack$ that packs any $\Stl \subseteq \Itl$ into at most
    $(1+O(\eps))\LP^*(\Stl)+O_\eps(1)$ bins, and
    \item \label{ass:rounding-area-bound}
    $\LP^*(\Stl) \le O(\area_{\SSizes}(\Stl))+O_\eps(1)$
    for all $\SSizes \in \Sigma$ and $\Stl \subseteq \Itl$.
\end{enumerate}
Then, with high probability, the Round-and-Approx framework computes in
polynomial time a packing of $\items$ into at most
$(1+\ln\rho)(1+O(\eps))\opt(\items)+O_\eps(1)$ bins.
\end{theorem}

\begin{proof}
Let $\SSizes \in \Sigma$ be as in assumption~\ref{ass:rounding-structured-packing}.
    With high probability there is a set
    $\items_{\rem,0} \subseteq \items_{\rem}^{\SSizes}$ with
    $\area_{\SSizes}(\items_{\rem,0}) \in O(\eps\opt(\items))+O_\eps(1)$ and
    $\LP^*(\items_{\rem}^{\SSizes}\setminus\items_{\rem,0})
    \le \frac{1}{\rho}\LP^*(\Itl)$ by \cref{lem:RnAscale}.
    We assume that this event occurs.
    As $\LP$ is a covering LP, the sum of feasible solutions
    for two disjoint item sets is feasible for their union.
    Hence, by assumption~\ref{ass:rounding-area-bound},
    \begin{align*}
        \LP^*(\items_{\rem}^{\SSizes})
        &\le \LP^*(\items_{\rem}^{\SSizes}\setminus\items_{\rem,0})
        + \LP^*(\items_{\rem,0})
        \le \frac{1}{\rho}\LP^*(\Itl)
        + O(\eps\opt(\items)) + O_\eps(1).
    \end{align*}
    By assumptions~\ref{ass:rounding-packing-algorithm}
    and~\ref{ass:rounding-structured-packing}, we obtain
    \begin{align*}
        \Apack(\items_{\rem}^{\SSizes})
        &\le (1+O(\eps))
        \left(\frac{1}{\rho}\LP^*(\Itl)
        + O(\eps\opt(\items))\right)+O_\eps(1)
        \le (1+O(\eps))\opt(\items)+O_\eps(1).
    \end{align*}
    By \cref{lem:placing-medium-items} and since $\area(\IMed) \le \eps\area(\items)$,
the medium items are packed into $O(\eps)\opt(\items)+2$ bins.
By \cref{thm:confLPptas}, $z^* \le (1+\eps)\CLP^*(\items)+2 \le (1+\eps)\opt(\items)+2$,
so randomized rounding uses
$\lceil(\ln\rho)z^*\rceil \le (\ln\rho)(1+\eps)\opt(\items)+O(1)$ bins.
Since the framework keeps the best packing over all $\SSizes\in\Sigma$, the last stage
uses at most $\Apack(\items_{\rem}^{\SSizes})$ bins for the $\SSizes$ from~\ref{ass:rounding-structured-packing}.
Summing up, with high probability, the total number of bins is at most
$(1+\ln\rho)(1+O(\eps))\opt(\items)+O_\eps(1)$.
\end{proof}

Combining this insight with the algorithms described in \cref{sec:three-half-asymptotic-approximation}, we can now prove \cref{thm:theorem1}.

\ThmRandomizedAsymptotic*

\begin{proof}
    We show that the assumptions of
    \cref{thm:round-and-approx} are satisfied for
    Demand Bin Packing with $\rho=\frac32$.
    By \cref{thm:structural-theorem}, there exist
    suitable values for $\mu$ and $\delta$ and a
    size vector $\SSizes$ such that an optimal
    packing of $\items$ can be transformed into a
    $\mu$-aligned $(\frac{\eps}{\mu},\SSizes)$-container
    packing using at most
    \[
        \left\lceil\frac32\opt(\items)\right\rceil
        +\lfloor\eps\opt(\items)\rfloor+6
    \]
    bins.
    Let $\Sigma$ be the set of all size vectors $\SSizes$ with $\SSizes_{\ILarge},\SSizes_{\IVer},\SSizes_{\IHor}\subseteq\ISizes\cup\Sizes$ which satisfy the cardinality bounds of \cref{thm:structural-theorem}; clearly, $|\Sigma|\le n^{O_\eps(1)}$.
    In particular, $\Sigma$ contains the size vector $\SSizes$ given by \cref{thm:structural-theorem}, required by assumption~\ref{ass:rounding-structured-packing}.

    Since $\Itl$ does not contain any medium items,
    each bin containing items from $\Itl$ corresponds
    to a configuration in
    $\mathcal{C}_{k,\SSizes}$, where
    $k=\lceil\frac{\eps}{\mu}\rceil$.
    We denote this set by $\mathcal C=\mathcal{C}_{k,\SSizes}$.
    Consequently, this packing induces a feasible
    integral solution to $\LP(\Itl)$, and hence
    \[
        \LP^*(\Itl)
        \leq \ILP^*(\Itl)
        \leq \frac32(1+O(\eps))\opt(\items)+O(1).
    \]
    We use this $\SSizes$ for assumption~\ref{ass:rounding-structured-packing}; the
    following arguments for \ref{ass:rounding-packing-algorithm} and \ref{ass:rounding-area-bound} hold for every $\SSizes \in \Sigma$.

    It remains to show that there exists a polynomial-time
    algorithm $\Apack$ satisfying the requirements of
    \cref{thm:round-and-approx}.
    To this end, consider an arbitrary rounded subset
    $\Stl\subseteq\Itl$.
    We compute an optimal basic feasible solution to
    $\LP(\Stl)$ and round up each of its non-zero
    components to the next integer.
    Since all coefficients in the LP are non-negative,
    the resulting multiset $\mathcal{C}'$ of bin
    configurations covers $\Stl$.
    Furthermore, since a basic feasible solution has
    at most $t$ non-zero components, we have
    \[
        |\mathcal{C}'|
        \leq \LP^*(\Stl)+t.
    \]

    Note that, for sufficiently small $\eps$, the
    conditions $\mu k\in O(\eps)$ and
    $\mu|\SSizes_{\IVer}|,\mu|\SSizes_{\IHor}|
    \leq \frac18$ are satisfied by our choice of
    parameters and the bounds on the cardinalities
    of the size sets.
    Hence, applying \cref{lem:Conf_lp-solution-to-packing}
    to $\Stl$ and $\mathcal{C}'$ yields a packing
    of $\Stl$ into at most
    \begin{align*}
        (1+O(\eps))|\mathcal{C}'|+O(1)
        &\leq (1+O(\eps))(\LP^*(\Stl)+t)+O(1)\\
        &\leq (1+O(\eps))\LP^*(\Stl)+O_\eps(1)
    \end{align*}
    bins, where the final inequality follows from
    $t\in O_\eps(1)$.
    Since the number of configurations is bounded
    by a constant depending only on $\eps$, and
    all steps can be performed in polynomial time,
    this establishes the existence of the required
    algorithm $\Apack$.

    Finally, by \cref{lem:greedy-bin-layout}, any $\Stl \subseteq \Itl$ can be packed into
$\lfloor 4\area_{\SSizes}(\Stl)\rfloor + 3$ bins with $\mu$-aligned layouts, which are
configurations as in the proof of \cref{thm:structural-theorem}. Hence
$\LP^*(\Stl) \le \ILP^*(\Stl) \le 4\area_{\SSizes}(\Stl)+3$, i.e.,
assumption~\ref{ass:rounding-area-bound} holds.

    Thus, all assumptions of
    \cref{thm:round-and-approx} are satisfied with
    $\rho=\frac32$.
    Applying this theorem yields a randomized
    polynomial-time algorithm that, with high
    probability, packs all items into at most
    \[
        \left(1+\ln\frac32\right)
        (1+O(\eps))\opt(\items)+O_\eps(1)
    \]
    bins.
    By scaling $\eps$ down suitably, we obtain
    the claimed asymptotic approximation ratio
    of $1+\ln(\frac32)+\eps$.
\end{proof}

%
%
%

\section{Proof details for the 2-Approximation}
\label{sec:2-approx-for-DBP}

In this section, we provide the details of our $2$-approximation algorithm. As discussed in \cref{sec:absolute-approx}, if the optimal packing uses more than $K$ bins for some sufficiently large constant $K$, we directly obtain a $2$-approximation using our asymptotic approximation algorithm (\cref{thm:rounding-based-algorithm-three-half}). Therefore, we consider the case when $\opt \le K$. We distinguish two cases depending on the value of $\opt$.

%
%
%

\subsection{ \texorpdfstring{$\opt \in [2,K]$}{OPT in [2,K]}}
\label{sec:opt-more-than-one}
We assume that we are in the case when $2\le \opt\le K$.
Our goal is to prove \cref{lem:small-opt}.

\smallopt*

For this, we first state the following lemma from \cite{jansen2009two}, which follows using Steinberg's algorithm.

\begin{lemma}[\cite{jansen2009two}]
\label{lem:pack-into-two-bins}
    There is an algorithm that packs any set of rectangles with total area at most~$\frac12$ into $2$ bins.
\end{lemma}

We now prove the following result, showing that it is possible to pack all items, except for a subset of items having a total area of $O(\eps)$, into $\opt$ bins. 
The remaining unpacked items can be packed into two additional bins using \cref{lem:pack-into-two-bins}.

\begin{lemma}
    There exists a polynomial-time algorithm that packs a subset $\items'\subseteq \items$ with $\area(\items \setminus \items')\in O(\epsilon)$ into $\opt$ bins.
\end{lemma}
\begin{proof}
    Using \cref{lem:demand-knapsack-restructuring} with error parameter $\hat{\eps} = \frac{\epsilon}{K}$, there exist values for $\mu,\delta$ with $\mu = \hat{\eps}^2\delta$, $\delta \geq \hat{\eps}^{O(1/\hat{\eps})}$, and sizes $\SSizes = (\SSizes_{\ILarge},\SSizes_{\IVer},\SSizes_{\IHor})$ with $|\SSizes_{\ILarge}| \leq \frac{2K}{\delta^2}$, and $|\SSizes_{\IVer}|,|\SSizes_{\IHor}| \in O(\frac{1}{\hat{\eps}}\log(\frac{1}{\delta}))$, such that it is possible to transform the packing inside each bin to have a $\mu$-aligned $(\frac{\hat{\eps}}{\mu},\SSizes)$-layout by discarding items $\items_{\rem,1}$ with $\area(\items_{\rem,1}) \in O(\frac{\epsilon}{K})$ and $\IMed \subseteq \items_{\rem,1}$. 
    The total area of the discarded items is at most $O(\frac{\epsilon}{K}) \opt \le O(\epsilon)$, since $\opt\le K$. 
    
    Given $K$, the algorithm computes $\SSizes$. This is possible as all large sizes contribute to $\SSizes_{\ILarge}$. 
    Afterward, it enumerates all possible configurations of all the $\opt$ bins (there are only $O_{\eps}(1)$ such options), packs the large items at the appropriate positions in the bins, and greedily adds items to containers for vertical, horizontal, and small items using the procedure from the proof of \cref{lem:fractional-layout-to-non-fractional-layout}. As a consequence (for the right configuration of bin layouts), the area of the set of items $\items_{\rem,2}$ that cannot be packed inside the containers can be bounded by $\area(\items_{\rem,2}) \in O(\mu\cdot \frac{\hat{\eps}}{\mu}\cdot K + O(\epsilon)) = O(\epsilon)$.
    Letting $\items'$ denote the items that are packed in the $\opt$ bins, the claim follows.

    Since $\opt$ is unknown, the algorithm runs this procedure for $m = 2, 3, \dots, K$ and stops at the first $m$ for which the items not packed have total area at most $\frac12$. 
    As the procedure succeeds for $m = \opt$, this happens for some $m \le \opt$. 
    Since $K$ is a constant, this takes polynomial time.
\end{proof}

Since $a(\items \setminus \items')=O(\epsilon)\le \frac12$, for sufficiently small $\epsilon$, we can pack the items of $\items \setminus\items'$ into two bins using \cref{lem:pack-into-two-bins}. 
Overall, we obtain a packing of $\items$ into $(\opt+2)$ bins, which completes the proof of \cref{lem:small-opt}.

%
%
%

\subsection{\texorpdfstring{$\opt=1$}{OPT=1}}
\label{sec:opt-is-one}
We now assume we are in the case when $\opt=1$.
Our goal is to prove \cref{lem:opt-is-one}.

\optisone*

We follow the template outlined in \cite{harren2009absolute} in order to repack items into two bins. For $\delta >0$, let $\mathcal{W}_{\delta} := \{i\in \items \mid w(i)>1-\delta\}$, and let $\mathcal{T}_{\delta}:= \{i\in \items \mid h(i)>1-\delta\}$. 
As in \cref{sec:absolute-approx}, let $\mathcal{W}:= \{i\in \items \mid w(i)>\frac12\}$ and $\mathcal{T}:= \{i\in \items\setminus \mathcal{W} \mid h(i)>\frac12\}$. 
Similar to \cite{harren2009absolute}, we consider two cases for some constant $\eps \in (0,\frac{1}{200})$. 

\textbf{Case $\mathbf{1}$:} For all $\delta\in (\epsilon,\frac12]$, it holds that $h(\mathcal{W}_{\delta})>\frac{\delta-\epsilon}{1+2\delta}$, and $w(\mathcal{T}_{\delta})>\frac{\delta-\epsilon}{1+2\delta}$.
This case is further subdivided into two sub-cases, \textbf{Case $\mathbf{1}$a} and \textbf{Case $\mathbf{1}$b}, depending on the values of $h(\mathcal{W})$ and $w(\mathcal{T})$.

\textbf{Case $\mathbf{1}$a:} Both $h(\mathcal{W}),w(\mathcal{T}) > \frac12$.
In this case, $\items$ does not contain any item $i$ such that both $w(i),h(i)>\frac12$; otherwise, $w(\mathcal{T})$ would be at most $\frac12$. Consider an optimal packing $\sigma: \mathcal{W}\cup \mathcal{T} \to \{1\}\times [0,1)$ of the items of $\mathcal{W}\cup \mathcal{T}$ into one bin. Let $P_{\sigma,1}^{\mathcal{W}}$ denote the profile of the items of $\mathcal{W}$. 
The following lemma was shown in \cref{sec:absolute-approx}. 

\partitionwideitems*

For the sake of completeness, here we include the pseudocode of the subroutine (\cref{alg:partition-wide-items} used to generate the sets $\widehat{\mathcal W}$ and $\widecheck{\mathcal W}$.

{
\renewcommand{\algorithmcfname}{Procedure}
\renewcommand{\algorithmautorefname}{Procedure}
\begin{algorithm}[ht]
\caption{Partition wide items into two sets}
\label{alg:partition-wide-items}
    \DontPrintSemicolon
    \SetAlgoLined
    \SetAlgoNoEnd
    \KwIn{bin $\bin$, packing $\sigma: \items \to [1] \times [0,1)$, set of wide items 
    $\mathcal{W} \subseteq \items$ 
    }
    \KwOut{Partition of $\mathcal{W}$ into two sets $(\widehat{\mathcal W}, \widecheck{\mathcal W})$ }
    sort items $i \in \mathcal{W}$ in non-decreasing order of $x_{\sigma}(i)$\;
    $\widehat{\mathcal W} \leftarrow \emptyset$, $\widecheck{\mathcal W} \leftarrow \emptyset$\;
    \ForEach{$i \in \mathcal{W}$ (considered in the sorted order)}{%
      \uIf{$\exists x \in [\frac{1}{2},x_{\sigma}(i)+w(i)):  h(\widehat{\mathcal W}) +h(i) > P_{\sigma,1}^{\mathcal{W}}(x)$}{
        $\widecheck{\mathcal W} \leftarrow \widecheck{\mathcal W} \cup \{i\}$\;
      }
      \Else{
      $\widehat{\mathcal W} \leftarrow \widehat{\mathcal W} \cup \{i\}$\;
        
      }
    }
    \Return $(\widehat{\mathcal W}, \widecheck{\mathcal W})$\;
\end{algorithm}
}

Using \cref{lem:partition-wide-items-main}, we obtain the following lemma.
Here we include a proof for completeness. 

\Lpacking*
\begin{proof}
    As discussed in \cref{sec:absolute-approx}, it is possible to transform the packing of $\mathcal{W}\cup \mathcal{T}$ so that the items of $\mathcal{T}$ are packed in two vertical stacks at the left and right boundaries of the bin above the profile $P$ of the items of $\mathcal{W}$.
    This is achieved by defining the left stack as $\mathcal{T}_{\mathrm{left}} := \{i \in \mathcal{T} \mid x_\sigma(i) < 1/2\}$ and $\mathcal{T}_{\mathrm{right}} = \mathcal{T} \setminus \mathcal{T}_{\mathrm{left}}$ and shifting the items in $\mathcal{T}_{\mathrm{left}}$ to the left such that each item starts when another item ends in the same order as before, and $\mathcal{T}_{\mathrm{right}}$ to the right, such that each item ends when another item starts, such that the last item ends at $1$. This shift is feasible, as the profile $P_{\sigma,1}^{\mathcal{W}}$ is non-decreasing in $[0,1/2]$ and non-increasing in $[1/2,1]$. For the same reason, it is possible to sort the items in $\mathcal{T}_{\mathrm{left}}$ in non-increasing order of heights (and place them next to each other) and the items in $\mathcal{T}_{\mathrm{right}}$ in non-decreasing order of heights, such that one of the tallest items ends at $1$, while maintaining a feasible packing for $\mathcal{T} \cup \mathcal{W}$.
    
    We assume w.l.o.g.~that the width of the left vertical stack is at least that of the right stack. 
    In order to prove \eqref{le:Lpacking-1}, we let $\mathcal{T}^*$ be the items packed in the left stack. 
    It can be seen that once the items of $\mathcal{T}\setminus \mathcal{T}^*$ are discarded, the items of $\mathcal{W}$ can be packed as rectangles by stacking them one above the other in non-increasing order of widths with the right edge of each item touching the right bin boundary.

    To show \eqref{le:Lpacking-2}, we apply \cref{lem:partition-wide-items-main} to obtain a partition $(\widehat{\mathcal W},\widecheck{\mathcal W})$ of $\mathcal{W}$, and let $\mathcal{W}^*$ be the set with the larger total height between $\widehat{\mathcal W}$ and $\widecheck{\mathcal W}$.
    Therefore, there exists a packing of $\mathcal{T} \cup \mathcal{W}^*$ as non-overlapping rectangles. 
    Using standard techniques, see, e.g., \cite{galvez2021approximating}, it is possible to transform this packing so that items of $\mathcal{T}$ are stacked at the top-left corner and items of $\mathcal{W}^*$ are stacked at the bottom-right corner of the bin. 
\end{proof}

Due to \cref{lem:l-packing}, items of $\mathcal{W}$ and $\mathcal{T}$ can be treated symmetrically. We assume w.l.o.g.~that $h(\mathcal{W})\ge w(\mathcal{T})>\frac12$. The following lemma was shown in \cite{harren2009absolute}, and the proof uses the properties of \cref{lem:l-packing}.

\begin{lemma}[\cite{harren2009absolute}]
\label{lem:pack-into-l}
    Let $\eps > 0$. 
    There is a polynomial-time algorithm that returns a packing $\hat{\sigma}:\mathcal{W}\cup \mathcal{T}' \to \{1\} \times [0,1)$ with $\mathcal{T}' \subseteq \mathcal{T}$ and $w(\mathcal{T}') > \frac{w(\mathcal{T})}{2}-\epsilon$ if there exists a feasible packing $\sigma: \mathcal{W} \cup \mathcal{T} \to \{1\} \times [0,1)$.
\end{lemma}

Using \cref{lem:pack-into-l}, \cite{harren2009absolute} showed that it is possible to compute a packing of all items into two bins. The idea is to first use \cref{lem:pack-into-l} to pack $\mathcal{W}$ together with a subset $\mathcal{T}' \subseteq \mathcal{T}$ into the first bin, then pack the items of $\mathcal{T} \setminus \mathcal{T}'$ in a vertical stack of width $w(\mathcal{T} \setminus \mathcal{T}')$ aligned with the left boundary of the second bin, and finally pack the remaining items using Steinberg's algorithm in the remaining free area in the second bin, proving the following lemma: 

\begin{lemma}[\cite{harren2009absolute}]
    If $h(\mathcal{W})\ge w(\mathcal{T})>\frac12$, and $h(\mathcal{W}_{\delta})>\frac{\delta-\epsilon}{1+2\delta}$ and $w(\mathcal{T}_{\delta}) > \frac{\delta-\epsilon}{1+2\delta}$ for all $\delta \in (\epsilon,\frac{1}{2}]$, then there exists a polynomial-time algorithm that packs $\items$ into two bins.
\end{lemma}

\textbf{\textbf{Case $\mathbf{1}$b: $\min\{h(\mathcal{W}),w(\mathcal{T})\} \le \frac12$}.} We assume $h(\mathcal{W})\ge w(\mathcal{T})$; the other case is symmetric. Therefore $w(\mathcal{T})\le \frac12$. In this case, \cite{harren2009absolute} gave an algorithm to compute a geometric packing of all items as rectangles into two bins. Broadly, the items of $\mathcal{W}$ are packed in a horizontal stack at the bottom right of the first bin, and items of $\mathcal{T}$ are packed in a vertical stack at the top left of the second bin, and then the remaining items are packed in the empty regions in the two bins.

\begin{lemma}[\cite{harren2009absolute}]
    If $h(\mathcal{W})\ge w(\mathcal{T})$, $w(\mathcal{T}) \le \frac12$, and $h(\mathcal{W}_{\delta})>\frac{\delta-\epsilon}{1+2\delta}$ and $w(\mathcal{T}_{\delta})>\frac{\delta-\epsilon}{1+2\delta}$ for all $\delta \in (\epsilon,\frac12]$, then there exists a polynomial-time algorithm that packs $\items$ into two bins.
\end{lemma}

\textbf{Case $\mathbf{2}$:} For some $\delta\in (\epsilon,\nicefrac12]$, it holds that $h(\mathcal{W}_{\delta})\le \frac{\delta-\epsilon}{1+2\delta}$ or $w(\mathcal{T}_{\delta}) \le \frac{\delta-\epsilon}{1+2\delta}$. We assume $h(\mathcal{W}_{\delta})\le \frac{\delta-\epsilon}{1+2\delta}$; the other case is symmetric.
In this case, let $\gamma = \frac{\delta-\epsilon}{1+2\delta} \le \frac14$ so that $h(\mathcal{W}_{\delta}) \le \gamma$. 
For any set of items $\items'$, let $\opt_{(\kappa,\eta)}(\items')$ be the maximum area of items of $\items'$ that can be packed inside a rectangular region of width $\kappa \in (0,1]$ and height $\eta \in (0,1]$, where individual items of $\items'$ may not fit into the region. 
The following lemma was shown by \cite{harren2009absolute} for the case when items are packed as rectangles---we show that the same holds true also in our setting.

\begin{lemma}
    The inequalities $\opt_{(1-w(\mathcal{T}_{\gamma}),1)}(\items\setminus \mathcal{T}_{\gamma}) \ge \area(\items \setminus \mathcal{T}_{\gamma})-2\gamma$ and $\opt_{(1,1-h(\mathcal{W}_{\gamma}))}(\items\setminus \mathcal{W}_{\gamma})\ge \area(\items \setminus \mathcal{W}_{\gamma})-2\gamma$ hold.
\end{lemma}
 
\begin{proof}
    For the first claim, define 
    \[
    J := \left\{i \in \items \setminus \mathcal{T}_{\gamma} \,\Big|\, [x_{\sigma}(i), x_{\sigma}(i)+w(i))\cap \left( \textstyle
    \bigcup_{j \in \mathcal{T}_{\gamma}} [x_{\sigma}(j),x_{\sigma}(j)+w(j)) \right) \neq \emptyset \right\} 
    \]
    where $\sigma$ is an optimal demand packing of $\items$ into one bin.
    Then, for any $x\in [0,1]$, if there exists an item $i\in \mathcal{T}_{\gamma}$ passing through $x$, the total demand of items in $\items \setminus \mathcal{T}_{\gamma}$ passing through $x$ is clearly at most $\gamma$. 
    Otherwise, let $L(x)$ (resp.\ $R(x)$) be the nearest item in $\mathcal{T}_{\gamma}$ lying to the left (resp.\ right) of $x$. 
    By the definition of $J$, any item in $J$ passing through $x$ must share an $x$-position with at least one of $L(x)$ or $R(x)$. 
    Thus, for any $x \in [0,1]$, the total demand of items in $J$ passing through $x$ is at most $2\gamma$. 
    It follows that $\area(J)\le 2\gamma$. 
    We discard the items of $J$. 
    Since each item of $\items \setminus (\mathcal{T}_{\gamma}\cup J)$ now completely lies between two consecutive items of $\mathcal{T}_{\gamma}$, it is possible to pack the items of $\mathcal{T}_{\gamma}$ one beside the other starting from the left boundary of the bin, occupying a width of $w(\mathcal{T}_{\gamma})$, and pack the remaining items $\items \setminus (\mathcal{T}_{\gamma}\cup J)$ in the region $[w(\mathcal{T}_{\gamma}),1]\times [0,1]$.
    
    For the second claim, we discard the items of $\items \setminus \mathcal{W}_{\gamma}$ that completely lie in the left- or rightmost strip of thickness $\gamma$, thus discarding items having a total area of at most $2\gamma$. As before, the remaining items of $\items \setminus \mathcal{W}_{\gamma}$ can be packed inside a rectangular area of width $1$ and height $1-h(\mathcal{W}_{\gamma})$. 
\end{proof}

Equipped with the above lemma, we can pack all input items into two bins, assuming $h(\mathcal{W}_{\delta})\le \frac{\delta-\epsilon}{1+2\delta}$ for some $\delta \in (\epsilon,\frac12]$. First, we pack $\mathcal{T}_{\gamma}$ into a stack of width $w(\mathcal{T}_{\gamma})$ on the left side of the first bin. This leaves an empty region of width $1-w(\mathcal{T}_{\gamma})$ and height $1$ at the right. Using \cref{thm:profit-area-ptas} (by scaling the width of each item by $1/(1-w(\mathcal{T}_{\gamma}))$ and setting the profit equal to the scaled area), we can pack items of $\items \setminus \mathcal{T}_{\gamma}$ having an area of at least $\area(\items \setminus \mathcal{T}_{\gamma})-2\gamma-\epsilon$ in the empty region (scaling back accordingly). 
Let $\items_{\rem}$ be the set of remaining items. \cite{harren2009absolute} showed that the items in $\items_{\rem}$ can all be (geometrically) packed into the second bin by first stacking items of $\items_{\rem}\cap \mathcal{W}_{\delta}$ at the bottom, and packing the remaining items using Steinberg's algorithm at the top.

\begin{lemma}[\cite{harren2009absolute}]
    All items in $\items_{\rem}$ can be packed into the second bin.
\end{lemma}

This completes the proof of \cref{lem:opt-is-one}.

\section{Asymptotic Lower Bound}
This section provides a brief proof that no polynomial-time algorithm for the Demand Bin Packing problem can have an asymptotic approximation ratio of $\rho < 1+ \frac{1}{2196}$ unless $\PP = \NP$.
This bound is a direct consequence of the explicit lower bound on 2D Geometric Bin Packing without rotations from \cite{chlebik2009hardness}.
We prove this by showing that the geometric instance used in \cite{DBLP:conf/soda/BansalS04} remains optimal in the Demand Bin Packing setting, 
and then that the explicit bound from \cite{chlebik2009hardness} transfers directly.
We denote a geometric packing as a function $\hat{\sigma}: \items \to \mathbb{N}_+ \times [0,1) \times [0,1)$, i.e., we assign the item $i$ to a bin $\bin_{\hat{\sigma}}(i)$, an $x$-position $x_{\hat{\sigma}}(i)$ and a $y$-position $y_{\hat{\sigma}}(i)$.

\begin{algorithm}[ht]
\caption{Demand to geometric packing}
\label{alg:2-item-demand-to-geometric}
\DontPrintSemicolon
\SetAlgoLined
\SetAlgoNoEnd
\KwIn{A bin $\bin$ and an ordered sequence of items $i_1, \dots, i_{|\items_{\sigma,\bin}|} \in \items_{\sigma,\bin }$ with $x_{\sigma}(i_j) \leq x_{\sigma}(i_{j+1})$ for $j=1,\dots,|\items_{\sigma,\bin}|-1$}
\KwOut{A geometric packing $\hat{\sigma}$}
    
    $\hat{\sigma}(i_1) \gets (\bin,x_\sigma(i_1), 0)$; \quad \quad
    $\hat{\sigma}(i_2) \gets (\bin,x_\sigma(i_2), 1-h(i_2))$\;
    $w_b \gets  x_\sigma(i_1)+ w(i_1)$; \quad
    $w_t \gets x_\sigma(i_2) +w(i_2)$\;
    
    \ForEach{$k \in \{3,\dots, |\items_{\sigma,\bin}|\}$}{%
        \If{$w_b \leq w_t$}{%
            $\hat{\sigma}(i_k) \gets (\bin,x_\sigma(i_k), 0)$; \quad
            $w_b \gets x_\sigma(i_k)+ w(i_k)$\;
        }
        \Else{%
            $\hat{\sigma}(i_k) \gets (\bin,x_\sigma(i_k), 1-h(i_k))$; \quad
            $w_t \gets x_\sigma(i_k)+ w(i_k)$\;
        }
    }
    \Return $\hat{\sigma}$
\end{algorithm}

\begin{lemma}\label{lem:two-item-bin-demand-geom}
    Let $\items_{\sigma,\bin}$ be the items in any bin $\bin$ of an optimal demand packing $\sigma$.
    If $|\items_{\sigma, \bin}(p)| \leq 2$ for all $p \in [0,1]$, the items $\items_{\sigma,\bin}$ can be geometrically packed into a single bin.
\end{lemma}
\begin{proof}
    Index the items of $\items_{\sigma,\bin}$ as $i_1, \dots, i_{|\items_{\sigma,\bin}|}$ such that
    $x_\sigma(i_1) \leq x_\sigma(i_2) \leq \dots \leq x_\sigma(i_{|\items_{\sigma,\bin}|})$ with ties broken arbitrarily.
    We first construct a geometric placement of the items using \cref{alg:2-item-demand-to-geometric}, then prove that this placement is a feasible geometric packing, i.e., fits within a bin with no item overlap.

    \textit{Geometric placement:}
    Consider the sequence of items $i_1, \dots, i_{|\items_{\sigma,\bin}|}$ to be placed by \cref{alg:2-item-demand-to-geometric}, where $w_b$ and $w_t$ denote the endpoints of the most recently placed items on the bottom and top sides of the bin, respectively.
    By the algorithm, $i_1$ is fixed to be placed at the bottom of the bin and $i_2$ at the top.
    Every subsequent item is then placed on the bottom or top side of the bin that has the earliest endpoint of that side's most recently placed item ($\min\{w_b, w_t\}$).
    Each placed item $i$ is assigned a starting position $x_{\hat{\sigma}}(i)$ and occupies a geometric block of width $w(i)$, so placing items this way retains their geometric shape.

    \textit{Packing feasibility:}
    What remains is to prove that $\hat{\sigma}$ is a feasible geometric packing.
    Note that \cref{alg:2-item-demand-to-geometric} does not modify an item's horizontal placement, i.e., 
    $x_{\hat{\sigma}}(i) = x_\sigma(i) $ and $ x_{\hat{\sigma}}(i) + w(i) = x_\sigma(i) +w(i)$ for all $i \in \items_{\hat{\sigma},\bin}$; it only modifies the vertical placement of the item.
    Assume, for contradiction, that two items overlap at a point $(p_x,p_y)$ in the bin. If an item from the bottom overlaps with an item from the top, it holds that $h(\items_{\sigma,\bin}(p_x)) > 1$, which cannot be true.
    Thus, for $\hat{\sigma}$ to be infeasible, two items placed on the same side of a bin (top or bottom) must overlap horizontally, i.e., one item starts before a previous item on that side ends.

    Without loss of generality, assume such an overlap happens on the bottom side of the bin when placing item $i_k$.
    Since the placement of $i_1$ and $i_2$ is fixed by the algorithm, an overlap can occur only for $k\geq 3$.
    Let $i_b$ denote the item that was most recently placed before $i_k$ at the bottom of the bin
    and $i_t$ be the item that was most recently placed before $i_k$ at the top of the bin.
    Then $w_b = x_{\hat{\sigma}}(i_b) +w(i_b)$, and $w_t = x_{\hat{\sigma}}(i_t) +w(i_t)$.
    Since $i_k$ was placed at the bottom of the bin, $w_b \leq w_t$, and by the overlap of items, $x_{\hat{\sigma}}(i_k)\leq x_p < w_b$.
    As $i_k$ was placed on the bottom, it holds that $w_b < w_t$. 
    Because the items are ordered, $x_{\hat{\sigma}}(i_b) \leq x_{\hat{\sigma}}(i_k)$ and $x_{\hat{\sigma}}(i_t) \leq x_{\hat{\sigma}}(i_k)$.

    As a consequence, $x_{\hat{\sigma}}(i_k)\leq x_p < x_{\hat{\sigma}}(i_k) +w(i_k)$, $x_{\hat{\sigma}}(i_t)\leq x_p < x_{\hat{\sigma}}(i_t) +w(i_t)$, and $x_{\hat{\sigma}}(i_b)\leq x_p < x_{\hat{\sigma}}(i_b) +w(i_b)$. 
    As such, there are three distinct items, $i_k$, $i_b$, and $i_t$, each of which intersects the point $x_p$.
    Hence, $|\items_{\hat{\sigma},\bin}(p)| \geq 3$.
    However, since \cref{alg:2-item-demand-to-geometric} does not modify the horizontal placement of any item, it holds that $|\items_{\hat{\sigma},\bin}(p)| = |\items_{\sigma,\bin}(p)|$ for all $p \in [0,1]$.
    This contradicts the initial assumption that $|\items_{\sigma,\bin}(p)| \leq 2$ for all $p \in [0,1]$.
    Hence, $\hat{\sigma}$ is a feasible packing and the result follows.
\end{proof}

With \cref{lem:two-item-bin-demand-geom}, we can obtain the main result of this section by describing a demand packing of items with certain sizes that has a geometric packing using the same number of bins.
These sizes can then be connected to the ones in \cite{DBLP:conf/soda/BansalS04} from which the explicit lower bound in \cite{chlebik2009hardness} is derived.

\begin{lemma}
    There is no polynomial-time asymptotic approximation algorithm for Demand Bin Packing with ratio $\rho < 1 + \frac{1}{2196}$ unless $\PP = \NP$.
\end{lemma}
\begin{proof}
    The result originates from a reduction from bounded \textsc{Maximum 3-Dimensional Matching} to a Geometric Bin Packing problem (see \cite{DBLP:conf/soda/BansalS04,chlebik2009hardness}), which builds on an instance we show has a geometrically structured optimal solution even in the context of Demand Bin Packing. 
    In short, given an instance of \textsc{Maximum 3-Dimensional Matching} with sets
    $X = \{x_1, \dots, x_q\}, Y=\{y_1,\dots, y_q\}, Z= \{z_1,\dots, z_q\}$ and triplets
    $T \subseteq X \times Y \times Z$, the reduction constructs specific values $x_i', y_j', z_k'$ for $i,j,k \in [q]$ and $t_l'$ for $ l \in [|T|]$ such that the item types defined below exhibit a specific optimal packing in a Geometric Bin Packing setting.
    We show that this geometric optimal packing is also an optimal packing for the same instance of items in the Demand Bin Packing setting.

    For the remainder of this proof, let the size of an item of width $w$ and height $h$ be denoted as $(w,h)$.
    An instance of \textsc{Maximum 3-Dimensional Matching} is mapped to an instance of Demand Bin Packing by introducing items that are one of the following types: For each $i,j,k \in [q]$ and  $l \in [|T|]$ and small values $c_{\textsc{x},i},c_{\textsc{y},j},c_{\textsc{z},k},c_{\textsc{w},l},c_{\textsc{h},l} \in \mathbb{R}$ define
    \begin{align*}
      T_{\textsc{x},i}  &= \textstyle \left(\frac14 - c_{\textsc{x},i},\ \frac12 + c_{\textsc{x},i}\right), &
      T_{\textsc{y},j}  &= \textstyle \left(\frac14 - c_{\textsc{y},j},\ \frac12 + c_{\textsc{y},j}\right), &
      T_{\textsc{z},k}  &= \textstyle \left(\frac14 - c_{\textsc{z},k},\ \frac12 + c_{\textsc{z},k}\right), \\
      T_{\textsc{x},i}' &= \textstyle \left(\frac14 + c_{\textsc{x},i},\ \frac12 - c_{\textsc{x},i}\right), &
      T_{\textsc{y},j}' &= \textstyle \left(\frac14 + c_{\textsc{y},j},\ \frac12 - c_{\textsc{y},j}\right), &
      T_{\textsc{z},k}' &= \textstyle \left(\frac14 + c_{\textsc{z},k},\ \frac12 - c_{\textsc{z},k}\right), \\
      T_l    &= \textstyle \left(\frac14 + c_{\textsc{w},l},\ \frac12 + c_{\textsc{h},l}\right), &
      T_l'   &= \textstyle \left(\frac14 - c_{\textsc{w},l},\ \frac12 - c_{\textsc{h},l}\right), &
      d    &= \textstyle \left(\frac34 - c_{\textsc{d}},\ 1\right).
    \end{align*}
    Further define $A = \{T_{\textsc{x},i}, T_{\textsc{x},i}', T_{\textsc{y},j}, T_{\textsc{y},j}', T_{\textsc{z},k}, T_{\textsc{z},k}'\}$ and $B = \{T_l, T_l'\}$ 
    
    \textit{Geometric repacking:}
    For sufficiently small $c_{\textsc{x},i},c_{\textsc{y},j},c_{\textsc{z},k},c_{\textsc{w},l},c_{\textsc{h},l}$, every item in $A \cup B$ has a width close to $\frac{1}{4}$ and a height close to $\frac{1}{2}$;
    in particular, any item in $A \cup B \cup \{d\}$ has a height which is larger than $\frac{1}{3}$.
    Similarly, for sufficiently small $c_{\textsc{d}}$, every item of type $d$ has a width close to $\frac{3}{4}$.
    Notably, since each item has a height strictly larger than $\frac{1}{3}$, any feasible packing has at most two items stacked vertically at any point within a single bin.
    
    Then, if a bin $\bin$ contains only items of the types defined above, any optimal demand packing $\sigma$ of these items satisfies $|\items_{\sigma,\bin}(p)| \leq 2$ for all  $p\in[0,1]$.
    By \cref{lem:two-item-bin-demand-geom}, such a bin can be repacked geometrically.
    Hence, a lower bound for a geometric packing of the above types of items must also be a lower bound for a demand packing of the same items.
    
    \textit{Explicit bound:}
    Choosing
    \begin{align*}
        c_{\textsc{x},i} &= 4\delta - \frac{x_i'}{c}, & 
        c_{\textsc{y},j} &= 3\delta - \frac{y_j'}{c}, & 
        c_{\textsc{z},k} &= 2\delta - \frac{z_k'}{c}, & 
        c_{\textsc{w},l} &= 8\delta + \frac{t_l'}{c}, &
        c_{\textsc{h},l} &= \delta - \frac{t_l'}{c}, &
        c_{\textsc{d}} &= 10\delta,
    \end{align*}
    where $x'_i, y'_j, z'_k, t_l',c,\delta$ are as defined in \cite{DBLP:conf/soda/BansalS04}, the item types and item sets defined above are exactly the types and sets defined in \cite{DBLP:conf/soda/BansalS04}.
    Additionally, each of these constants can be shown to be small enough for the above geometric repacking to be applicable.
    The explicit lower bound for 2D Geometric Bin Packing without rotations from \cite{chlebik2009hardness} then transfers directly, yielding a lower bound of $1 + \frac{1}{2196}$ for the asymptotic approximation ratio of Demand Bin Packing.
\end{proof}

\section{A slightly tighter structural result}

The proof of the structural lemma yields stronger bounds than those
encoded by the uniform layout parameter $k=\frac{1}{\eps\delta}$.
We record these bounds here, both to clarify the source of the running
time and to indicate which part of the structural argument would have
to be improved to obtain a faster algorithm.
In particular, by
\cref{lem:bound-on-number-of-starting-points}, the total width of the
horizontal containers is bounded by
  $O\left(
      \frac{1}{\eps} {\log(\frac{1}{\delta})}
      +|\SSizes_{\IHor}|
    \right)
  =
  O\left(\frac{1}{\eps^2} {\log(\frac{1}{\eps})} \right)$,
where the latter equality follows from
$|\SSizes_{\IHor}|\in O(\frac{1}{\eps} \log(\frac{1}{\delta}))$ and
$\delta\geq\eps^{O(\nicefrac{1}{\eps})}$.
Moreover, \cref{lem:chains-for-vertical-items} implies that the total
width of the small containers is at most~$1$.

These bounds allow us to relax the thresholds used in the item
classification. To see this, let
  $W_{\IHor}
  :=
  \sum_{K\in\mathcal{K}_{\IHor}}w(K)
  \in
  O\left( \frac{1}{\eps^2} {\log(\frac{1}{\eps})} \right)$.
The area lost by removing fractionally packed horizontal items and by
rounding the heights of the horizontal containers is bounded by
$O(W_{\IHor}h_{\max,\IHor})$. Hence, it suffices to require
$h_{\max,\IHor}
  \in
  O\left(\frac{\eps^3}{\log(\nicefrac{1}{\eps})}\right)$.

For simplicity, we impose the slightly stronger bound
$h_{\max,\IHor}\leq\eps^4$. Similarly, since the total width of the
small containers is at most~$1$, small items may have height up to~$\eps$ while causing a loss of area at most $O(\eps)$.
Consequently, for $\mu=\eps^2\delta$, we may classify the items as
follows:
\begin{itemize} \parskip -0.18em 
    \item
    $\ILarge
      =\{i\in\items\mid h(i)\geq\eps^4,\ w(i)\geq\delta\}$;
    \item
    $\IHor
      =\{i\in\items\mid h(i)<\eps^4,\ w(i)\geq\delta\}$;
    \item
    $\IVer
      =\{i\in\items\mid h(i)\geq\eps,\ w(i)\leq\mu\}$;
    \item
    $\ISmall
      =\{i\in\items\mid h(i)<\eps,\ w(i)\leq\mu\}$;
    \item
    $\IMed
      =\{i\in\items\mid w(i)\in(\mu,\delta)\}$.
\end{itemize}

\begin{corollary}
For any $\eps > 0$, set of items $\items$ and packing $\sigma: \items \to [m]\times [0,1)$, there exist $\delta,\mu \in [\eps^{O(1/\eps)},\eps]$ with $\mu = \eps^2 \delta$ such that when partitioning the items into large, horizontal, vertical, small, and medium items as above, and removing items of total area $O(\eps m)$, every bin $\bin$ admits a layout
consisting of large items $\ILarge_\bin$ and container sets
$\mathcal{K}_{\IVer,\bin}$, $\mathcal{K}_{\IHor,\bin}$, and
$\mathcal{K}_{\ISmall,\bin}$ such that
  \[\sum_{K\in\mathcal{K}_{\IVer,\bin}}h(K)
      \in {\textstyle O\left(\frac1{\eps\delta}\right)}, \quad
  \sum_{K\in\mathcal{K}_{\IHor,\bin}} w(K)
      \in {\textstyle O\left(\frac{1}{\eps^2} {\log(\frac{1}{\eps})} \right)}, \quad
  \sum_{K\in\mathcal{K}_{\ISmall,\bin}}w(K)\leq 1, \quad \text{and} \quad |\ILarge_\bin| \in {\textstyle O(\frac1{\eps^4\delta})}.\]
\end{corollary}
\begin{proof}

We now verify that the proof of the structural lemma remains valid under this classification. First consider
\cref{DBP1:lem:rounding-item-sizes}. Since every vertical item has height at least~$\eps$, the number of rounded vertical heights satisfies
$|\SSizes_{\IVer}|
  \in O\left( \frac{1}{\eps} {\log(\frac{1}{\eps})}\right)$.
The lower bound~$\delta$ on the width of horizontal items is unchanged,
and hence
$|\SSizes_{\IHor}|
  \in O\left( \frac{1}{\eps} {\log(\frac{1}{\delta})} \right)$.
Every large item has a height of at least $\eps^4$. 
Using that for the $\SSizes$-half compliant packing given by \cref{lem:S-height-or-width-compliant-packings} it holds that 
$|\SSizes|\in O(\frac{1}{\eps^4})$, the number of rounded heights
of large items is bounded by
  $O\left(
      |\SSizes| \cdot
      \frac{1}{\eps} \log(\frac{1}{\eps^4})
    \right)
  =
  O\left(\frac{1}{\eps^6}\right)$.
The bound on the number of rounded widths is unchanged and satisfies
  $O\left(
      |\SSizes|
      \frac{1}{\eps} {\log(\frac{1}{\delta})} 
    \right)
  =
  O\left(\frac{1}{\eps^7}\right)$.
Since every large item has area at least $\eps^4\delta$, each bin
contains at most $O\left(\frac1{\eps^4\delta}\right)$
large items. This improves the previous bound of
$O(\frac{1}{\delta^2})$.

The complexity of the profile separating vertical and small items from large and horizontal items does not improve, however. 
Indeed, every item in $\ILarge\cup\IHor$ has width at least~$\delta$, and therefore
$\sum_{i\in(\ILarge\cup\IHor)\cap \items_{\sigma,\bin}}h(i)
  \leq \frac1\delta$ for each bin $\bin$.
Thus, the profile~$P$ introduced in
\cref{lem:separate_ver_small_from_large_hor} has the same asymptotic
number of steps as before.

The proof of \cref{lem:chains-for-vertical-items} does not depend on
the minimum height of the vertical items or on the maximum height of
the small items. Hence, it yields
  $\sum_{K\in\mathcal{K}_{\IVer}}h(K)
  \in
  O\left(|\mathcal{X}_P|+|\SSizes_{\IVer}|\right)
  =
  O\left(\frac1{\eps\delta}\right)$
and $\sum_{K\in\mathcal{K}_{\ISmall}}w(K)\leq 1$.
Similarly, the proof of
\cref{lem:bound-on-number-of-starting-points} is independent of the
maximum height of the horizontal items and yields
$\sum_{K\in\mathcal{K}_{\IHor}}w(K)
  \in
  O\left( \frac{1}{\eps} \log(\frac{1}{\delta}) \right)
  =
   O\left( \frac{1}{\eps^2} \log(\frac{1}{\eps}) \right)$,
which proves the claimed bounds.
\end{proof}

Despite these improvements, guessing the resulting structure still requires a running time of at least
$(\frac{1}{\eps})^{(\nicefrac{1}{\eps}^{O(\nicefrac{1}{\eps})})}$.
The refined bounds only reduce the constant hidden in the term $O(\frac{1}{\eps})$ in the exponent. The dominant source of complexity remains the profile~$P$ separating vertical and small items from large and horizontal items.
Thus, reducing the double-exponential running time would require a stronger simplification of this interaction. More precisely, one would need to reduce the number of steps of~$P$.

\section{AI disclosure} All scientific results presented in this paper were developed by the authors. AI-based tools were only used to improve the clarity, readability, and linguistic quality of the manuscript. The authors take full responsibility for the content and correctness of the paper.

%
%
%

\bibliographystyle{plain}
\bibliography{references}

%
%
%
\appendix

\section{Omitted Proofs}

\begin{proof}[Proof of \cref{lem:linear-grouping}]
    If $|\items'| \leq \max\{\frac{2}{\eps},3\}$, it holds that the number of different heights in $\items'$ is bounded by $\mathcal{O}(\frac{1}{\eps})$. 
    Therefore, we assume w.l.o.g.\ that $|\items'| >\max\{\frac{2}{\eps},3\} = \frac{2}{\eps}$ for $\eps \in (0,\frac{1}{3})$.

    Let $k := \left\lceil \frac{|\items'|}{\lceil \eps |\items'| \rceil} \right\rceil$.
    Sort the items in $\items'$ by non-increasing height and assign the items---in the sorted 
        order---to the sets $\items'_j$, $j \in [k]$,     such that 
        $|\items'_j| = \lceil \eps|\items'|\rceil$ for $j \in [k-1]$ and 
        $|\items'_{k}| = |\items'| - (k-1) \lceil \eps |\items'| \rceil \in [1, \lceil \eps |\items'| \rceil]$.
    Note that the relations
            $\left\lceil \frac{1}{\eps} \right\rceil = \left\lceil \frac{|\items'|}{\eps |\items'|} \right\rceil \geq k \geq 
            \left\lceil \frac{|\items'|}{\eps |\items'| + 1} \right\rceil = 
            \left\lceil \frac{1}{\eps} \left( 1 -
            \frac{1}{\eps |\items'| + 1} \right)\right\rceil \geq 
            \frac{1}{\eps} \left( 1 - \frac{1}{\eps |\items'| + 1} \right) > 
            \frac{1}{2 \eps} \geq \frac{3}{2}$ hold, where the two rightmost inequalities follow from
            the assumptions $|\items'| > \frac{2}{\eps} \geq 3$,
            and the leftmost inequality holds with equality when $\eps |\items'| \in \mathbb{N}$.
        It follows that $k \in [2, \frac{1}{\eps}]$.
    Then, it holds that ${h}(\ell) \geq h_{\max}(\items'_{j+1})
    $ for all 
        $\ell \in \items'_{j}$, $j \in [k-1]$.
    Round the heights of the items $\items'$ according to
        $\hat{h}(i) := h_{\max}(\items'_j)$, $i \in \items'_j$, $j \in [k]$.
    The packing $\sigma$ is then updated to $\sigma'$ by the following procedure.
    Let $\items'' := \items'_{1}$ and remove all items in the set $\items'_{1}$, i.e., 
        the $\lceil \eps|\items'|\rceil$ tallest items in $\items'$, from the packing.
    Then, for each $j \in [k-1]$, let the items in the set $\items'_{j+1}$
        take the places of the items in the set $\items'_{j}$ in the packing.
    The resulting packing $\sigma'$ of the items $\items \setminus \items''$ is feasible, 
        since ${h}(\ell) \geq \hat{h}(i)$ holds for all $\ell \in \items'_{j}$ and 
        $i \in \items'_{j+1}$, $j \in [k-1]$.
\end{proof}

\end{document}

%% file: figures/comparison_geom_demand.tex
\begin{tikzpicture}
	\pgfmathsetmacro{\w}{0.65*4/9}
	\pgfmathsetmacro{\h}{0.65}

        \begin{scope}[xshift = 15*\w cm]
            \draw (0*\w,0*\h) rectangle (9*\w,4*\h);
            
        	\draw[fill = colora] (0*\w,0*\h) rectangle node[midway, opacity=1]{\footnotesize{$i_1$}}(7*\w,1*\h);
    		
    		\begin{scope}[yshift = 1*\h cm]
    		\draw[fill = colorb] (0*\w,0*\h) rectangle node[midway, opacity=1]{\footnotesize$i_2$}(3*\w,3*\h);	
    		\end{scope}
    		
    		\begin{scope}[xshift = 3*\w cm, yshift = 1*\h cm]
    		\draw[fill = colorc] (0*\w,0*\h) rectangle node[midway, opacity=1]{\footnotesize$i_3$}(3*\w,2*\h);	
    		\end{scope}
    		
    		\begin{scope}[xshift = 3*\w cm, yshift = 3*\h cm]
    		\draw[fill = colorSelectRegion] (0*\w,0*\h) rectangle node[midway, opacity=1]{\footnotesize$i_4$}(5*\w,1*\h);
    		\end{scope}
    		
    		\begin{scope}[xshift = 6*\w cm, yshift = 2*\h cm]
    		\draw[fill = colorSpecialItems] (0*\w,0*\h) rectangle node[midway, opacity=1]{\footnotesize$i_5$}(2*\w,1*\h);
            \draw[fill = colorSpecialItems] (2*\w,1*\h) rectangle node[midway, opacity=1]{\footnotesize$i_5$}(3*\w,2*\h);	
    		\end{scope}
    		
    		\begin{scope}[xshift = 8*\w cm, yshift = 0*\h cm]
    		\draw[fill = colora!50!colorb] (0*\w,0*\h) rectangle node[midway, opacity=1]{\footnotesize$i_6$}(1*\w,3*\h);	
    		\end{scope}
    		
    		\begin{scope}[xshift = 7*\w cm, yshift = 0*\h cm]
    		\draw[fill = colorc!50!colorb] (0*\w,0*\h) rectangle node[midway, opacity=1]{\footnotesize$i_7$}(1*\w,2*\h);
    		\end{scope}

    		\begin{scope}[xshift = 6*\w cm, yshift = 1*\h cm]
    		\draw[fill = colord!50!colorc] (0*\w,0*\h) rectangle node[midway, opacity=1]{\footnotesize $i_8$}(1*\w,1*\h);
    		\end{scope}
    
            \node at (5*\w,-\h) {Demand packing};
        \end{scope}

        \begin{scope}
    
            \draw (0*\w,0*\h) rectangle (9*\w,4*\h);
    
            \draw[fill = colora] (0*\w,0*\h) rectangle node[midway, opacity=1]{\footnotesize{$i_1$}}(7*\w,1*\h);
    		
    		\begin{scope}[yshift = 1*\h cm]
    		\draw[fill = colorb] (0*\w,0*\h) rectangle node[midway, opacity=1]{\footnotesize$i_2$}(3*\w,3*\h);	
    		\end{scope}
    		
    		\begin{scope}[xshift = 3*\w cm, yshift = 1*\h cm]
    		\draw[fill = colorc] (0*\w,0*\h) rectangle node[midway, opacity=1]{\footnotesize$i_3$}(3*\w,2*\h);	
    		\end{scope}
    		
    		\begin{scope}[xshift = 3*\w cm, yshift = 3*\h cm]
    		\draw[fill = colorSelectRegion] (0*\w,0*\h) rectangle node[midway, opacity=1]{\footnotesize$i_4$}(5*\w,1*\h);
    		\end{scope}
    		
    		\begin{scope}[xshift = 6*\w cm, yshift = 2*\h cm]
    		\draw[fill = colorSpecialItems] (0*\w,0*\h) rectangle node[midway, opacity=1]{\footnotesize$i_5$}(3*\w,1*\h);	
    		\end{scope}

    		\begin{scope}[xshift = 7*\w cm, yshift = 0*\h cm]
    		\draw[fill = colorc!50!colorb] (0*\w,0*\h) rectangle node[midway, opacity=1]{\footnotesize$i_7$}(1*\w,2*\h);
    		\end{scope}

    		\begin{scope}[xshift = 6*\w cm, yshift = 1*\h cm]
    		\draw[fill = colord!50!colorc] (0*\w,0*\h) rectangle node[midway, opacity=1]{\footnotesize $i_8$}(1*\w,1*\h);
    		\end{scope}
    
            \begin{scope}[xshift = 11*\w cm, yshift = 0*\h cm]	
    		\draw[fill = colora!50!colorb] (0*\w,0*\h) rectangle node[midway, opacity=1]{\footnotesize$i_6$}(1*\w,3*\h);	
    		\end{scope}
    
            \node at (5*\w,-\h) {\qquad \qquad Geometric packing \qquad \qquad};
		\end{scope}

    \end{tikzpicture}

%% file: figures/comparison-U-L.tex
\begin{tikzpicture}
    \pgfmathsetmacro{\w}{2.2}
    \pgfmathsetmacro{\h}{2.2}
    \pgfmathsetmacro{\os}{0.1}

    \begin{scope}
        \draw (0,0) rectangle (1*\w,1*\h);
        \draw[fill = colora] (0*\w,0.2*\h) rectangle (0.1*\w, 1*\h);
        \draw[fill = colora] (0.9*\w,0.2*\h) rectangle (1*\w, 1*\h);
    
        \draw[fill = colorb] (0.1*\w,0.2*\h) rectangle (0.9*\w, 0.4*\h);
        \draw[fill = colorb] (0*\w,0*\h) rectangle (1*\w, 0.2*\h);
    
        \draw[->, thick] (\w + \os, 0.5*\h) -- (1.5*\w -\os, 0.5*\h);
        \node at (1.25*\w,-0.4) {Geometric packing};
    \end{scope}

    \begin{scope}[xshift = 1.5*\w cm]
        \draw (0,0) rectangle (1*\w,1*\h);
        \draw[fill = colora] (0*\w,0.2*\h) rectangle (0.1*\w, 1*\h);
        \draw[fill = colora] (0.1*\w,0.2*\h) rectangle (0.2*\w, 1*\h);
    
        \draw[fill = colorb] (0.2*\w,0.2*\h) rectangle (1*\w, 0.4*\h);
        \draw[fill = colorb] (0*\w,0*\h) rectangle (1*\w, 0.2*\h);
    \end{scope}

    \begin{scope}[xshift = 3.5*\w cm]
        \draw (0,0) rectangle (1*\w,1*\h);
        \draw[fill = colora] (0*\w,0.2*\h) rectangle (0.1*\w, 1*\h);
        \draw[fill = colora] (0.9*\w,0.2*\h) rectangle (1*\w, 1*\h);
    
        \draw[fill = red!50] (0.1*\w,0.2*\h) rectangle (0.9*\w, 0.4*\h);
        \draw[fill = red!50] (0*\w,0*\h) rectangle (0.1*\w, 0.2*\h);
        \draw[fill = colorb] (0.1*\w,0*\h) rectangle (1*\w, 0.2*\h);
    
        \draw[->, thick] (\w + \os, 0.5*\h) -- (1.5*\w -\os, 0.5*\h);
        \node at (1.25*\w,-0.4) {Demand packing};
    \end{scope}

    \begin{scope}[xshift = 5*\w cm]
        \draw (0,0) rectangle (1*\w,1*\h);
        \draw[fill = colora] (0*\w,0.2*\h) rectangle (0.1*\w, 1*\h);
        \draw[fill = colora] (0.1*\w,0.2*\h) rectangle (0.2*\w, 1*\h);
    
        \draw[fill = red!50] (0.2*\w,0.2*\h) rectangle (1.1*\w, 0.4*\h);
        \draw[fill = colorb] (0.1*\w,0*\h) rectangle (1*\w, 0.2*\h);
    \end{scope}

\end{tikzpicture}

%% file: figures/overview-proof-dependencies.tex
\begin{tikzpicture}[
    node distance=0.75cm and 1.0cm,
    box/.style={
        draw,
        rounded corners,
        align=center,
        text width=2.9cm,
        minimum height=0.85cm
    },
    medbox/.style={
        draw,
        rounded corners,
        align=center,
        text width=3.85cm,
        minimum height=0.85cm
    },
    widebox/.style={
        draw,
        rounded corners,
        align=center,
        text width=4.25cm,
        minimum height=0.85cm
    },
    arrow/.style={->, thick},
    every node/.style={font=\small}
]

    \node[box] (opt) {
        Optimal packing: \\
        $\opt$
    };

    \node[medbox, below=1.05cm of opt] (structured) {
        Structured~packing:\\
        $(\frac32+\eps)\opt+O(1)$\\
        (\cref{thm:structural-theorem})
    };

    \node[box, right=of structured] (algo) {
        Algorithm: \\
        $(\frac32+\eps)\opt+4$\\
        (\cref{thm:rounding-based-algorithm-three-half})
    };

    \node[box, above=1.05cm of algo] (knapsack) {
        Demand-Knapsack \\
        with bounded profit/area: \\
        $\opt-\eps$\\
        (\cref{thm:profit-area-ptas})
    };

    \node[widebox, right=1.35cm of knapsack] (asymptotic) {
        Round-\&-Approx: \\
        $(1+\ln(\frac32)+\eps)\opt+O_{\eps}(1)$\\
        (\cref{thm:theorem1})
    };

    \node[box] (final) at (asymptotic.center |- algo.center) {
        $2\opt$\\
        (\cref{thm:theorem2})
    };

    \node[box, right=1.35cm of asymptotic] (smallopt) {
        If $\opt \in [2,K]$: \\
        $\opt+2$\\
        (\cref{lem:small-opt})
    };

    \node[box] (oneopt) at (smallopt.center |- final.center) {
        If $\opt =1$: \\
        $2\opt$\\
        (\cref{lem:opt-is-one})
    };

    \draw[arrow] (opt) -- (structured);
    \draw[arrow] (structured) -- (algo);

    \draw[arrow] (algo.north east) -- (asymptotic.south west);
    \draw[arrow] (knapsack.east) -- (asymptotic.west);

    \draw[arrow] (algo.east) -- (final.west);
    \draw[arrow] (smallopt.south west) -- (final.north east);
    \draw[arrow] (oneopt.west) -- (final.east);

\end{tikzpicture}

%% file: figures/partition.tex
\begin{tikzpicture}[x=0.06cm, y=0.06cm]

    
\fill[mygreen2] (0,0) rectangle (40+32,4);
\draw[-, line width=0.2pt] (0,0) rectangle (40+32,4);

\fill[mypink] (40+32,0) rectangle (48+32,4);
\draw[-, line width=0.2pt] (40+32,0) rectangle (48+32,4);

\fill[mygreen1] (4,4) rectangle (32+32,8);
\draw[-, line width=0.2pt] (4,4) rectangle (32+32,8);

\fill[myblue1] (32+32,4) rectangle (36+32,8);
\draw[-, line width=0.2pt] (32+32,4) rectangle (36+32,8);

\fill[mypink] (36+32,4) rectangle (40+32,8);
\draw[-, line width=0.2pt] (36+32,4) rectangle (40+32,8);

\fill[myorange] (40+32,4) rectangle (44+32,8);
\draw[-, line width=0.2pt] (40+32,4) rectangle (44+32,8);

\fill[myorange] (8,8) rectangle (40+32,12);
\draw[-, line width=0.2pt] (8,8) rectangle (40+32,12);

\fill[mypink] (12,12) rectangle (36+32,16);
\draw[-, line width=0.2pt] (12,12) rectangle (36+32,16);

\fill[myblue1] (16,16) rectangle (32+32,20);
\draw[-, line width=0.2pt] (16,16) rectangle (32+32,20);

\draw[-, line width=0.5pt] 
    (48+32,0) --
    (48+32,4) -- (44+32,4) --
    (44+32,8) -- (40+32,8) --
    (40+32,12) -- (36+32,12) --
    (36+32,16) -- (32+32,16) --
    (32+32,20) -- (16,20) -- 
    (16,16) -- (12,16) --
    (12,12) -- (8,12) --
    (8,8) -- (4,8) --
    (4,4) -- (0,4) -- (0,0); 

\draw[-, line width=0.2pt] 
    (0,0) -- (48+32,0);

\node at (24+16,-5) {$\mathcal W$};

\draw[->, line width=1pt] (52+32,10) -- (64+32,10);

\begin{scope}[xshift = 170]

\fill[mygreen2] (0,0) rectangle (40+32,4);
\draw[-, line width=0.2pt] (0,0) rectangle (40+32,4);

\fill[mygreen1] (4,4) rectangle (32+32,8);
\draw[-, line width=0.2pt] (4,4) rectangle (32+32,8);

\fill[myblue1] (16,8) rectangle (36+32,12);
\draw[-, line width=0.2pt] (16,8) rectangle (36+32,12);

\draw[-, line width=0.5pt] 
    (48+32,0) --
    (48+32,4) -- (44+32,4) --
    (44+32,8) -- (40+32,8) --
    (40+32,12) -- (36+32,12) --
    (36+32,16) -- (32+32,16) --
    (32+32,20) -- (16,20) -- 
    (16,16) -- (12,16) --
    (12,12) -- (8,12) --
    (8,8) -- (4,8) --
    (4,4) -- (0,4) -- (0,0); 

\draw[-, line width=0.2pt] 
    (0,0) -- (48+32,0);

\node at (24+16,-5) {$\widehat{\mathcal W}$};

\end{scope}
\begin{scope}[xshift = 330]

\fill[mypink] (12,0) rectangle (48+32,4);
\draw[-, line width=0.2pt] (12,0) rectangle (48+32,4);

\fill[myorange] (8,4) rectangle (44+32,8);
\draw[-, line width=0.2pt] (8,4) rectangle (44+32,8);

\draw[-, line width=0.5pt] 
    (48+32,0) --
    (48+32,4) -- (44+32,4) --
    (44+32,8) -- (40+32,8) --
    (40+32,12) -- (36+32,12) --
    (36+32,16) -- (32+32,16) --
    (32+32,20) -- (16,20) -- 
    (16,16) -- (12,16) --
    (12,12) -- (8,12) --
    (8,8) -- (4,8) --
    (4,4) -- (0,4) -- (0,0); 

\draw[-, line width=0.2pt] 
    (0,0) -- (48+32,0);

\node at (24+16,-5) {$\widecheck{\mathcal W}$};

\end{scope}

\end{tikzpicture}

%% file: figures/subfigure-half-bins.tex
\begin{subfigure}[t]{0.32\textwidth}
\centering
    \begin{tikzpicture}
        \pgfmathsetmacro{\w}{2.2}
        \pgfmathsetmacro{\h}{2.2}
        \pgfmathsetmacro{\os}{0.1}
        \draw (0,0) rectangle (1*\w,1*\h);
        \draw[fill = colora] (0*\w,0.0*\h) rectangle (1*\w,0.5*\h);
        \draw[dashed] (-\os-0.2,0.5*\h) node[left]{$\nicefrac{1}{2}$} --(\w+\os,0.5*\h); 
        \draw[dashed] (0.5*\w,-\os) --(0.5*\w,\h+\os) node[above]{$\nicefrac{1}{2}$};
    \end{tikzpicture}
    \caption{Horizontal half-bin}
    \label{fig:horizontal-half-bin}
\end{subfigure}
\hfill
\begin{subfigure}[t]{0.32\textwidth}
\centering
    \begin{tikzpicture}
        \pgfmathsetmacro{\w}{2.2}
        \pgfmathsetmacro{\h}{2.2}
        \pgfmathsetmacro{\os}{0.1}
        \draw (0,0) rectangle (1*\w,1*\h);
        \draw[fill = colora] (0*\w,0.0*\h) rectangle (0.5*\w,1*\h);
        \draw[dashed] (-\os-0.2,0.5*\h) node[left]{$\nicefrac{1}{2}$} --(\w+\os,0.5*\h);
        \draw[dashed] (0.5*\w,-\os) --(0.5*\w,\h+\os) node[above]{$\nicefrac{1}{2}$};
    \end{tikzpicture}
\caption{Vertical half-bin}
\label{fig:vertical-half-bin}
\end{subfigure}
\hfill
\begin{subfigure}[t]{0.32\textwidth}
\centering
    \begin{tikzpicture}
        \pgfmathsetmacro{\w}{2.2}
        \pgfmathsetmacro{\h}{2.2}
        \pgfmathsetmacro{\os}{0.1}
        \draw (0,0) rectangle (1*\w,1*\h);
        \draw[fill = colora] (0*\w,0.0*\h) -- (1*\w,0*\h) --(1*\w,0.75*\h)--(0.5*\w,0.75*\h)--(0.5*\w,0.25*\h)--(0*\w,0.25*\h)--(0*\w,0*\h);
        \draw[dashed] (-\os-0.2,0.25*\h) node[left]{$\nicefrac14$} --(\w+\os,0.25*\h);
        \draw[dashed] (-\os-0.2,0.75*\h) node[left]{$\nicefrac34$} --(\w+\os,0.75*\h);
        \draw[dashed] (0.5*\w,-\os) --(0.5*\w,\h+\os) node[above]{$\nicefrac{1}{2}$};
    \end{tikzpicture}
\caption{L-half-bin}
\label{fig:L-half-bin}
\end{subfigure}

%% file: figures/no-wide-items.tex
\begin{tikzpicture}
\pgfmathsetmacro{\w}{2.2}
\pgfmathsetmacro{\h}{2.2}
\pgfmathsetmacro{\os}{0.1}

\draw (0,0) rectangle (1*\w,1*\h);

\draw[fill = colorRemovedItems] (0.02*\w,0) rectangle (0.3*\w,0.1*\h);
\draw[fill = colorRemovedItems] (0.03*\w,0.1*\h) rectangle (0.4*\w,0.2*\h);
\draw[fill = colorRemovedItems] (0.04*\w,0.2*\h) rectangle (0.2*\w,0.25*\h);
\draw[fill = colorRemovedItems] (0.06*\w,0.25*\h) rectangle (0.15*\w,0.4*\h);
\draw[fill = colorRemovedItems] (0.07*\w,0.4*\h) rectangle (0.45*\w,0.6*\h);
\draw[fill = colorRemovedItems] (0.075*\w,0.6*\h) rectangle (0.4*\w,0.9*\h);

\draw[fill = colorBackgroundItems] (0.3*\w,0)--(0.3*\w,0.1*\h) -- (0.4*\w,0.1*\h)--(0.4*\w,0.2*\h)--(0.2*\w,0.2*\h)--(0.2*\w,0.25*\h)--(0.15*\w,0.25*\h)--(0.15*\w,0.4*\h)--(0.45*\w,0.4*\h)--(0.45*\w,0.6*\h)--(0.4*\w,0.6*\h)--(0.4*\w,0.9*\h)--(0.1*\w,0.9*\h)--(0.1*\w,1*\h)--(1*\w,1*\h)--(1*\w,0*\h)
--(0.3*\w,0);

\draw[dashed] (0.1*\w,-\os) --(0.1*\w,\h+\os) node[above]{$\eps$};
\draw[dashed] (0.5*\w,-\os) --(0.5*\w,\h+\os) node[above]{$\nicefrac{1}{2}$};

\node at (0.5*\w,-0.3) {$\bin_1$};

\begin{scope}[xshift = 1.3*\w cm]
\draw (0,0) rectangle (1*\w,1*\h);

\draw[fill = colorRemovedItems] (0.02*\w,0) rectangle (0.4*\w,0.15*\h);
\draw[fill = colorRemovedItems] (0.03*\w,0.15*\h) rectangle (0.2*\w,0.2*\h);
\draw[fill = colorRemovedItems] (0.04*\w,0.2*\h) rectangle (0.4*\w,0.3*\h);
\draw[fill = colorRemovedItems] (0.06*\w,0.3*\h) rectangle (0.45*\w,0.45*\h);
\draw[fill = colorRemovedItems] (0.07*\w,0.45*\h) rectangle (0.3*\w,0.7*\h);
\draw[fill = colorRemovedItems] (0.075*\w,0.7*\h) rectangle (0.2*\w,0.9*\h);

\draw[fill = colorBackgroundItems] (0.4*\w,0*\h) --(0.4*\w,0.15*\h) -- (0.2*\w,0.15*\h)--(0.2*\w,0.2*\h) -- (0.4*\w,0.2*\h) -- (0.4*\w,0.3*\h) --(0.45*\w,0.3*\h) --(0.45*\w,0.45*\h) -- (0.3*\w,0.45*\h) -- (0.3*\w,0.7*\h) -- (0.2*\w,0.7*\h) -- (0.2*\w,0.9*\h) --(0.1*\w,0.9*\h) 
--(0.1*\w,1*\h)--(1*\w,1*\h)--(1*\w,0*\h)
--(0.3*\w,0);

\draw[dashed] (0.1*\w,-\os) --(0.1*\w,\h+\os) node[above]{$\eps$};
\draw[dashed] (0.5*\w,-\os) --(0.5*\w,\h+\os) node[above]{$\nicefrac{1}{2}$};

\node at (0.5*\w,-0.3) {$\bin_2$};
\end{scope}

\begin{scope}[xshift = 3*\w cm]

\draw (0,0) rectangle (1*\w,1*\h);

\draw[fill = colorBackgroundItems] (0.3*\w,0)--(0.3*\w,0.1*\h) -- (0.4*\w,0.1*\h)--(0.4*\w,0.2*\h)--(0.2*\w,0.2*\h)--(0.2*\w,0.25*\h)--(0.15*\w,0.25*\h)--(0.15*\w,0.4*\h)--(0.45*\w,0.4*\h)--(0.45*\w,0.6*\h)--(0.4*\w,0.6*\h)--(0.4*\w,0.9*\h)--(0.1*\w,0.9*\h)--(0.1*\w,1*\h)--(1*\w,1*\h)--(1*\w,0*\h)
--(0.3*\w,0);

\draw[dashed] (0.1*\w,-\os) --(0.1*\w,\h+\os) node[above]{$\eps$};
\draw[dashed] (0.5*\w,-\os) --(0.5*\w,\h+\os) node[above]{$\nicefrac{1}{2}$};
\node at (0.5*\w,-0.3) {$\bin_1$};

\begin{scope}[xshift = 1.3*\w cm]
\draw (0,0) rectangle (1*\w,1*\h);

\draw[fill = colorBackgroundItems] (0.4*\w,0*\h) --(0.4*\w,0.15*\h) -- (0.2*\w,0.15*\h)--(0.2*\w,0.2*\h) -- (0.4*\w,0.2*\h) -- (0.4*\w,0.3*\h) --(0.45*\w,0.3*\h) --(0.45*\w,0.45*\h) -- (0.3*\w,0.45*\h) -- (0.3*\w,0.7*\h) -- (0.2*\w,0.7*\h) -- (0.2*\w,0.9*\h) --(0.1*\w,0.9*\h) 
--(0.1*\w,1*\h)--(1*\w,1*\h)--(1*\w,0*\h)
--(0.3*\w,0);

\draw[dashed] (0.1*\w,-\os) --(0.1*\w,\h+\os) node[above]{$\eps$};
\draw[dashed] (0.5*\w,-\os) --(0.5*\w,\h+\os) node[above]{$\nicefrac{1}{2}$};
\node at (0.5*\w,-0.3) {$\bin_2$};
\end{scope}

\begin{scope}[xshift = 2.6*\w cm]
\draw (0,0) rectangle (1*\w,1*\h);

\draw[fill = colorRemovedItems] (0.0*\w,0) rectangle (0.28*\w,0.1*\h);
\draw[fill = colorRemovedItems] (0.0*\w,0.1*\h) rectangle (0.37*\w,0.2*\h);
\draw[fill = colorRemovedItems] (0.0*\w,0.2*\h) rectangle (0.16*\w,0.25*\h);
\draw[fill = colorRemovedItems] (0.0*\w,0.25*\h) rectangle (0.09*\w,0.4*\h);
\draw[fill = colorRemovedItems] (0.0*\w,0.4*\h) rectangle (0.38*\w,0.6*\h);
\draw[fill = colorRemovedItems] (0.0*\w,0.6*\h) rectangle (0.325*\w,0.9*\h);

\begin{scope}[xshift = 0.5*\w cm]
\draw[fill = colorRemovedItems] (0.0*\w,0) rectangle (0.38*\w,0.15*\h);
\draw[fill = colorRemovedItems] (0.0*\w,0.15*\h) rectangle (0.17*\w,0.2*\h);
\draw[fill = colorRemovedItems] (0.0*\w,0.2*\h) rectangle (0.36*\w,0.3*\h);
\draw[fill = colorRemovedItems] (0.0*\w,0.3*\h) rectangle (0.39*\w,0.45*\h);
\draw[fill = colorRemovedItems] (0.0*\w,0.45*\h) rectangle (0.23*\w,0.7*\h);
\draw[fill = colorRemovedItems] (0.0*\w,0.7*\h) rectangle (0.125*\w,0.9*\h);
\end{scope}

\draw[dashed] (0.1*\w,-\os) --(0.1*\w,\h+\os) node[above]{$\eps$};
\draw[dashed] (0.5*\w,-\os) --(0.5*\w,\h+\os) node[above]{$\nicefrac{1}{2}$};
\node at (0.5*\w,-0.3) {$\bin'$};
\end{scope}

\end{scope}

\end{tikzpicture}

%% file: figures/repacking-two-subsets.tex
\begin{tikzpicture}
\pgfmathsetmacro{\w}{2.2}
\pgfmathsetmacro{\h}{2.2}
\pgfmathsetmacro{\os}{0.1}

\draw (0,0) rectangle (1*\w,1*\h);

\draw[fill = colorRemovedItems] (0.02*\w,0) rectangle (0.6*\w,0.1*\h);
\draw[fill = colorRemovedItems] (0.04*\w,0.1*\h) rectangle (0.7*\w,0.22*\h);

\draw[fill = colorRemovedItems] (0.2*\w,0.95*\h) rectangle (0.97*\w,1*\h);
\draw[fill = colorRemovedItems] (0.4*\w,0.95*\h) rectangle (0.94*\w,0.85*\h);

\draw[fill = colorBackgroundItems] (0.6*\w,0) -- (0.6*\w,0.1*\h) -- (0.7*\w,0.1*\h) -- (0.7*\w,0.22*\h) -- (0.07*\w,0.22*\h) -- (0.02*\w,0.22*\h) -- (0.02*\w,0.4*\h) -- (0.035*\w,0.4*\h) -- (0.035*\w,0.8*\h) -- (0.05*\w,0.8*\h) -- (0.05*\w,1*\h) -- (0.04*\w,1*\h) -- (0.2*\w,1*\h) -- (0.2*\w,0.95*\h) -- (0.4*\w,0.95*\h) -- (0.4*\w,0.85*\h) -- (0.93*\w,0.85*\h) -- (0.93*\w,0.55*\h) -- (0.97*\w,0.55*\h) -- (0.97*\w,0.2*\h) -- (0.98*\w,0.2*\h) -- (0.98*\w,0*\h) -- (0.6*\w,0);

\draw[dashed] (0.1*\w,-\os) --(0.1*\w,\h+\os) node[above]{$\eps$};
\draw[dashed] (0.5*\w,-\os) --(0.5*\w,\h+\os) node[above]{$\nicefrac{1}{2}$};
\draw[dashed] (0.9*\w,-\os) --(0.9*\w,\h+\os) node[above]{$1\tightminus \eps$};

\draw[dashed] (-\os,0.1*\h) node[left]{$\eps$} -- (\w+\os,0.1*\h);
\draw[dashed] (-\os,0.9*\h) node[left]{$1\tightminus\eps$} -- (\w+\os,0.9*\h);

\node at (0.5*\w,-0.3) {$\bin_1$};

\begin{scope}[xshift = 1.3*\w cm]
\draw (0,0) rectangle (1*\w,1*\h);

\draw[fill = colorRemovedItems] (0.02*\w,0) rectangle (0.95*\w,0.15*\h);

\draw[fill = colorBackgroundItems] (0.8*\w,0.15*\h) -- 
(0.02*\w,0.15*\h) -- (0.02*\w,0.4*\h) -- (0.03*\w,0.4*\h) -- (0.03*\w,0.7*\h) -- (0.05*\w,0.7*\h) -- (0.05*\w,0.9*\h) -- (0.08*\w,0.9*\h) -- (0.08*\w,1.0*\h) -- (0.92*\w,1*\h) -- (0.92*\w,0.55*\h) -- (0.93*\w,0.55*\h) -- (0.93*\w,0.25*\h) -- (0.96*\w,0.25*\h) -- (0.96*\w,0.15*\h) -- (0.8*\w,0.15*\h);

\draw[dashed] (0.1*\w,-\os) --(0.1*\w,\h+\os) node[above]{$\eps$};
\draw[dashed] (0.5*\w,-\os) --(0.5*\w,\h+\os) node[above]{$\nicefrac{1}{2}$};
\draw[dashed] (0.9*\w,-\os) --(0.9*\w,\h+\os) node[above]{$1\tightminus\eps$};

\draw[dashed] (-\os,0.1*\h) -- (\w+\os,0.1*\h);
\draw[dashed] (-\os,0.9*\h) -- (\w+\os,0.9*\h);

\node at (0.5*\w,-0.3) {$\bin_2$};
\end{scope}

\begin{scope}[xshift = 3*\w cm]

\draw (0,0) rectangle (1*\w,1*\h);

\draw[fill = colorBackgroundItems] (0.02*\w,0.0*\h) -- (0.02*\w,0.18*\h) -- (0.035*\w,0.18*\h) -- (0.035*\w,0.58*\h) -- (0.05*\w,0.58*\h) -- (0.05*\w,0.78*\h) -- (0.2*\w,0.78*\h) 
-- (0.2*\w,0.73*\h) 
-- (0.4*\w,0.73*\h) -- (0.4*\w,0.63*\h)
-- (0.6*\w,0.63*\h) -- (0.6*\w,0.73*\h)
-- (0.7*\w,0.73*\h) -- (0.7*\w,0.85*\h)
-- (0.93*\w,0.85*\h) -- (0.93*\w,0.55*\h) -- (0.97*\w,0.55*\h) -- (0.97*\w,0.2*\h) -- (0.98*\w,0.2*\h) -- (0.98*\w,0*\h) -- (0.02*\w,0);

\draw[dashed] (-\os,0.9*\h)node[left]{$1\tightminus\eps$} --(\w+\os,0.9*\h) ;
\node at (0.5*\w,-0.3) {$\bin_1$};

\begin{scope}[xshift = 1.3*\w cm]
\draw (0,0) rectangle (1*\w,1*\h);

\begin{scope}[yshift= -0.15 *\w cm]
\draw[fill = colorBackgroundItems] (0.8*\w,0.15*\h) -- 
(0.02*\w,0.15*\h) -- (0.02*\w,0.4*\h) -- (0.03*\w,0.4*\h) -- (0.03*\w,0.7*\h) -- (0.05*\w,0.7*\h) -- (0.05*\w,0.9*\h) -- (0.08*\w,0.9*\h) -- (0.08*\w,1.0*\h) -- (0.92*\w,1*\h) -- (0.92*\w,0.55*\h) -- (0.93*\w,0.55*\h) -- (0.93*\w,0.25*\h) -- (0.96*\w,0.25*\h) -- (0.96*\w,0.15*\h) -- (0.8*\w,0.15*\h);
\end{scope}

\draw[dashed] (-\os,0.9*\h)node[left]{$ $} --(\w+\os,0.9*\h) ;
\node at (0.5*\w,-0.3) {$\bin_2$};
\end{scope}

\begin{scope}[xshift = 2.6*\w cm]
\draw (0,0) rectangle (1*\w,1*\h);

\draw[fill = colorRemovedItems] (0.0*\w,0) rectangle (0.58*\w,0.1*\h);
\draw[fill = colorRemovedItems] (0.0*\w,0.1*\h) rectangle (0.66*\w,0.22*\h);
\draw[fill = colorRemovedItems] (0.0*\w,0.32*\h) rectangle (0.77*\w,0.37*\h);
\draw[fill = colorRemovedItems] (0.0*\w,0.22*\h) rectangle (0.54*\w,0.32*\h);
\draw[fill = colorRemovedItems] (0.0*\w,0.5*\h) rectangle (0.93*\w,0.65*\h);

\draw[dashed] (-\os,0.5*\h) --(\w+\os,0.5*\h) node[right]{$\nicefrac{1}{2}$};
\node at (0.5*\w,-0.3) {$\bin'$};
\end{scope}

\end{scope}

\end{tikzpicture}

%% file: figures/repackg-huge-set.tex
\begin{tikzpicture}
\pgfmathsetmacro{\w}{2.2}
\pgfmathsetmacro{\h}{2.2}
\pgfmathsetmacro{\os}{0.1}

\begin{scope}[xshift = 0*\w cm]
    \draw (0,0) rectangle (1*\w,1*\h);

    \draw[fill = colorBackgroundItems] (0*\w,0.7*\h) -- (0*\w,0.75*\h) -- (0.4*\w,0.75*\h) -- (0.4*\w,0.8*\h) -- (0.7*\w,0.8*\h) -- (0.7*\w,0.7*\h) -- (0.8*\w,0.7*\h) --(0.8*\w,0.85*\h) -- (0.95*\w,0.85*\h) --
    (0.95*\w,0.7*\h) --(0*\w,0.7*\h);
    
    \draw[fill = colorNamedItems] (0*\w,0.0*\h) rectangle (1*\w,0.7*\h);

    \draw[fill = colorRemovedItems] (0.07*\w,0.75*\h) rectangle (0.4*\w,0.9*\h);
    \draw[fill = colorRemovedItems] (0.4*\w,0.8*\h) rectangle (0.7*\w,0.95*\h);
    \draw[fill = colorRemovedItems] (0.7*\w,0.7*\h) rectangle (0.8*\w,1*\h);
    \draw[fill = colorRemovedItems] (0.8*\w,0.85*\h) rectangle (0.95*\w,0.98*\h);
    
    \draw[dashed] (-\os,0.5*\h) node[left]{$\nicefrac{1}{2}$} --(\w+\os,0.5*\h);
    
    \draw[dashed] (0.1*\w,-\os) --(0.1*\w,\h+\os) node[above]{$\eps$};
    \draw[dashed] (0.5*\w,-\os) --(0.5*\w,\h+\os) node[above]{$\nicefrac{1}{2}$};
    \draw[dashed] (0.9*\w,-\os) --(0.9*\w,\h+\os) node[above]{$1\tightminus\eps$};
    
    \node[anchor=south,text height=1.5ex,text depth=0.25ex] at (0.5*\w,-0.3*\h) {$\bin_1$};
\end{scope}

\begin{scope}[xshift = 1.3*\w cm]
    \draw (0,0) rectangle (1*\w,1*\h);
    
    \draw[fill = colorNamedItems] (0.02*\w,0.0*\h) rectangle (0.96*\w,0.56*\h);
    
    \draw[fill = colorRemovedItems] (0.07*\w,0.98*\h) rectangle (0.13*\w,0.7*\h);
    \draw[fill = colorRemovedItems] (0.13*\w,0.95*\h) rectangle (0.35*\w,0.85*\h);
    \draw[fill = colorRemovedItems] (0.4*\w,0.97*\h) rectangle (0.45*\w,0.65*\h);
    \draw[fill = colorRemovedItems] (0.45*\w,0.92*\h) rectangle (0.7*\w,0.75*\h);
    \draw[fill = colorRemovedItems] (0.7*\w,0.96*\h) rectangle (0.8*\w,0.83*\h);
    \draw[fill = colorRemovedItems] (0.8*\w,0.94*\h) rectangle (0.97*\w,0.68*\h);
    
    \draw[fill = colorBackgroundItems] (0.02*\w,0.56*\h) -- (0.02*\w,0.7*\h) -- (0.13*\w,0.7*\h)--(0.13*\w,0.85*\h)--(0.35*\w,0.85*\h)--(0.35*\w,0.9*\h)--(0.4*\w,0.9*\h)--(0.4*\w,0.65*\h)--(0.45*\w,0.65*\h)--(0.45*\w,0.75*\h)--(0.7*\w,0.75*\h)--(0.7*\w,0.83*\h)--(0.8*\w,0.83*\h)--(0.8*\w,0.68*\h)--(0.94*\w,0.68*\h)--(0.94*\w,0.56*\h)--(0.02*\w,0.56*\h);

    \draw[dashed] (-\os,0.5*\h) node[left]{$\nicefrac{1}{2}$} --(\w+\os,0.5*\h);
    
    \draw[dashed] (0.1*\w,-\os) --(0.1*\w,\h+\os) node[above]{$\eps$};
    \draw[dashed] (0.5*\w,-\os) --(0.5*\w,\h+\os) node[above]{$\nicefrac{1}{2}$};
    \draw[dashed] (0.9*\w,-\os) --(0.9*\w,\h+\os) node[above]{$1\tightminus\eps$};
    
    \node[anchor=south,text height=1.5ex,text depth=0.25ex] at (0.5*\w,-0.3*\h) {$\bin_2$};
\end{scope}

\begin{scope}[xshift = 3*\w cm]
    \draw (0,0) rectangle (1*\w,1*\h);

    \draw[fill = colorBackgroundItems] (0*\w,0.7*\h) -- (0*\w,0.75*\h) -- (0.4*\w,0.75*\h) -- (0.4*\w,0.8*\h) -- (0.7*\w,0.8*\h) -- (0.7*\w,0.7*\h) -- (0.8*\w,0.7*\h) --(0.8*\w,0.85*\h) -- (0.95*\w,0.85*\h) --
    (0.95*\w,0.7*\h) --(0*\w,0.7*\h);
    
    \draw[fill = colorNamedItems] (0*\w,0.0*\h) rectangle (1*\w,0.7*\h);
    
    \draw[dashed] (-\os,0.9*\h) node[left]{$1\tightminus\eps$} -- (\w+\os,0.9*\h);

    \node[anchor=south,text height=1.5ex,text depth=0.25ex] at (0.5*\w,-0.3*\h) {$\bin_1$};
\end{scope}

\begin{scope}[xshift = 4.3*\w cm]
    \draw (0,0) rectangle (1*\w,1*\h);
    \draw[fill = colorNamedItems] (0.02*\w,0.0*\h) rectangle (0.96*\w,0.56*\h);
    
    \draw[fill = colorBackgroundItems] (0.02*\w,0.56*\h) -- (0.02*\w,0.7*\h) -- (0.13*\w,0.7*\h)--(0.13*\w,0.85*\h)--(0.35*\w,0.85*\h)--(0.35*\w,0.9*\h)--(0.4*\w,0.9*\h)--(0.4*\w,0.65*\h)--(0.45*\w,0.65*\h)--(0.45*\w,0.75*\h)--(0.7*\w,0.75*\h)--(0.7*\w,0.83*\h)--(0.8*\w,0.83*\h)--(0.8*\w,0.68*\h)--(0.94*\w,0.68*\h)--(0.94*\w,0.56*\h)--(0.02*\w,0.56*\h);
    \draw[dashed] (-\os,0.9*\h)node[left]{$ $} --(\w+\os,0.9*\h) ;
    \node[anchor=south,text height=1.5ex,text depth=0.25ex] at (0.5*\w,-0.3*\h) {$\bin_2$};
\end{scope}

\begin{scope}[xshift = 5.6*\w cm]
    \draw (0,0) rectangle (1*\w,1*\h);

    \draw[fill = colorRemovedItems] (0.07*\w,0.75*\h) rectangle (0.4*\w,0.9*\h);
    \draw[fill = colorRemovedItems] (0.4*\w,0.8*\h) rectangle (0.7*\w,0.95*\h);
    \draw[fill = colorRemovedItems] (0.7*\w,0.7*\h) rectangle (0.8*\w,1*\h);
    \draw[fill = colorRemovedItems] (0.8*\w,0.85*\h) rectangle (0.95*\w,0.98*\h);

    \begin{scope}[yshift=-0.5*\w cm]
        \draw[fill = colorRemovedItems] (0.07*\w,0.98*\h) rectangle (0.13*\w,0.7*\h);
        \draw[fill = colorRemovedItems] (0.13*\w,0.95*\h) rectangle (0.35*\w,0.85*\h);
        \draw[fill = colorRemovedItems] (0.4*\w,0.97*\h) rectangle (0.45*\w,0.65*\h);
        \draw[fill = colorRemovedItems] (0.45*\w,0.92*\h) rectangle (0.7*\w,0.75*\h);
        \draw[fill = colorRemovedItems] (0.7*\w,0.96*\h) rectangle (0.8*\w,0.83*\h);
        \draw[fill = colorRemovedItems] (0.8*\w,0.94*\h) rectangle (0.97*\w,0.68*\h);
    \end{scope}
    \draw[dashed] (-\os,0.5*\h) --(\w+\os,0.5*\h) node[right]{$\nicefrac{1}{2}$};
    \node[anchor=south,text height=1.5ex,text depth=0.25ex] at (0.5*\w,-0.3*\h) {$\bin'$};
\end{scope}

\end{tikzpicture}

%% file: figures/repacking-one-subset.tex
\begin{tikzpicture}
\pgfmathsetmacro{\w}{2.2}
\pgfmathsetmacro{\h}{2.2}
\pgfmathsetmacro{\os}{0.1}

\draw (0,0) rectangle (1*\w,1*\h);

\draw[fill = colorRemovedItems] (0.02*\w,0.8*\h) rectangle (0.6*\w,1*\h);
\draw[fill = colorNamedItems] (0.3*\w,0.0*\h) rectangle (0.92*\w,0.32*\h);

\draw[fill = colorRemovedItems] (0.65*\w,0.98*\h) rectangle (0.75*\w,0.35*\h);
\draw[fill = colorRemovedItems] (0.8*\w,0.95*\h) rectangle (0.85*\w,0.85*\h);
\draw[fill = colorRemovedItems] (0.85*\w,0.93*\h) rectangle (0.98*\w,0.65*\h);

\draw[fill = colorBackgroundItems] (0.02*\w,0*\h) -- (0.02*\w,0.3*\h) -- (0.05*\w,0.3*\h) -- (0.05*\w,0.6*\h) -- (0.07*\w,0.6*\h) -- (0.07*\w,0.8*\h)-- (0.6*\w,0.8*\h)
-- (0.6*\w,0.9*\h) -- (0.65*\w,0.9*\h) -- (0.65*\w,0.35*\h) -- (0.75*\w,0.35*\h)
-- (0.75*\w,0.86*\h) -- (0.8*\w,0.86*\h) -- (0.8*\w,0.85*\h) -- (0.85*\w,0.85*\h)
-- (0.85*\w,0.65*\h) -- (0.93*\w,0.65*\h) -- (0.93*\w,0.45*\h) -- (0.97*\w,0.45*\h) -- (0.97*\w,0.32*\h) -- (0.3*\w,0.32*\h) -- (0.3*\w,0*\h) -- (0.02*\w,0*\h);

\draw[dashed] (-\os-0.1,0.9*\h) node[left]{$1\tightminus\eps$} -- (\w+\os,0.9*\h) ;
\draw[dashed] (-\os-0.2,0.25*\h) node[left]{$\nicefrac{1}{4}$} -- (\w+\os,0.25*\h) ;
\draw[dashed] (-\os-0.2,0.75*\h) node[left]{$\nicefrac{3}{4}$} --(\w+\os,0.75*\h);

\draw[dashed] (0.1*\w,-\os) --(0.1*\w,\h+\os) node[above]{$\eps$};
\draw[dashed] (0.5*\w,-\os) --(0.5*\w,\h+\os) node[above]{$\nicefrac{1}{2}$};
\draw[dashed] (0.9*\w,-\os) --(0.9*\w,\h+\os) node[above]{$1\tightminus\eps$};

\node[anchor=south,text height=1.5ex,text depth=0.25ex] at (0.5*\w,-0.3*\h)  {$\bin_1$};

\begin{scope}[xshift = 1.3*\w cm]
\draw (0,0) rectangle (1*\w,1*\h);

\draw[fill = colorRemovedItems] (0.04*\w,1*\h) rectangle (0.55*\w,0.85*\h);
\draw[fill = colorRemovedItems] (0.59*\w,0.98*\h) rectangle (0.69*\w,0.65*\h);
\draw[fill = colorRemovedItems] (0.69*\w,0.95*\h) rectangle (0.8*\w,0.75*\h);
\draw[fill = colorRemovedItems] (0.85*\w,0.93*\h) rectangle (0.93*\w,0.85*\h);

\draw[fill = colorNamedItems] (0.4*\w,0*\h) rectangle (0.93*\w,0.6*\h);

\draw[fill = colorBackgroundItems] (0.02*\w,0*\h) -- (0.02*\w,0.3*\h) -- (0.04*\w,0.3*\h) -- (0.04*\w,0.7*\h) -- (0.07*\w,0.7*\h) -- (0.07*\w,0.85*\h) -- (0.55*\w,0.85*\h) -- (0.55*\w,0.9*\h) -- (0.59*\w,0.9*\h) -- (0.59*\w,0.65*\h) -- (0.69*\w,0.65*\h) -- (0.69*\w,0.75*\h) -- (0.8*\w,0.75*\h) -- (0.8*\w,0.9*\h) -- (0.85*\w,0.9*\h) -- (0.85*\w,0.85*\h) -- (0.93*\w,0.85*\h) -- (0.93*\w,0.7*\h) -- (0.96*\w,0.7*\h) -- (0.96*\w,0.6*\h) -- (0.4*\w,0.6*\h) -- (0.4*\w,0*\h) -- (0.02*\w,0*\h);

\draw[dashed] (-\os,0.9*\h) -- (\w+\os,0.9*\h);
\draw[dashed] (-\os,0.25*\h) -- (\w+\os,0.25*\h) ;
\draw[dashed] (-\os,0.75*\h) --(\w+\os,0.75*\h);

\draw[dashed] (0.1*\w,-\os) --(0.1*\w,\h+\os) node[above]{$\eps$};
\draw[dashed] (0.5*\w,-\os) --(0.5*\w,\h+\os) node[above]{$\nicefrac{1}{2}$};
\draw[dashed] (0.9*\w,-\os) --(0.9*\w,\h+\os) node[above]{$1\tightminus\eps$};

\node[anchor=south,text height=1.5ex,text depth=0.25ex] at (0.5*\w,-0.3*\h)  {$\bin_2$};
\end{scope}

\begin{scope}[xshift = 3*\w cm]

\draw (0,0) rectangle (1*\w,1*\h);

\draw[dashed] (-\os,0.9*\h)node[left]{$1\tightminus\eps$} --(\w+\os,0.9*\h) ;
\node[anchor=south,text height=1.5ex,text depth=0.25ex] at (0.5*\w,-0.3*\h)  {$\bin_1$};

\draw[fill = colorNamedItems] (0.3*\w,0.0*\h) rectangle (0.92*\w,0.32*\h);

\draw[fill = colorBackgroundItems] (0.02*\w,0*\h) -- (0.02*\w,0.3*\h) -- (0.05*\w,0.3*\h) -- (0.05*\w,0.6*\h) -- (0.07*\w,0.6*\h) -- (0.07*\w,0.8*\h)-- (0.6*\w,0.8*\h)
-- (0.6*\w,0.9*\h) -- (0.65*\w,0.9*\h) -- (0.65*\w,0.35*\h) -- (0.75*\w,0.35*\h)
-- (0.75*\w,0.86*\h) -- (0.8*\w,0.86*\h) -- (0.8*\w,0.85*\h) -- (0.85*\w,0.85*\h)
-- (0.85*\w,0.65*\h) -- (0.93*\w,0.65*\h) -- (0.93*\w,0.45*\h) -- (0.97*\w,0.45*\h) -- (0.97*\w,0.32*\h) -- (0.3*\w,0.32*\h) -- (0.3*\w,0*\h) -- (0.02*\w,0*\h);

\begin{scope}[xshift = 1.3*\w cm]
\draw (0,0) rectangle (1*\w,1*\h);

\draw[fill = colorNamedItems] (0.4*\w,0*\h) rectangle (0.93*\w,0.6*\h);

\draw[fill = colorBackgroundItems] (0.02*\w,0*\h) -- (0.02*\w,0.3*\h) -- (0.04*\w,0.3*\h) -- (0.04*\w,0.7*\h) -- (0.07*\w,0.7*\h) -- (0.07*\w,0.85*\h) -- (0.55*\w,0.85*\h) -- (0.55*\w,0.9*\h) -- (0.59*\w,0.9*\h) -- (0.59*\w,0.65*\h) -- (0.69*\w,0.65*\h) -- (0.69*\w,0.75*\h) -- (0.8*\w,0.75*\h) -- (0.8*\w,0.9*\h) -- (0.85*\w,0.9*\h) -- (0.85*\w,0.85*\h) -- (0.93*\w,0.85*\h) -- (0.93*\w,0.7*\h) -- (0.96*\w,0.7*\h) -- (0.96*\w,0.6*\h) -- (0.4*\w,0.6*\h) -- (0.4*\w,0*\h) -- (0.02*\w,0*\h);

\draw[dashed] (-\os,0.9*\h)node[left]{$ $} --(\w+\os,0.9*\h) ;

\node[anchor=south,text height=1.5ex,text depth=0.25ex] at (0.5*\w,-0.3*\h)  {$\bin_2$};
\end{scope}

\begin{scope}[xshift = 2.6*\w cm]
\draw (0,0) rectangle (1*\w,1*\h);

\draw[fill = colorRemovedItems] (0.02*\w,0.8*\h) rectangle (0.6*\w,1*\h);
\draw[fill = colorRemovedItems] (0.65*\w,0.98*\h) rectangle (0.75*\w,0.35*\h);
\draw[fill = colorRemovedItems] (0.8*\w,0.95*\h) rectangle (0.85*\w,0.85*\h);
\draw[fill = colorRemovedItems] (0.85*\w,0.93*\h) rectangle (0.98*\w,0.65*\h);

\begin{scope}[rotate= 180, xshift =-\w cm, yshift=-\w cm]
\draw[fill = colorRemovedItems] (0.04*\w,1*\h) rectangle (0.55*\w,0.85*\h);
\draw[fill = colorRemovedItems] (0.59*\w,0.98*\h) rectangle (0.69*\w,0.65*\h);
\draw[fill = colorRemovedItems] (0.69*\w,0.95*\h) rectangle (0.8*\w,0.75*\h);
\draw[fill = colorRemovedItems] (0.85*\w,0.93*\h) rectangle (0.93*\w,0.85*\h);
\end{scope}

 \draw[ thick, color=red] (0, 0.75*\h) -- (0.5*\w, 0.75*\h) -- (0.5*\w, 0.25*\h) -- (1*\w, 0.25*\h);
\draw[dashed] (0.5*\w,-\os) --(0.5*\w,\h+\os) node[above]{$\nicefrac{1}{2}$};

\draw[dashed] (-\os,0.25*\h) --(\w+\os,0.25*\h) node[right]{$\nicefrac{1}{4}$};
\draw[dashed] (-\os,0.75*\h) --(\w+\os,0.75*\h) node[right]{$\nicefrac{3}{4}$};

\node[anchor=south,text height=1.5ex,text depth=0.25ex] at (0.5*\w,-0.3*\h)  {Two L-half-bins $\bin'$};
\end{scope}

\end{scope}

\end{tikzpicture}

%% file: figures/repackg-larger-one-half.tex
\begin{tikzpicture}
\pgfmathsetmacro{\w}{2.2}
\pgfmathsetmacro{\h}{2.2}
\pgfmathsetmacro{\os}{0.1}

\draw (0,0) rectangle (1*\w,1*\h);

\draw[fill = colorNamedItems] (0.02*\w,0.0*\h) rectangle (0.7*\w,0.3*\h);
\draw[fill = colorNamedItems] (0.06*\w,0.3*\h) rectangle (0.6*\w,0.6*\h);
\draw[fill = colorRemovedItems] (0.45*\w,0.74*\h) rectangle (0.97*\w,1*\h);

\draw[fill = colorRemovedItems] (0.07*\w,0.98*\h) rectangle (0.13*\w,0.7*\h);
\draw[fill = colorRemovedItems] (0.13*\w,0.95*\h) rectangle (0.35*\w,0.85*\h);
\draw[fill = colorRemovedItems] (0.4*\w,0.93*\h) rectangle (0.45*\w,0.65*\h);

\draw[fill = colorBackgroundItems] (0.02*\w,0.6*\h) -- (0.02*\w,0.7*\h) -- (0.13*\w,0.7*\h) -- (0.13*\w,0.85*\h) -- (0.35*\w,0.85*\h) -- (0.35*\w,0.9*\h) -- (0.4*\w,0.9*\h) -- (0.4*\w,0.65*\h) -- (0.45*\w,0.65*\h) -- (0.45*\w,0.74*\h) -- (0.92*\w,0.74*\h) -- (0.92*\w,0.4*\h) -- (0.96*\w,0.4*\h) -- (0.96*\w,0.0*\h) -- (0.7*\w,0.0*\h)-- (0.7*\w,0.3*\h)-- (0.6*\w,0.3*\h) -- (0.6*\w,0.6*\h) -- (0.02*\w,0.6*\h);

\draw[dashed] (-\os-0.1,0.9*\h) node[left]{$1\tightminus\eps$} -- (\w+\os,0.9*\h) ;
\draw[dashed] (-\os-0.2,0.25*\h) node[left]{$\nicefrac{1}{4}$} -- (\w+\os,0.25*\h) ;
\draw[dashed] (-\os-0.2,0.5*\h) node[left]{$\nicefrac{1}{2}$} --(\w+\os,0.5*\h);
\draw[dashed] (-\os-0.2,0.75*\h) node[left]{$\nicefrac{3}{4}$} --(\w+\os,0.75*\h);

\draw[dashed] (0.1*\w,-\os) --(0.1*\w,\h+\os) node[above]{$\eps$};
\draw[dashed] (0.5*\w,-\os) --(0.5*\w,\h+\os) node[above]{$\nicefrac{1}{2}$};
\draw[dashed] (0.9*\w,-\os) --(0.9*\w,\h+\os) node[above]{$1\tightminus\eps$};

\node[anchor=south,text height=1.5ex,text depth=0.25ex] at (0.5*\w,-0.3*\h) {$\bin_1$};

\begin{scope}[xshift = 1.3*\w cm]
    \draw (0,0) rectangle (1*\w,1*\h);
  
    \draw[fill = colorBackgroundItems] (0.02*\w,0.56*\h) -- (0.02*\w,0.7*\h) -- (0.13*\w,0.7*\h)--(0.13*\w,0.85*\h)--(0.35*\w,0.85*\h)--(0.35*\w,0.9*\h)--(0.4*\w,0.9*\h)--(0.4*\w,0.65*\h)--(0.45*\w,0.65*\h)--(0.45*\w,0.75*\h)--(0.7*\w,0.75*\h)--(0.7*\w,0.83*\h)--(0.8*\w,0.83*\h)--(0.8*\w,0.68*\h)--(0.94*\w,0.68*\h)--(0.94*\w,0*\h) -- (0.7*\w,0*\h) -- (0.7*\w,0.56*\h) --(0.02*\w,0.56*\h);

    \draw[fill = colorNamedItems] (0.02*\w,0.0*\h) rectangle (0.7*\w,0.6*\h);
    
    \draw[fill = colorRemovedItems] (0.07*\w,0.98*\h) rectangle (0.13*\w,0.7*\h);
    \draw[fill = colorRemovedItems] (0.13*\w,0.95*\h) rectangle (0.25*\w,0.85*\h);
    \draw[fill = colorRemovedItems] (0.3*\w,0.97*\h) rectangle (0.45*\w,0.65*\h);
    \draw[fill = colorRemovedItems] (0.48*\w,0.94*\h) rectangle (0.97*\w,0.68*\h);

    \draw[dashed] (-\os,0.9*\h) -- (\w+\os,0.9*\h);
    \draw[dashed] (-\os,0.25*\h) -- (\w+\os,0.25*\h) ;
    \draw[dashed] (-\os,0.5*\h) --(\w+\os,0.5*\h);
    \draw[dashed] (-\os,0.75*\h) --(\w+\os,0.75*\h);

    \draw[dashed] (0.1*\w,-\os) --(0.1*\w,\h+\os) node[above]{$\eps$};
    \draw[dashed] (0.5*\w,-\os) --(0.5*\w,\h+\os) node[above]{$\nicefrac{1}{2}$};
    \draw[dashed] (0.9*\w,-\os) --(0.9*\w,\h+\os) node[above]{$1\tightminus\eps$};
    
    \node[anchor=south,text height=1.5ex,text depth=0.25ex] at (0.5*\w,-0.3*\h) {$\bin_2$};
\end{scope}

\begin{scope}[xshift = 3*\w cm]

\draw (0,0) rectangle (1*\w,1*\h);

\draw[fill = colorNamedItems] (0.02*\w,0.0*\h) rectangle (0.7*\w,0.3*\h);
\draw[fill = colorNamedItems] (0.06*\w,0.3*\h) rectangle (0.6*\w,0.6*\h);

\draw[fill = colorBackgroundItems] (0.02*\w,0.6*\h) -- (0.02*\w,0.7*\h) -- (0.13*\w,0.7*\h) -- (0.13*\w,0.85*\h) -- (0.35*\w,0.85*\h) -- (0.35*\w,0.9*\h) -- (0.4*\w,0.9*\h) -- (0.4*\w,0.65*\h) -- (0.45*\w,0.65*\h) -- (0.45*\w,0.74*\h) -- (0.92*\w,0.74*\h) -- (0.92*\w,0.4*\h) -- (0.96*\w,0.4*\h) -- (0.96*\w,0.0*\h) -- (0.7*\w,0.0*\h)-- (0.7*\w,0.3*\h)-- (0.6*\w,0.3*\h) -- (0.6*\w,0.6*\h) -- (0.02*\w,0.6*\h);


\draw[dashed] (-\os,0.9*\h)node[left]{$1\tightminus\eps$} --(\w+\os,0.9*\h) ;
\node[anchor=south,text height=1.5ex,text depth=0.25ex] at (0.5*\w,-0.3*\h) {$\bin_1$};

\begin{scope}[xshift = 1.3*\w cm]
    \draw (0,0) rectangle (1*\w,1*\h);
    
    \draw[fill = colorBackgroundItems] (0.02*\w,0.56*\h) -- (0.02*\w,0.7*\h) -- (0.13*\w,0.7*\h)--(0.13*\w,0.85*\h)--(0.25*\w,0.85*\h)--(0.25*\w,0.9*\h)--(0.3*\w,0.9*\h)--(0.3*\w,0.65*\h)--(0.45*\w,0.65*\h)--(0.45*\w,0.68*\h)-- (0.94*\w,0.68*\h)--(0.94*\w,0*\h) -- (0.7*\w,0*\h) -- (0.7*\w,0.56*\h) --(0.02*\w,0.56*\h);
    
    \draw[fill = colorNamedItems] (0.02*\w,0.0*\h) rectangle (0.7*\w,0.6*\h);
    \draw[dashed] (-\os,0.9*\h)node[left]{$ $} --(\w+\os,0.9*\h) ;
    
    \node[anchor=south,text height=1.5ex,text depth=0.25ex] at (0.5*\w,-0.3*\h) {$\bin_2$};
    \end{scope}

\begin{scope}[xshift = 2.6*\w cm]
    \draw (0,0) rectangle (1*\w,1*\h);
    
    \draw[fill = colorRemovedItems] (0.45*\w,0.74*\h) rectangle (0.97*\w,1*\h);
    
    \draw[fill = colorRemovedItems] (0.07*\w,0.98*\h) rectangle (0.13*\w,0.7*\h);
    \draw[fill = colorRemovedItems] (0.13*\w,0.95*\h) rectangle (0.35*\w,0.85*\h);
    \draw[fill = colorRemovedItems] (0.4*\w,0.93*\h) rectangle (0.45*\w,0.65*\h);
    
    \begin{scope}[yshift=-0.5*\w cm]
        \draw[fill = colorRemovedItems] (0.07*\w,0.98*\h) rectangle (0.13*\w,0.7*\h);
        \draw[fill = colorRemovedItems] (0.13*\w,0.95*\h) rectangle (0.25*\w,0.85*\h);
        \draw[fill = colorRemovedItems] (0.3*\w,0.97*\h) rectangle (0.45*\w,0.65*\h);
        \draw[fill = colorRemovedItems] (0.48*\w,0.94*\h) rectangle (0.97*\w,0.68*\h);
    \end{scope}
    \draw[dashed] (-\os,0.5*\h) --(\w+\os,0.5*\h) node[right]{$\nicefrac{1}{2}$};

    \node[anchor=south,text height=1.5ex,text depth=0.25ex] at (0.5*\w,-0.3*\h) {$\bin'$};
\end{scope}

\end{scope}

\end{tikzpicture}

%% file: figures/repackg-two-large-items-no-tall.tex
\begin{tikzpicture}
\pgfmathsetmacro{\w}{2.2}
\pgfmathsetmacro{\h}{2.2}
\pgfmathsetmacro{\os}{0.1}

\begin{scope}
\draw (0,0) rectangle (1*\w,1*\h);
\draw[fill=colorBackgroundItems](0,0) rectangle (1*\w,1*\h);

\draw[fill = colorRemovedItems] (0*\w,0*\h) rectangle (0.55*\w, 0.3*\h);
\draw[fill = colorNamedItems] (0.45*\w,0.65*\h) rectangle (1*\w, 1*\h);

\draw[fill = colorDiscardedItems] (0.7*\w, 0*\h) rectangle (0.75*\w, 0.6*\h);
\draw[fill = colorDiscardedItems] (0.85*\w, 0*\h) rectangle (0.9*\w, 0.55*\h);

\draw[fill = colorRemovedItems] (0.55*\w, 0.35*\h) rectangle (0.7*\w, 0.5*\h);
\draw[fill = colorRemovedItems] (0.75*\w, 0.2*\h) rectangle (0.85*\w, 0.6*\h);
\draw[fill = colorRemovedItems] (0.85*\w, 0.55*\h) rectangle (1*\w, 0.65*\h);

\end{scope}

\draw[dashed] (-\os-0.2,0.25*\h) node[left]{$\nicefrac{1}{4}$} -- (\w+\os,0.25*\h) ;
\draw[dashed] (-\os-0.2,0.5*\h) node[left]{$\nicefrac{1}{2}$} --(\w+\os,0.5*\h);
\draw[dashed] (-\os-0.2,0.75*\h) node[left]{$\nicefrac{3}{4}$} --(\w+\os,0.75*\h);

\draw[dashed] (0.5*\w,-\os) --(0.5*\w,\h+\os) node[above]{$\nicefrac{1}{2}$};

\node[anchor=south,text height=1.5ex,text depth=0.25ex] at (0.5*\w,-0.3*\h)  {Original bin $\bin$};

\begin{scope}[xshift=2*\w cm]
    \draw (0,0) rectangle (1*\w,1*\h);
    \draw[fill=colorBackgroundItems](0,0) rectangle (1*\w,1*\h);

    \draw[fill = white] (0*\w,0*\h) rectangle (0.55*\w, 0.3*\h);
    \draw[fill = colorNamedItems] (0.45*\w,0.65*\h) rectangle (1*\w, 1*\h);

    \draw[fill=white] (0.55*\w, 0.35*\h) -- (0.7*\w, 0.35*\h)--(0.7*\w, 0*\h)--(0.75*\w, 0*\h)--(0.75*\w, 0.2*\h) -- (0.85*\w, 0.2*\h)-- (0.85*\w, 0*\h) -- (0.9*\w, 0*\h)
    -- (0.9*\w, 0.55*\h) -- (1*\w, 0.55*\h)-- (1*\w, 0.65*\h) -- (0.85*\w, 0.65*\h) -- (0.85*\w, 0.6*\h) -- (0.7*\w, 0.6*\h) --  (0.7*\w, 0.5*\h) --  (0.55*\w, 0.5*\h)-- (0.55*\w, 0.35*\h);

    \draw[dashed] (-\os-0.2,0.25*\h) node[left]{$\nicefrac{1}{4}$} -- (\w+\os,0.25*\h) ;
    \draw[dashed] (-\os-0.2,0.5*\h) node[left]{$\nicefrac{1}{2}$} --(\w+\os,0.5*\h);
    \draw[dashed] (-\os-0.2,0.75*\h) node[left]{$\nicefrac{3}{4}$} --(\w+\os,0.75*\h);

    \draw[dashed] (0.5*\w,-\os) --(0.5*\w,\h+\os) node[above]{$\nicefrac{1}{2}$};

    \node[anchor=south,text height=1.5ex,text depth=0.25ex] at (0.5*\w,-0.3*\h) {Repacked $\bin$};
\end{scope}

\begin{scope}[xshift = 3.5*\w cm]
    \draw (0,0) rectangle (1*\w,1*\h);

    \draw[fill = colorRemovedItems] (0*\w,0*\h) rectangle (0.55*\w, 0.3*\h);

    \draw[fill = colorRemovedItems] (0.55*\w, 0*\h) rectangle (0.7*\w, 0.15*\h);
    \draw[fill = colorRemovedItems] (0.75*\w, 0*\h) rectangle (0.85*\w, 0.4*\h);
    \draw[fill = colorRemovedItems] (0.85*\w, 0*\h) rectangle (1*\w, 0.1*\h);

    \draw[dashed] (-\os-0.2,0.1*\h) node[left]{$\eps$} -- (\w+\os,0.1*\h) ;
    \draw[dashed] (-\os-0.2,0.5*\h) node[left]{$\nicefrac{1}{2}$} --(\w+\os,0.5*\h);

    \draw[dashed] (0.5*\w,-\os) --(0.5*\w,\h+\os) node[above]{$\nicefrac{1}{2}$};

    \node[anchor=south,text height=1.5ex,text depth=0.25ex] at (0.5*\w,-0.3*\h) {Horizontal half-bin $\bin'$};
\end{scope}

\end{tikzpicture}

%% file: figures/overview-graphical-regions.tex
\begin{tikzpicture}
\pgfmathsetmacro{\w}{5}
\pgfmathsetmacro{\h}{5}
\pgfmathsetmacro{\os}{0.1}
\pgfmathsetmacro{\erfc}{0.05}

\colorlet{cTempGreen}{colorGreenSoft!80}
\colorlet{cTempRed}{colorSpecialItems!60}
\colorlet{cTempOrange}{colorRemovedItems!60}

\pgfmathsetmacro{\lh}{0.6}
\pgfmathsetmacro{\lsy}{1} 
\pgfmathsetmacro{\lsx}{-6} 
\newcounter{tempLineCount}

\begin{scope}
    \draw (0,0) rectangle (1*\w,1*\h);
    \draw[fill=colorBackgroundItems](0,0) rectangle (1*\w,1*\h);
    
    \draw[fill = colorNamedItems] (0*\w,0.0*\h) rectangle node[midway,xshift=1ex]{$\iBotLeft$} (0.51*\w,0.3*\h);
    \draw[fill = colorNamedItems] ({(0.44+\erfc)*\w},0.7*\h) rectangle node[midway,xshift=2ex]{$\iTopRight$} (1*\w,1*\h);

    \draw[fill=cTempGreen] (0*\w,0.3*\h) rectangle (\erfc*\w,1*\h);
    
    \draw[fill=cTempRed](\erfc*\w,0.3*\h) rectangle (0.25*\w,1*\h);
    \draw[fill=cTempOrange](0.25*\w,0.3*\h) rectangle ({(0.49-\erfc)*\w},1*\h);
    \draw[fill=cTempGreen]({(0.49-\erfc)*\w},0.3*\h) rectangle ({(0.44+\erfc)*\w},1*\h);

    \draw[fill=cTempGreen](0.51*\w,0*\h) rectangle ({(0.51+\erfc)*\w},0.7*\h);
    \draw[fill=cTempOrange]({(0.51+\erfc)*\w},0*\h) rectangle (0.75*\w,0.7*\h);
    \draw[fill=cTempRed](0.75*\w,0*\h) rectangle ({(1-\erfc)*\w},0.7*\h);
    \draw[fill=cTempGreen]({(1-\erfc)*\w}, 0*\h) rectangle (1*\w,0.7*\h);
    
    \draw[dashed] (\erfc*\w,-\os) --(\erfc*\w,\h+\os) node[above]{\scriptsize $\eps$};
    
    \draw[dashed] (0.25*\w,-\os) --(0.25*\w,\h+\os) node[above]{$\nicefrac{1}{4}$};
    \draw[dashed] ({(0.49-\erfc)*\w},-\os) --({(0.49-\erfc)*\w},\h+5*\os) node[above]{\scriptsize $x_\sigma(\iTopRight)\tightminus\eps$};
    \draw[dashed] (0.75*\w,-\os) --(0.75*\w,\h+\os) node[above]{$\nicefrac{3}{4}$};
    \draw[dashed]  ({(1-\erfc)*\w},-\os) --({(1-\erfc)*\w},\h+\os) node[above]{\scriptsize $1\tightminus\eps$};
    
    \draw[dashed] ({(0.51+\erfc)*\w},-\os)   --({(0.51+\erfc)*\w},\h+\os) node[above]{\scriptsize $~x_\sigma(\iTopRight)\tightminus\eps$};

\end{scope}

\begin{scope}[yshift=-0.25*\h cm]
    
    \begin{scope}[xshift={\lsx * 1cm}, yshift={(\lsy*\h-\value{tempLineCount}*\lh) * 1cm}]
        
        \draw node[left, align=right]{\small \cref{rep:two-large-items-tall-close-to-border}} (0*\w,0*\h) -- (1*\w,0*\h);
        \fill[cTempRed] (\erfc*\w, \erfc*\h) rectangle (0.25*\w,-0.05*\h); 
        \node at (0.15*\w, 0) {\small $\tallEdgesLeft$};
        
        \fill[cTempRed] ({(1-\erfc)*\w}, \erfc*\h) rectangle (0.75*\w,-0.05*\h); 
        \node at (0.85*\w, 0) {\small $\tallEdgesRight$};
        
        \stepcounter{tempLineCount} 
    \end{scope}
    
    \begin{scope}[xshift={\lsx * 1cm}, yshift={(\lsy*\h-\value{tempLineCount}*\lh) * 1cm}]
        
        \draw node[left, align=right]{\small \cref{rep:two-large-items-tall-one-tall-in-middle}} (0*\w,0*\h) -- (1*\w,0*\h);
        \fill[cTempRed] (\erfc*\w, \erfc*\h) rectangle (0.25*\w,-0.05*\h); 
        \node at (0.15*\w, 0) {\small $\tallEdgesLeft$};
        
        \fill[cTempOrange] ({(0.51+\erfc)*\w}, \erfc*\h) rectangle (0.75*\w,-0.05*\h); 
        \node at (0.65*\w, 0) {\small $\tallEdgesRight$};
    
    \stepcounter{tempLineCount} 
    \end{scope}
    
    \begin{scope}[xshift={\lsx * 1cm}, yshift={(\lsy*\h-\value{tempLineCount}*\lh) * 1cm}]
        \draw node[left, align=right]{(Mirrored) { \small \cref{rep:two-large-items-tall-one-tall-in-middle}}} (0*\w,0*\h) -- (1*\w,0*\h);
        \fill[cTempOrange] (0.25*\w, \erfc*\h) rectangle ({(0.49-\erfc)*\w},-0.05*\h); 
        \node at (0.35*\w, 0) {\small $\tallEdgesLeft$};

        \fill[cTempRed] ({(1-\erfc)*\w}, \erfc*\h) rectangle (0.75*\w,-0.05*\h); 
        \node at (0.85*\w, 0) {\small $\tallEdgesRight$};
        
        \stepcounter{tempLineCount} 
    \end{scope}
    
    \begin{scope}[xshift={\lsx * 1cm}, yshift={(\lsy*\h-\value{tempLineCount}*\lh) * 1cm}]
        
        \draw node[left, align=right]{\small \cref{rep:two-large-items-tall-all-tall-in-middle}}(0*\w,0*\h) -- (1*\w,0*\h);
        \fill[cTempOrange] (0.25*\w, \erfc*\h) rectangle ({(0.49-\erfc)*\w},-0.05*\h); 
        \node at (0.35*\w, 0) {\small $\tallEdgesLeft$};
        
        \fill[cTempOrange] ({(0.51+\erfc)*\w}, \erfc*\h) rectangle (0.75*\w,-0.05*\h); 
        \node at (0.65*\w, 0) {\small $\tallEdgesRight$};
        
        \stepcounter{tempLineCount} 
    \end{scope}
    
    \begin{scope}[xshift={\lsx * 1cm}, yshift={(\lsy*\h-\value{tempLineCount}*\lh) * 1cm}]
        
        \draw node[left, align=right]{\small  Repackings \ref{rep:two-large-items-tall-one-big-tall-1} and \ref{rep:two-large-items-tall-one-big-tall-2}} (0*\w,0*\h) -- (1*\w,0*\h);
        
        \fill[white] (0, \erfc*\h) rectangle (0.49*\w,-0.05*\h);
        
        \fill[cTempGreen] (0*\w, \erfc*\h) rectangle (\erfc*\w,-0.05*\h);

        \fill[cTempGreen] ({(0.49-\erfc)*\w}, \erfc*\h) rectangle ({(0.44+\erfc)*\w},-0.05*\h);

        \draw[dashed]
          ({(\erfc/2)*\w},0) --
          ({((0.49-2*\erfc)/2 + (\erfc))*\w - 0.05*\w},0)
          ({((0.49-2*\erfc)/2 + (\erfc))*\w + 0.05*\w},0) --
          ({(0.49-\erfc/2)*\w},0);
        
        \draw ({(\erfc/2)*\w},{\erfc/2*\h}) -- ({(\erfc/2)*\w},{-\erfc/2*\h}); 
        \draw ({(0.49-\erfc/2)*\w},{\erfc/2*\h}) -- ({(0.49-\erfc/2)*\w},{-\erfc/2*\h}); 
        \node at ({((0.49-2*\erfc)/2 + (\erfc))*\w}, 0) {$i_l$};
        
        \stepcounter{tempLineCount} 
    \end{scope}
    \begin{scope}[xshift={\lsx * 1cm}, yshift={(\lsy*\h-\value{tempLineCount}*\lh) * 1cm}]
        
        \draw node[left, align=right]{\small (Mirrored) Repackings \ref{rep:two-large-items-tall-one-big-tall-1} and \ref{rep:two-large-items-tall-one-big-tall-2}} (0*\w,0*\h) -- (1*\w,0*\h);
        
        \fill[white](0.51*\w, \erfc*\h) rectangle (1*\w,-0.05*\h) ;

        \fill[cTempGreen] (0.51*\w, \erfc*\h) rectangle ({(0.51+\erfc)*\w},-0.05*\h);

        \fill[cTempGreen] ({(1-\erfc)*\w}, \erfc*\h) rectangle (1*\w,-0.05*\h);

        \draw[dashed] ({(0.51+\erfc/2)*\w},0*\h) -- ({((1-0.51-2*\erfc)/2 + (0.51+\erfc)-0.05)*\w}, 0) ({((1-0.51-2*\erfc)/2 + (0.51+\erfc)+0.05)*\w}, 0) -- ({(1-\erfc/2)*\w}, 0*\h) ;
        \draw ({(0.51+\erfc/2)*\w},{\erfc/2*\h}) -- ({(0.51+\erfc/2)*\w},{-\erfc/2*\h}); 
        \draw ({(1-\erfc/2)*\w},{\erfc/2*\h}) -- ({(1-\erfc/2)*\w},{-\erfc/2*\h}); 
        \node at ({((1-0.51-2*\erfc)/2 + (0.51+\erfc))*\w}, 0) {$i_r $}; 

    \end{scope}
    
    \begin{scope}[xshift={\lsx * 1cm}]
        \pgfmathsetmacro{\tempDashBot}{{(\lsy*\h-\value{tempLineCount}*\lh) - 2*\os}}
        \pgfmathsetmacro{\tempDashPause}{{(\lsy*\h-(\value{tempLineCount}-0)*\lh) - \os}}
        \pgfmathsetmacro{\tempDashResume}{{(\lsy*\h-(\value{tempLineCount}-1.75)*\lh) - \os}}
        \pgfmathsetmacro{\tempDashTop}{{\lsy*\h+2*\os}}

        \draw[dashed]  (\erfc*\w,\tempDashBot) --(\erfc*\w,\tempDashTop) node[above]{\footnotesize $\eps$};
        \draw[dashed] (0.25*\w,\tempDashResume) --(0.25*\w,\tempDashTop) node[above]{$\nicefrac{1}{4}$};

        \draw[dashed]  ({(0.49-\erfc)*\w},\tempDashBot)  --({(0.49-\erfc)*\w},{\tempDashTop + 4*\os}) node[above]{\scriptsize $x_\sigma(\iTopRight)\tightminus\eps$};

        \draw[dashed] ({(0.51+\erfc)*\w},\tempDashBot) --({(0.51+\erfc)*\w},\tempDashPause)-- ({(0.51+\erfc)*\w},\tempDashResume)  --({(0.51+\erfc)*\w},\tempDashTop) node[above]{\scriptsize $~x_\sigma(\iTopRight)\tightminus\eps$}  ;
        
        \draw[dashed]  (0.75*\w,\tempDashResume)  --(0.75*\w,\tempDashTop) node[above]{$\nicefrac{3}{4}$};
        
       \draw[dashed] ({(1-\erfc)*\w},\tempDashBot) -- ({(1-\erfc)*\w},\tempDashPause)-- ({(1-\erfc)*\w},\tempDashResume) --({(1-\erfc)*\w},\tempDashTop) node[above]{\scriptsize $1\tightminus\eps$};
        
    \end{scope}
\end{scope}

\end{tikzpicture}

%% file: figures/repackg-two-large-items-tall-close-to-border.tex
    \begin{tikzpicture}
\pgfmathsetmacro{\w}{2.2}
\pgfmathsetmacro{\h}{2.2}
\pgfmathsetmacro{\os}{0.1}

\draw (0,0) rectangle (1*\w,1*\h);
\draw[fill=colorBackgroundItems](0,0) rectangle (1*\w,1*\h);

\draw[fill = colorNamedItems] (0.0*\w,0.0*\h) rectangle (0.6*\w,0.3*\h);
\draw[fill = colorNamedItems] (0.4*\w,0.6*\h) rectangle (1*\w,1*\h);

\draw[fill = colorNamedItems] (0.15*\w,1*\h) rectangle (0.3*\w,0.45*\h);
\draw[fill = colorNamedItems] (0.65*\w,0*\h) rectangle (0.8*\w,0.52*\h);

\draw[fill = white] (0.8*\w, 0*\h) -- (1*\w, 0*\h) -- (1*\w, 0.6*\h) -- (0.55*\w, 0.6*\h) -- (0.55*\w, 0.52*\h)  -- (0.8*\w, 0.52*\h) -- (0.8*\w, 0*\h);

\draw[fill = colorRemovedItems] (0.8*\w,0*\h) rectangle (1*\w,0.3*\h);
\draw[fill = colorRemovedItems] (0.85*\w,0.3*\h) rectangle (0.95*\w,0.4*\h);
\draw[fill = colorRemovedItems] (0.85*\w,0.4*\h) rectangle (0.95*\w,0.52*\h);
\draw[fill = colorRemovedItems] (0.55*\w,0.52*\h) rectangle (1*\w,0.6*\h);
\draw[fill = white] (0*\w,1*\h) -- (0*\w, 0.3*\h) -- (0.1*\w,0.3*\h) -- (0.1*\w,0.35*\h) -- (0.35*\w,0.35*\h) -- (0.35*\w, 0.4*\h) -- (0.15*\w,0.4*\h) -- (0.15*\w, 1*\h) -- (0*\w,1*\h);

\draw[fill = colorRemovedItems] (0*\w,1*\h) rectangle (0.15*\w,0.6*\h);
\draw[fill = colorRemovedItems] (0.05*\w,0.6*\h) rectangle (0.15*\w,0.4*\h);
\draw[fill = colorRemovedItems] (0*\w,0.4*\h) rectangle (0.35*\w,0.35*\h);

\draw[dashed] (-\os-0.2,0.25*\h) node[left]{$\nicefrac{1}{4}$} -- (\w+\os,0.25*\h) ;
\draw[dashed] (-\os-0.2,0.5*\h) node[left]{$\nicefrac{1}{2}$} --(\w+\os,0.5*\h);
\draw[dashed] (-\os-0.2,0.75*\h) node[left]{$\nicefrac{3}{4}$} --(\w+\os,0.75*\h);

\draw[dashed] (0.1*\w,-\os) --(0.1*\w,\h+\os) node[above]{\footnotesize $\eps~$};
\draw[dashed] (0.25*\w,-\os) --(0.25*\w,\h+\os) node[above]{$\nicefrac{1}{4}$};
\draw[dashed] (0.5*\w,-\os) --(0.5*\w,\h+\os) node[above]{$\nicefrac{1}{2}$};
\draw[dashed] (0.75*\w,-\os) --(0.75*\w,\h+\os) node[above]{$\nicefrac{3}{4}$};
\draw[dashed] (0.9*\w,-\os) --(0.9*\w,\h+\os-0.1) node[above]{\footnotesize $~~~~1\tightminus\eps$};
\node[anchor=south,text height=1.5ex,text depth=0.25ex] at (0.5*\w,-0.3*\h)  {Original bin $\bin$};

\begin{scope}[xshift = 2*\w cm]
\draw (0,0) rectangle (1*\w,1*\h);
\draw[fill=colorBackgroundItems](0,0) rectangle (1*\w,1*\h);

\draw[fill = white] (0*\w,1*\h) -- (0*\w, 0.3*\h) -- (0.1*\w,0.3*\h) -- (0.1*\w,0.35*\h) -- (0.35*\w,0.35*\h) -- (0.35*\w, 0.4*\h) -- (0.15*\w,0.4*\h) -- (0.15*\w, 1*\h) -- (0*\w,1*\h);
\draw[fill = colorNamedItems] (0.0*\w,0.0*\h) rectangle (0.6*\w,0.3*\h);
\draw[fill = colorNamedItems] (0.25*\w,0.6*\h) rectangle (0.85*\w,1*\h);

\draw[fill = colorNamedItems] (0*\w,1*\h) rectangle (0.15*\w,0.45*\h);
\draw[fill = colorNamedItems] (0.65*\w,0*\h) rectangle (0.8*\w,0.52*\h);

\draw[fill = white] (0.8*\w, 0*\h) -- (1*\w, 0*\h) -- (1*\w, 1*\h)-- (0.85*\w, 1*\h)-- (0.85*\w, 0.6*\h)   -- (0.55*\w, 0.6*\h) -- (0.55*\w, 0.52*\h)  -- (0.8*\w, 0.52*\h) -- (0.8*\w, 0*\h);

\draw[dashed] (-\os-0.2,0.25*\h) node[left]{$\nicefrac{1}{4}$} -- (\w+\os,0.25*\h) ;
\draw[dashed] (-\os-0.2,0.5*\h) node[left]{$\nicefrac{1}{2}$} --(\w+\os,0.5*\h);
\draw[dashed] (-\os-0.2,0.75*\h) node[left]{$\nicefrac{3}{4}$} --(\w+\os,0.75*\h);
\draw[dashed] (0.5*\w,-\os) --(0.5*\w,\h+\os) node[above]{$\nicefrac{1}{2}$};
\draw[dashed] (0.9*\w,-\os) --(0.9*\w,\h+\os-0.1) node[above]{\footnotesize $1\tightminus\eps$};
\node[anchor=south,text height=1.5ex,text depth=0.25ex] at (0.5*\w,-0.3*\h) {Repacked $\bin$};

\begin{scope}[xshift = 1.5*\w cm]
\draw (0,0) rectangle (1*\w,1*\h);

\begin{scope}[yshift=0.4*\h cm, xshift=-0.5*\w cm]

\draw[fill = colorRemovedItems] (0.8*\w,0*\h) rectangle (1*\w,0.3*\h);
\draw[fill = colorRemovedItems] (0.85*\w,0.3*\h) rectangle (0.95*\w,0.4*\h);
\draw[fill = colorRemovedItems] (0.85*\w,0.4*\h) rectangle (0.95*\w,0.52*\h);
\draw[fill = colorRemovedItems] (0.55*\w,0.52*\h) rectangle (1*\w,0.6*\h);
\end{scope}

\begin{scope}[yshift=-0.3*\h cm]

\draw[fill = colorRemovedItems] (0*\w,1*\h) rectangle (0.15*\w,0.6*\h);
\draw[fill = colorRemovedItems] (0.05*\w,0.6*\h) rectangle (0.15*\w,0.4*\h);
\draw[fill = colorRemovedItems] (0*\w,0.4*\h) rectangle (0.35*\w,0.35*\h);
\end{scope}

\draw[dashed] (-\os-0.2,0.25*\h) node[left]{$\nicefrac{1}{4}$} -- (\w+\os,0.25*\h) ;
\draw[dashed] (-\os-0.2,0.5*\h) node[left]{$\nicefrac{1}{2}$} --(\w+\os,0.5*\h);
\draw[dashed] (-\os-0.2,0.75*\h) node[left]{$\nicefrac{3}{4}$} --(\w+\os,0.75*\h);

\draw[dashed] (0.25*\w,-\os) --(0.25*\w,\h+\os) node[above]{$\nicefrac{1}{4}$};
\draw[dashed] (0.5*\w,-\os) --(0.5*\w,\h+\os) node[above]{$\nicefrac{1}{2}$};

\node[anchor=south,text height=1.5ex,text depth=0.25ex] at (0.5*\w,-0.3*\h) {Vertical half-bin $\bin'$};
\end{scope}
\end{scope}
\end{tikzpicture}

%% file: figures/repackg-tall-items-one-in-middle.tex
\begin{tikzpicture}
\pgfmathsetmacro{\w}{2.2}
\pgfmathsetmacro{\h}{2.2}
\pgfmathsetmacro{\os}{0.1}


\begin{scope}
\draw (0,0) rectangle (1*\w,1*\h);
\draw[fill=colorBackgroundItems](0,0) rectangle (1*\w,1*\h);

\draw[fill = colorNamedItems] (0*\w,0.0*\h) rectangle (0.51*\w,0.3*\h); 
\draw[fill = colorNamedItems] (0.4*\w,0.7*\h) rectangle (1*\w,1*\h); 


\draw[fill = white] (0*\w,1*\h) rectangle (0.3*\w,0.3*\h);

\draw[fill = colorNamedItems] (0.15*\w,1*\h) rectangle (0.30*\w,0.45*\h);

\draw[fill = colorNamedItems] (0.65*\w,0*\h) rectangle (0.75*\w,0.55*\h);

\draw[fill = colorRemovedItems] (0*\w, 0.6*\h) rectangle (0.15*\w, 1*\h);
\draw[fill = colorRemovedItems] (0.05*\w, 0.5*\h) rectangle (0.15*\w, 0.6*\h);
\draw[fill = colorRemovedItems] (0*\w, 0.4*\h) rectangle (0.4*\w, 0.45*\h);
\draw[fill = colorRemovedItems] (0*\w, 0.3*\h) rectangle (0.35*\w, 0.4*\h);

\draw[fill = colorRemovedItems] (0.51*\w, 0*\h) rectangle (0.65*\w, 0.1*\h);
\draw[fill = colorRemovedItems] (0.55*\w, 0.1*\h) rectangle (0.65*\w, 0.2*\h);

\draw[fill = colorDiscardedItems] (0.51*\w, 0.4*\h) rectangle (0.6*\w, 0.6*\h);
\draw[fill = colorNamedItems] (0.3*\w, 0.6*\h)  rectangle (0.65*\w, 0.7*\h);

\draw[fill = colorDiscardedItems] (0.51*\w, 0.1*\h) rectangle (0.55*\w, 0.2*\h);

\draw[fill = colorSpecialItems] (0.51*\w, 0.2*\h) rectangle (0.65*\w, 0.35*\h);
\draw[fill = colorSpecialItems] (0.65*\w, 0.55*\h) rectangle (0.8*\w, 0.7*\h);

\draw[dashed] (-\os-0.2,0.5*\h) node[left]{$\nicefrac{1}{2}$} --(\w+\os,0.5*\h);
\draw[dashed] (-\os-0.2,0.25*\h) node[left]{$\nicefrac{1}{4}$} --(\w+\os,0.25*\h);
\draw[dashed] (-\os-0.2,0.75*\h) node[left]{$\nicefrac{3}{4}$} --(\w+\os,0.75*\h);

\draw[dashed] (0.1*\w,-\os) --(0.1*\w,\h+\os) node[above]{\footnotesize $\eps$};

\draw[dashed] (0.25*\w,-\os) --(0.25*\w,\h+\os) node[above]{$\nicefrac{1}{4}$};

\draw[dashed] (0.51*\w,-\os) --(0.51*\w,\h+\os) node[above]{$ $};
\draw[dashed] (0.61*\w,-\os) --(0.61*\w,\h+\os) node[above]{$ $};
\draw [decorate,decoration={brace,amplitude=2pt,raise=1ex}]
  (0.51*\w,\h) -- (0.61*\w,\h) node[midway,yshift=1em]{\footnotesize $\eps$};
\draw[dashed] (0.75*\w,-\os) --(0.75*\w,\h+\os) node[above]{$\nicefrac{3}{4}$};

\node[anchor=south,text height=1.5ex,text depth=0.25ex] at (0.5*\w,-0.3*\h) {Original $\bin$};
\end{scope}

\begin{scope}[xshift=2*\w cm]
\draw (0,0) rectangle (1*\w,1*\h);

\draw[fill=colorBackgroundItems](0,0) rectangle (1*\w,1*\h);

\draw[fill = colorNamedItems] (0.1*\w,0.0*\h) rectangle (0.61*\w,0.3*\h); 
\draw[fill = colorNamedItems] (0.4*\w,0.7*\h) rectangle (1*\w,1*\h);

\draw[fill = white] (0*\w,1*\h) rectangle (0.3*\w,0.3*\h);

\draw[fill = colorNamedItems] (0.15*\w,1*\h) rectangle (0.30*\w,0.45*\h);

\draw[fill = colorNamedItems] (0.65*\w,0*\h) rectangle (0.75*\w,0.55*\h);

\draw[fill = white] (0,0) -- (0.1*\w, 0*\h)-- (0.1*\w, 0.3*\h)-- (0.35*\w, 0.3*\h)-- (0.35*\w, 0.4*\h)-- (0.4*\w, 0.4*\h)-- (0.4*\w, 0.45*\h)-- (0.15*\w, 0.45*\h)-- (0.15*\w, 1*\h)-- (0*\w, 1*\h) --(0,0);

\draw[fill = white] (0.51*\w, 0.4*\h) rectangle (0.6*\w, 0.6*\h);
\draw[fill = colorNamedItems] (0.3*\w, 0.6*\h)  rectangle (0.65*\w, 0.7*\h);


\draw[fill = white] (0.51*\w, 0.3*\h) -- (0.61*\w, 0.3*\h) -- (0.61*\w, 0*\h) -- (0.65*\w, 0*\h) -- (0.65*\w, 0.35*\h) -- (0.51*\w, 0.35*\h) -- (0.51*\w, 0.3*\h);
\draw[fill = white] (0.65*\w, 0.55*\h) rectangle (0.8*\w, 0.7*\h);

\draw[dashed] (-\os-0.2,0.5*\h) node[left]{$\nicefrac{1}{2}$} --(\w+\os,0.5*\h);

\draw[dashed] (0.1*\w,-\os) --(0.1*\w,\h+\os) node[above]{\footnotesize $\eps$};

\node[anchor=south,text height=1.5ex,text depth=0.25ex] at (0.5*\w,-0.3*\h) {Repacked $\bin$};
\end{scope}

\begin{scope}[xshift = 3.5*\w cm]
  \draw (0,0) rectangle (1*\w,1*\h);

\draw[fill = colorRemovedItems] (0*\w, 0.6*\h) rectangle (0.15*\w, 1*\h);
\draw[fill = colorRemovedItems] (0.05*\w, 0.5*\h) rectangle (0.15*\w, 0.6*\h);
\draw[fill = colorRemovedItems] (0*\w, 0.4*\h) rectangle (0.4*\w, 0.45*\h);
\draw[fill = colorRemovedItems] (0*\w, 0.3*\h) rectangle (0.35*\w, 0.4*\h);

\draw[fill = colorRemovedItems] (0.25*\w, 0.5*\h) rectangle (0.39*\w, 0.6*\h);
\draw[fill = colorRemovedItems] (0.25*\w, 0.6*\h) rectangle (0.35*\w, 0.7*\h);

\draw[fill = colorSpecialItems] (0*\w, 0*\h) rectangle (0.29*\w, 0.15*\h);

\draw[dashed] (-\os-0.2,0.25*\h) node[left]{$\nicefrac14$} --(\w+\os,0.25*\h);
\draw[dashed] (-\os-0.2,0.5*\h) node[left]{$\nicefrac{1}{2}$} --(\w+\os,0.5*\h);

\draw[dashed] (0.25*\w,-\os) --(0.25*\w,\h+\os) node[above]{$\nicefrac{1}{4}$};
\draw[dashed] (0.5*\w,-\os) --(0.5*\w,\h+\os) node[above]{$\nicefrac{1}{2}$};

\node[anchor=south,text height=1.5ex,text depth=0.25ex] at (0.5*\w,-0.3*\h) {Vertical half-bin $\bin'$};
\end{scope}

\end{tikzpicture}

%% file: figures/repackg-tall-items-close-to-center.tex
\pgfmathsetmacro{\w}{2.4}   
\pgfmathsetmacro{\h}{2.4}   
\pgfmathsetmacro{\os}{0.1} 
\pgfmathsetmacro{\gap}{1.2}   
\pgfmathsetmacro{\rowgap}{1.5}  
\tikzset{
  bins/.style            = {x=\w cm, y=\h cm},   
  background item/.style = {draw, fill=colorBackgroundItems},
  named item/.style      = {draw, fill=colorNamedItems},
  removed item/.style    = {draw, fill=colorRemovedItems},
  special item/.style    = {draw, fill=colorSpecialItems},
  freed region/.style    = {draw, fill=white},
  bin label/.style       = {anchor=north, text height=1.5ex, text depth=0.25ex},
  row label/.style       = {anchor=south, rotate=90},
}

\begin{tikzpicture}[bins]
\begin{scope}
  \node[row label] at ([xshift=-0.85cm]0,0.5) {\emph{Case 1}};
  \draw[background item] (0,0) rectangle (1,1);
  \draw[named item]   (0,0) rectangle (0.6,0.3);           
  \draw[named item]   (0.4,0.7) rectangle (1,1);
  \draw[removed item] (0.25,0.45) rectangle (0.35,1);      
  \draw[named item]   (0.65,0) rectangle (0.75,0.55);       
  \draw[special item] (0.36,0.4) rectangle (0.65,0.5);      
  \draw[special item] (0.65,0.575) rectangle (0.9,0.675);
  \draw[removed item] (0,0.6) rectangle (0.125,1);          
  \draw[removed item] (0.125,0.3) rectangle (0.25,0.45);
  \draw[removed item] (0.9,0.2) rectangle (1,0.4);
  \draw[dashed] ([xshift=-\os cm-0.2cm]0,0.5) node[left]{$\nicefrac{1}{2}$} -- ([xshift=\os cm]1,0.5);
  \draw[dashed] ([yshift=-\os cm]0.25,0) -- ([yshift=\os cm]0.25,1) node[above]{$\nicefrac{1}{4}$};
  \draw[dashed] ([yshift=-\os cm]0.5,0) -- ([yshift=\os cm]0.5,1) node[above]{$\nicefrac{1}{2}$};
  \draw[dashed] ([yshift=-\os cm]0.75,0) -- ([yshift=\os cm]0.75,1) node[above]{$\nicefrac{3}{4}$};
  \node[bin label] at ([yshift=-\os cm-0.05cm]0.5,0) {Original bin $\bin$};

  \begin{scope}[xshift={\w cm+\gap cm}]
    \draw[background item] (0,0) rectangle (1,1);
    \draw[named item] (0,0) rectangle (0.6,0.3);            
    \draw[named item] (0.4,0.6) rectangle (1,0.9);
    \draw[named item] (0.9,0.5) rectangle (1,0.8);
    \draw[named item] (0.65,0) rectangle (0.75,0.55);       
    \draw[freed region] (0,1) -- (0,0.6) -- (0.125,0.6) -- (0.125,0.85) -- (0.25,0.85)
      -- (0.25,0.45) -- (0.35,0.45) -- (0.35,0.9) -- (0.9,0.9) -- (0.9,0.8)
      -- (1,0.8) -- (1,1) -- cycle;
    \draw[dashed] ([xshift=-\os cm-0.2cm]0,0.5) node[left]{$\nicefrac{1}{2}$} -- ([xshift=\os cm]1,0.5);
    \draw[dashed] ([yshift=-\os cm]0.25,0) -- ([yshift=\os cm]0.25,1) node[above]{$\nicefrac{1}{4}$};
    \draw[dashed] ([yshift=-\os cm]0.5,0) -- ([yshift=\os cm]0.5,1) node[above]{$\nicefrac{1}{2}$};
    \draw[dashed] ([yshift=-\os cm]0.75,0) -- ([yshift=\os cm]0.75,1) node[above]{$\nicefrac{3}{4}$};
    \node[bin label] at ([yshift=-\os cm-0.05cm]0.5,0) {Repacked $\bin$};
  \end{scope}

  \begin{scope}[xshift={2*\w cm+2*\gap cm}]
    \draw (0,0) rectangle (1,1);
    \draw[special item] (0,0) rectangle (0.54,0.1);
    \draw[removed item] (0.54,0) rectangle (0.665,0.15);
    \draw[removed item] (0.665,0) rectangle (0.765,0.2);
    \draw[removed item] (0.765,0) rectangle (0.89,0.4);
    \draw[removed item] (0.89,0) rectangle (0.99,0.55);
    \draw[dashed] ([xshift=-\os cm-0.2cm]0,0.25) node[left]{$\nicefrac{1}{4}$} -- ([xshift=\os cm]1,0.25);
    \draw[dashed] ([xshift=-\os cm-0.2cm]0,0.75) node[left]{$\nicefrac{3}{4}$} -- ([xshift=\os cm]1,0.75);
    \draw[dashed] ([xshift=-\os cm-0.2cm]0,0.5) node[left]{$\nicefrac{1}{2}$} -- ([xshift=\os cm]1,0.5);
    \draw[dashed] ([xshift=-\os cm-0.2cm]0,0.05) node[left]{$\eps$} -- ([xshift=\os cm]1,0.05);
    \draw[dashed] ([yshift=-\os cm]0.5,0) -- ([yshift=\os cm]0.5,1) node[above]{$\nicefrac{1}{2}$};
    \node[bin label] at ([yshift=-\os cm-0.05cm]0.5,0) {L-half-bin $\bin'$};
  \end{scope}
\end{scope}

\begin{scope}[yshift={-\h cm-\rowgap cm}]
  \node[row label] at ([xshift=-0.85cm]0,0.5) {\emph{Case 2}};
  \draw[background item] (0,0) rectangle (1,1);
  \draw[named item]   (0,0) rectangle (0.55,0.3);           
  \draw[named item]   (0.45,0.7) rectangle (1,1);
  \draw[removed item] (0.25,0.45) rectangle (0.35,1);       
  \draw[removed item] (0.65,0) rectangle (0.75,0.55);       
  \draw[special item] (0.2,0.35) rectangle (0.65,0.45);     
  \draw[removed item] (0.35,0.6) rectangle (0.45,1);       
  \draw[removed item] (0.5,0.6) rectangle (0.75,0.7);
  \draw[removed item] (0.35,0.475) rectangle (0.65,0.575);
  \draw[removed item] (0.55,0) rectangle (0.65,0.3);
  \draw[dashed] ([xshift=-\os cm-0.2cm]0,0.5) node[left]{$\nicefrac{1}{2}$} -- ([xshift=\os cm]1,0.5);
  \draw[dashed] ([yshift=-\os cm]0.25,0) -- ([yshift=\os cm]0.25,1) node[above]{$\nicefrac{1}{4}$};
  \draw[dashed] ([yshift=-\os cm]0.5,0) -- ([yshift=\os cm]0.5,1) node[above]{$\nicefrac{1}{2}$};
  \draw[dashed] ([yshift=-\os cm]0.75,0) -- ([yshift=\os cm]0.75,1) node[above]{$\nicefrac{3}{4}$};
  \draw[dashed] ([yshift=-\os cm]0.9,0) -- ([yshift=\os cm]0.9,1) node[above]{$\eps$};
  \node[bin label] at ([yshift=-\os cm-0.05cm]0.5,0) {Original bin $\bin$};

  \begin{scope}[xshift={\w cm+\gap cm}]
    \draw[background item] (0,0) rectangle (1,1);
    \draw[freed region] (0.25,1) -- (0.25,0.45) -- (0.2,0.45) -- (0.2,0.3) -- (0.55,0.3)
      -- (0.55,0) -- (0.65,0) -- (0.65,0.7) -- (0.35,0.7) -- (0.35,1) -- cycle;
    \draw[named item] (0,0) rectangle (0.55,0.3);           
    \draw[named item] (0.35,0.7) rectangle (0.9,1);
    \draw[freed region] (0.9,0) rectangle (1,1);
    \draw[dashed] ([xshift=-\os cm-0.2cm]0,0.5) node[left]{$\nicefrac{1}{2}$} -- ([xshift=\os cm]1,0.5);
    \draw[dashed] ([yshift=-\os cm]0.25,0) -- ([yshift=\os cm]0.25,1) node[above]{$\nicefrac{1}{4}$};
    \draw[dashed] ([yshift=-\os cm]0.5,0) -- ([yshift=\os cm]0.5,1) node[above]{$\nicefrac{1}{2}$};
    \draw[dashed] ([yshift=-\os cm]0.75,0) -- ([yshift=\os cm]0.75,1) node[above]{$\nicefrac{3}{4}$};
    \draw[dashed] ([yshift=-\os cm]0.9,0) -- ([yshift=\os cm]0.9,1) node[above]{$\eps$};
    \node[bin label] at ([yshift=-\os cm-0.05cm]0.5,0) {Repacked $\bin$};
  \end{scope}

  \begin{scope}[xshift={2*\w cm+2*\gap cm}]
    \draw (0,0) rectangle (1,1);
    \draw[special item] (0,0.6) rectangle (0.45,0.7);       
    \draw[removed item] (0,0) rectangle (0.1,0.55);        
    \draw[removed item] (0.4,0) rectangle (0.5,0.55);
    \draw[removed item] (0.1,0) rectangle (0.2,0.4);        
    \draw[removed item] (0.25,0.5) rectangle (0.5,0.6);
    \draw[removed item] (0.1,0.4) rectangle (0.4,0.5);
    \draw[removed item] (0.3,0) rectangle (0.4,0.3);
    \draw[dashed] ([xshift=-\os cm-0.2cm]0,0.75) node[left]{$\nicefrac{3}{4}$} -- ([xshift=\os cm]1,0.75);
    \draw[dashed] ([xshift=-\os cm-0.2cm]0,0.5) node[left]{$\nicefrac{1}{2}$} -- ([xshift=\os cm]1,0.5);
    \draw[dashed] ([xshift=-\os cm-0.2cm]0,0.1) node[left]{$\eps$} -- ([xshift=\os cm]1,0.1);
    \draw[dashed] ([yshift=-\os cm]0.5,0) -- ([yshift=\os cm]0.5,1) node[above]{$\nicefrac{1}{2}$};
    \node[bin label] at ([yshift=-\os cm-0.05cm]0.5,0) {Vertical half-bin $\bin'$};
  \end{scope}
\end{scope}
\end{tikzpicture}%

%% file: figures/repackg-lhs-gap-items.tex
\pgfmathsetmacro{\w}{2.2}   
\pgfmathsetmacro{\h}{2.2}   
\pgfmathsetmacro{\os}{0.2} 
\pgfmathsetmacro{\gapA}{1}   
\pgfmathsetmacro{\gapB}{0.8}   
\pgfmathsetmacro{\rowgap}{0.9} 
\tikzset{
  bins/.style         = {x=\w cm, y=\h cm},    
  background item/.style = {draw, fill=colorBackgroundItems},
  named item/.style   = {draw, fill=colorNamedItems},
  removed item/.style = {draw, fill=colorRemovedItems},
  special item/.style = {draw, fill=colorSpecialItems},
  freed region/.style = {draw, fill=white},
  col label/.style    = {anchor=south, text height=1.5ex, text depth=0.25ex},
  row label/.style    = {anchor=south, rotate=90},
}

\begin{tikzpicture}[bins]
\begin{scope}[yshift={0}]  
  \node[row label] at ([xshift=-0.75cm]0,0.5) {\emph{Case 1}};
    \draw[background item] (0,0) rectangle (1,1);
    \draw[named item] (0,0) rectangle (0.6,0.26);    
    \draw[removed item] (0.4,0.7) rectangle (1,1);         
    \draw[named item] (0,0.49) rectangle (0.35,1);     
    \draw[named item]   (0.65,0) rectangle (0.75,0.55);    
    \draw[removed item] (0,0.26) rectangle (0.2,0.36);     
    \draw[removed item] (0.2,0.375) rectangle (0.4,0.475);
    \draw[dashed] ([xshift=-\os cm]0,0.5) node[left]{$\nicefrac{1}{2}$} -- ([xshift=\os cm]1,0.5);
    \draw[dashed] (0.5,0) -- ([yshift=\os cm]0.5,1) node[above]{$\nicefrac{1}{2}$};

    \begin{scope}[xshift={\w cm+\gapA cm}]
      \draw[background item] (0,0) rectangle (1,1);
      \draw[freed region] (0,1) -- (0,0.9) -- (0.4,0.9) -- (0.4,0.7) -- (1,0.7) -- (1,1) -- cycle;
      \draw[named item] (0,0) rectangle (0.6,0.26);    
      \draw[named item] (0,0.39) rectangle (0.35,0.9);     
      \draw[named item] (0.65,0) rectangle (0.75,0.55);    
      \draw[dashed] (-0, 0.9)node[left]{$1\tightminus\eps$} --(1.1,0.9) ;
    \end{scope}

    \begin{scope}[xshift={2*\w cm+\gapA cm+\gapB cm}]
      \draw (0,0) rectangle (1,1);
      \draw[removed item] (0.4,0) rectangle (1,0.3);       
      \draw[removed item] (0,0) rectangle (0.2,0.1);
      \draw[removed item] (0.2,0) rectangle (0.4,0.1);
      \draw[dashed] ([xshift=-\os cm]0,0.5) node[left]{$\nicefrac{1}{2}$} -- ([xshift=\os cm]1,0.5);
    \end{scope}
\end{scope}

\begin{scope}[yshift={-1*(\h cm+\rowgap cm)}]  
  \node[row label] at ([xshift=-0.75cm]0,0.5) {\emph{Case 2a}};
    \draw[background item] (0,0) rectangle (1,1);
    \draw[named item] (0,0) rectangle (0.6,0.26);    
    \draw[named item]   (0.4,0.7) rectangle (1,1);        
    \draw[named item] (0,0.49) rectangle (0.35,1);    
    \draw[removed item] (0.65,0) rectangle (0.75,0.55);    
    \draw[special item] (0.3,0.26) rectangle (0.65,0.36);  
    \draw[removed item] (0.2,0.375) rectangle (0.3,0.475);
    \draw[removed item] (0,0.26) rectangle (0.2,0.41);
    \draw[removed item] (0.75,0.2) rectangle (1,0.4);     
    \draw[dashed] ([xshift=-\os cm]0,0.5) node[left]{$\nicefrac{1}{2}$} -- ([xshift=\os cm]1,0.5);
    \draw[dashed] (0.5,0) -- ([yshift=\os cm]0.5,1) node[above]{$\nicefrac{1}{2}$};

    \begin{scope}[xshift={\w cm+\gapA cm}]
        \draw[background item] (0,0) rectangle (1,1);
        \draw[named item] (0,0) rectangle (0.6,0.26);    
        \draw[named item] (0.4,0.6) rectangle (0.65,0.9);    
        \draw[named item] (0.65,0.15) rectangle (0.75,0.45);
        \draw[named item] (0.75,0.5) rectangle (1,0.8);
        \draw[named item] (0,0.34) rectangle (0.2,0.85);    
        \draw[named item] (0.2,0.39) rectangle (0.35,0.9);
        \draw[freed region] (0,1) -- (0,0.85) -- (0.2,0.85) -- (0.2,0.9) -- (0.65,0.9)
                -- (0.65,0.45) -- (0.75,0.45) -- (0.75,0.8) -- (1,0.8) -- (1,1) -- cycle;
        \draw[dashed] (-0, 0.9)node[left]{$1\tightminus\eps$} --(1.1,0.9) ; 
    \end{scope}

    \begin{scope}[xshift={2*\w cm+\gapA cm+\gapB cm}]
      \draw (0,0) rectangle (1,1);
      \draw[removed item] (0.65,0) rectangle (0.75,0.55);  
      \draw[special item] (0.3,0) rectangle (0.65,0.1);
      \draw[removed item] (0.2,0) rectangle (0.3,0.1);
      \draw[removed item] (0,0) rectangle (0.2,0.15);
      \draw[removed item] (0.75,0) rectangle (1,0.2);
      \draw[dashed] (0.5,0) -- ([yshift=\os cm]0.5,1) node[above]{$\nicefrac{1}{2}$};
      \draw[dashed] (0,0.25) node[left]{$\nicefrac{1}{4}$} -- (0.5,0.25)
                    (0.5,0.75) -- (1,0.75) node[right]{$\nicefrac{3}{4}$};
    \end{scope}
\end{scope}

\begin{scope}[yshift={-2*(\h cm+\rowgap cm)}]  
  \node[row label] at ([xshift=-0.75cm]0,0.5) {\emph{Case 2b}};
    \draw[background item] (0,0) rectangle (1,1);
    \draw[named item] (0,0) rectangle (0.6,0.26);    
    \draw[named item]   (0.4,0.7) rectangle (1,1);         
    \draw[named item] (0,0.49) rectangle (0.35,1);    
    \draw[named item]   (0.65,0) rectangle (0.75,0.55);    
    \draw[special item] (0.3,0.26) rectangle (0.45,0.36);  
    \draw[removed item] (0.2,0.375) rectangle (0.3,0.475);
    \draw[removed item] (0,0.26) rectangle (0.2,0.41);
    \draw[removed item] (0.6,0.65) rectangle (1,0.7);     
    \draw[removed item] (0.5,0.55) rectangle (0.91,0.65);
    \draw[removed item] (0.8,0.4) rectangle (1,0.55);
    \draw[removed item] (0.89,0.3) rectangle (1,0.4);
    \draw[removed item] (0.8,0) rectangle (0.95,0.3);
    \draw[dashed] ([xshift=-\os cm]0,0.5) node[left]{$\nicefrac{1}{2}$} -- ([xshift=\os cm]1,0.5);
    \draw[dashed] (0.5,0) -- ([yshift=\os cm]0.5,1) node[above]{$\nicefrac{1}{2}$};
    \draw[dashed] (0.9,0) -- ([yshift=\os cm]0.9,1) node[above]{$1\tightminus\eps$};

    \begin{scope}[xshift={\w cm+\gapA cm}]
        \draw[background item] (0,0) rectangle (1,1);
        \draw[named item] (0,0) rectangle (0.6,0.26);    
        \draw[named item] (0.4,0.7) rectangle (1,1);        
        \draw[named item] (0,0.49) rectangle (0.35,1);     
        \draw[named item] (0.65,0) rectangle (0.75,0.55);    
        \draw[freed region] (0,0.26) -- (0.45,0.26) -- (0.45,0.36) -- (0.2,0.36)
                -- (0.2,0.41) -- (0,0.41) -- cycle;   
        \draw[freed region] (0.8,0) -- (0.95,0) -- (0.95,0.3) -- (1,0.3) -- (1,0.55)
                -- (0.91,0.55) -- (0.91,0.65) -- (1,0.65) -- (1,0.7) -- (0.6,0.7)
                -- (0.6,0.65) -- (0.5,0.65) -- (0.5,0.55) -- (0.8,0.55) -- (0.8,0.4)
                -- (0.89,0.4) -- (0.89,0.3) -- (0.8,0.3) -- cycle;  
    \end{scope}

    \begin{scope}[xshift={2*\w cm+\gapA cm+\gapB cm}]
      \draw (0,0) rectangle (1,1);
      \draw[special item] (0.3,0) rectangle (0.45,0.1);    
      \draw[removed item] (0.2,0) rectangle (0.3,0.1);
      \draw[removed item] (0,0) rectangle (0.2,0.15);
      \draw[removed item] (0.5,0.65) rectangle (0.9,0.7);  
      \draw[removed item] (0.5,0.55) rectangle (0.91,0.65);
      \draw[removed item] (0.5,0.4) rectangle (0.7,0.55);
      \draw[removed item] (0.5,0.3) rectangle (0.61,0.4);
      \draw[removed item] (0.5,0) rectangle (0.65,0.3);
      \draw[dashed] (0.5,0) -- ([yshift=\os cm]0.5,1) node[above]{$\nicefrac{1}{2}$};
      \draw[dashed] (0,0.25) node[left]{$\nicefrac{1}{4}$} -- (0.5,0.25)
                    (0.5,0.75) -- (1,0.75) node[right]{$\nicefrac{3}{4}$};
    \end{scope}
\end{scope}

\node[col label] at ([yshift=0.75cm]0.5,1) {Original $\bin$};
\begin{scope}[xshift={\w cm+\gapA cm}]
  \node[col label] at ([yshift=0.75cm]0.5,1) {Repacked $\bin$};
\end{scope}
\begin{scope}[xshift={2*\w cm+\gapA cm+\gapB cm}]
  \node[col label] at ([yshift=0.75cm]0.5,1) {Half-bin $\bin'$};
\end{scope}
\end{tikzpicture}%

%% file: figures/repackg-lhs-no-gap.tex
\begin{tikzpicture}
\pgfmathsetmacro{\w}{2.2}
\pgfmathsetmacro{\h}{2.2}
\pgfmathsetmacro{\os}{0.1}

\draw (0,0) rectangle (1*\w,1*\h);
\draw[fill=colorBackgroundItems](0,0) rectangle (1*\w,1*\h);
\draw[fill = colorNamedItems] (0*\w,0.0*\h) rectangle (0.6*\w,0.26*\h);
\draw[fill = colorNamedItems] (0.4*\w,0.7*\h) rectangle (1*\w,1*\h);

\draw[fill = white] (0.9*\w, 0*\h) -- (1*\w, 0*\h) -- (1*\w, 0.7*\h) --(0.6*\w, 0.7*\h) -- (0.6*\w, 0.55*\h) --(0.9*\w, 0.55*\h) --  (0.9*\w, 0*\h);

\draw[fill = colorNamedItems] (0.05*\w,1*\h) rectangle (0.35*\w,0.3*\h);

\draw[fill = colorNamedItems] (0.70*\w,0*\h) rectangle (0.80*\w,0.55*\h);

\draw[fill = colorRemovedItems] (0.8*\w, 0*\h) rectangle (0.95*\w, 0.2*\h);
\draw[fill = colorRemovedItems] (0.8*\w, 0.2*\h) rectangle (1*\w, 0.3*\h);
\draw[fill = colorRemovedItems] (0.85*\w, 0.3*\h) rectangle (1*\w, 0.55*\h);
\draw[fill = colorRemovedItems] (0.60*\w, 0.55*\h) rectangle (1*\w, 0.65*\h);
\draw[fill = colorRemovedItems] (0.52*\w, 0.65*\h) rectangle (1*\w, 0.7*\h);

\draw[dashed] (-\os-0.2,0.5*\h) node[left]{$\nicefrac{1}{2}$} --(\w+\os,0.5*\h);

\draw[dashed] (0.1*\w,-\os) --(0.1*\w,\h+\os) node[above]{\footnotesize $\eps$};
\draw[dashed] (0.5*\w,-\os) --(0.5*\w,\h+\os) node[above]{$\nicefrac{1}{2}$};
\draw[dashed] (0.9*\w,-\os) --(0.9*\w,\h+\os) node[above]{\footnotesize $1\tightminus\eps$};

\node[anchor=south,text height=1.5ex,text depth=0.25ex] at (0.5*\w,-0.3*\h)  {Original bin $\bin$};

\begin{scope}[xshift=2*\w cm]
\draw (0,0) rectangle (1*\w,1*\h);
\draw[fill=colorBackgroundItems](0,0) rectangle (1*\w,1*\h);
\draw[fill = colorNamedItems] (0*\w,0.0*\h) rectangle (0.6*\w,0.26*\h);
\draw[fill = colorNamedItems] (0.4*\w,0.7*\h) rectangle (1*\w,1*\h);

\draw[fill = white] (0.9*\w, 0*\h) -- (1*\w, 0*\h) -- (1*\w, 0.7*\h) --(0.6*\w, 0.7*\h) -- (0.6*\w, 0.55*\h) --(0.9*\w, 0.55*\h) --  (0.9*\w, 0*\h);

\draw[fill = colorNamedItems] (0.05*\w,1*\h) rectangle (0.35*\w,0.3*\h);

\draw[fill = colorNamedItems] (0.70*\w,0*\h) rectangle (0.80*\w,0.55*\h);

\draw[fill = white] (0.8*\w, 0*\h) -- (1*\w, 0*\h) -- (1*\w, 0.7*\h) -- (0.52*\w, 0.7*\h) -- (0.52*\w, 0.65*\h) -- (0.60*\w, 0.65*\h) -- (0.60*\w, 0.55*\h) -- (0.85*\w, 0.55*\h)  -- (0.85*\w, 0.3*\h) -- (0.8*\w, 0.3*\h) -- (0.8*\w, 0*\h) ;

\draw[dashed] (-\os-0.2,0.5*\h) node[left]{$\nicefrac{1}{2}$} --(\w+\os,0.5*\h);

\draw[dashed] (0.1*\w,-\os) --(0.1*\w,\h+\os) node[above]{\footnotesize $\eps$};
\draw[dashed] (0.5*\w,-\os) --(0.5*\w,\h+\os) node[above]{$\nicefrac{1}{2}$};
\draw[dashed] (0.9*\w,-\os) --(0.9*\w,\h+\os) node[above]{\footnotesize $1\tightminus\eps$};

\node[anchor=south,text height=1.5ex,text depth=0.25ex] at (0.5*\w,-0.3*\h)  {Repacked $\bin$};
\end{scope}


\begin{scope}[xshift = 3.5*\w cm]
\draw (0,0) rectangle (1*\w,1*\h);

\draw[fill = colorRemovedItems] (0*\w, 0*\h) rectangle (0.15*\w, 0.2*\h);
\draw[fill = colorRemovedItems] (0*\w, 0.2*\h) rectangle (0.2*\w, 0.3*\h);
\draw[fill = colorRemovedItems] (0*\w, 0.3*\h) rectangle (0.15*\w, 0.55*\h);
\draw[fill = colorRemovedItems] (0*\w, 0.55*\h) rectangle (0.4*\w, 0.65*\h);
\draw[fill = colorRemovedItems] (0*\w, 0.65*\h) rectangle (0.48*\w, 0.7*\h);

\draw[dashed] (-\os-0.2,0.5*\h) node[left]{$\nicefrac{1}{2}$} --(\w+\os,0.5*\h);
\draw[dashed] (-\os-0.2,0.75*\h) node[left]{$\nicefrac{3}{4}$} --(\w+\os,0.75*\h);

\draw[dashed] (0.5*\w,-\os) --(0.5*\w,\h+\os) node[above]{$\nicefrac{1}{2}$};
\draw[dashed] (0.1*\w,-\os) --(0.1*\w,\h+\os) node[above]{\footnotesize $\eps$};

\node[anchor=south,text height=1.5ex,text depth=0.25ex] at (0.5*\w,-0.3*\h)  {Vertical half-bin $\bin'$};
\end{scope}

\end{tikzpicture}

%% file: figures/profile_separation.tex
\begin{tikzpicture}[x=0.85cm,y=0.6cm,font=\small]
\colorlet{profileBlue}{blue!75!black}
\colorlet{profileRed}{orange!85!black}
\draw[->,gray!70] (0,0)--(9.5,0) node[right] {$x$};
\fill[pattern=north east lines, pattern color=gray]
    (2.65,4.5) -- (3,4.5)
    -- (3,1.8) -- (2.65,1.8)
    -- cycle;

\fill[pattern=north east lines, pattern color=gray]
    (6,4.5) -- (6.25,4.5)
    -- (6.25,1.85) -- (6,1.85)
    -- cycle;
\foreach \x in {1,2,3,4,5,6,7,8,9}{\draw[gray!65,densely dotted] (\x,0)--(\x,4.6);}
\draw[profileBlue,very thick] (0,2.75)--(.45,2.75)--(.45,3.05)--(.95,3.05)--(.95,2.9)--(1.4,2.9)--(1.4,3.3)--(1.9,3.3)--(1.9,3.05)--(2.3,3.05)--(2.3,3.4)--(2.65,3.4)--(2.65,1.8)--(3.05,1.8)--(3.05,2.05)--(3.55,2.05)--(3.55,1.9)--(4.05,1.9)--(4.05,2.2)--(4.55,2.2)--(4.55,1.95)--(5.05,1.95)--(5.05,2.1)--(5.55,2.1)--(5.55,1.85)--(6.25,1.85)--(6.25,3.45)--(6.7,3.45)--(6.7,3.2)--(7.2,3.2)--(7.2,3.55)--(7.65,3.55)--(7.65,3.35)--(8.15,3.35)--(8.15,3.65)--(8.65,3.65)--(8.65,3.35)--(9.2,3.35);

\draw[profileRed,very thick] (0,3.4)--(3,3.4)--(3,2.2)--(6,2.2)--(6,3.65)--(9.2,3.65);
\draw[profileBlue,dash pattern=on 4pt off 3pt] (2.65,-0.25)--(2.65,3.95);
\draw[profileBlue,dash pattern=on 4pt off 3pt] (6.25,-0.25)--(6.25,3.95);
\draw[profileRed,dash pattern=on 4pt off 3pt] (3,0)--(3,4.05);
\draw[profileRed,dash pattern=on 4pt off 3pt] (6,0)--(6,4.05);
\node[below=5pt,profileBlue] at (2.65,0) {$\hat x_j$};
\node[below=5pt,profileBlue] at (6.25,0) {$\hat x_{j+1}$};
\node[profileRed] at (3,4.65) {$\check x_j$};
\node[profileRed] at (6,4.65) {$\check x_{j+1}$};
\draw[->,profileRed,thick] (2.69,.65)--(2.97,.65);
\draw[->,profileRed,thick] (6.21,.95)--(6.03,.95);
\node[black!65] at (4.5,2.48) {$\hat P_j$};
\node[black!65] at (1.3,3.72) {$\hat P_{j-1}$};
\node[black!65] at (7.55,3.98) {$\hat P_{j+1}$};

\begin{scope}[shift={(0.3,0.5)}]
\draw[profileBlue,very thick] (0,0)--(.5,0) node[right,black] {$\hat P$ };
\draw[profileRed,very thick] (0,0.5)--(0.5,0.5) node[right,black] {$P$};
\end{scope}
\node[gray!65,rotate=90] at (1.85,1.55) {$\mu$-grid};

\begin{scope}[shift={(13,0.0)}]
\draw[->,gray!70] (0,0)--(3,0) node[right] {$x$};
\foreach \x in {1,2}{\draw[gray!65,densely dotted] (\x,0)--(\x,4.6);}

\draw[thick, profileBlue]
(0,2.8) -- (0.2,2.8)
-- (0.2,3.1) -- (0.4,3.1)
-- (0.4,2.9) -- (0.6,2.9)
-- (0.6,3.3) -- (0.8,3.3)
-- (0.8,3.0) -- (1.2,3.0)
-- (1.2,2.0) -- (1.3,2.0)
-- (1.3,2.3) -- (1.5,2.3)
-- (1.5,1.9) -- (1.7,1.9)
-- (1.7,2.2) -- (1.8,2.2)
-- (1.8,3.5) -- (2.1,3.5)
-- (2.1,3.3) -- (2.4,3.3)
-- (2.4,3.6) -- (2.7,3.6)
-- (2.7,3.2) -- (3.0,3.2);

\draw[thick, profileRed]
    (0,3.3) -- (1,3.3)
    -- (1,3.6) -- (3,3.6);

\draw[profileBlue,dash pattern=on 4pt off 3pt] (1.2,0.25) node[below,profileBlue] {$\hat x_j$}--(1.2,3.95);
\draw[profileBlue,dash pattern=on 4pt off 3pt] (1.8,-0.3) node[below,profileBlue] {$\hat x_{j+1}$}--(1.8,3.95);

\draw[->,profileRed] (1.2,.65)--(2,.65);
\draw[->,profileRed] (1.8,.95)--(1,.95);

\draw[profileRed,dash pattern=on 4pt off 3pt] (1,3.6) --(1,4.5) node[above]{$\check x_{j+1}$};

\fill[pattern=north east lines, pattern color=gray]
    (1,4.5) -- (2,4.5)
    -- (2,3.5) -- (1.8,3.5)
    -- (1.8,2.2) -- (1.7,2.2)
    -- (1.7,1.9) -- (1.5,1.9)
    -- (1.5,2.3) -- (1.3,2.3)
    -- (1.3,2.0) -- (1.2,2.0)
    -- (1.2,3.0) -- (1,3.0)
    -- cycle;

\end{scope}
\end{tikzpicture}

%% file: figures/subfigure-profiles.tex
\begin{subfigure}[t]{0.34\textwidth}
        \centering
        \begin{tikzpicture}[
            xscale=4,
            yscale=0.7,
            item/.style={draw, fill=gray!15},
            guide/.style={dashed, magenta, thick},
            profile/.style={blue!70!black, thick},
            every node/.style={font=\small},
            roundedprofile/.style={teal!70!black, very thick},
            vguide/.style={densely dashed, teal!70!black, thin}
        ]
        
        \def\xmid{0.52}
        \def\xright{1.12}
        \def\ytop{3.60}
        \pgfmathsetmacro{\ystep}{\ytop/5}
        \draw[opacity=0] (-0.05,-0.90) rectangle (1.15,3.95);

        \foreach \yb/\xs/\xe/\hi in {
            0.00/0.00/0.77/0.38,   
            0.38/0.11/0.85/0.42,   
            0.80/0.17/1.17/0.50,   
            1.30/0.24/0.82/0.35,   
            1.65/0.31/1.00/0.56,   
            2.21/0.36/0.95/0.52,   
            2.73/0.43/1.10/0.47,   
            3.20/0.50/1.07/0.40    
        }{
            \draw[item] (\xs,\yb) rectangle (\xe,\yb+\hi);
        }
        
        \draw[profile]
            (0.00,0.00) -- (0.00,0.38)
            -- (0.11,0.38) -- (0.11,0.80)
            -- (0.17,0.80) -- (0.17,1.30)
            -- (0.24,1.30) -- (0.24,1.65)
            -- (0.31,1.65) -- (0.31,2.21)
            -- (0.36,2.21) -- (0.36,2.73)
            -- (0.43,2.73) -- (0.43,3.20)
            -- (0.50,3.20) -- (0.50,3.60)
            -- (\xmid,3.60);
        
        \draw[guide] (\xmid,-0.25) -- (\xmid,3.90) node[right,rotate=90] {$\ell/2^{k+1}$};

        \foreach \i in {1,...,5}{
            \draw[blue!35, semithick] (0,\i*\ystep) -- (\xright,\i*\ystep);
        }
        \draw[|-|,thick,blue!35]
            (1.18,0) -- (1.18,\ystep)
            node[midway,below,rotate=90,black] {$\eps h(\IHor_{k,\ell})$};

        \foreach \x/\lab in {
            0.11/2,
            0.24/3,
            0.31/4,
            0.43/5
        }{
            \draw[vguide] (\x,0) -- (\x,3.90) node[right, rotate=90] {$x_{k,\ell,\lab}$};
        } 
        \end{tikzpicture}
        \caption{Original profile.}
\end{subfigure}\hfill
\begin{subfigure}[t]{0.32\textwidth}
        \centering
        \begin{tikzpicture}[
            xscale=4,
            yscale=0.7,
            item/.style={draw, fill=gray!15},
            guide/.style={dashed, magenta, thick},
            profile/.style={blue!70!black, thick},
            every node/.style={font=\small},
            roundedprofile/.style={orange, ultra thick},
            vguide/.style={densely dashed, teal!70!black, thin}
        ]
        
        \def\xmid{0.52}
        \def\xright{1.12}
        \def\ytop{3.60}
        \pgfmathsetmacro{\ystep}{\ytop/5}
        \draw[opacity=0] (-0.05,-0.90) rectangle (1.15,3.95);
        \begin{scope}[yshift=-\ystep cm]
        \foreach \yb/\xs/\xe/\hi in {
            0.00/0.00/0.77/0.38,   
            0.38/0.11/0.85/0.42,   
            0.80/0.17/1.17/0.50,   
            1.30/0.24/0.82/0.35,   
            1.65/0.31/1.00/0.56,   
            2.21/0.36/0.95/0.52,   
            2.73/0.43/1.10/0.47,   
            3.20/0.50/1.07/0.40    
        }{
            \draw[item] (\xs,\yb) rectangle (\xe,\yb+\hi);
        }
        \draw[item,pattern=north west lines] (0.00,0.00) rectangle (0.77,0.38);
        \draw[item,pattern=north west lines] (0.11,0.38) rectangle (0.85,\ystep);
        \end{scope}
        
        \draw[
            decorate,
            decoration={brace,amplitude=4pt}
        ]
        (0.88,0.00) -- (0.88,-0.72)
        node[midway,right=5pt] {$ \in \IHor_{\rem}$};
        
        \draw[profile]
            (0.00,0.00) -- (0.00,0.38)
            -- (0.11,0.38) -- (0.11,0.80)
            -- (0.17,0.80) -- (0.17,1.30)
            -- (0.24,1.30) -- (0.24,1.65)
            -- (0.31,1.65) -- (0.31,2.21)
            -- (0.36,2.21) -- (0.36,2.73)
            -- (0.43,2.73) -- (0.43,3.20)
            -- (0.50,3.20) -- (0.50,3.60)
            -- (\xmid,3.60);
        
        \draw[guide] (\xmid,-0.25) -- (\xmid,3.90) node[right, rotate=90] {$\ell/2^{k+1}$};

        \foreach \i in {1,...,5}{
            \draw[blue!35, semithick] (0,\i*\ystep) -- (\xright,\i*\ystep);
        }

        \draw[roundedprofile]
            (0.00,0.00) -- (0.11,0.00)
            -- (0.11,0.80) -- (0.24,0.80)
            -- (0.24,1.65) -- (0.31,1.65)
            -- (0.31,2.21) -- (0.43,2.21)
            -- (0.43,4*\ystep) -- (\xmid,4*\ystep);
        
        \draw[thin,orange] (\xmid,3.20) -- ++(0.1,0.7) node[right,black]{$\check{P}_{k,\ell}$};
        \foreach \x/\lab in {
            0.11/2,
            0.24/3,
            0.31/4,
            0.43/5
        }{
            \draw[vguide] (\x,0) -- (\x,3.90) node[right, rotate=90] {$x_{k,\ell,\lab}$};
        }   
        \end{tikzpicture}
        \caption{Rounded profile.}
\end{subfigure}\hfill
\begin{subfigure}[t]{0.32\textwidth}
        \centering
        \begin{tikzpicture}[
            xscale=4,
            yscale=0.7,
            item/.style={draw, fill=gray!15},
            guide/.style={dashed, magenta, thick},
            profile/.style={blue!70!black, thick},
            every node/.style={font=\small},
            roundedprofile/.style={orange, ultra thick},
            vguide/.style={densely dashed, teal!70!black, thin}
        ]
        
        \def\xmid{0.52}
        \def\xright{1.12}
        \def\ytop{3.60}
        \pgfmathsetmacro{\ystep}{\ytop/5}
        \draw[opacity=0] (-0.05,-0.90) rectangle (1.15,3.95);
        \begin{scope}[shift={(0,-\ystep)}]
        \foreach \yb/\xs/\xe/\hi in {
            0.00/0.00/0.77/0.38,   
            0.38/0.11/0.85/0.42,   
            0.80/0.11/1.11/0.50,   
            1.30/0.24/0.82/0.35,   
            1.65/0.24/0.93/0.56,   
            2.21/0.31/0.90/0.52,   
            2.73/0.43/1.10/0.47,   
            3.20/0.43/1.00/0.40    
        }{
            \draw[item] (\xs,\yb) rectangle (\xe,\yb+\hi);
        }
        \draw[item,pattern=north west lines] (0.00,0.00) rectangle (0.77,0.38);
        \draw[item,pattern=north west lines] (0.11,0.38) rectangle (0.85,\ystep);
        \end{scope}
        
        \draw[profile]
            (0.00,0.00) -- (0.00,0.38)
            -- (0.11,0.38) -- (0.11,0.80)
            -- (0.17,0.80) -- (0.17,1.30)
            -- (0.24,1.30) -- (0.24,1.65)
            -- (0.31,1.65) -- (0.31,2.21)
            -- (0.36,2.21) -- (0.36,2.73)
            -- (0.43,2.73) -- (0.43,3.20)
            -- (0.50,3.20) -- (0.50,3.60)
            -- (\xmid,3.60);
        
        \draw[guide] (\xmid,-0.25) -- (\xmid,3.90) node[right, rotate=90] {$\ell/2^{k+1}$};

        \foreach \i in {1,...,5}{
            \draw[blue!35, semithick] (0,\i*\ystep) -- (\xright,\i*\ystep);
        }
        
        \draw[roundedprofile]
            (0.00,0.00) -- (0.11,0.00)
            -- (0.11,0.80) -- (0.24,0.80)
            -- (0.24,1.65) -- (0.31,1.65)
            -- (0.31,2.21) -- (0.43,2.21)
            -- (0.43,4*\ystep) -- (\xmid,4*\ystep);
        
        \foreach \x/\lab in {
            0.11/2,
            0.24/3,
            0.31/4,
            0.43/5
        }{
            \draw[vguide] (\x,0) -- (\x,3.90) node[right, rotate=90] {$x_{k,\ell,\lab}$};
        }   
        \end{tikzpicture}
        \caption{Shifted rectangles.}
\end{subfigure}